\documentclass[11pt,letterpaper]{article}
\usepackage[T1]{fontenc}
\usepackage{lmodern}
\usepackage[margin=1.02in,headheight=14pt]{geometry}
\usepackage{amsmath,amsthm,amssymb,mathtools,booktabs,microtype,xcolor}
\usepackage{longtable}

\renewcommand{\mathtt}{\mathrm}
\definecolor{link}{RGB}{18,66,104}
\usepackage[colorlinks=true,allcolors=link,bookmarksnumbered=true]{hyperref}
\hypersetup{pdftitle={Joint Lower Bounds on the Maximum Partial Hamming Correlation of Frequency-Hopping Sequence Sets},pdfsubject={Frequency-hopping sequence sets}}
\newtheorem{theorem}{Theorem}[section]
\newtheorem{proposition}[theorem]{Proposition}
\newtheorem{corollary}[theorem]{Corollary}
\newtheorem{lemma}[theorem]{Lemma}
\newtheorem{conjecture}[theorem]{Conjecture}
\theoremstyle{definition}
\newtheorem{example}[theorem]{Example}

\numberwithin{equation}{section}
\newcommand{\F}{\mathbb F}
\newcommand{\Z}{\mathbb Z}
\newcommand{\E}{\mathbb E}
\newcommand{\cS}{\mathcal S}
\newcommand{\cT}{\mathcal T}
\newcommand{\cI}{\mathcal I}
\newcommand{\cD}{\mathcal D}
\newcommand{\1}{\mathbf 1}
\newcommand{\ceil}[1]{\left\lceil #1\right\rceil}
\newcommand{\floor}[1]{\left\lfloor #1\right\rfloor}
\newcommand{\ph}[1]{P_{\cS}(#1)}
\newcommand{\hs}{h^*}
\newcommand{\OPT}{\operatorname{OPT}}
\newcommand{\gap}{\Delta^*}
\newcommand{\Tr}{\operatorname{Tr}}
\newcommand{\ord}{\operatorname{ord}}
\newcommand{\wt}{\boldsymbol w}
\newcommand{\positive}[1]{\left(#1\right)_{+}}
\newcommand{\doi}[1]{\href{https://doi.org/#1}{doi:\nolinkurl{#1}}}
\DeclareMathOperator{\tr}{tr}
\allowdisplaybreaks[4]
\newcommand{\AuthorNames}{Xing Liu}
\newcommand{\Affiliations}{College of Electrical Engineering, Sichuan University, Chengdu 610065, China \\ liuxing4@126.com}
\title{Joint Lower Bounds on the Maximum\\[3pt]
Partial Hamming Correlation of\\[3pt]
Frequency-Hopping Sequence Sets}
\author{\AuthorNames}
\hypersetup{pdfauthor={\AuthorNames},
 pdfkeywords={frequency-hopping sequence sets, maximum partial Hamming correlation, joint lower bounds, incompatibility of window optima}}
\date{}
\makeatletter
\renewcommand{\maketitle}{%
\begin{center}
{\LARGE\bfseries\@title\par}
\ifx\AuthorNames\empty\else\medskip{\large \AuthorNames\par}\smallskip{\small\Affiliations\par}\fi
\end{center}}
\makeatother
\begin{document}
\maketitle

\begin{abstract}
The minima of the maximum partial Hamming correlation at different
window lengths can be incompatible. Among sets of four quinary
frequency-hopping sequences of period $31$, the minima at lengths
$5$ and $10$ are $2$ and $3$, respectively. No set attains both.
For nonnegative weights $u,v$, the minimum weighted sum is
$2u+3v+\min\{u,v\}$. This excess over separately attainable minima
motivates joint lower bounds in which one set serves every length.
We derive such bounds by counting cyclic separations, packing
overlapping windows and imposing consistency on the transition
tables of the shifted sequences.
Over every nonbinary finite field we construct infinite families
with exact two-window excess $\min\{u,v\}$. For a family of binary sets of
period $2(2^r-1)$, a short window of weight $u$ and
$r-O(\log r)$ consecutive longer windows of total weight $v$ give
exact excess $\min\{u,2v\}$. In a second binary family the excess
for two proper windows of unit weight grows at least as
$(1/126-o(1))N^{5/18}$, where $N$ is the period. We also exhibit
minimal incompatible collections of three, four and five lengths.
For the quinary parameters we determine the minimum sum over all
$31$ lengths to be $141$ and classify the three minimizing profiles.
The individual minima at lengths $11$, $15$ and $16$ remain open.
\end{abstract}


\section{Introduction}\label{sec:intro}
How much is lost when one frequency-hopping sequence (FHS) set
must serve several observation lengths? Write $\ph{L}$ for the
maximum number of coincidences in $L$ consecutive positions over
all starting phases and nontrivial comparisons in $\cS$. For four
sequences of period $31$ over five symbols we prove
\begin{equation}\label{eq:first}
 \min_{\cS}\ph{5}=2,\qquad \min_{\cS}\ph{10}=3,\qquad
 \boxed{\min_{\cS}\big(\ph{5}+\ph{10}\big)=6.}
\end{equation}
The pairs $(2,4)$ and $(3,3)$ occur. To exclude $(2,3)$ we show that
attaining $2$ at length $5$ forces an entire correlation profile,
including a peak of $4$ at length $10$. It follows that for $u,v\ge0$,
\begin{equation}\label{eq:firstwt}
 \min_{\cS}\{u\ph{5}+v\ph{10}\}=2u+3v+\min\{u,v\}.
\end{equation}
The last term is the cost of requiring a common set.
If $u>v$, a decimation attaining $(2,4)$ is optimal.
If $v>u$, a different decimation attaining $(3,3)$ is optimal.
Both constructions come from quinary $m$-sequences and both
are optimal when $u=v$. The two-window calculation is proved in
Section~\ref{constr} without assuming the optimum over all $31$
lengths.

\subsection{Relation to strict optimality}
Full-period bounds include those of Peng and Fan \cite{PF}.
Niu et al.\ \cite{Niu}, Zhou et al.\ \cite{Zhou} and Cai et al.\
\cite{Cai} derived bounds for a specified observation length.
Wang and Peng \cite{WP} compared the resulting pointwise estimates.
Related problems include bounds on family size \cite{CaiSize} and
on average partial correlation \cite{RFZ}. In our objective each
window length has its own worst comparison and starting position.
We take those maxima before summing the weighted costs.

In the strict optimality problem, one asks for equality in a
prescribed bound at every window length. Bao and Ji \cite{BJ}
characterized this property by cyclic distances between coincidences.
Xie et al.\ \cite{Xie} constructed strictly optimal sets using
trace maps and a general construction. Yang and Liu \cite{YL}
used interleaving to construct optimal sets and extended the method
to the low-hit-zone setting. Han, Peng and Liu \cite{HPL}
obtained nonexistence results for low-hit-zone sets.
For conventional sets, Liu, Zhou and Li \cite{A2} gave two
nonexistence conditions. Section~\ref{sec:setup} explains why
a single length, $L=2$, already prevents equality under either
condition. Liu and Zhou \cite{A4} gave a different bound for
low-hit-zone sets and its conventional specialization.
Their improved Singleton bound \cite{A5} exploits cyclic shifts.
Liu \cite{A1} and Liu and Zeng \cite{A3} developed linear programming
bounds for conventional and low-hit-zone sequences, respectively.

The distinction can be stated using two minimizations.
For a prescribed estimate $b_L\le\min_{\cS}P_{\cS}(L)$,
nonexistence of a strictly optimal set may follow from strict
inequality at a single length. The question studied here is whether
\[
 \min_{\cS}\sum_L w_L P_{\cS}(L)
 \;>\;\sum_L w_L\min_{\cS} P_{\cS}(L)
\]
can hold when the two sides range over exactly the same class
of sets. Every term on the right is attainable. A strict
inequality therefore identifies an obstruction to using one
set across the selected lengths.

\subsection{Contributions and scope}
To the best of our knowledge, \eqref{eq:first} is the first example
of incompatible true optima at two proper lengths ($L<N$) for
conventional FHS sets with unrestricted delays. We are also unaware
of an earlier weighted joint bound in this setting with a positive
excess over the weighted sum of attainable minima. Formula
\eqref{eq:firstwt} determines that excess for every $u,v>0$.
These priority claims concern true minima. Nonexistence results
for simultaneous equality in prescribed bounds are discussed above.

\paragraph{General bounds.}
By Theorem~\ref{th:prime}, if one set attains the prescribed bounds
at several eligible lengths, some prime divides the full-period
bound $d$ and every attained bound value at those lengths.
Theorem~\ref{th:coverhit}
conditions on one coincidence and allows fractional window covers.
Section~\ref{sec:pack} counts disjoint classes of received words
on overlapping intervals. Corollary~\ref{pk:weights} converts
the resulting alternatives into a weighted bound.
Theorem~\ref{th:fourcounts} and Corollary~\ref{cor:slide} relate
peaks at consecutive lengths to those at longer lengths.
Proposition~\ref{prop:r7cuts} strengthens this test by using the
same transition tables for every length.

\paragraph{Exact values and growth.}
Section~\ref{sec:family} gives exact weighted gaps over finite
fields, including all weights on the first $44$ lengths at
period $80$ under the size conditions of Theorem~\ref{fam:80}.
In the binary case Theorem~\ref{hy:binaryfamily} treats a growing
interval of long windows for every integer $r\ge512$.
Section~\ref{sec:unbounded} takes a different approach.
A moment bound gives unbounded excess even for two unit weights.
Theorem~\ref{th:twogap} gives an exponent of $1/4$, improved to
$5/18$ in Corollary~\ref{cor:power}. Corollary~\ref{cor:r7transfer}
transfers the finite bound to all lengths for arbitrary alphabets.

\paragraph{Minimal collections and attaining sets.}
Section~\ref{sec:conj} asks how many lengths can be indispensable
for incompatibility. We prove the cases of orders two through five
of Conjecture~\ref{conj:main}, allowing a single sequence at
orders four and five. Sections~\ref{sec:sample} and~\ref{sec:five}
use decimations to attain joint bounds. For the ternary pair at
period $13$ we determine the optimum for every weight vector.
For the four quinary sequences at period $31$ we determine $28$
individual minima and the optimum for unit weights on all lengths.

\subsection{Selected exact gaps}
The table gives costs above the sum of the true individual minima.
Weights are arbitrary and nonnegative on the indicated lengths and
zero elsewhere. All delays and starting positions are allowed.
\begin{center}
\normalsize
\renewcommand{\arraystretch}{1.25}
\begin{tabular}{@{}llll@{}}
\toprule
$(N,M,q)$ & Lengths & Exact gap & Formula or result\\
\midrule
$(31,4,5)$ & $5,10$ & $\min\{w_5,w_{10}\}$ & \eqref{eq:firstwt}\\
$(13,2,3)$ & $1,\ldots,13$ & $\min\{w_4,w_7\}$ & \eqref{eq:exact}\\
$(13,2,2)$ & $5,8,10$ & $\min\{w_5,w_8,w_{10}\}$ & \eqref{tri:opt}\\
$(254,M,2)$ & $127,138,139$ & $\min\{w_{127},2(w_{138}+w_{139})\}$ & Sec.~\ref{sec:254}\\
$(q^r-1,M,q)$ & $A,B$ & $\min\{w_A,w_B\}$ & \eqref{fam:exact}\\
\bottomrule
\end{tabular}
\end{center}
For period $254$ use the range in Proposition~\ref{prop:prime254}. The last row
uses the hypotheses of Theorem~\ref{fam:main}, with $q>2$,
$A=(q^r-1)/(q-1)$ and $B=A+r$. In the third row, setting any one
of the three weights to zero gives zero gap. This is why bounds on
pairs alone cannot describe every joint optimum.

\paragraph{Reading the proofs.}
For \eqref{eq:firstwt}, start with the shifted rows in
Section~\ref{sec:shifted}, then use Sections~\ref{sec:gaps}--\ref{constr}
and Appendix~\ref{five}. Section~\ref{unit} proves the total $141$
before classifying its minimizers. Sections~\ref{weighted} and~\ref{local}
treat weighted costs and small collections. Sections~\ref{sec:moments}--\ref{sec:sampling}
distinguish necessary conditions for an improvement from exact
optima in restricted classes. For the general transition bounds,
one can go directly from Section~\ref{sec:setup} to the definition
of $B_s$ in Section~\ref{sec:lags} and then to
Sections~\ref{sec:slide} and~\ref{sec:cuts}. Appendices~\ref{app:order4}
and~\ref{app:order5} complete the arguments of Section~\ref{sec:conj}
independently of the quinary analysis.

\par
\begingroup
\setcounter{tocdepth}{1}
\normalsize
\makeatletter
\renewcommand*\l@section{\vskip 2.4pt\@dottedtocline{1}{0em}{2.2em}}
\makeatother
\tableofcontents
\endgroup
\setcounter{tocdepth}{2}
\par

\section{Frequency-hopping sequences and window optima}\label{sec:setup}
\subsection{Partial Hamming correlation of an FHS set}\label{sec:phc}
We use the partial Hamming correlation function of Bao and Ji
\cite{BJ}. We denote the function by $H$ and its maxima by $P$.
Let $F=\{f_0,\ldots,f_{q-1}\}$ be a frequency alphabet of size
$q\ge2$. An FHS of length $N\ge2$ over $F$ is a sequence
$X=(x(t))_{t=0}^{N-1}$ with $x(t)\in F$. We extend $X$ periodically
by taking all time indices modulo $N$. An $(N,M;q)$-FHS set
$\cS=\{X_0,\ldots,X_{M-1}\}$ consists of $M$ distinct such sequences,
where $1\le M\le q^N$. We write $X_i(t)$ for the symbol of $X_i$
at time $t$. A common alphabet is fixed when taking minima over sets.

For $X=(x(t))$ and $Y=(y(t))$ in $\cS$, let $h[a,b]=1$ if $a=b$
and $h[a,b]=0$ otherwise. The \emph{partial Hamming correlation}
at time delay $\tau$ over a correlation window of length $L$
starting at $j$ is
\begin{equation}\label{eq:phc}
 H_{X,Y}(\tau;j\mid L)
   =\sum_{t=j}^{j+L-1}h[x(t),y(t+\tau)],
 \qquad 0\le j,\tau<N,\quad 1\le L\le N.
\end{equation}
It is a partial Hamming autocorrelation if $X=Y$ and a partial
Hamming cross-correlation if $X\ne Y$. For a single sequence and for a pair of distinct sequences, respectively, put
\begin{equation}\label{eq:individualPHC}
\begin{aligned}
 P_X^{\mathrm a}(L)
    &=\max_{\substack{0\le j<N\\1\le\tau<N}}H_{X,X}(\tau;j\mid L),\\
 P_{X,Y}^{\mathrm c}(L)
    &=\max_{\substack{0\le j<N\\0\le\tau<N}}H_{X,Y}(\tau;j\mid L)
      \qquad(X\ne Y).
\end{aligned}
\end{equation}
Only autocorrelation excludes zero delay. The maximum partial
Hamming autocorrelation and cross-correlation of $\cS$ are
\[
 P_{\cS}^{\mathrm a}(L)=\max_{X\in\cS}P_X^{\mathrm a}(L),\qquad
 P_{\cS}^{\mathrm c}(L)=\max_{\substack{X,Y\in\cS\\X\ne Y}}P_{X,Y}^{\mathrm c}(L)
 \quad(M\ge2).
\]
For $M=1$ set $P_{\cS}^{\mathrm c}(L)=0$ and keep the same
autocorrelation convention. The \emph{maximum partial Hamming
correlation} of the FHS set is
\begin{equation}\label{eq:peak}
 \boxed{\ph{L}=\max\{P_{\cS}^{\mathrm a}(L),P_{\cS}^{\mathrm c}(L)\}.}
\end{equation}
At $L=N$, \eqref{eq:phc} is independent of $j$ and gives the
periodic Hamming correlation $H_{X,Y}(\tau)$. Its nontrivial maximum
is $\lambda=\ph{N}$. The notation $(N,M,\lambda;q)$ specifies this
additional parameter. It may vary when only $(N,M,q)$ are fixed.
\subsection{Single-window and joint optima}\label{sec:objectives}
For a fixed FHS set we call $\ph{L}$ the peak at length $L$ and write $P(L)$ for short. We call
$(P(1),\ldots,P(N))$ its correlation profile. For fixed $(N,M,q)$,
the true single-window minimum and the joint optimum are
\begin{equation}\label{eq:objectives}
 \hs(L)=\min_{\cS}\ph{L},\qquad
 \OPT(\wt)=\min_{\cS}\sum_{L=1}^N w_L\ph{L},\qquad w_L\ge0 .
\end{equation}
Both minima range over all $(N,M;q)$-FHS sets unless otherwise stated.
In $\OPT(\wt)$ one set serves all lengths. The maximizing comparison
and starting position in \eqref{eq:peak} may vary with $L$.

Select a collection of lengths by setting all other weights to zero. Define the \emph{incompatibility gap}
\begin{equation}\label{eq:gap}
 \gap(\wt)=\OPT(\wt)-\sum_{L=1}^N w_L\hs(L).
\end{equation}
Finiteness guarantees that all the minima exist. In particular,
\[
 \gap(\wt)=\min_{\cS}\sum_{L=1}^N w_L\bigl(\ph{L}-\hs(L)\bigr).
\]
Each summand is nonnegative. Thus $\gap(\wt)=0$ precisely when
a single set attains $\hs(L)$ for every length of positive weight.
The choice of positive weights affects the size of the gap, while
its vanishing depends only on their support. For a subset $I$ of lengths, let $\mathbf1_I$ denote its indicator vector.
Thus $\OPT(\mathbf1_I)$ is the least sum of the peaks on $I$.
If lower estimates for $\hs(L)$ are used in place of the true
minima, a strict gain over their weighted sum alone does not prove
a positive gap. For that purpose one may compare a joint lower
bound with the weighted sum of individual upper bounds.

\paragraph{Window operations.}
We use $x_+=\max(x,0)$ and $[E]$ for the indicator of a statement
$E$. Extending a window by one position and splitting it into two
consecutive intervals give, respectively,
\begin{equation}\label{eq:windowops}
 P(L)\le P(L+1)\le P(L)+1,\qquad P(a+b)\le P(a)+P(b)
\end{equation}
whenever the displayed lengths lie in $[1,N]$. The first pair
of inequalities also holds for $\hs$ by taking minima. In the
second inequality all three peaks refer to the same set.
\paragraph{Pareto optimality.}
If $w_L>0$ at every length, each minimizer is Pareto optimal. Indeed,
decreasing one peak without increasing any other would strictly decrease
the weighted sum. This implication alone gives no bound on the size of
a smaller collection of lengths on which the same set is optimal.

\subsection{Shifted sequences and projection counts}\label{sec:shifted}
For the counting arguments we use an equivalent form of
\eqref{eq:peak}. Write $T=MN$. For each label $u=(i,a)$ with
$0\le i<M$ and $a\in\Z_N$, form the cyclic shift
$x_u(t)=X_i(a+t)$. For $u'=(i',b)$,
\[
 \sum_{t=0}^{L-1}h[x_u(t),x_{u'}(t)]
 = H_{X_i,X_{i'}}(b-a;a\mid L).
\]
Here and below residues are represented by integers in $[0,N-1]$.
If $i=i'$, distinct labels require $b-a\ne0$. If $i\ne i'$,
every delay is allowed. Conversely each permitted $(j,\tau)$
arises from $a=j$ and $b=j+\tau$ modulo $N$. Therefore
\begin{equation}\label{eq:shifted}
 \ph{L}=\max_{u\ne u'}\sum_{t=0}^{L-1}h[x_u(t),x_{u'}(t)].
\end{equation}
The maximum is taken over distinct labels even when the shifted
sequences coincide. This convention preserves \eqref{eq:peak}
for FHSs with a shorter least period and for members that are
cyclic shifts of one another.

Choose an ordered pair of distinct labels uniformly and set
\[
 Y_t=h[x_u(t),x_{u'}(t)],\qquad
 R=\sum_{t\in\Z_N}Y_t,\qquad J_s=\sum_{t\in\Z_N}Y_tY_{t+s}.
\]
In this counting model $Y=(Y_t)_{t\in\Z_N}$ denotes the binary \emph{coincidence word} of the two shifted sequences. Its distribution is invariant under cyclic shift. In particular, $P(L)$ is the largest number of ones in any length-$L$ interval of any coincidence word in the support. For an integer $a\ge1$ put
\begin{equation}\label{eq:constants}
 c_a=\frac{b_a(2T-(b_a+1)a)}{T(T-1)},\quad b_a=\floor{T/a},\quad
 p=c_q,\quad v=c_{q^2},\quad d=\ceil{Np},\quad\delta=d-Np .
\end{equation}
Partitioning the labels into at most $a$ classes gives at least $T(T-1)c_a$ ordered pairs of distinct labels in the same class. Indeed, transferring an element from a larger class to a smaller one reduces the count whenever the sizes differ by at least two. The minimum follows by balancing the sizes. Also $c_a\le1/a$ by averaging over independent uniform assignments.

Partition by the symbols in a specified set $S$ of coordinates. This gives
\begin{equation}\label{eq:proj}
 \Pr(Y_i=1\text{ for every }i\in S)\ge c_{q^{|S|}} .
\end{equation}
Consequently
\begin{equation}\label{eq:lag}
 \E R\ge Np,\qquad \E J_s\ge Nv\quad(1\le s<N),\qquad
 \sum_{s=1}^{N-1}J_s=R(R-1).
\end{equation}
The last equality counts ordered pairs of different ones in a single word.

A word of weight $R$ has on average $LR/N$ ones in a length-$L$ interval. As a result,
\begin{equation}\label{eq:avg}
 P(L)\ge \ceil{LP(N)/N}\ge \ceil{Ld/N}.
\end{equation}
For $T>q$, a convenient single-window estimate is
\begin{equation}\label{eq:base}
 P(L)\ge\ell(L):=\max\left\{\ceil{Ld/N},\
  \ceil{\frac{1+\sqrt{1+4L(L-1)v}}2},\
  \min\{L,\ceil{\log_q T}-1\}\right\}.
\end{equation}
For the second term set $C=\sum_{t=0}^{L-1}Y_t$. By \eqref{eq:proj},
\[
 P(L)(P(L)-1)\ge\E[C(C-1)]\ge L(L-1)v.
\]
Since $T>q$ forces $P(L)\ge1$, solving this inequality gives the stated bound. For the third, take $j=\min\{L,\ceil{\log_q T}-1\}$. Since $q^j<T$, two distinct labels agree in the first $j$ columns of the window. If $T\le q$, assigning distinct symbols to all $T$ original positions gives $P(L)=0$ simultaneously for every $L$.

\subsection{Strict optimality relative to prescribed bounds}
Given a lower bound $\ph{L}\ge B(L)$, an FHS set is
\emph{strictly optimal with respect to $B$} if $\ph{L}=B(L)$ for
every $1\le L\le N$. This entails $\ph{L}=\hs(L)$ at every length.
For a set attaining all the true minima, strict optimality with respect
to $B$ is equivalent to $B(L)=\hs(L)$ for every $L$.

In the formulas below take $T>q$ and write $p_0=(T-q)/(q(T-1))$. The unrounded full-period estimates underlying the Peng--Fan bounds \cite{PF} are $Np_0$ and $Np$, with $p_0\le p$ by the sum-of-squares inequality. The corresponding single-rounding and nested-rounding expressions are
\begin{equation}\label{eq:two}
 B_1(L;\rho)=\ceil{L\rho},\qquad
 B_2(L;\rho)=\ceil{\frac LN\ceil{N\rho}},\qquad
 \rho\in\{p_0,p\}.
\end{equation}
The former arise in the full-zone specialization of the partial-correlation bounds \cite{Niu,Zhou}. The latter appear in the improvement by Cai et al.\ \cite{BJ,Cai}. In our notation, bounds (7) and (8) of Liu, Zhou and Li
\cite[p.~1831]{A2} are $B_1(L;p)$ and $B_2(L;p)$, respectively.
Their two nonexistence theorems read as follows.
\begin{itemize}
\item By \cite[Theorem~1, p.~1831]{A2}, if $MN>q^2$ and $q\ge2$,
there is no strictly optimal set with respect to $B_1(L;p)$,
the bound of Niu et al.
\item By \cite[Theorem~2, p.~1832]{A2}, if $MN>q^2$, $N>2$
and $q\ge 2N/(N-2)$, there is no strictly optimal set with respect
to $B_2(L;p)$, the bound of Cai et al.
\end{itemize}
Here $MN>q^2$ is equivalent to $N>q^2/M$, and $N>2$ makes
the denominator in the second condition positive.
For completeness, $MN>q^2$ forces $P(2)=2$. But $B_1(2;\rho)\le1$ because $\rho\le 1/q$. Under the second condition, $\ceil{N\rho}\le N/q+1\le N/2$, so $B_2(2;\rho)\le1$ as well. At $(31,4,5)$ both obstructions apply already at $L=2$.

\paragraph{The Liu--Zhou bound and its full-zone specialization.}
In the notation of Liu and Zhou \cite{A4}, the family size, sequence length, alphabet size and window length are $U,V,\rho,W$, respectively. These correspond to $M,N,q,L$ here. Let $0\le K\le N-1$ be the largest permitted delay, with $M(K+1)>1$. Let $P_{\cS,K}(L)$ denote the maximum partial Hamming correlation over delays $0,\ldots,K$, using ordered sequence pairs and excluding trivial autocorrelation. Theorem~1 of \cite{A4} gives
\[
       P_{\cS,K}(L)\ge\min\{\ceil{\log_q(M(K+1))}-1,L\}.
\]
Taking $K=N-1$ gives the lower bound for conventional sets in \cite[Corollary~1, Eq.~(6), p.~879]{A4},
\begin{equation}\label{eq:family}
       \boxed{\ph{L}\ge\min\{\ceil{\log_q(MN)}-1,L\}.}
\end{equation}
To see both assertions directly, suppose $r=P_{\cS,K}(L)<L$. Take the $M(K+1)$ shifted labels with phases from $0$ through $K$. Order any two by phase so that their relative delay lies in the zone. Their first $r+1$ symbols cannot be identical. Hence $M(K+1)\le q^{r+1}$. If $r=L$, the minimum with $L$ makes the bound automatic.

This is the third term of \eqref{eq:base}. For the quinary example in \eqref{eq:first}, it gives $P(2)\ge2$, resolving the individual obstruction at length two. At lengths five and ten, \eqref{eq:base} gives $2$ and $3$, respectively. Indeed $d=6$, $v=1/31$ and $5^2<124<5^3$. Both values turn out to be exact. Their sum still falls short of the joint optimum.

\section{A joint bound from cyclic separations}\label{sec:prime}
We compare two counts of the same separations. Projection bounds
force many separations to occur in words of maximum weight if
$P(N)=d$. If the attained bounds at eligible lengths and $d$ had
no common prime divisor, these equalities would force $P(N)=d$
and exclude too many separations.
Until Section~\ref{sec:small} assume $v>0$ and $d\ge2$, with $v,d,\delta$ as in \eqref{eq:constants}.
Choose an integer $1\le k\le N$ and distinct lengths $L_1,\ldots,L_k$ in $[1,N]$.
For each $i$ take any established integer lower bound $\ell_i$
with $\ceil{dL_i/N}\le\ell_i\le\hs(L_i)$. Define
\begin{equation}\label{eq:budget}
 b=\floor{\frac{\delta(d-1)(d-2)}{Nv}},\qquad g=\gcd(d,N).
\end{equation}
For a nonnegative integer $\Gamma$, put
\begin{equation}\label{eq:lambda}
 \Lambda(\Gamma)=
 \begin{cases}
 N-g(2\floor{\Gamma/g}+1)+2\floor{\Gamma/d},&2\Gamma<N,\\[2pt]
 2\max\{0,\floor{(N-\Gamma-1)/d}\},&2\Gamma\ge N.
 \end{cases}
\end{equation}
The data needed from the $i$th window are
\begin{equation}\label{eq:radii}
 e_i=N\ell_i-dL_i,\qquad z_i=\frac d{\gcd(d,\ell_i)},\qquad
 \Gamma_i=(z_i+d/z_i-2)e_i.
\end{equation}

\begin{theorem}[Common prime divisor]\label{th:prime}
Let $\cI=\{i:\Lambda(\Gamma_i)>b\}$. For each sequence set there is a prime $\pi\mid d$, possibly depending on the set, such that
\[
  i\in\cI,\quad P(L_i)=\ell_i\quad\Longrightarrow\quad \pi\mid\ell_i.
\]
In particular, for arbitrary nonnegative weights,
\begin{equation}\label{eq:main}
 \boxed{\displaystyle
 \sum_{i=1}^k w_{L_i} \ph{L_i}\ \ge\
 \sum_{i=1}^k w_{L_i}\ell_i+\sum_{i\in\cI}w_{L_i}
 -\max_{\substack{\pi\mid d\\\pi\ {\rm prime}}}
       \sum_{\substack{i\in\cI\\\pi\mid\ell_i}}w_{L_i} .}
\end{equation}
The bound holds also with $\cI$ replaced by the simpler set
\begin{equation}\label{eq:simple}
 \{i:\Gamma_i<N-d(1+\floor{b/2})\}.
\end{equation}
\end{theorem}

When the $\ell_i$ are exact, the correction is a lower
bound for \eqref{eq:gap} even for positive weights outside the
list, since all other peaks are at least their individual minima. For numerical estimates that have not been
proved sharp, it quantifies the gain over those estimates.
The correction in \eqref{eq:main} is the weight that must be discarded to make all remaining eligible bounds divisible by one prime factor of $d$. For two eligible lengths with $\gcd(d,\ell_1,\ell_2)=1$, it is at least $\min(w_{L_1},w_{L_2})$. For any eligible $i$ with $\gcd(d,\ell_i)=1$ one has $P(L_i)\ge\ell_i+1$. With more windows the same formula accounts for both effects.

\subsection{Proof of Theorem~\ref{th:prime}}
\begin{lemma}\label{lem:missing}
If $P(N)=d$, there are at most $b$ nonzero cyclic separations absent from every coincidence word of weight $d$.
\end{lemma}
\begin{proof}
Let $S$ consist of the $s\in\{1,\ldots,N-1\}$ for which $J_s=0$
in every coincidence word of weight $d$. Since $R\le d$, integrality gives $\Pr(R<d)\le \E(d-R)\le\delta$. Thus \eqref{eq:lag} yields
\[
 Nv|S|\le\sum_{s\in S}\E J_s\le
 \E\big[\1_{\{R<d\}}R(R-1)\big]\le\delta(d-1)(d-2).
\]
\end{proof}

\begin{lemma}\label{lem:count}
The integer $\Lambda(\Gamma)$ counts the $t\in\{1,\ldots,N-1\}$ satisfying
\begin{equation}\label{eq:missing}
       |dt-jN|>\Gamma\quad\text{for every }1\le j<d.
\end{equation}
In particular, $\Lambda(\Gamma)>0$ implies $\Gamma<N-d$.
\end{lemma}
\begin{proof}
If $2\Gamma\ge N$, the intervals $[jN-\Gamma,jN+\Gamma]$ overlap or touch. The uncovered ends are $dt<N-\Gamma$ and
$d(N-t)<N-\Gamma$. Each contains
$\max\{0,\floor{(N-\Gamma-1)/d}\}$ admissible integers $t$, yielding the second line of \eqref{eq:lambda}. If $2\Gamma<N$, work first modulo $N$ and include the interval with center zero. The residues $dt\bmod N$ are precisely the multiples of $g$, each with multiplicity $g$. There are $g(2\floor{\Gamma/g}+1)$ covered residues counted with multiplicity. To retain only the centers $jN$ with $1\le j<d$, remove the two endpoint regions $dt\le \Gamma$ and $d(N-t)\le \Gamma$. Together they account for $1+2\floor{\Gamma/d}$ values of $0\le t<N$, including $0$. Subtract the resulting count from $N-1$. Finally, $d\le\ceil{N/2}$ since $p\le1/q$. Between the first and last centers an integer is within $\floor{N/2}\le N-d$ of a center. Outside them the maximum distance for $dt$ is $N-d$.
\end{proof}

\begin{proof}[Proof of Theorem~\ref{th:prime}]
Let $J=\{i\in\cI:P(L_i)=\ell_i\}$. If $J$ is empty any prime
divisor of $d$ suffices. Otherwise, suppose for a contradiction that
$\gcd(d,\{\ell_a:a\in J\})=1$.

\emph{Producing all residues.}
Choose $i\in J$ maximizing $e_i$. The residues $\ell_a$, $a\in J$,
generate $\Z_d$, and the subgroup generated by $\ell_i$ has order
$z_i$. Their images generate the quotient of order $d/z_i$ even
using only additions, since inverses in a finite group are positive
multiples. A shortest path from zero to a prescribed coset visits
no vertex twice. Thus at most $d/z_i-1$ additions reach that coset,
and at most $z_i-1$ further additions of $\ell_i$ reach any specified
residue in it. This covers $z_i=1$ and $z_i=d$, when one of
the two parts of the path is empty. Maximizing $e_i$ once gives
a single error bound for all the residues.

For each $1\le j<d$, write $n_{j,a}$ for the multiplicities in such
a sum with residue $j$. Then
\[
 \sum_{a\in J}n_{j,a}\ell_a=f_jd+j,\qquad
 E_j=\sum_{a\in J}n_{j,a}e_a\le(d/z_i+z_i-2)e_i=\Gamma_i
\]
with $f_j\ge0$. Indeed $e_a\in[0,e_i]$ and the total number of
summands is at most $d/z_i+z_i-2$. Using $dL_a=N\ell_a-e_a$
gives $d\sum_a n_{j,a}L_a=N(f_jd+j)-E_j$. Thus
\begin{equation}\label{eq:concat}
 A_j=\sum_{a\in J}n_{j,a}L_a=f_jN+r_j,\qquad
 r_j=\frac{jN-E_j}{d}.
\end{equation}
In particular $r_j$ is integral. Lemma~\ref{lem:count} and
$\Lambda(\Gamma_i)>b\ge0$ give $\Gamma_i<N-d$. Hence
$1<(N-\Gamma_i)/d\le r_j\le (d-1)N/d<N$.

\emph{Forcing the full-period maximum.}
For any coincidence word $Y$, let $C_Y(a,l)=\sum_{t=0}^{l-1}Y_{a+t}$
for integers $l\ge0$, with indices reduced modulo $N$. Splitting
an $A_j$-interval into periods and, independently, into the prescribed
windows gives
\[
 f_jR+C_Y(a,r_j)=C_Y(a,A_j)
   \le\sum_{b\in J}n_{j,b}P(L_b)=f_jd+j
 \quad\text{for every }a.
\]
This uses only the original peaks at lengths at most $N$, even
when $A_j>N$. If $f_1=0$, then $r_1\ge2$ gives $P(2)\le1$, contrary to
$v>0$ and \eqref{eq:lag} at lag one. If $f_1\ge1$, a word of weight
at least $d+1$, read from a one, would give at least
$f_1(d+1)+1>f_1d+1$ ones. Thus $P(N)\le d$, with equality by
\eqref{eq:avg}.

\emph{Bounding separations in both directions.}
In a word of weight $d$, let $t$ be the forward distance from a
one to its $j$th successor. Starting there, the $f_j$ full periods
contribute $f_jd$ ones, so the residual interval of length $r_j$
contains at most $j$. If $t<r_j$ that interval would contain the
initial one and its next $j$ successors. Hence $t\ge r_j$, with
equality permitted because the right endpoint is excluded.
From the successor
back to the original one the rank is $d-j$, so $N-t\ge r_{d-j}$.
Consequently
\[
 jN-\Gamma_i\le jN-E_j\le dt\le jN+E_{d-j}\le jN+\Gamma_i .
\]
Every ordered pair of distinct ones has some such rank. The same
$\Lambda(\Gamma_i)>b$ separations are therefore absent from all
weight-$d$ words, contradicting Lemma~\ref{lem:missing}.

It follows that $\gcd(d,\{\ell_a:a\in J\})>1$ for nonempty $J$.
Choose any prime divisor $\pi$ of this gcd. For every eligible index
with $\pi\nmid\ell_i$, integrality gives $P(L_i)\ge\ell_i+1$.
Their extra weight is at least
\[
 \sum_{i\in\cI}w_{L_i}
  -\sum_{\substack{i\in\cI\\\pi\mid\ell_i}}w_{L_i},
\]
which is at least the claimed correction even though the prime
may depend on the set. This proves \eqref{eq:main}. For \eqref{eq:simple}, the first $1+\floor{b/2}$ positive separations and their negatives all satisfy \eqref{eq:missing}. They number $2(1+\floor{b/2})>b$ and are distinct since $d\ge2$ and $d(1+\floor{b/2})<N$.
\end{proof}

\paragraph{Extension to neighboring windows.}
The same prime gives a bound at every length, including lengths
outside the original list. Let $l(L)$ be any known lower bound on
$P(L)$ and define
\[
 b_\pi(L)=\max\left\{l(L),\
 \max_i\big(\ell_i+[i\in\cI,\ \pi\nmid\ell_i]-(L_i-L)_+\big)\right\}.
\]
For arbitrary nonnegative weights $u_L$ we obtain
\[
 \sum_{L=1}^N u_L P(L)\ge
 \min_{\substack{\pi\mid d\\\pi\ \mathrm{prime}}}
 \sum_{L=1}^N u_L b_\pi(L).
\]
Indeed, $P(L)$ is nondecreasing and increases by at most one
at each step. Apply both facts to the simultaneous bounds at
$L_i$ for the prime supplied by Theorem~\ref{th:prime}.
Taking $l(L_i)\ge\ell_i$ and restricting to the given lengths
recovers at least the right side of \eqref{eq:main}.

\begin{example}[Two intervals of lengths]\label{ex:160}
Take $(N,M,q)=(160,5,26)$. Here $d=6$, $\delta=30/799$ and $b=\floor{375/31}=12$. For the lengths in $A=\{47,\ldots,53\}$ and $B=\{74,\ldots,80\}$, the respective baselines $\ceil{dL/N}$ are $2$ and $3$. Within each interval $\Gamma_i$ is largest at the shortest length. At these two lengths we obtain
\[
\begin{array}{c|rrrrr}
 L&\ell&e&z&\Gamma&\Lambda(\Gamma)\\ \hline
 47&2&38&3&114&14\\
 74&3&36&2&108&16
\end{array}
\]
Both groups are eligible. Writing $W_A=\sum_{L\in A}w_L$ and similarly for $B$, we conclude that
\[
 \sum_{L\in A\cup B} w_L P(L)\ge 2W_A+3W_B+\min(W_A,W_B).
\]
With unit weights this gives $42$. The three estimates in \eqref{eq:base} together give only $35$. Indeed $T<q^3$, and $v=248/(800\cdot799)$ gives $53\cdot52v<2$ and $80\cdot79v<6$. This comparison does not require the fourteen separate estimates to be sharp.
\end{example}

\subsection{A direct inequality for repeated windows}
A useful alternative does not require factoring $d$. It applies when a combination of window lengths leaves a short remainder.

\begin{proposition}\label{prop:tail}
Let $a_i\ge0$ be integers, $\sum_i a_iL_i=fN+s$ with $2\le s<N$. If
\[
   Nv\min\{2(s-1),N-1\}>\delta(d-1)(d-2),
\]
then $\sum_i a_iP(L_i)\ge fd+2$.
\end{proposition}
\begin{proof}
If $f=0$, use $P(2)=2$. If $f\ge1$ and $P(N)\ge d+1$, start at a one in a word attaining the full-period maximum. Otherwise $P(N)=d$. The set of nonzero residues represented by $\pm1,\ldots,\pm(s-1)$ has more than $b$ elements. By Lemma~\ref{lem:missing}, a word of weight $d$ has two ones in an interval of length $s$. In each case, concatenate the prescribed windows from the indicated starting position.
\end{proof}

For example, at $(N,M,q)=(3569,4,118)$, one has $d=30$, $\delta=6/2855$, and $\delta(d-1)(d-2)/(Nv)=3045/22$. Since $5\cdot2498+1903=4N+117$ and $232>3045/22$, the proposition gives $5P(2498)+P(1903)\ge122$. The baselines $21,16$ give only $121$ in this combination, so $P(2498)+P(1903)\ge38$.

\subsection{What projection counts can certify}\label{sec:sharp}
Consider the relaxation in which $Y$ has any shift-invariant distribution on $\{0,1\}^N$ satisfying \eqref{eq:proj} for every nonempty $S$. Define each peak by maximizing over the support and all starting positions. Every sequence set yields such a distribution. In this subsection use the baseline $\ell_i=\ceil{dL_i/N}$. The proofs of Theorem~\ref{th:prime} and Proposition~\ref{prop:tail} apply verbatim to this relaxation.

\begin{theorem}[Sharpness under projection counts]\label{th:project}
Suppose $q^2<T\le q^3$, $d\ge2$, and every selected index belongs to $\cI$. Put
\[
 B=\ceil{N/d},\qquad r=dB-N,\qquad
 a=\floor{\frac{d-\floor{N/(2B)}-1}{2}} .
\]
If
\begin{equation}\label{eq:projtest}
 r<B,\qquad Nv\le \min\{1/4,a/(4B)\},\qquad
 L_i\le\ell_i B-r\quad\text{for all }i,
\end{equation}
then the right side of \eqref{eq:main} equals the minimum weighted sum in the relaxation.
\end{theorem}

\begin{proof}
Fix a prime $\pi\mid d$. Form a word of length $dB$ by putting ones at
\[
 jB+U_{j\bmod\pi},\qquad 0\le j<d.
\]
Let $U_{\pi-1}=0$. Independently for each of the other residue classes, use zero with probability $1/2$ and a uniform offset in $\{0,\ldots,B-1\}$ with probability $1/2$. Delete the last $r$ positions, all zero by construction, and apply a uniform cyclic shift.

Before deletion every interval of length $(d-\ell_i)B$ contains at least $d-\ell_i-1$ complete blocks. When $\ell_i=d$ the required estimate is trivial. If $\pi\mid\ell_i$, periodicity with period $\pi B$ gives exactly $d-\ell_i$ ones. The lower estimates persist upon deletion of zeros, since an interval in the shortened word comes from an interval of at least the same length. Taking complements and using \eqref{eq:projtest}, we obtain
\begin{equation}\label{eq:upperproj}
       P(L_i)\le \ell_i+\1_{\{\pi\nmid\ell_i\}}.
\end{equation}

Each position has probability $d/N\ge p$ of being a one. Projections on at least three positions have lower bound zero. For a pair it suffices by symmetry to consider $1\le t\le N/2$. Write $t=jB+s$ with $0\le s<B$. When $s=0$, blocks $0$ and $j$ both have offset zero with probability at least $1/4$. For $s>0$, call a block nonfixed if its residue is different from $\pi-1$. Use the following pairs of blocks, without wrapping around the end of the word.
\begin{itemize}
\item If $\pi\nmid j$, take two blocks $j$ apart with the second offset variable nonfixed. Require offsets $0,s$ in that order.
\item If $\pi\mid j$, take two blocks $j+1$ apart with the first offset variable nonfixed. Require offsets $B-s,0$ in that order.
\end{itemize}
In either case the two offset classes differ. There are at least $d-j-1$ consecutive candidates for the block required to have a nonfixed offset, at least $a$ of which are nonfixed. Each pair succeeds with probability at least $1/(4B)$, and the resulting ordered point pairs are distinct. In the second
case the realized separation is $(j+1)B-(B-s)=t$, including
$j=0$. None of the chosen ones is deleted. Linearity of expectation gives $\E J_t\ge Nv$. The random rotation then gives the required two-column probability. Choosing a prime that maximizes the retained weight in \eqref{eq:main} proves equality by \eqref{eq:upperproj}.
\end{proof}

\begin{example}\label{ex:2698}
For $(N,M,q)=(2698,3,89)$ we have $d=30$, $b=\floor{146160/173}=844$, $B=90$, $r=2$, $a=7$ and $Nv=346/24279<7/360$. The following quantities come directly from \eqref{eq:lambda} and \eqref{eq:radii}.
\[
 \begin{array}{c|rrr}
  \text{lengths}&\ell&\max \Gamma_i&\min \Lambda(\Gamma_i)\\ \hline
  A=\{537,538\}&6&702&1338\\
  B'=\{897,898\}&10&770&1206\\
  C=\{1347,1348\}&15&900&956
 \end{array}
\]
The largest length in each group is $\ell B-r$. Thus for actual sequence sets
\[
 \sum_{L\in A\cup B'\cup C} w_L P(L)
 \ge 6W_A+10W_{B'}+15W_C+\min(W_A,W_{B'},W_C).
\]
With unit weights the right side is $64$. In the relaxation, the primes $2,3,5$ preserve respectively the groups $(A,B')$, $(A,C)$ and $(B',C)$, so each pair of groups can attain its baselines. Attainment for actual sequence sets requires further information.
\end{example}

\subsubsection{Arbitrarily many essential lengths in the relaxation}
\begin{corollary}\label{cor:order}
For every $k\ge2$ there are $k$ lengths such that every proper subcollection attains its separate minima simultaneously in the relaxation, but the whole collection does not. The gap in that model is $\min_i w_{L_i}$ for weights supported on these lengths.
\end{corollary}
\begin{proof}
Choose distinct primes $\pi_1,\ldots,\pi_k$ with $D=\prod_i\pi_i\ge40$. For any $M\ge1$ let
\[
 q=M(D-1)+1,\quad B=q+1,\quad N=DB-1,\quad
 b_i=D/\pi_i,\quad L_i=N-b_iB .
\]
Here $T=q(MD+1)-1$ and $T-q^2=Mq-1$, so $q^2<T<2q^2$. Substitution in \eqref{eq:constants} gives $Np=D=d$ and $Nv=2(Mq-1)/(M(T-1))<2/q$. Also $a\ge(D-3)/4$, and $(D-3)/(16B)>2/q$ for $q\ge D\ge40$. Thus \eqref{eq:projtest} holds since $\ell_i=D-b_i$ and $L_i=\ell_i B-1$.

We have $e_i=b_i$ and $\Gamma_i\le(D-1)^2<N-D$, so all windows pass \eqref{eq:simple} with $b=0$. Each $\pi_i$ divides every $\ell_j$ except $\ell_i$, and no prime divides $D$ and all the $\ell_j$. The assertion follows from Theorems~\ref{th:prime} and~\ref{th:project}.
\end{proof}

\subsubsection{An additional restriction from the shift action}
For the very same lengths the situation for actual sequences is different. We give a direct proof because it locates the obstruction to lifting the preceding distributions.

\begin{proposition}\label{prop:run}
Suppose $N>2$, $d=Np$ is a positive integer, $d<N-1$, and integers $k\ge2$ and $f\ge1$ satisfy $k\mid d$ and $kL=fN-1$. Then
\begin{equation}\label{eq:run}
                       P(L)\ge fd/k+1 .
\end{equation}
In this proposition only, we extend \eqref{eq:phc} and \eqref{eq:peak} to $L>N$ by periodicity.
\end{proposition}
\begin{proof}
Assume $P(L)\le fd/k$. Averaging gives $R\le\floor{fNd/(fN-1)}=d$ for every pair, forcing $R=d$ by \eqref{eq:lag}. Let $C_L(t)$ count the ones starting at $t$ in a window of length $L$ and put $E_t=fd/k-C_L(t)$. Then
\[
 \sum_{b=0}^{k-1}E_{t+bL}=fd-C_{fN-1}(t)=Y_{t-1}.
\]
Each $E_t$ is a nonnegative integer. Since $\gcd(L,N)=1$, reading in steps of $L$ traverses the entire word. Each unit of $E$ contributes a block of $k$ consecutive ones in this order, with no overlap. As $R<N$, each maximal run of ones has length divisible by $k$.

Now take one original sequence $X$ and write $u_i=X(iL)$. The comparison at lag $L$ has a maximal run $u_i=u_{i+1}$ of length $r$ divisible by $k$. After translating assume the run starts at $i=0$. Then $u_0=\cdots=u_r$ differs from both $u_{-1}$ and $u_{r+1}$. Thus $u_i=u_{i+2}$ holds in a maximal run of length $r-1$ starting at zero. This is a nontrivial comparison since $N>2$ and $\gcd(L,N)=1$. Its run length contradicts divisibility by $k$.
\end{proof}
For Corollary~\ref{cor:order} one has $\pi_iL_i=(\pi_i-1)N-1$. Consequently every actual set satisfies $P(L_i)\ge\ell_i+1$ separately. An obstruction involving an arbitrary number of lengths in the projection model therefore does not establish such an obstruction for true single-window optima.

\subsection{When the two-column lower bound vanishes}\label{sec:small}
We now consider $q<T\le q^2$, for which $v=0$. Write $W_I=\sum_{L\in I}w_L$ for a set $I$ of lengths. Coincidences at two specified positions are still constrained because the rows are cyclic shifts. For a nonzero lag $t$ define the $q\times q$ matrix
\[
 B_t(a,b)=\#\{(j,i):X_j(i)=a,\ X_j(i+t)=b\},\qquad \theta_t=\tr B_t.
\]
The row and column sums with the same index coincide. The trace $\theta_t$ is the sum of the $M$ full-period autocorrelations at lag $t$.

\begin{theorem}\label{th:lag}
Suppose $q<T\le q^2$. For integers $2\le s\le N$, $0\le h<N$, set
\[
 k=q^2-T,\quad u=\floor{N/q},\quad
 \cD_s=\{1\le t<N:\min(t,N-t)<s\},
\]
\[
 U_t=\begin{cases}2M\floor{h/2},&2t=N,\\ Mh,&2t\ne N,\end{cases}
 \qquad V_t=U_t-\1_{\{t\in\cD_s,\ U_t=q-k+1\}} .
\]
If $\min_{t\in\cD_s}U_t<q-k$ or $\sum_{t=1}^{N-1}V_t<Mu(2N-(u+1)q)$, then
\begin{equation}\label{eq:low}
 P(s)\ge2 \quad\text{or}\quad P(N)\ge h+1.
\end{equation}
Under the same numerical test, for any integer lower bounds
$\ell_L\le\hs(L)$ and nonnegative weights,
\begin{equation}\label{eq:loww}
\sum_{L=1}^N w_L(P(L)-\ell_L)\ge
\min\left\{\sum_{L\ge s}w_L(2-\ell_L)_+,\
 \sum_{L=1}^N w_L\positive{\ceil{L(h+1)/N}-\ell_L}\right\}.
\end{equation}

\end{theorem}
\begin{proof}
Suppose $P(s)\le1$ and $P(N)\le h$. For $1\le t<s$, an entry of $B_t$ at least two would give two labels agreeing at both $0$ and $t$. Thus $B_t$ is a zero-one matrix for every $t\in\cD_s$, using $B_{N-t}=B_t^{\mathsf T}$. Its complement has $k$ ones with matching row and column sums. Exactly one off-diagonal one is impossible, so $\theta_t\ge q-k$ and $\theta_t\ne q-k+1$. For all $t$, $\theta_t\le U_t$ because hits at a half-period lag occur in pairs. Hence $\theta_t\le V_t$. If $n_{j,a}$ is the number of occurrences of $a$ in $X_j$, then
\[
 \sum_{t=1}^{N-1}\theta_t=\sum_{j,a} n_{j,a}(n_{j,a}-1)
       \ge Mu(2N-(u+1)q)
\]
by balancing frequencies within each word. This proves \eqref{eq:low}. Monotonicity of $P$ and \eqref{eq:avg} give \eqref{eq:loww}.
\end{proof}

\begin{corollary}\label{cor:low}
Let $M=1$, $q\ge4$, $N=q^2-2$, and take
\[
 A=\{\ceil{q/2}+1,\ldots,q\},\qquad B=\{N-q+1,\ldots,N\}.
\]
Then
\begin{equation}\label{eq:14}
 \sum_{L\in A\cup B}w_LP(L)\ge W_A+(q-1)W_B+\min(W_A,W_B).
\end{equation}
\end{corollary}
\begin{proof}
Take $h=q-1$ and $s=\ceil{q/2}+1$. Here $k=2$, so each of the $2\ceil{q/2}$ short lags has $V_t\le q-2$. None is a half-period lag. Relative to $(N-1)(q-1)$ the available loss is at most
\[
 (N-1)(q-1)-(q-1)(q^2-4)=q-1<2\ceil{q/2}.
\]
Thus \eqref{eq:low} holds. Also $d=q-1$ by \eqref{eq:constants}, giving baselines $1$ on $A$ and $q-1$ on $B$. A full-period peak of at least $q$ forces $P(L)\ge q$ on $B$, as $q(q-1)<N$.
\end{proof}

\begin{example}[An exact five-window gap]\label{ex:14}
At $q=4$ take just the windows $3,11,12,13,14$. The two words
\[
 X=00122131103302,\qquad X'=01233132030211
\]
have profiles $(1,4,4,4,4)$ and $(2,3,3,3,3)$ on these lengths. Here is a direct verification. The sets of coincidence positions for positive lags through $7$ are
\[
\begin{array}{c|l|l}
t & X & X'\\\hline
1&0,3,7,10&3,12\\
2&5,12&4,8,13\\
3&2,5,9,12&3,6,12\\
4&6,13&1,7,10\\
5&2,6,9,13&2,4,11\\
6&2,9&3,8,13\\
7&\varnothing&5,12
\end{array}
\]
Opposite lags translate the sets. In the first column of sets all successive gaps are at least three, and the first row fits in eleven positions. In the second column each set has at most three elements and none has three within a length-three interval. Lag $5$ gives a double hit there. The lower bounds from \eqref{eq:avg} complete the verification. Corollary~\ref{cor:low}, with weight zero at length four, now gives the exact gap $\min(w_3,\sum_{L=11}^{14}w_L)$.
\end{example}

\subsection{Window covers conditioned on a coincidence}\label{sec:cover}
We now use the full count of ordered separations in \eqref{eq:lag}.
The only size assumption for the following theorem is $T>q$. In particular
$v=0$ is allowed. First choose a position at which the two rows
agree. Windows that cover this position count a known coincidence.
The other positions contribute through the separation counts of
the same pair of rows. We keep the notation of \eqref{eq:constants}.
\begin{theorem}[Covers with a distinguished column]\label{th:coverhit}
Give the circular interval of length $L$ starting at $t$ a weight
$a_{t,L}\ge0$. Write $w_L=\sum_t a_{t,L}$, and let $m_j$ be the
total weight of the intervals containing $j$. Define
\[
 \rho=m_0,\qquad
 0\le\beta\le\min_{j\ne0}\frac{m_j+m_{-j}}2,\qquad
 \gamma=\sum_{L=1}^N Lw_L-\rho-(N-1)\beta.
\]
For $x\ge1$ put $\Phi(x)=k(2x-k-1)$ where $k=\lfloor x\rfloor$,
and use $\Phi(x)=0$ on $0\le x<1$. Then
\begin{equation}\label{eq:coverhit}
 \sum_{L=1}^N w_LP(L)\ \ge \rho+\min_{x\in\{Np,d,d+1,\ldots,N\}}
 \frac{\beta\Phi(x)+\gamma Nv}{x}.
\end{equation}
If the $w_L$ are integers one can round the right side up.
For fixed $w_L$ the best placement in this bound is obtainable
by a finite linear program.
\end{theorem}

\begin{proof}
Put $H=\sum_L w_LP(L)$. Translate every interval by $t$.
Multiply $H\ge\sum_jm_jY_{j+t}$ by $Y_t$ and sum over $t$.
Using $J_0=R$, $J_j=J_{-j}$ and $\sum_{j\ne0}J_j=R(R-1)$ gives
\[
 (H-\rho)\mathbb E R
 \ge \beta\mathbb E[R(R-1)]+\gamma Nv.
\]
For any integer $k$, $(R-k)(R-k-1)\ge0$, so
$\mathbb E[R(R-1)]\ge\Phi(\mathbb E R)$. The quotient in
\eqref{eq:coverhit} is monotone or constant between consecutive
integers, proving the bound. For the linear program impose
$0\le\beta\le(m_j+m_{-j})/2$ for every $j\ne0$ and maximize a
common lower estimate subject to the finitely many linear
inequalities indexed by $x$.
\end{proof}

\paragraph{A direct arithmetic test.}
For integers $n_L\ge0$ with $\sum_Ln_LL=fN+s$, $1\le s<N$,
place the windows consecutively starting at zero. The resulting
cover has $\rho=f+1$, $\beta=f$, $\gamma=s-1$. Hence
\begin{equation}\label{eq:hittail}
 (s-1)Nv> f(d-1)\delta
 \quad\Longrightarrow\quad
 \sum_L n_LP(L)\ge fd+2 .
\end{equation}
Indeed, if the peak sum is at most $fd+1$, the conditioning
inequality gives
$(s-1)Nv\le f\mathbb E[R(d-R)]\le f(d-1)\delta$.
The last step uses $(d-R)(d-1-R)\ge0$ and $\mathbb E R\ge d-\delta$.
When $2f\le d-2$, this test implies every exclusion from the earlier
tail criterion of Proposition~\ref{prop:tail},
$\min\{2(s-1),N-1\}Nv>(d-1)(d-2)\delta$.

\paragraph{An infinite family separating the two tests.}
Take a multiple $q$ of ten with $q\ge40$, and set
\[
 N=6q+4,\quad M=q/5,\quad T=(6q^2+4q)/5,\qquad
 A=5q/2,\quad B=7q/2+8 .
\]
Here $b_q=6q/5$, $b_{q^2}=1$, and direct substitution yields
\[
 d=6,\qquad
 \delta=\frac{6(q-5)}{5(T-1)},\qquad Nv=\frac{2(q+4)}{T-1}.
\]
The averaged single-window estimates are
$P(A)\ge\lceil6A/N\rceil=3$ and $P(B)\ge\lceil6B/N\rceil=4$.
Since $A+B=N+4$ and $5\delta<3Nv$, \eqref{eq:hittail} gives
\begin{equation}\label{eq:anchorex}
 P(A)+P(B)\ge8,\qquad
 uP(A)+v'P(B)\ge3u+4v'+\min\{u,v'\}\quad(u,v'\ge0).
\end{equation}
The previous tail test fails because $6Nv\le20\delta$.
Indeed, it cannot improve these estimates by any repetition of
the two windows. If $aA+bB=fN+s$ with $2\le s<N$ and
$3a+4b\le6f+1$, then
\[
 a(3N-6A)+b(4N-6B)\le N-6s<N.
\]
Both coefficients $3q+12$ and $3q-32$ exceed $N/3$, so $a+b\le2$.
The normalized error $3a+4b-6f$ must equal one, leaving only
$a=b=1$. The test of Theorem~\ref{th:prime} also has neither length eligible:
its two radii are $3(3q+12)$ and $3(3q-32)$, both greater than $N-6$.

\paragraph{Exactly what the projection inequalities certify.}
For clarity, consider the relaxation allowing any shift-invariant
law of $Y$ satisfying all the projection inequalities above, with
peaks taken over its support. In this model \eqref{eq:anchorex} is
sharp for every $u,v'$. We prove this to separate the joint
obstruction from any individual improvement in this model.

Write $D=q+1$, so $N=6D-2$. For $r=2$ or $3$, choose $r$ distinct
positions uniformly from $\{0,\ldots,rD-3\}$. In the case $r=3$
condition on the three positions lying in no cyclic interval of
$\ell=B+2-3D=q/2+7$ positions modulo $3D$. Repeat the chosen pattern
of length $rD$ to length $6D$, remove the last two zeros, and
rotate uniformly. The case $r=2$ gives both peaks at most four
since $A,B\le4D-2$. The case $r=3$ gives $P(A)\le3$ since
$A\le3D-2$, and $P(B)\le5$ by the condition on the triple.
Indeed, restoring the two zeros increases the length of any tested
interval by at most two.

To verify the projection constraints, every word has weight six and
$T<q^3$, so only pairs remain. For any nonzero lag, at least
$6D-2(6/r)\cdot2$ ordered position pairs have both residues
allowed: in the shortened word at most $2(6/r)-2$ positions are
forbidden, and one may discard pairs meeting either forbidden end.
For $r=2$ the probability that both residues are selected is at
least $2/[(2q)(2q-1)]$. For $r=3$ and two distinct allowed residues,
at most $2(\ell-1)$ of $3q-1$ possible third choices violate the
condition, since even their distance from the first residue must
be at most $\ell-1$ in one direction. Thus at least half the choices
survive. The conditional probability of selecting both residues
is at least $3/[(3q+1)3q]$. Both lower estimates hold for two
identical allowed residues as well by requiring an additional
distinct residue. Consequently
\[
 \mathbb E J_t\ge
 \min\left\{\frac{6q-6}{q(2q-1)},\frac{6q-2}{q(3q+1)}\right\}
 >\frac{2(q+4)}{T-1}=Nv \qquad(t\ne0).
\]
The strict inequality follows by cross-multiplication for $q\ge40$.
Thus the two laws have peak pairs $(4,4)$ and $(3,5)$, respectively,
by \eqref{eq:anchorex}. For actual FHS sets the same lower bound
holds unconditionally. The two laws do not establish attainability
by actual sets.

\section{Joint packing bounds for overlapping windows}\label{sec:pack}
Section~\ref{sec:prime} used the positions at which two labels
agree. Here we use a second consequence of the shifted-row
description in \eqref{eq:shifted}. A short block of symbols can
identify a row and hence determine the symbols on both sides.
For each $L$ put $\delta_L=L-P(L)$. This is the minimum Hamming
distance over distinct labels in any fixed block of $L$ consecutive
columns of the shift array. Moving a block permutes its rows.
We exploit this last fact throughout the section. In particular, we
can test a block against the same set of centers wherever it starts.
The unsubscripted $\delta$ in \eqref{eq:constants} is a rounding
error. By \eqref{eq:windowops},
$\delta_L\le\delta_{L+1}\le\delta_L+1$. A center on a fixed
block means the restriction of a labelled row to that block.
When the distance on the block is positive, a center determines
the label, hence also its unique continuation on both sides.

Ding et al.\ \cite[Theorem~6]{Ding} used sphere packing for the
full-period code of shifts. For a fixed $L$, if $\delta_L\ge 2t+1$,
the $T$ balls of radius $t$ about the length-$L$ rows are disjoint.
Thus, with $b=q-1$,
\[
 T V_q(L,t)\le q^L,\qquad V_q(L,t)=\sum_{i=0}^t\binom Li b^i .
\]
We count in a common ambient space for several lengths. A received
word can be close to a center on a short interval without being
close to any center on the full interval. The position of its
first such interval supplies extra terms in the volume bound.

\subsection{A two-window inequality}
The following special case gives a test using only the parameters.
Let $2\le A<B=A+m\le N$, with $1\le m\le A$, and put
\begin{equation}\label{pk:W}
 W_1=q^{m+1}-(q-1)^{m+1}+(A-m)(q-1).
\end{equation}
Then
\begin{equation}\label{pk:or}
 \boxed{T W_1>q^B\quad\Longrightarrow\quad
        P(A)\ge A-1\ \text{or}\ P(B)\ge B-2.}
\end{equation}
The next theorem proves this and allows larger target distances.

\begin{theorem}[Packing at two lengths]\label{pk:double}
Let $2\le A<B=A+m\le N$ with $m\ge1$, allowing $m>A$.
Suppose $\delta_A\ge 2u$ and
$\delta_B\ge 2u+2v_0+1$ for integers $u\ge1$, $v_0\ge0$.
Put $t=u-1$, write $m=aA+s$ with $0\le s<A$, and set
\[
 D=\sum_{i=0}^{v_0-au}\binom si\binom{A-s}{u-i}b^{(a+1)u+i},
\]
where an empty sum is zero and out-of-range binomial coefficients
are zero. Then
\begin{equation}\label{pk:2}
 \boxed{T\left[q^m V_q(A,t)
   +\binom{A-1}t b^t \sum_{j=1}^m b^j q^{m-j}+D\right]\le q^B.}
\end{equation}
\end{theorem}
\begin{proof}
Call an $A$-block covered if it is at distance at most $t$
from some shifted row on that block. A covered block determines its
center uniquely. The $(A-1)$-blocks have minimum distance at least
$2t+1$. If an uncovered $A$-block loses its last symbol, its
remaining prefix is at distance at least $t$ from every center.
Indeed, distance less than $t$ would imply coverage upon restoring
the last symbol. At most one center is at distance $t$. If a center is at distance exactly $t$, the prepended symbol must
equal the preceding symbol of that same labelled row to cover the
new block. Thus at most one choice is forbidden, including when
$t=0$. The argument with a suffix gives the other direction.

Count words of length $B$ according to the leftmost start $j$ of a
covered $A$-block, numbering from zero. At $j=0$ there are
$T V_q(A,t)q^m$ words. For $j>0$, choose a center, change exactly
$t$ symbols among its first $A-1$ positions, and keep the last symbol.
Deleting the last symbol now leaves distance $t$ from that center
and at least $t+1$ from all others. At least $b$ symbols can be
prepended to make the preceding block uncovered. Repeat the preceding
paragraph to obtain at least $b^j$ left extensions. The $m-j$ symbols
to the right are free. This gives the second term, with disjoint
counts for distinct $j$. For fixed $j$ the word recovers the unique
center at $j$, its error, and both extensions. Thus the product
count is injective even if a later block is covered as well.

It remains to count some words with no covered block. Identify the
alphabet with $\Z_q$ for symbolwise addition. Add to each $B$-row
all errors of weight at most $u+v_0$ whose every $A$-block has weight
exactly $u$. Each $A$-block is now at distance at least $u$ from
every center by the triangle inequality. The long balls are disjoint.
Let $e_l$ be the indicator of a nonzero error at position $l$.
Subtracting consecutive block weights gives $e_l=e_{l+A}$ for
$0\le l<m$. Conversely this condition and first-block weight $u$
give weight $u$ in every short block. There are $a+1$ full copies
of the support pattern and a prefix of length $s$. If that prefix
has weight $i$, the total weight is $(a+1)u+i$, so $i\le v_0-au$.
The first pattern has $\binom si\binom{A-s}{u-i}$ choices. Only the indicators
repeat, so the values at all nonzero positions can be chosen
independently. The count per row is $D$.
\end{proof}

For $u=1$, $v_0=0$ and $m\le A$, the first two terms per center
are $q^m+\sum_{j=1}^m b^j q^{m-j}=q^{m+1}-b^{m+1}$,
and $D=(A-m)b$, including $m=A$. This proves \eqref{pk:or}.

\paragraph{What the overlapping starts contribute.}
For $1\le m\le A$, under $\delta_A\ge2$ and $\delta_B\ge3$, using just the initial
$A$-block gives the volume $q^m+Ab$ per row. One can also translate
a fixed collection of errors by every row. Allow a zero initial
$A$-block with an arbitrary tail, or one nonzero symbol at position
$i$ in the first $A$ positions, counted from one, with the first
$\min(i,m)$ tail symbols zero. The collection has size
\[
 W=q^m+\sum_{i=1}^A bq^{m-\min(i,m)}
   =2q^m-1+(A-m)b.
\]
Two errors of these types are at distance at most one in the first
block if one initial block is zero. Otherwise let $i\le j$ be their
two initial error positions. If $i\le m$, shifting the block by $i$
gives distance at most one. If $i>m$, the full distance is at most
two. Thus translates by different rows cannot intersect. The
center-dependent choices in Theorem~\ref{pk:double} improve this
count by
\[
 W_1-W=\sum_{j=2}^m q^{m-j}(b^j-b),
\]
strictly positive for $q>2$ and $m\ge2$.

\subsection{A correction for missing states}\label{pk:missingsec}
If $\delta_A\ge2$, each length-$(A-1)$ word occurs at most once
among the $T$ labels. Missing words permit additional extensions.
To count them, we complete a partial permutation of the state space
and retain paths that use a consecutive run of added edges.

\begin{theorem}[Missing states]\label{pk:missing}
Let $A\ge2$, $1\le m\le A$, $B=A+m\le N$, and suppose
$\delta_A\ge2$, $\delta_B\ge3$. With $s=A-1$, set
\[
 E_0=\ceil{\frac{qT}{s}\left(1-\frac{T}{q^s}\right)},\qquad
 C_m=q^m-(q+m-1)(q-1)^{m-1}.
\]
Then
\begin{equation}\label{pk:strong}
       \boxed{T W_1+C_m E_0\le q^B.}
\end{equation}
Here $C_m>0$ for $m\ge2$, so the volume increases strictly
whenever $m\ge2$ and $T<q^s$, including the binary case.
\end{theorem}
\begin{proof}
Let $S$ be the set of $T$ length-$s$ rows. A word of length $A$
specifies an edge from its prefix of length $s$ to its suffix of
length $s$. Call an edge legal if the word is a length-$A$ row.
The prefix and suffix sets both equal $S$ by shifting the labels.
Since $\delta_s\ge1$, each vertex of $S$ occurs exactly once on
each side, so the legal edges permute $S$. In particular $T\le q^s$.
All arguments here include $s=1$, when a word of length $s-1$
is the empty word.

Let $e$ count edges from $S^c$ to $S$. In a uniform word of length
$2s$, the two disjoint $s$-blocks are independent. If the first
belongs to $S^c$ and the second to $S$, at least one of $s$ steps
crosses from $S^c$ to $S$. Consequently
\[
 (1-T/q^s)T/q^s\le se/q^{s+1},\qquad e\ge E_0 .
\]
For a fixed middle word $z$ of length $s-1$, each vertex $iz$
can go to any $zj$. Write $a_z=\#\{i:iz\in S\}$. Each legal successor of such a vertex
has the form $zj$, and the legal predecessor of each $zj\in S$
has the form $iz$. Thus the two classes have equal size $a_z$
and are matched bijectively.
Match the remaining vertices on both sides arbitrarily for each
$z$. These new edges, with adjacency matrix $D$ local to this proof, permute $S^c$.
Removing the completed permutation from the full graph leaves a
matrix $H$ with every row and column sum $b=q-1$. The matrix of
all illegal edges is $H+D$.

Let $f$ be the indicator column of $S$ and $\1$ the all-one column.
We have $e=\sum_z a_z(q-a_z)$. Among the $q$ entries of $Hf$
indexed by vertices $iz$, there are $a_z$ copies of $a_z-1$ and
$q-a_z$ copies of $a_z$. The same calculation applies to the
transpose. Hence
\[
 \|Hf\|_2^2=\|H^{\mathsf T}f\|_2^2
 =\sum_z\big((q-2)a_z^2+a_z\big)=b^2T-(b-1)e .
\]
Put $y_l=(\1-f)^{\mathsf T}H^lf$. Then $y_0=0$ and $y_1=e$.
By Cauchy--Schwarz on each row and the column sums,
$\|Hx\|_2\le b\|x\|_2$. For $l\ge2$ this gives
\[
 y_l=b^lT-\langle H^{\mathsf T}f,H^{l-2}Hf\rangle
       \ge (b-1)b^{l-2}e .
\]

Number starts from zero. If the first legal edge starts at $j$, the first $j$ edges are
illegal and end in $S$. The next edge, which is legal, is uniquely determined. Conversely
a starting vertex and a path of $j$ illegal edges ending in $S$,
followed by its legal edge, determine a unique prefix of length
$s+j+1$. The number of such prefixes is
$\1^{\mathsf T}(H+D)^jf$.
Count the paths using only $H$ and those with exactly one nonempty
run of $D$-edges. For a run of length $a\ge1$ followed by $l$
edges of $H$, use $\1^{\mathsf T}D^a=(\1-f)^{\mathsf T}$.
In fact, if the run is preceded by $j-a-l$ edges of $H$, the
number of paths is
$\1^{\mathsf T}H^{j-a-l}D^aH^lf=b^{j-a-l}y_l$.
The case $l=0$ vanishes, and different locations of the run
are disjoint since the two edge sets are disjoint. Thus for
$j\ge2$ we obtain
\begin{align*}
 \1^{\mathsf T}(H+D)^jf
 &\ge b^jT+\sum_{a=1}^{j-1}\sum_{l=1}^{j-a} b^{j-a-l}y_l\\
 &\ge b^jT+e\sum_{i=2}^j
       \big((i-1)b^{i-2}-(i-2)b^{i-3}\big)\\
 &= b^jT+(j-1)b^{j-2}e .
\end{align*}
In the second line $i=j-a+1$. The $l=1$ term contributes
$b^{i-2}e$ and the other $i-2$ terms each contribute at least
$(b-1)b^{i-3}e$. The last sum telescopes by writing its term
as $F(i)-F(i-1)$ for $F(i)=(i-1)b^{i-2}$.
For $j=0,1$ the counts are $T,bT$ exactly. Appending the free $m-j$ symbols and retaining
the uncovered words from Theorem~\ref{pk:double} gives an extra
term at least
\[
 E_0\sum_{j=2}^m(j-1)b^{j-2}q^{m-j}=E_0 C_m .
\]
The identity follows by differentiating the finite geometric sum
$\sum_{j=1}^m x^{j-1}q^{m-j}=(q^m-x^m)/(q-x)$ at $x=q-1$.
\end{proof}

For example, $C_3=3q-2$. Counting only a missing predecessor in
the first extension gives $q^{m-1}-b^{m-1}$ in place of $C_m$.
Indeed among the $Tb$ first backward steps, exactly $e$ end at a
missing predecessor and each of these permits all $q$ second
steps. In subsequent steps every path has at least $b$ choices.
For $m=3$ the resulting coefficient is $q^2-b^2=2q-1$.
Allowing one $D$-edge at any position raises it to $3q-3$,
by the terms $a=1$ in the double sum. A run of two $D$-edges
contributes the final unit in $C_3$.

\subsection{Several lengths and arbitrary weights}\label{pk:manysec}
Take $1\le L_1<\cdots<L_k=B\le N$. We test simultaneous
requirements $\delta_{L_i}\ge a_i$, where $1\le a_i\le L_i$
are integers. Choose integers $t_i\ge0$ with
\[
 a_i\ge2t_i+2\quad (i<k),\qquad a_k\ge2t_k+1.
\]
Let $D_i$ count the errors in $\Z_q^{L_i}$ of weight at most $t_i$
such that, for each $j<i$, every internal $L_j$-block has weight in
$[t_j+1,a_j-1-t_j]$. Let $D_i^-$ count those of weight exactly
$t_i$ with last symbol zero. These numbers use only finite
coefficient sums. Give each constrained interval $I$, including the
whole block, a variable $z_I$. In
\[
  \prod_{x=1}^{L_i}\left(1+(q-1)\prod_{I\ni x}z_I\right)
\]
sum the coefficients with exponents in the indicated ranges.
For $D_i^-$ omit the final factor and impose total weight $t_i$.

Set $c'_0=0$. For $i\ge1$ one may take $c'_i=i$, or use the sharper
integer
\[
 c'_i=\max\big\{|J|:J\subseteq\{1,\ldots,i\},\
    a_j\le t_j+t_l+1\text{ whenever }j,l\in J,\ j<l\big\}.
\]
Write $\eta_i=(q-c'_i)_+$, $n_i=B-L_i$ and use $0^0=1$.

\begin{theorem}[Joint packing at several lengths]\label{pk:many}
If all the distance requirements hold, then
\begin{equation}\label{pk:multi}
 \boxed{\displaystyle T\sum_{i=1}^k
     \left(D_i \eta_{i-1}^{n_i}+
       D_i^-\sum_{h=1}^{n_i} \eta_i^h \eta_{i-1}^{n_i-h}\right)\le q^B.}
\end{equation}
\end{theorem}

\begin{proof}
Identify the alphabet with $\Z_q$. A length-$L_j$ block is covered at its length if it lies within
distance $t_j$ of a center. Classify a received word by the smallest
index $i$ at which any block is covered and then by the leftmost
such start $h$. Words with no covered block are discarded. We give
a lower count in each class, so it suffices to construct a subset
with uniquely recoverable data. At that start write a center plus any of the $D_i$
errors if $h=0$, or any of the $D_i^-$ errors if $h>0$. Each
choice is distinct by $\delta_{L_i}>2t_i$. No shorter test block
inside it is covered. Its distance from the chosen row on that
block is at least $t_j+1$ and at most $a_j-1-t_j$, so its distance
from every other row is at least $t_j+1$.

First extend to the right by $n_i-h$ symbols, avoiding coverage at
all smaller indices. Then extend to the left by $h$ symbols,
avoiding coverage at indices through $i$. At each step and each
such length only one new block has to be checked. The neighboring
block was uncovered, except on the first left extension at index $i$.
In this exception $h>0$ implies $i<k$, and the condition defining
$D_i^-$ is exactly the one used for the first extension in
Theorem~\ref{pk:double}. Thus each active length forbids at most one
symbol. Here the distance of the overlap from a possible
center is exactly the allowed radius, since a smaller distance
would already have covered the neighboring block. In the exceptional
first step it is exactly $t_i$ by the deleted zero error coordinate.

For each distinct forbidden symbol choose one of its lengths.
If two such lengths have indices $j<l$, align their centers at
the new coordinate, using the common absolute indexing of the shift
array. The shorter new interval is a prefix or suffix of the longer
one. The two labels differ at the added coordinate, since the
forbidden symbol must match the center. On the common length-$L_j$
block the centers differ in at most $t_j+t_l+1$ places, counting
the new coordinate. Therefore $a_j\le t_j+t_l+1$. This proves
the claimed bound on the number of forbidden symbols. There are
at least $\eta_{i-1}$ choices at each right extension and $\eta_i$ at
each left extension. The classification recovers the chosen
block and its center uniquely. Summing these disjoint counts proves
\eqref{pk:multi}.
\end{proof}

For $k=1$ this recovers ordinary sphere packing. For $k=2$,
$(a_1,a_2)=(2u,2u+2v_0+1)$ and $(t_1,t_2)=(u-1,u+v_0)$ give
Theorem~\ref{pk:double}. The middle constraints then require
weight exactly $u$ in each short block.

\begin{corollary}[Weighted correction]\label{pk:weights}
Let $\ell_L$ be any integer lower bounds on $\hs(L)$. If the left
side of \eqref{pk:multi} exceeds $q^B$, put $r_i=L_i-a_i+1$. Then
\begin{equation}\label{pk:weighted}
 \OPT(\wt)\ge\sum_{L=1}^N w_L\ell_L+
 \min_{1\le i\le k}\sum_{L=1}^N w_L\big(r_i-(L_i-L)_+-\ell_L\big)_+ .
\end{equation}
This holds also if \eqref{pk:strong} fails numerically, with
$(L_1,L_2)=(A,B)$ and $(a_1,a_2)=(2,3)$.
\end{corollary}
\begin{proof}
Fix one set. Failure of a necessary packing condition forces
$\delta_{L_i}<a_i$ for at least one index $i$, so
$P(L_i)\ge L_i-a_i+1=r_i$ by integrality. For that same $i$,
\[
 P(L)-\ell_L\ge\big(r_i-(L_i-L)_+-\ell_L\big)_+
 \qquad(1\le L\le N)
\]
by \eqref{eq:windowops}. Sum first with nonnegative weights, then
take the smallest of the $k$ possible corrections. The result is
independent of the set, so we can minimize over sets. The same
reasoning applies to \eqref{pk:strong}.
\end{proof}

In particular, retaining only the term $L=L_i$ in each inner sum
gives the simpler gain $\min_i w_{L_i}(r_i-\ell_{L_i})_+$.
Several tests can share weights. Split $\wt$ into nonnegative
vectors $\wt^{(j)}$ with $\sum_j\wt^{(j)}\le\wt$ componentwise,
apply a different test to each vector, and use the pointwise
bounds for the remaining weights. Adding these inequalities counts
the baseline once and sums the separate gains.

\subsection{An exact bound for a single coincidence word}\label{pk:cyclic}
A complementary question measures precisely what periodicity alone
implies. The following result separates that information from the
constraint that all comparisons originate from the same shift array.

\begin{theorem}[Cyclic interval capacities]\label{pk:cap}
Let $\mathcal L\subseteq[1,N]\cap\Z$ and $0\le u_L\le L$ be
integers for $L\in\mathcal L$. Consider all $N$-periodic binary
words whose every length-$L$ window has weight at most $u_L$ for
$L\in\mathcal L$. For $1\le A\le N$, the largest possible weight
in a length-$A$ window is
\begin{equation}\label{pk:capacity}
 \boxed{U_A(u)=\min_{\substack{0\le k<N,\ n_L\ge0\\
                  \sum_{L\in\mathcal L}n_L\le N}}
 \floor{\frac{\sum_{L\in\mathcal L}n_L u_L+
       (A+kN-\sum_{L\in\mathcal L}n_LL)_+}{k+1}} .}
\end{equation}
The minimization uses integers only.
\end{theorem}
\begin{proof}
If the specified window contains $h$ ones, extending it to $A+kN$
positions from the same start gives at least $(k+1)h$ ones.
Concatenate $n_L$ blocks of each length $L$. A shortfall in length
costs at most one per position. This gives the displayed upper bound.

For the converse put $h=U_A(u)$. On vertices $0,\ldots,N-1$ put
edges with step and cost $(1,1),(-1,0)$ and $(L,u_L)$ from each
vertex, keeping parallel edges distinct. Add one special edge with step and cost $(N-A,0)$ from
$A\bmod N$ to zero. For a step $l$ from $i$ to $j$ write
$i+l=j+wN$. Give the edge of cost $c$ length $c-wh$.

Consider a simple circuit with total step $aN$. It has at most
$N$ edges, so $a\le N$. Its length is nonnegative for $a\le0$.
If $a\ge1$, let $n_L$ count the edges of the prescribed lengths
and $z$ the ordinary forward unit edges. Since the special edge
occurs at most once,
\[
 z\ge (A+(a-1)N-\textstyle\sum_L n_LL)_+ .
\]
Take $k=a-1$ in \eqref{pk:capacity}. The cost is at least $ah$,
so there is no negative circuit.

The shortest path lengths $F(j)$ from zero are finite integers.
Extend them by $F(i+N)=F(i)+h$. The edge inequalities become
$F(i+l)-F(i)\le c$. Thus $F(i+1)-F(i)$ defines a periodic binary
word satisfying all the prescribed bounds. The special edge gives
$F(N)\le F(A)$, so $F(A)=F(N)=h$ as $F(0)=0$. This realizes
the maximum even with all the ones in the initial $A$-block.
\end{proof}

For a full profile $u$, equality $U_A(u)=u_A$ at all lengths
characterizes realizability by a collection of arbitrary periodic
binary words, with the maximum taken over the collection. Take one
witness for each $A$. Realizability by the comparisons of an FHS set
imposes additional requirements. The necessity argument always gives
\begin{equation}\label{pk:wrap}
 \sum_L n_LP(L)\ \ge\ (k+1)P(A)-(A+kN-\textstyle\sum_Ln_LL)_+
\end{equation}
for arbitrary nonnegative integers $n_L,k$. For $N=12$ this gives
$P(6)+2P(8)\ge2P(10)$. In a single binary coincidence word,
$\texttt{111000111000}$ realizes peaks $3,6$ at $6,10$ and
$\texttt{110011001100}$ realizes $4,6$ at $8,10$. The three peaks
$3,4,6$ are impossible together.

With $n\ne0$ put $\gamma_n=\min_{n_L>0}w_L/n_L$. Applying
\eqref{pk:wrap} to the weight vector $\gamma_n n$ and using
the pointwise bounds on the remainder gives
\[
 \OPT(\wt)\ge\sum_L w_L\ell_L+
 \sup_{A,k,n}\gamma_n
 \left((k+1)\ell_A-(A+kN-\textstyle\sum_L n_LL)_+-\sum_Ln_L\ell_L\right)_+ .
\]
Here $1\le A\le N$ and $k\ge0$ are integers, and $n$ is a nonzero
vector of nonnegative integers. A finite bound follows by taking
the maximum over $k<N$ and $\sum_Ln_L\le N$ as in \eqref{pk:capacity}.

\subsection{Higher error weights and partially occupied short states}
Let $T=MN$, $b=q-1$, $1\le m<A$, $B=A+m\le N$,
$s=A-1$, $K=A-m$, and $Q=q^s$. Write
$V_q(s,t)=\sum_{j=0}^t\binom sj b^j$.
We compare the $m+1$ overlapping $A$-blocks in a $B$-block
by counting how often a possible continuation lies outside a
union of short Hamming balls.

\begin{theorem}[A bound from missing short states]\label{th:misshigher}
Suppose $1\le u\le K$, $2u\le A$,
$\delta_A\ge 2u$ and $\delta_B\ge2u+1$. Put
\[
 D=\binom Ku b^u,\qquad R=Q-TV_q(s,u-1),
\]
\[
 J=m\left\lfloor\frac{Kb}{u}\right\rfloor+
       \left\lfloor\frac{(K-1)b}{u}\right\rfloor,\qquad
 \xi=\min\left\{m+1,\frac{RJ}{TD}\right\}.
\]
Then $R\ge0$ and
\begin{align}
 TD&\le (Q-R)b^{m+1}+RJ,\label{hy:union}\\
 TD\left(\frac bq\right)^{\lfloor\xi\rfloor}
 \left(1-\frac{\xi-\lfloor\xi\rfloor}{q}\right)
 &\le Q b^{m+1}.\label{hy:integer}
\end{align}
In particular, the entropy bound
\begin{equation}\label{hy:entropy}
 \log_{q/b}\!\left(\frac{TD}{Q b^{m+1}}\right)\le\xi
\end{equation}
holds. These inequalities are necessary conditions on the
parameters and require no information about the individual sequences.
\end{theorem}
\begin{proof}
Index coordinates from zero. The $T$ shifted rows on any
$s$-block have minimum distance at least $2u-1$, because
adjoining one coordinate can increase distance by at most one.
The disjoint radius-$(u-1)$ balls around these rows leave exactly
$R$ words uncovered. Call these words missing states. Moving a
block permutes the labels and preserves the covered states.

For each length-$B$ row change exactly $u$ symbols among the
$K$ coordinates $m,\ldots,A-1$ common to all $A$-blocks.
This gives $TD$ distinct words $y$ by the distance at $B$.
On each $A$-block the word $y$ is at distance $u$ from
its originating row and at least $u$ from every other row.
Consequently, when the preceding $s$-block is covered, at least
one next symbol is forbidden. Indeed the next letter of the
nearby center would give distance at most $u-1$ on the new
$A$-block. There are at most $b$ continuations at such a state,
and at most $q$ at a missing state.

Let $n(y)$ count missing $s$-states at starts $0,\ldots,m$.
We claim $\sum_y n(y)\le RJ$. For a fixed missing state at
a fixed start, all $u$ changes must lie inside this $s$-block.
Each possible original row determines its changes and hence
$y$ uniquely, since the original $s$-row determines its label.
Record the $u$ pairs consisting of a changed coordinate and its
original symbol. Two different original rows cannot share any
such pair: their distance on this block would be at most $2u-2$.
The available pairs number at most $Kb$, or $(K-1)b$ at start
zero since coordinate $A-1$ is excluded there. Summing these
bounds proves the claim. The words with $n(y)=0$ have at most
$Q-R$ possible initial states and at most $b$ choices at each
extension. Every other word is counted at least once in the claim.
This gives \eqref{hy:union}.

For a sharper count, assign mass $1/Q$ to each initial state.
In the tree of prefixes of the constructed words pass $1/b$
of a prefix's mass to each child if its last state is covered,
and $1/q$ to each child otherwise. Total mass cannot increase.
At depth $B$ the mass of $y$ is
$Q^{-1}b^{-(m+1)}(b/q)^{n(y)}$, hence
\[
 \sum_y(b/q)^{n(y)}\le Q b^{m+1}.
\]
The piecewise linear interpolation of $(b/q)^k$ at the
nonnegative integers $k$ is decreasing and convex. Its value
at the average of $n(y)$ is at least its value at $\xi$,
and at most the average of its values at $n(y)$ by convexity.
This gives \eqref{hy:integer}. The interpolation lies above
the exponential function itself, proving \eqref{hy:entropy}.
\end{proof}

For $q=2$ and $u=1$, put $\rho=T/Q$. Here $D=K$, $R=Q-T$
and $J=(m+1)K-1$. Thus the union and entropy bounds give
\begin{align}
 \rho(1-1/K)&\le (m+1-1/K)(1-\rho),\label{hy:binaryunion}\\
 \log_2(\rho K)&\le\min\left\{m+1,\ (m+1-1/K)\frac{1-\rho}{\rho}\right\}.\label{hy:binaryentropy}
\end{align}
Either violation implies $P(A)\ge A-1$ or $P(B)\ge B-2$.
For example, if $0<\rho<1$ and $m\le A/2$, simultaneous
attainment of the two distance requirements forces
\[
 m+1\ge\frac{\rho}{1-\rho}\log_2(\rho A/2).
\]
Thus at a fixed density the logarithmic factor can matter
even when the direct union count becomes inconclusive.

\subsection{Three window lengths and consecutive correct predictions}
\label{sec:run}

The missing-state argument extends to a shorter decoding window
and an intermediate distance constraint. We can use every start of
the intermediate window, even when two such windows overlap in
all but one symbol.

\begin{theorem}[Three distances]\label{th:run}
Let $1\le s<C<B\le N$, $k=C-s$, $n=B-s$,
$K=2C-B>0$, $b=q-1$ and $Q=q^s$. Take $1\le u\le K$
with $2u-1\le s$. Put
\[
 D=\binom Ku b^u,\qquad
 R=Q-T V_q(s,u-1),\qquad
 \mu=\min\left\{1,\frac{R\lfloor Kb/u\rfloor}{TD}\right\}.
\]
Let $F_k(n)$ count $q$-ary words of length $n$ containing no run
of $k$ zeros. Explicitly, $F_k(j)=q^j$ for $0\le j<k$ and
$F_k(j)=b\sum_{i=1}^k F_k(j-i)$ for $j\ge k$.
If $\delta_s\ge2u-1$, $\delta_C\ge2u$ and $\delta_B\ge2u+1$,
then $R\ge0$ and
\begin{equation}\label{eq:runs}
 \boxed{\quad TD\le Q F_k(n)^{1-\mu} q^{n\mu}.\quad}
\end{equation}
It is permissible to replace $F_k(n)$ by
$q^n(1-q^{-k})^{\lfloor n/k\rfloor}$.
\end{theorem}
\begin{proof}
Change $u$ symbols at positions in $[B-C,C)$, producing $TD$
different words by the long distance. Every internal $C$-block
has distance at least $u$ from every row there. A state is an
$s$-block. Its radius-$(u-1)$ decoder is unique when defined.
For each of the $n$ extension steps a uniformly chosen changed
word has probability at most $\mu$ of having an undecodable state.
Indeed there are $R$ such states. For one of them the $u$ errors
must all be inside the state. The lists of changed positions paired
with original letters for distinct possible centers are disjoint,
as otherwise two centers would have distance at most $2u-2$
on that state. There are at most $Kb$ available pairs.

Whenever the state is decodable, predict the next symbol of its
unique center. If the prediction succeeds, the new state is still
decodable with the shifted center, by the distance at $s$. Thus
$k$ consecutive successes would give a $C$-block at distance at
most $u-1$, which is impossible. Count successes from zero at
the initial state, and reset the count to zero at an incorrect
prediction or a step from an undecodable state. In particular,
a step from an undecodable state always starts at count zero.

For $0\le j<k$ let $F_{j}(h;k)$ count the legal continuations
of length $h$ from a present run of $j$ successes under the
rule of at most $k-1$ consecutive successes, with one success
letter and $b$ failure letters. Thus $F_0(h;k)=F_k(h)$,
$F_j(0;k)=1$ and, taking $F_k(h;k)=0$,
\[
 F_j(h;k)=b F_0(h-1;k)+F_{j+1}(h-1;k).
\]
Start each initial state with mass $1/Q$. At a decodable
prefix with $h$ extensions left, pass to each available child
a fraction $F_{j'}(h-1;k)/F_j(h;k)$, where $j'$ is its new
run length. At an undecodable prefix pass $1/q$ to each child.
Total mass never increases. At the latter steps the ratio of
the actual fraction to the telescoping fraction is
\[
 a_h=\frac{F_k(h)}{q F_k(h-1)}\le1.
\]
If $D_h(y)$ indicates such a step on the path to $y$, its leaf
mass is $(Q F_k(n))^{-1}\prod_{h=1}^n a_h^{D_h(y)}$.
The arithmetic mean of these products is at least their
geometric mean, which is at least
$\prod_h a_h^\mu=(F_k(n)/q^n)^\mu$.
This proves \eqref{eq:runs}. Testing disjoint $k$-blocks instead
of all starts gives the asserted upper estimate on $F_k(n)$.
\end{proof}

In particular, when $u=1$ and $\rho=T/q^s\in(1/2,1]$, set
$\theta=2-1/\rho$. A convenient explicit exclusion is
\begin{equation}\label{eq:or3}
 \rho(2C-B)(q-1)>q^{B-s}
 (1-q^{s-C})^{\theta\lfloor(B-s)/(C-s)\rfloor}
 \quad\Longrightarrow\quad
 \delta_s=0\ \text{or}\ \delta_C\le1\ \text{or}\ \delta_B\le2.
\end{equation}
For example, $\delta_s=0$ forces $\delta_{s+1}\le1$ by
\eqref{eq:windowops}, even if $w_s=0$. When $k=1$ it follows that
$\delta_C\ge2$ already implies $\delta_s\ge1$. The separate bound \eqref{hy:integer} also
retains rounding and the smaller first-step count.

The proof of Corollary~\ref{pk:weights} applies to every exclusion
above. In particular, if the strict inequality in \eqref{eq:or3}
holds, then for arbitrary nonnegative weights and any integer
lower bounds $\ell_L\le\hs(L)$,
\begin{equation}\label{eq:runweights}
 \OPT(\wt)\ge\sum_L w_L\ell_L+
 \min_{(t,j)\in\{(s,s),(C,C-1),(B,B-2)\}}
 \sum_L w_L\big(j-(t-L)_+-\ell_L\big)_+ .
\end{equation}
The inner sum can charge several lengths even if the failed
distance condition is at a length of weight zero.

\section{Exact gaps over nonbinary fields and binary alphabets}\label{sec:family}
The two-window test \eqref{pk:or} can rule out simultaneous
attainment even when the distance required at each length is
individually attainable. We construct two sets from different
recurrences. Each recurrence makes one of the two distance
requirements hold. The joint bound then specifies when to use
each set. We first treat nonbinary alphabets. We then extend
the range of admissible sizes and weights, and use
\eqref{hy:binaryentropy} to obtain a different gap for binary sets.

\subsection{An infinite family for every prime power greater than two}
\begin{theorem}\label{fam:main}
Let $q>2$ be a prime power. For an integer $r\ge4$ put
\[
 N=q^r-1,\qquad A=(q^r-1)/(q-1),\qquad B=A+r .
\]
Assume that $r\mid A$, that $A-r-(q-1)^r\ge2$, and that $A$ has
a divisor $D\ge5$ coprime to $q-1$. Take any positive integer $M$ with
\begin{equation}\label{fam:sizes}
 (1-q^{-r})q^{A-1}<T=MN\le(1-q^{-r-1})q^{A-1}.
\end{equation}
Then $B<N$ and
\begin{equation}\label{fam:profile}
 \hs(L)=\begin{cases}
 L,&1\le L\le A-2,\\
 A-2,&L=A-1,\\
 L-2,&A\le L\le B-1,\\
 B-3,&L=B.
 \end{cases}
\end{equation}
For nonnegative weights supported on $[1,B]$,
\begin{equation}\label{fam:gap}
 \boxed{\min\{w_A,w_B\}\le\gap(\wt)\le
         \min\left\{\sum_{j=A}^{B-2}w_j,w_B\right\}.}
\end{equation}
Both bounds coincide if $w_A\ge w_B$ or if $w_{A+1}=\cdots=w_{B-2}=0$.
In particular, for $u,v\ge0$,
\begin{equation}\label{fam:exact}
 \min_{\cS}\{u\ph{A}+v\ph{B}\}=(A-2)u+(B-3)v+\min\{u,v\}.
\end{equation}
For each such $q$ there are infinitely many admissible $r$, each
with at least one permissible value of $M$.
\end{theorem}

\begin{proof}
We first establish the distance bounds. We then give recurrences
attaining them separately and compare the resulting profiles.
\paragraph{Parameter choices.}
We have $A\ge10r$ by starting at $q=3$, $r=4$ and using
$A(r+1)=qA(r)+1$ for fixed $q$. Hence $B<N$, and the interval
in \eqref{fam:sizes} has width $(q-1)q^{A-r-2}>N$.
Take any prime $p\mid q-1$ and put $r=p^e$ with $e\ge2$. In
\[
 A=\prod_{i=0}^{e-1}\big(1+q^{p^i}+\cdots+q^{(p-1)p^i}\big)
\]
each factor is divisible by $p$, so $r\mid A$. For $p=2$ take
$D=(q^2+1)/2$, a divisor of $A$ congruent to $1$ modulo $q-1$.
Here $4\mid r$ and $D-1=(q-1)(q+1)/2$. For odd $p$ use
$D=(1+q+\cdots+q^{p-1})/p$, which divides the first factor of $A$.
The numerator is $p$ modulo $q-1$. Moreover
\[
  pD\equiv p+\tbinom p2(q-1)\equiv p\pmod{p^2}.
\]
Thus $p\nmid D$, and any other prime dividing $q-1$ cannot
divide $pD$. Both choices give
$D\ge5$. Finally $(q-1)^r/A\to0$, so all sufficiently large $e$
work.

\paragraph{Upper bounds on distances.}
Since $T>q^{A-2}$, two labels have identical prefixes through
length $A-2$, so $\delta_{A-1}\le1$. Moreover,
\[
 T\big(1+(B-1)(q-1)\big)>
 (1-q^{-r})q^{A-1}\big(q^r+(r-1)(q-1)\big)>q^{B-1}.
\]
The last strict inequality uses
$(r-1)(q-1)(1-q^{-r})>1$. Radius-one packing gives
$\delta_{B-1}\le2$, hence
$\delta_L\le2$ for $A\le L<B$ and $\delta_B\le3$. These give
all lower bounds in \eqref{fam:profile}. For the joint bound,
\[
 W_1=q^{r+1}+(q-1)\big(A-r-(q-1)^r\big)
       \ge q^{r+1}+2(q-1).
\]
Since $2(q-1)(1-q^{-r})>q$, we have $TW_1>q^B$.
By \eqref{pk:or}, $\delta_A\ge2$ and $\delta_B\ge3$ cannot
hold together. In contrast, the fixed collection of errors in
Section~\ref{sec:pack} has $W=3q^r-2-r(q-1)<q^{r+1}$, which
would allow even $T=q^{A-1}$.

\paragraph{The two recurrences.}
Choose a primitive element $\alpha$ of $\F_{q^r}$, let
$c=\alpha^A$, and let $h$ be the monic minimal polynomial of
$\alpha$ over $\F_q$. Then $c$ generates $\F_q^*$,
$\deg h=r$ and $h\mid z^A-c$. Write $R=A/D$ and choose
$\beta\in\F_q^*$ with $\beta^D=c$. Such a $\beta$ exists
because the $D$th power map permutes $\F_q^*$. Define
\begin{equation}\label{fam:rec}
 f(z)=\frac{z^R-1}{z-1}\frac{z^A-c}{z^R-\beta},\qquad
 G(z)=\frac{z^A-c}{h(z)}U(z),\qquad U(z)=\sum_{i=0}^{r-1}z^i .
\end{equation}
Both polynomials have degree $A-1$. In each product one
factor divides $z^A-1$, since $R\mid A$ and $r\mid A$. The other
divides $z^A-c$, using $(z^R)^D-\beta^D=z^A-c$ in the first
product. These two ambient polynomials are coprime because $c\ne1$,
and each divides $z^{A(q-1)}-1=z^N-1$.

For $p=f,G$, take the two-sided sequences satisfying $p(\sigma)X=0$,
where $(\sigma X)(i)=X(i+1)$. The nonzero end coefficients give
a unique solution for every state of $A-1$ successive symbols.
All $q^{A-1}$ states have periods dividing $N$. Those of period
dividing $i$ form a subspace of dimension $\deg\gcd(p,z^i-1)$
by applying B\'ezout's identity to $\sigma$. In detail, a sequence
killed by $p(\sigma)$ and $\sigma^i-1$ is killed by their polynomial
gcd, and the converse follows by divisibility. A recurrence of
degree $d'$ with nonzero end coefficients has dimension $d'$,
also for the constant gcd, whose only solution is zero.

For a prime $\ell\mid N$, consider $i=N/\ell$. If $\ell\mid q-1$,
no root of $z^A=c$ satisfies $z^i=1$, since $c^{(q-1)/\ell}\ne1$.
Otherwise there are at most $\gcd(A,i)=A/\ell$ common roots, by
taking ratios of roots. The remaining roots of $p$ come from
$z^A-1$, at most $R-1$ for $f$ or $r-1$ for $G$. As $z^N-1$
is square-free, the dimension is at most
$A/2+\max(R-1,r-1)\le7A/10-1$.
Every proper divisor of $N$ divides some $N/\ell$ with $\ell$
prime. Thus the fraction of states of smaller period is at most
\[
 \sum_{\substack{\ell\mid N\\ \ell\ \mathrm{prime}}}
   q^{(7A/10-1)-(A-1)}
 \le Nq^{-3A/10}<q^{-2r}<q^{-r-1}.
\]
Consequently the number of full-period states exceeds
$(1-q^{-r-1})q^{A-1}\ge MN$.
For each recurrence we may therefore choose any $M$ orbits of
size $N$ and take one representative per orbit. All shifted labels
then have distinct states, so $\delta_{A-1}\ge1$.

For $f$, the second factor in \eqref{fam:rec} has $D$ nonzero
coefficients in powers of $z^R$. The first factor repeats each
coefficient $R$ times. Thus all coefficients of $f$ are nonzero.
A nonzero difference of two shifted rows cannot vanish throughout
an $A$-block or have weight one there. This gives $\delta_A\ge2$.

\paragraph{The check columns for $G$.}
Write $G(z)=\sum_{i=0}^{A-1}g_i z^i$ and put $g_i=0$ outside this
range. The $r+1$ consecutive recurrence equations on a $B$-block
have columns $W_i=(g_i,g_{i-1},\ldots,g_{i-r})^{\mathsf T}$ for
$0\le i<B$. With $h(z)=\sum_{j=0}^rh_jz^j$, the identity
$hG=(z^A-c)U$ gives
\begin{equation}\label{fam:check}
 \sum_{j=0}^rh_jg_{i-j}=
 \begin{cases}
 -c,&0\le i<r,\\
 0,&r\le i<A,\\
 1,&A\le i<A+r .
 \end{cases}
\end{equation}
In particular a middle column cannot be proportional to an end
column by a nonzero scalar.

On its original range $g_0,\ldots,g_{A-1}$ is a segment of a
nonzero sequence $\Tr_{\F_{q^r}/\F_q}(\theta\alpha^{-i})$.
In fact, for $r\le i<A$,
\[
 \sum_{j=0}^rh_j\Tr_{\F_{q^r}/\F_q}(\theta\alpha^{-i+j})
  =\Tr_{\F_{q^r}/\F_q}(\theta\alpha^{-i}h(\alpha))=0 .
\]
The trace is nonzero as a linear map because its defining
polynomial is nonzero of degree $q^{r-1}<q^r$. Multiplication by a
nonzero field element is bijective, so the trace pairing is
nondegenerate. Since $\alpha^{-1}$ has degree $r$, the first $r$
values run through all states as $\theta$ varies. Choose the state
$(g_0,\ldots,g_{r-1})$ and extend by the recurrence, using $h_0\ne0$.
This gives the assertion on the original range only, leaving the
zero padding in the check matrix unchanged.

Here $\theta\ne0$ since $g_0\ne0$. The first $r$ entries of $W_i$
in the middle are pairings of $\theta\alpha^{-i}$ with
$1,\alpha,\ldots,\alpha^{r-1}$. Thus $W_i\ne0$, and
$W_{i+l}=\mu W_i$ for two middle columns would imply
$\theta\alpha^{-i}(\alpha^{-l}-\mu)=0$. But
$\alpha^l\notin\F_q^*$ for $0<l<A$ since
$\F_q^*=\langle\alpha^A\rangle$.

Within each end, the columns are nonzero and pairwise
nonproportional. Numbering entries from zero, the last nonzero
entry of $W_i$ for $0\le i<r$ is at $i$, and the first one of
$W_{A+j}$ for $0\le j<r$ is at $j+1$. Proportionality across
the ends would force $W_i=-cW_{A+j}$ by \eqref{fam:check}, with
$i>j$. Put $k=i-j$ and $V(z)=\sum_{a=0}^{k-1}g_a z^a$.
Comparing the entries gives
\[
 g_k=\cdots=g_i=0,\qquad g_a=-c\,g_{A-k+a}\quad(0\le a<k),
 \qquad g_l=0\quad(A+j-r\le l<A-k).
\]
Consequently $G\equiv V\bmod z^{i+1}$ and
$\deg(G+c^{-1}z^{A-k}V)<A+j-r$. Multiplying by $h$, the first
relation gives coefficient $-c$ in $hV$ at degrees $0$ through $i$.
For $i=j+k\le t\le r+k-1$ we have $A+j\le A-k+t\le A+r-1$.
The second relation gives
\[
 0=[z^{A-k+t}]\big(hG+c^{-1}z^{A-k}hV\big)
   =1+c^{-1}[z^t]hV .
\]
This accounts for every remaining coefficient because
$\deg(hV)\le r+k-1$.
Thus $hV=-c(1+z+\cdots+z^{r+k-1})$, forcing $\alpha^{r+k}=1$
although $0<r+k<2r<N$.

All columns are therefore nonzero and pairwise nonproportional.
A nonzero difference cannot have weight one or two in a $B$-block,
and weight zero is impossible by distinctness of the states.
This proves $\delta_B\ge3$ and hence $\delta_{B-1}\ge2$ for $G$.

\paragraph{Attainment.}
Both constructions have $\delta_{A-1}=1$ and the first $A-2$
distances vanish for all sets. For $f$ we have $\delta_L=2$
for $A\le L<B$, so $\delta_B=2$ by \eqref{pk:or}. For $G$ we
have $\delta_B=3$ and $\delta_{B-1}=2$, so $\delta_A=1$ by
\eqref{pk:or} and monotonicity. The intermediate distances for
$G$ lie in $\{1,2\}$. This proves \eqref{fam:profile} and explains
why the exclusion gives precisely the lower bound in
\eqref{fam:gap}. Up to $B$, the set from $f$ loses one unit only
at $B$, while $G$ loses at most one at each length from $A$ through
$B-2$ and nothing elsewhere. Choosing the less costly of the two
proves the upper bound and the claimed exact formulas.
\end{proof}

\subsection{Exact formulas on long initial intervals of lengths}
For the next two examples, strings of coefficients are written
in order of increasing degree over $\F_3$. For a polynomial $p$,
put $Q_p=(z^N-1)/p$ and $d_i(p)=\gcd(p,z^i-1)$, taken monic.
The displayed quotients and divisors can be checked by multiplication
and the Euclidean algorithm. For each recurrence take one representative
of each of any $M$ full orbits as above. We list the check columns
in reverse entry order, normalizing the first nonzero entry to one.

\begin{theorem}[Period $40$]\label{fam:40}
Let $q=3$, $N=40$, and $23\,724\,929\le M\le29\,056\,482$.
Then \eqref{fam:profile} and \eqref{fam:gap} hold with $A=20$,
$B=23$. In particular, for all nonnegative weights supported on
$\{1,\ldots,23\}\setminus\{21\}$,
\[
 \OPT(\wt)=\sum_{L=1}^{23}w_L\hs(L)+\min\{w_{20},w_{23}\}.
\]
\end{theorem}
\begin{proof}
Here $T=40M>3^{18}$ and $45T>3^{22}$, giving the same individual
lower bounds as in Theorem~\ref{fam:main}. For the joint test,
$W=87$, $W_1=99$ and $C_3=7$. At the lower endpoint $T=948\,997\,160$,
\[
 99T+7\ceil{\frac{3T}{19}(1-T/3^{19})}-3^{23}=1996 .
\]
Removing the rounding reduces this by less than seven. The resulting
quadratic has derivative at least $99-21/19>0$ for $T\le3^{19}$.
Thus Theorem~\ref{pk:missing} excludes the two desired distances
throughout the interval. The fixed volume $87$ alone would require
$M\ge27\,052\,638$, and $99T$ alone falls short at our lower endpoint. More precisely, for the test
$99T+cE_0>3^{23}$ the least $M$ for $c=0,5,6,7$ is, respectively,
\[
 23\,773\,531,\quad 23\,738\,886,\quad 23\,731\,914,\quad 23\,724\,929.
\]
For a direct check put $F_c(M)=99T+cE_0-3^{23}$ with $T=40M$.
The values at the stated $M_c$ and their predecessors are
\[
 \begin{array}{c|rrrr}
 c&0&5&6&7\\\hline
 F_c(M_c-1)&-27&-577&-3531&-1936\\
 F_c(M_c)&3933&3363&405&1996
 \end{array}
\]
Each $F_c$ increases with $M$ for $T\le3^{19}$. The unrounded
argument of $E_0$ drops by at most $120/19$ per step, so $E_0$
drops by at most seven while $99T$ increases by $3960$.

Use $f=\texttt{11112222111122221111}$ and
$g=\texttt{22112122001021202021}$. The recurrence data are
\begin{center}\normalsize
\begin{tabular}{@{}lcccc@{}}\toprule
$p$ & $Q_p$ & $d_4(p)$ & $d_8(p)$ & $d_{20}(p)$\\\midrule
$f$&\texttt{2100120012001200120021}&1111&1111&1111\\
$g$&\texttt{1221202120212021202111}&2121&21212121&2121\\\bottomrule
\end{tabular}
\end{center}
The short periods divide $8$ or $20$, whose gcd is four. The two
full-period state counts are $3^{19}-3^3$ and $3^{19}-3^7$,
respectively. Both suffice, as $(3^{19}-3^7)/40=29\,056\,482$.
The coefficients of $f$ are nonzero. For $g$, pad at both ends with
three zeros and take successive four-symbol blocks. The normalized
columns are
\[
\begin{array}{llllllll}
0001&0011&0112&1122&1221&1121&1212&1211\\
1220&1100&1002&0010&0102&1021&0121&1210\\
1202&1010&0101&1012&0120&1200&1000&
\end{array}
\]
and are distinct. Thus $f$ gives $\delta_{20}\ge2$ and $g$ gives
$\delta_{23}\ge3$. The attainment argument in Theorem~\ref{fam:main}
applies unchanged.
\end{proof}

\par
\begin{theorem}[Period $80$]\label{fam:80}
Let $q=3$, $N=80$ and
\[
      3^{43}/87<T=80M\le3^{39}-3^{19}-3^7+3^3 .
\]
Then \eqref{fam:profile} holds with $A=40$ and $B=44$.
For every nonnegative weight vector supported on $[1,44]$,
\begin{equation}\label{fam:80gap}
 \boxed{\OPT(\wt)=\sum_{L=1}^{44}w_L\hs(L)+\min\{w_{40},w_{44}\}.}
\end{equation}
In particular $M=3^{35}+1$ is admissible.
\end{theorem}
\begin{proof}
We have $T>3^{38}$, $87T>3^{43}$ and $283T>3^{44}$.
The first two give the individual lower bounds by the same argument
as before. Here $W=233<243<W_1=283$, so \eqref{pk:or} gives the
required exclusion.

We use the following recurrences.
\begin{center}\normalsize
\begin{tabular}{@{}ll@{}}\toprule
$f$&\texttt{1111111122222222111111112222222211111111}\\
$Q_f$&\texttt{210000001200000012000000120000001200000021}\\
$g$&\texttt{2022011201222220101220222120221221102101}\\
$Q_g$&\texttt{102210100110100012221202121010011202011201}\\\bottomrule
\end{tabular}
\end{center}
For $i=8,16,40$, the three divisors $d_i(f)$ all equal
$\texttt{11111111}$. The divisors $d_i(g)$ in this order are
\[
   \texttt{1011},\qquad\texttt{20120211},\qquad
   \texttt{11202202010220111111}.
\]
The short periods divide $16$ or $40$, with intersection given by
$8$. The full-period counts are $3^{39}-3^7$ and
$3^{39}-3^{19}-3^7+3^3$, both sufficient. The polynomial $f$
has no zero coefficient, so $\delta_{40}\ge2$. The polynomial $g$
has no consecutive zero coefficients, hence two consecutive checks
have no zero column and $\delta_{41}\ge2$. Five consecutive checks
for $g$ give the following distinct normalized columns.
\begin{center}\normalsize
\setlength{\tabcolsep}{4pt}
\begin{tabular}{@{}llllllll@{}}\toprule
00001&00010&00101&01011&10110&01102&11022&10221\\
01120&11201&12012&10211&01222&12222&11111&11110\\
11102&11020&10202&01012&10122&01220&12202&11011\\
10111&01112&11121&11210&12101&12022&10112&01121\\
11211&12112&12211&11220&12201&11021&10210&01202\\
12020&10100&01000&10000\\\bottomrule
\end{tabular}
\end{center}
Thus $g$ gives $\delta_{44}\ge3$. Together with the exclusion and
the individual bounds we obtain
\begin{center}
\begin{tabular}{@{}lrrrrrr@{}}\toprule
$L$ & $1$--$38$ & $39$ & $40$ & $41$ & $42,43$ & $44$\\\midrule
$\hs(L)$&$L$&38&38&39&$L-2$&41\\
$P(L)$ from $f$&$L$&38&38&39&$L-2$&42\\
$P(L)$ from $g$&$L$&38&39&39&$L-2$&41\\\bottomrule
\end{tabular}
\end{center}
Use $f$ if $w_{44}\le w_{40}$ and $g$ otherwise. This proves
\eqref{fam:80gap}.
\end{proof}

\subsection{A strictly larger weight region over each nonbinary field}
Fix a prime power $q>2$ and a real number $1/2<\rho_0<1$.
Take $r$ sufficiently large in terms of $q$ and $\rho_0$, and set
\[
 N=q^r-1,\qquad A=N/(q-1),\qquad s=A-1,\qquad B=A+r .
\]
Assume $r\mid A$ and that some divisor $D\ge5$ of $A$ is coprime
to $q-1$. Put $\theta_0=2-1/\rho_0$
and take any positive integer $M$ such that
\[
 \rho_0\le \rho=MN/q^{s}\le1-q^{-r-1}.
\]
Define
\[
 k=\left\lfloor\log_q
 \frac{\theta_0 r}{4(\log_q r)\log(3q)}\right\rfloor,\qquad
 C=s+k,\quad I=[A,C],\quad W_I=\sum_{i\in I}w_i .
\]
Here $\log$ is the natural logarithm. In particular $k$ tends to
infinity and $s<C<B<N$.

\begin{theorem}[Nonbinary fields at lower densities]\label{th:nb}
For all these parameters,
\begin{align}
 h^*(s)&=s-1,\qquad h^*(L)=L-2\quad(L\in I),
 & B-4&\le h^*(B)\le B-3. \label{eq:nbindividual}
\end{align}
If $\rho>1-q^{-r}$, then $h^*(B)=B-3$. Throughout the larger
density range, put $\sigma=B-2-h^*(B)\in\{1,2\}$. For nonnegative weights on $s,I,B$,
\begin{equation}\label{eq:nb}
 \boxed{\quad
 \min\{\sigma w_B,W_I,w_s+w_A\}\le\gap(\wt)
 \le\min\{\sigma w_B,W_I+(\sigma-1)w_B\}.\quad}
\end{equation}
In the high-density range $\rho>1-q^{-r}$, one can also give
weight to any other length through $B$. In that case
\begin{equation}\label{eq:nbwide}
 \min\{w_B,W_I,w_s+w_A\}\le\gap(\wt)
 \le\min\left\{w_B,\sum_{L=A}^{B-2}w_L\right\}.
\end{equation}
In particular, if $w_B\le W_I$ and $w_B\le w_s+w_A$, the true
gap in \eqref{eq:nbwide} is exactly $w_B$.
\end{theorem}

For example, in the high-density range take $r$ large enough that
$k\ge2$, so $A+1\in I$. For unit weights at $s,A+1,B$ the loss is
exactly one, although $w_A=0$. The lower
correction $\min\{w_A,w_B\}$ in \eqref{fam:gap}
vanishes for these weights. With unit weights at $A,B$ alone,
the true gap is at least one throughout the larger density range
by \eqref{eq:nb}. This uses no assertion that the minimum at $B$
is known everywhere in that range. For weights $u,v$ on $A,B$
with $u\ge2v$, the exact minimum is $(A-2)u+(B-2)v$, as follows
from the distance alternatives in the proof.

\begin{proof}
We first prove an exclusion and then give the two constructions
needed to compare with actual minima. In \eqref{eq:or3} we have
$\theta\ge\theta_0$, $2C-B\ge A-r$ and
$\rho(A-r)(q-1)>q^r/3$ for large $r$. Also
\[
 \theta\lfloor(r+1)/k\rfloor q^{-k}
 \ge \theta_0\frac{r}{2\log_q r}\,
                 \frac{4(\log_q r)\log(3q)}{\theta_0 r}
 =2\log(3q).
\]
Thus the right side of the numerical test is at most
$q^{r+1}/(3q)^2<q^r/3$. In particular
\[
 \delta_B\ge3\quad\Longrightarrow\quad
 \delta_s=0\ \text{or}\ \delta_C\le1,
 \qquad\text{and in either case }\delta_A\le1 .
\]
This proves the lower correction once the individual bounds
are established. At a fixed limiting density strictly between
$1/2$ and $q/(q+1)$ the previous two-window test in \eqref{pk:strong} does not yield this exclusion at $A,B$. Indeed
$W_1=q^{r+1}-(q-1)^{r+1}+(A-r)(q-1)$ gives
$TW_1/q^B=\rho(1+1/q)+o(1)$, and the missing-state correction
there divided by $q^B$ is at most
$q^r\lceil qT(1-\rho)/s\rceil/q^B=o(1)$.

Since $T>q^{A-2}$, through $A-2$ all distances are zero and
$\delta_s\le1$. We have $\delta_C\le2$ and $\delta_B\le4$ by
radius-one and radius-two packing, respectively, since
\[
 \rho(1+C(q-1))>q^k,\qquad
 \rho\binom B2(q-1)^2>q^{r+1}
\]
for all sufficiently large $r$. If $\rho>1-q^{-r}$ then
$\rho(1+(B-1)(q-1))>q^r$, so $\delta_{B-1}\le2$ and
$\delta_B\le3$.

\paragraph{Using the two recurrences.}
For fixed $q$, the parameter argument of Theorem~\ref{fam:main}
gives infinitely many admissible $r$. For each such $r$ the
interval \eqref{fam:sizes} lies in the present range for large $r$.
The full-period count in that proof uses only the upper bound
on $T$. Thus both recurrences in \eqref{fam:rec} still give
$M$ orbits of size $N$ with distinct $s$-states. The nonzero
coefficients of $f$ give $\delta_A\ge2$, and the check columns
of $G$ in \eqref{fam:check} give $\delta_B\ge3$ and
$\delta_{B-1}\ge2$. No lower bound on the number of selected
orbits is needed for these distance guarantees.

\paragraph{Attainment.}
Both constructions have $\delta_s=1$. The first has
$\delta_A=2$ and therefore $\delta_B=2$, so it loses nothing
on $I$. The second has $\delta_B\ge3$ and therefore
$\delta_C=1$, so it loses exactly one at each length in $I$.

These statements and the packing bounds prove
\eqref{eq:nbindividual}. The first construction loses
$\sigma w_B$ and the second loses at most $W_I+(\sigma-1)w_B$
on the stated support. Conversely if $\delta_B\le2$ there is a
loss of at least $\sigma w_B$. Otherwise, if $\delta_s=0$, then
$\delta_A\le1$, so both $s$ and $A$ lose at least one. If
$\delta_s>0$, then $\delta_C\le1$, so every length in $I$ loses
at least one.
This proves \eqref{eq:nb}. When $u\ge2v$, the loss at $A$ alone
on the latter branch is at least $u\ge\sigma v$, so the first
construction is optimal at $A,B$.

In the high-density range all distances in $[A,B-1]$ are at
most two. The first construction attains two throughout this
interval, and the second attains three at $B$ and two at $B-1$.
It loses at most one at each length in $[A,B-2]$. This proves
\eqref{eq:nbwide} and the equality assertion.
\end{proof}

\subsection{An exact binary family with many longer windows}
Let $r\ge512$ be any integer. Choose an integer $d$ satisfying
\begin{equation}\label{eq:r7width}
 1\le d\le r-3,\qquad 20r^4<2^{\lfloor d/3\rfloor}.
\end{equation}
Set
\[
 A=2^r-1,\quad N=2A,\quad m=r+d,\quad B=A+m,\quad
 E=A+2r-3,\quad Q=2^{A-1},\quad \rho=MN/Q.
\]
The choice $d=\lfloor r/2\rfloor$ always works. Indeed, with
$j=\lfloor r/6\rfloor\ge85$, the inequality
$20\cdot6^4(j+1)^4<2^j$ holds at $85$ and persists by induction.
To start the interval as early as possible in \eqref{eq:r7width},
take $d=3(1+\lfloor\log_2(20r^4)\rfloor)$. This gives
$r-O(\log r)$ consecutive long lengths.
Take any integer $M$ with $2/3\le\rho\le1-2/\sqrt A$.
One explicit choice is $M=\lfloor3Q/(8A)\rfloor$.
Indeed $Q\ge24A$ by induction, so $3/4-2A/Q\le\rho\le3/4$
lies in the prescribed range since $A\ge127$.
\begin{theorem}[One short window and a long interval]\label{hy:binaryfamily}
For these binary parameters,
\[
 h^*(L)=
 \begin{cases}
 L,&1\le L\le A-2,\\
 A-2,&L=A-1,A,\\
 L-4,&B\le L\le E .
 \end{cases}
\]
For any nonnegative weights supported on
$\{1,\ldots,A\}\cup\{B,\ldots,E\}$,
\begin{equation}\label{hy:exact}
 \min_{\mathcal S}\sum_L w_LP_{\mathcal S}(L)
 =\sum_L w_Lh^*(L)+\min\left\{w_A,\ 2\sum_{L=B}^E w_L\right\}.
\end{equation}
In particular, with weights $u,v$ on $A$ and any one of the
$r-d-2$ longer lengths, the exact excess is $\min\{u,2v\}$.
\end{theorem}
\begin{proof}
Since $MN>2^{A-2}$, two distinct labels agree through length
$A-2$. Therefore $\delta_L=0$ for $L\le A-2$,
$\delta_{A-1}\le1$ and $\delta_A\le2$.
The inequality $MN\binom E2>2^E$ gives $\delta_E\le4$
by radius-two packing. Indeed $E-1>2^r$ and
$\rho\binom E2>2^{2r}/3>2^{E-A+1}$.
Use \eqref{hy:binaryentropy} at $A,E$, with $m'=2r-3$
and $K'=A-2r+3>3\cdot 2^r/4$.
The left side is greater than $r-1$ and the right side
is at most $(2r-2)/2=r-1$. Thus $\delta_A=2$
forces $\delta_L=2$ for all $A\le L\le E$.
If $\delta_A\le1$ instead, the loss at $A$ is at least one.
It remains to realize the two alternatives with
$\delta_{A-1}=1$ in both cases, and with
$\delta_L=4$ throughout $[B,E]$ in the second.

\paragraph{The first construction.}
Write $A=2h+1$. Take a binary $A$-word $y$, extend it
$A$-periodically, and put $x_j=y_j+(j\bmod2)$ in $\mathbb F_2$.
Then $x_{j+A}=1+x_j$. Shifting $x$ by one replaces its
underlying $y$ by a complemented rotation. Allow all weights
$k<h$ with $k\not\equiv h\pmod2$, together with the weights
$A-k$. These weights are closed under complementation and
no two are consecutive. The resulting family of words $x$ of
length $2A$ is closed under cyclic shifts. Their projections onto
the first $A$ positions have mutual distance at least two, since
adding the same alternating word preserves distances. By the alternating partial sum of
binomial coefficients their number is
\[
 2\sum_{\substack{0\le k<h\\k\not\equiv h\pmod 2}}
 \binom{2h+1}k = Q-\binom{2h}{h}.
\]
Here $\binom{2h}h/4^h\le(2h+1)^{-1/2}$ by induction, since
$(2h+1)(2h+3)\le(2h+2)^2$. Every proper period dividing
$2A$ of such an $x$ must be $2d'$ with $d'\mid A$, $d'<A$,
since $A$ is odd and $x_{j+A}=1+x_j$. Then $y$ has period
$\gcd(2d',A)=d'\le A/3$. There are at most $A2^{A/3}$ such words.
For $A\ge127$, induction gives $2^{A/3}\ge2A^{3/2}$, since
$2^{1/3}>(128/127)^{3/2}$. Thus even $A2^{2A/3}\le Q/\sqrt A$,
an estimate we will use again below.
Hence at least $Q(1-2/\sqrt A)$ full-period states remain.
Select one representative of each of $M$ full orbits.

\paragraph{A polynomial with independent short segments.}
Let $h_1(z)$ be the minimal polynomial of a primitive element
$\alpha$ of $\mathbb F_{2^r}$ and put $H(z)=(1+z)h_1(z)$.
We claim there exists a monic irreducible
binary polynomial $g\ne h_1$ of degree $r$ such that, with
coefficients extended by zero outside $[0,r]$, the vectors
\[
 U_i=(g_i,g_{i-1},\ldots,g_{i-d+1})^\top,\qquad 0\le i<m,
\]
have no nonempty zero sum of at most three distinct vectors.
Fix a nonempty set $I$ of at most three indices and suppose
$\sum_{i\in I}U_i=0$ with $g_0=g_r=1$. For every $0\le u<d$ the
interval $[u,u+r]$ meets $I$. To prove this at $u=0$, if the
least index $i$ exceeded $r$, coordinate $i-r$ of the sum
would consist of $g_r$ alone. If the assertion first failed at
$u>0$, the previous interval would contain just $u-1$ from $I$,
leaving $g_0$ alone in coordinate $u-1$.

Let $i(u)$ be the least member of $I$ in this interval.
It is nondecreasing and takes at most three values. On a run of
at least $\lfloor d/3\rfloor$ consecutive coordinates it is constant.
Each equation on that run determines $g_{i(u)-u}$ from coefficients
with strictly larger indices. Solving in order of increasing $u$
recovers those bits from all the remaining bits. Thus the number
of excluded strings is at most
\[
 m^3 2^{r+1-\lfloor d/3\rfloor}.
\]
Here $m^3$ suffices to encode the sets $I$ by repeating the last
index when necessary. At least $(2^r-r2^{r/2})/r$ monic
irreducibles of degree $r$ exist, by deleting the proper subfields
from $\mathbb F_{2^r}$ and dividing by $r$. The excluded count
is less than $(4/5)2^r/r$ by \eqref{eq:r7width} and $m<2r$.
Since $r(1+2^{r/2})<2^r/5$, we can also exclude $h_1$.

\paragraph{The second construction.}
Use the recurrence $\sum_{j=0}^{A-1}f_j x_{t+j}=0$ with polynomial
\[
 f(z)=\frac{1+z^A}{H(z)}g(z).
\]
It has degree $A-1$, constant term one, and divides
$(1+z^A)^2=1+z^N$ because $g\mid 1+z^A$.
All $Q$ initial states give sequences of period dividing $N$.
By the polynomial Euclidean algorithm, the two recurrence conditions for period dividing $A$ are equivalent to the one given by their polynomial gcd. Thus states of period dividing $A$ number $2^{A-r-1}$, since
$\gcd(f,1+z^A)=(1+z^A)/H$. For an odd prime $p\mid A$
at most $2^{2A/3}$ states have period dividing $N/p$.
There are at most $r$ prime divisors of $A$, so at least
$Q(1-2^{-r})-r2^{2A/3}\ge Q(1-2/\sqrt A)$ states have full
period. Again choose $M$ full orbits. The distinct initial
states give $\delta_{A-1}\ge1$, hence $\delta_A\ge1$.

For the distance at $B$, put $f_j=0$ outside $[0,A-1]$ and
let $c_j=f_{j\bmod A}$. We first show that the cyclic columns
\[
 C_i=(c_i,c_{i-1},\ldots,c_{i-m})^\top,\qquad 0\le i<A,
\]
have no vanishing sum on one, two or three distinct indices.
Suppose such a sum vanishes on $I$. Put $Z=1+z^A$,
$P_I=\sum_{i\in I}z^{A-1-i}$ and let $R$ be the remainder
of $P_I f$ modulo $Z$. For $0\le j\le r$ the coefficient of
$z^{A-1-j}$ in $R$ is $\sum_{i\in I}c_{i-j}=0$.
Thus if $R\ne0$ then $\deg(HR)\le(r+1)+(A-r-2)<A$.
Yet $Z\mid HR$ since $Hf=Zg$. Hence $R=0$, so $H\mid P_Ig$.
As $g$ is coprime to $H$, we have $P_I(1)=P_I(\alpha)=0$.
The first equality leaves only two indices. The second would
identify two distinct powers of $\alpha$ with exponents in
$[0,A-1]$, contrary to its order $A$.

The $m+1$ consecutive recurrence checks on a $B$-block have
columns $W_i=(f_i,f_{i-1},\ldots,f_{i-m})^\top$ for $0\le i<B$.
We have $W_i=C_i$ for $m\le i<A$, while
$W_i+W_{A+i}=C_i$ for $0\le i<m$. Apply the linear map
\[
 (w_0,\ldots,w_m)\longmapsto
 \left(\sum_{j=0}^{r+1}H_j w_{a+j}\right)_{0\le a<d}.
\]
Since $Hf=(1+z^A)g$, this map kills the middle columns and
takes both $W_i$ and $W_{A+i}$ to $U_i$ at the ends.
A dependence on at most three distinct columns can therefore
only use middle columns, or use a matched pair of ends and
possibly one middle column. Both cases contradict the property
of the $C_i$. The checks exclude every nonzero difference of
weight at most three, and equality of two blocks is impossible
by distinct initial states. Thus $\delta_B\ge4$ and the upper bound
on $\delta_E$ forces $\delta_L=4$ throughout $[B,E]$.
Hence $\delta_A=1$. The two attained profiles give the
single-length minima on the indicated support and yield
\eqref{hy:exact}.
\end{proof}

\paragraph{Comparison with the earlier packing test.}
For $B\le L\le E$, put $j=L-A$ and $K=A-j$. At $q=2$ the
volume and correction coefficient in \eqref{pk:strong} are
$W_1=2^{j+1}+K-1$ and $C_j=2^j-j-1$. Put
$E_0=\lceil 2T(1-\rho)/(A-1)\rceil$.
Here $E_0/Q\le2/(A-1)+1/Q\le3/A$. Hence
\[
 \frac{T W_1+C_j E_0}{2^L}
 \le \rho+\frac{A}{2^{j+1}}+\frac3{2A}.
\]
For $j\ge\lceil3r/2\rceil$ this is at most
$1-2/\sqrt A+1/(2\sqrt A)+3/(2A)<1$.
Thus the earlier test with its missing-state correction does
not exclude the distance pair $(2,3)$ on this subinterval.
At smaller $j$ the displayed estimate still gives a comparison
whenever its right side is at most one.

\subsection{An exact correction involving two growing intervals}
\label{sec:band}
The following variant of Theorem~\ref{hy:binaryfamily} allows a
growing number of short lengths to compete with a growing number
of long ones. Let $r\ge2^{22}$, $l=\lceil\log_2 r\rceil$ and
\[
 d=48l,\; A=2^r-1,\; N=2A,\; s=A-1,\;
 B=A+r+d,\quad E=A+r+2d,\quad
 k=\left\lfloor\log_2\frac{r}{1024l^2}\right\rfloor .
\]
Take $q=2$, $2/3\le\rho=MN/2^s\le1-2/\sqrt A$.
Let $I=[A,A+k-1]$ and $J=[B,E]$ denote integer intervals.
Write $W_I=\sum_{L\in I}w_L$ and $W_J=\sum_{L\in J}w_L$.

\begin{theorem}[Two growing intervals]\label{th:band}
The true minima are $L$ through $A-2$, $A-2$ at $s$,
$L-2$ on $I$, and $L-4$ on $J$.
For any nonnegative weights supported on $[1,A+k-1]\cup J$,
\begin{equation}\label{eq:band}
 \boxed{\min\{2W_J,W_I,w_s+w_A\}
    \le\gap(\wt)\le\min\{2W_J,W_I\}.}
\end{equation}
In particular equality with the upper bound holds if
$w_s+w_A\ge\min\{2W_J,W_I\}$. With unit weights on $s,A,A+1$
and any one member of $J$, the true excess is exactly two.
\end{theorem}
\begin{proof}
Use the two constructions of Theorem~\ref{hy:binaryfamily}
with $m=r+d$. Here $2d=96l\le r-3$ since $l\ge22$ and $96l+3\le2^{l-1}<r$, and
$2^{\lfloor d/3\rfloor}=2^{16l}\ge r^{16}>20r^4$,
so \eqref{eq:r7width} applies without a further polynomial count.
Thus the first construction has $\delta_A\ge2$, the second
has $\delta_B\ge4$, and both have $\delta_s=1$.
Since $T>2^{A-2}$ the minima through $s$ follow.
At $C=A+k-1$, radius-one packing would require
$\rho(1+C)\le 2^k$ if $\delta_C\ge3$, which fails.
The bound $\delta_E\le4$ follows by radius-two packing as
$E\le A+2r-3$. This proves all the single-window assertions.

Now use \eqref{eq:or3} with long length $E$ and intermediate
length $C$. Put $n=E-s=r+2d+1$. Here $k\ge2$, $k\le l$,
$\theta\ge1/2$ and $\rho(2C-E)>2^{r-1}$. Also
\[
 \theta\lfloor n/k\rfloor 2^{-k}
 \ge \frac{r}{4l}\frac{1024l^2}{r}=256l.
\]
Since $1-x\le 2^{-x}$ on $[0,1]$, the right side of the
numerical test is at most $2^{n-256l}<2^{r-1}$.
If $\delta_E\le2$, the excess on $J$ is at least $2W_J$.
If $\delta_s=0$, the loss at $s,A$ is at least $w_s+w_A$.
Otherwise $\delta_C\le1$, so every length in $I$ loses at
least one. These alternatives prove the lower bound.
The first construction realizes loss $2W_J$, because $\delta_A=2$
and $\delta_s=1$ force $\delta_E\le2$. The second realizes
loss $W_I$, because $\delta_B\ge4$ and $\delta_s=1$ force
$\delta_C\le1$. This proves the upper bound.
\end{proof}

\subsection{An exact finite example at period 254}\label{sec:254}
An explicit pair of polynomials replaces the large-degree count
in Theorem~\ref{hy:binaryfamily}. Primality of the half-period
also sharpens the number of states we can retain.

\begin{proposition}[Period $254$]\label{prop:prime254}
Let $q=2$, $N=254$, $T=254M$ and assume
\begin{equation}\label{eq:r7prime}
 2^{139}<9731 T,\qquad T+\binom{126}{63}+2\le2^{126}.
\end{equation}
Then $\hs(i)=i$ for $1\le i\le125$, $\hs(126)=\hs(127)=125$,
$\hs(138)=134$ and $\hs(139)=135$.
For nonnegative weights supported on
$\{1,\ldots,127,138,139\}$,
\[
 \gap(\wt)=\min\{w_{127},2(w_{138}+w_{139})\}.
\]
\end{proposition}
\begin{proof}
Set $A=127$, $B=138$, $E=139$ and $\rho=T/2^{126}$.
The first condition is the strict radius-two packing test
$T(1+139+\binom{139}{2})>2^{139}$, giving $\delta_{139}\le4$.
It also gives $\rho>8192/9731>3/4$. Thus $\delta_{125}=0$
by counting prefixes, and at $m'=12$ the left side of
\eqref{hy:binaryentropy} exceeds $\log_2(115\cdot3/4)>6$,
while the right side is at most $13/3$. As in
Theorem~\ref{hy:binaryfamily}, $\delta_{127}=2$ therefore
forces $\delta_{139}=2$.

In the first construction there are $2^{126}-\binom{126}{63}$
allowed states. A short period would force the underlying
$127$-word to have period a proper divisor of $127$, hence
to be constant. Both constants are allowed. Removing them
leaves at least $T$ full-period states by \eqref{eq:r7prime}.
For the second construction the fraction of full-period
states is at least $1-2^{-7}-7\cdot2^{254/3-126}>0.93>\rho$.
For the last inequality one may use
$\binom{126}{63}=6034934435761406706427864636568328000$,
obtained from $\binom{2j}{j}/\binom{2j-2}{j-1}=2(2j-1)/j$.

Take $r=7$, $m=11$, $d=4$ and
\[
 h_1=z^7+z+1,\qquad g=z^7+z^5+z^2+z+1.
\]
Write a polynomial as the hexadecimal integer whose bit
$j$ is its coefficient at $z^j$. The successive squares
$z^{2^i}$ modulo $h_1$ and $g$ for $1\le i\le7$ are
\[
 \begin{array}{c|rrrrrrr}
 h_1&04&10&06&14&16&12&02\\
 g  &04&10&4e&65&56&6b&02
 \end{array}
\]
in that notation. Thus both divide $z^{128}+z$ and have no
linear factor, so both are irreducible since seven is prime.
The first is primitive since 127 is prime. Define $H,f,U_i,W_i,C_i$
as in the second construction in the proof of
Theorem~\ref{hy:binaryfamily}. For direct verification, the coefficient
word of $f$ in the same hexadecimal notation is
$\mathtt{63b64a4272d119aa03f7cf5c374c560b}$.
Multiplication by $H$ gives $(1+z^{127})g$.
For a column use its first entry as
the most significant bit. The end vectors, obtained from
$Hf=(1+z^{127})g$, are as follows.
\[
 \begin{array}{c|rrrrrrrrrrr}
 i&0&1&2&3&4&5&6&7&8&9&10\\\hline
 U_i&8&c&e&7&3&9&4&a&5&2&1\\
 W_i&800&c00&600&b00&580&2c0&160&0b0&058&82c&c16\\
 W_{127+i}&63b&31d&18e&0c7&063&031&018&00c&006&003&001
 \end{array}
\]
The $U_i$ are distinct and nonzero, so the only additional
case to check is three end columns with distinct indices
$i,j,k$ and $U_i+U_j+U_k=0$.
The following table gives all such triples and a hexadecimal
mask $v$ for each.
\[
 \begin{array}{cc|cc|cc}
 (i,j,k)&v&(i,j,k)&v&(i,j,k)&v\\\hline
 (0,1,6)&401&(1,5,8)&00c&(3,8,9)&006\\
 (0,5,10)&011&(2,3,5)&041&(4,5,7)&041\\
 (0,7,9)&028&(2,6,7)&030&(4,9,10)&003\\
 (1,2,9)&300&(3,4,6)&081&(6,8,10)&048
 \end{array}
\]
Each mask selects two coordinates. Adding those coordinates
modulo two gives zero on $C_i,C_j,C_k$ and one on
$W_i+W_j+W_k$. Since $W_{127+i}=W_i+C_i$, the sum remains
nonzero under any choices of ends. This proves the required
distance four. The two constructions and the exclusion just
proved give the stated profile and weighted minimum by the
argument of Theorem~\ref{hy:binaryfamily}.
\end{proof}

The range \eqref{eq:r7prime} includes $7/8\le\rho\le9/10$ and
extends it at both ends. Over the whole range, the normalized
left side of the earlier missing-state test is at most
$0.93+127/2^{12}+3/254<1$ at both longer lengths.

\section{An unbounded gap over true single-window minima}\label{sec:unbounded}
The exact formulas in Section~\ref{sec:family} allow the weights
to vary with the parameters. We now fix the nonzero weights at one
and ask how large the excess can be on a fixed number of lengths. To obtain gaps that grow with the period, we need a
quantitative restriction on the simultaneous peaks. Products of centered coincidence counts give a joint bound in which control of a long window and its two halves forces a large peak on a short interval. We first compare this bound with independent constructions for three lengths. Section~\ref{two:sub} then uses fourth moments to eliminate the short window from the objective.
Section~\ref{power:section} strengthens the asymptotic estimate
and allows unequal complementary lengths for the underlying
inequality.

\subsection{Moving the dividing point of a period}
Assume $N$ is even and $N\ge6$. Use the same normalization for all lengths,
\[
 K=\sqrt{(q-1)N},\qquad G_L=\frac{qP(L)-L}{K},\qquad
 h=\max\{1,G_N,G_{N/2}\}.
\]
\begin{theorem}[Three-window inequality]\label{th:slide}
For $1\le s\le N/5$, put $\alpha=\max(0,G_s)$, $z=s/N$ and
\[
 \epsilon=(h-1)(1+h)^2+\frac{(K-1)(K+1)^2}{T}.
\]
Then
\begin{equation}\label{eq:slide}
                   z(1-4\alpha)_+\le 2\sqrt{\epsilon}.
\end{equation}
\end{theorem}
In particular, if $G_N,G_{N/2}\le h_0$ for a given $h_0\ge1$, calculate $\epsilon_0$ by replacing $h$ by $h_0$. Whenever $2\sqrt{\epsilon_0}<z$, one has
\[
       P(s)\ge \ceil{\frac{s+(K/4)(1-2\sqrt{\epsilon_0}/z)}q}.
\]
Thus each choice of $h_0$ gives three explicit alternatives for integer peaks.

\begin{proof}
We need only treat $\alpha<1/4$ and $\epsilon\le 1/100$, since $z\le1/5$. Since $4(h-1)\le\epsilon$, we have $h\le1.0025<\sqrt6/2\le K/2$. In this proof choose the labels $u,u'$ uniformly and independently, \emph{including} equal labels, and put
\[
 \xi_i=\frac{q\1\{x_u(i)=x_{u'}(i)\}-1}{\sqrt{q-1}},\quad
 X=\frac1{\sqrt N}\sum_{i=0}^{N/2-1}\xi_i,\quad
 Y=\frac1{\sqrt N}\sum_{i=N/2}^{N-1}\xi_i,\quad Z=X+Y .
\]
On the diagonal $u=u'$ we have $(X,Y,Z)=(K/2,K/2,K)$. Off the diagonal all three variables are at most $h$ by the
definitions of $G_{N/2}$ and $G_N$. The diagonal has probability $1/T$.
We include it in the moment calculations here and in
Sections~\ref{two:sub} and~\ref{power:section}. All peak values
still exclude it.

\paragraph{Moment estimates.}
For any list of positions, with repetitions allowed, the expectation of the product of the corresponding $\xi_i$ is nonnegative. In fact $(qI-\mathbf1\mathbf1^{\mathsf T})/\sqrt{q-1}$ is a Gram matrix on the alphabet. Products are inner products of tensor products of its Gram vectors. Averaging over the two independent labels gives the squared norm of a mean vector.

Let $\mu=\E Z$, $V=\E Z^2-1$ and $C=\E Z^3$. We have $\mu,V\ge0$ and $C\ge(3-2/N)\mu\ge2\mu$. To see this, use $\xi_i^2=1+(q-2)\xi_i/\sqrt{q-1}$. Terms with all three indices equal contribute at least $\mu/N$ to $C$, and those with exactly two equal contribute at least $3(N-1)\mu/N$. All remaining terms are nonnegative. Also $\E XY\le V/2$ and $\E ZXY\le C/3$ by expansion.

Indeed, the pure terms in $\E Z^2$ contribute
$\E X^2+\E Y^2\ge1$, and the mixed terms in $\E Z^3$ contribute
$3\E ZXY$.

For $g(x)=(1-x)(1+x)^2$ we have $\E(-g(Z))_+\le\epsilon$ by the separate bounds on and off the diagonal, using $\Pr(u=u')=1/T$. Expanding $\E g(Z)$ yields
\begin{equation}\label{eq:m1}
 \E g(Z)_++V+C-\mu\le\epsilon,\qquad
 \mu\le\epsilon,\qquad V+C/2\le\epsilon .
\end{equation}
Here the positive part is taken before expectation.

\paragraph{Simultaneous slack in the two halves.}
Set $F=(h-X)(h-Y)$ and define the unnormalized weighted expectation
\[
       \E_* W=\E[\1_{\{u\ne u'\}}(1+Z)_+W].
\]
We have $F\ge0$ also on the diagonal since $K/2\ge h$. Since $4h\le(1+h)^2$, we have $h(h-1)\le\epsilon/4$.
Expanding $F=h^2-hZ+XY$ gives
\begin{align*}
 \E[(1+Z)F]
 &\le h(h-1)(1+\mu)-(h-1/2)V+C/3\\
 &\le (1.01/4+2/3)\epsilon <0.92\epsilon.
\end{align*}
On $Z=-1-t<-1$, we have $4F\le(2h+1+t)^2$ and $g(Z)=(2+t)t^2$. Hence
\[
 4tF\le (2h+1)^2 t+(2h+1)(2+t)t^2.
\]
Since $\E(-1-Z)_+\le\sqrt{\epsilon/2}$ by \eqref{eq:m1}, discarding the negative part of the weight costs at most
$(2h+1)^2\sqrt{\epsilon/2}/4+(2h+1)\epsilon/4$. We conclude that
\begin{equation}\label{eq:m2}
             \E_*F\le 1.60\sqrt\epsilon+1.68\epsilon.
\end{equation}

\paragraph{Moving the halves.}
Shift the starting position by $s$, writing $X',Y',F'$ for the resulting variables. The full-period sum $Z$ is unchanged. Write $D=X-X'=U_1-U_2$, where $U_1,U_2$ are the normalized sums over the first $s$ positions of the respective halves. Termwise positivity of the products gives
\[
 2z-V\le \E D^2\le2z+V,\qquad |\E ZD^2|\le C.
\]
Indeed, the constant parts of the diagonal terms of $D^2$ contribute $2z$. On expanding the remaining terms, take the absolute value
of each expectation separately.
The resulting terms are among the nonnegative summands of $V$. For the cubic expression, discarding the signs gives a sub-sum of $C$. Since $D=0$ on the diagonal,
\begin{equation}\label{eq:m3}
                    \E_*D^2\ge2z-V-C.
\end{equation}
Off the diagonal $U_1,U_2\le\alpha$. Thus $|D|^3\le(2\alpha-U_1-U_2)D^2$, also valid on the diagonal. The two pure cubes have nonnegative expectations and $\E(U_1^2U_2+U_1U_2^2)\le C/3$. It follows that
\begin{equation}\label{eq:m4}
               \E|D|^3\le2\alpha(2z+V)+C/3.
\end{equation}
Finally, off the diagonal let $J=2h-Z\ge h$. The numbers $a=h-X$ and $a'=h-X'$ lie in $[0,J]$ and differ by $|D|$ in absolute value. For fixed difference, the concave quadratic $a(J-a)+a'(J-a')$ is minimized at an endpoint. Thus
\[
 F+F'\ge |D|(J-|D|),\qquad D^2\le |D|^3/h+F+F'.
\]
The second inequality follows by multiplying the first by $|D|/J$ and using $|D|\le J$ and $J\ge h$. The weight in $\E_*$ is shift invariant and is at most $1+h$ off the diagonal. Thus
\[
 \E_*D^2\le\frac{1+h}{h}\E|D|^3+2\E_*F\le 2\E|D|^3+2\E_*F .
\]
Combining \eqref{eq:m2}--\eqref{eq:m4} gives
\[
 (2-8\alpha)z
 \le V+C+4\alpha V+2C/3+3.20\sqrt\epsilon+3.36\epsilon
 \le 3.20\sqrt\epsilon+6.70\epsilon\le 4\sqrt\epsilon.
\]
We used $V+C\le2\epsilon$ and $4\alpha V+2C/3\le4\epsilon/3$. This proves \eqref{eq:slide}.
\end{proof}

\subsection{Separate witnesses for three window lengths}
Let $m\ge81$ be odd and set
\begin{equation}\label{eq:par}
 Q=2^m,\quad n=Q-1,\quad N=2n,\quad q=2,\quad
 \ell_N=\log N,\quad
 \cD=\left[\frac{N}{384\ell_N},\frac{N}{324\ell_N}\right]\cap\Z .
\end{equation}
Here and below $\log$ without a subscript is natural. Write $G_L^*=(2\hs(L)-L)/\sqrt N$.

\begin{lemma}\label{lem:wit}
For every $1\le M\le Q/2$,
\begin{equation}\label{eq:twolong}
 G_N^*,G_n^*\le1+\frac{1.01}{\sqrt N},\qquad
 G_s^*\le\frac16\quad(s\in\cD).
\end{equation}
\end{lemma}
\begin{proof}
We give separate constructions, so no compatibility between the witnesses is assumed. For the two long windows we use quadratic functions of the type occurring in Kerdock codes \cite{Kerdock}. All estimates needed here follow from the next calculation.

Let $\gamma$ generate $\F_Q^*$ and let $\Tr$ denote the absolute trace. Label coordinate $i$ by $(u,t)=(\gamma^i,i\bmod 2)$, which runs through $\F_Q^*\times\F_2$ once. Put
\[
 f(v)=\sum_{0\le i<j<m}v^{2^i+2^j}.
\]
Squaring permutes the summands, so $f(v)\in\F_2$. Expansion gives
\[
 f(v+w)+f(v)+f(w)=\Tr(v)\Tr(w)+\Tr(vw).
\]
For $a\ne a'$ let $c=a+a'$, $V_c=\{u:\Tr(cu)=0\}$, and
$\Phi(u)=f(au)+f(a'u)+\Tr(bu)$. On $V_c$ the polar form of $\Phi$ reduces to $\Tr(c^2uv)$, since $\Tr(au)=\Tr(a'u)$ there. This restriction is nondegenerate. Indeed, the orthogonal complement of $V_c$ under $\Tr(c^2uv)$ is generated by $c^{-1}$, which is outside $V_c$ because $\Tr(1)=1$. The radical on the full space thus has dimension at most one. For a subspace $E$ the square of the character sum is
\[
 \left|\sum_{u\in E}(-1)^{\Phi(u)}\right|^2
 =\sum_{v\in E}(-1)^{\Phi(v)}\sum_{u\in E}(-1)^{\Phi(u+v)+\Phi(u)+\Phi(v)} .
\]
For $v$ outside the radical of the restriction, the exponent
in the inner sum is a nonzero linear functional of $u$. Pairing
each $u$ with its translate by a vector where the functional is one
makes that sum zero. On the radical the inner sum is $|E|$. Hence the absolute sums on $V_c$ and $\F_Q$ are at most $\sqrt{Q/2}$ and $\sqrt{2Q}$, respectively.

\paragraph{Full period.}
For $a\ne0$, $b\in\F_Q$, take the binary rows
\[
               f(au)+\Tr(bu)+t\Tr(au).
\]
For any two binary rows, the sign inner product over a window
with $L$ positions and $c_0$ hits is $2c_0-L$. Its maximum over
distinct labels divided by $\sqrt N$ is $G_L$.

A shift by $j$ sends $(a,b)$ to
$(\gamma^j a,\gamma^j(b+(j\bmod2)a))$. Returning the first
parameter requires $n\mid j$ and returning the second then requires
$j$ even. Since $n$ is odd, the parameter orbits have size $N$. Map bits to signs by $x\mapsto(-1)^x$. For $a\ne a'$, summing products over $t$ restricts the character sum to $V_c$. Removing $u=0$ gives an inner product at most $\sqrt{2Q}-2$. For $a=a'$ and $b\ne b'$ the inner product is
$2\sum_{u\ne0}(-1)^{\Tr((b+b')u)}=-2$. Both bounds are strictly less than $N$, so distinct parameter pairs give distinct rows. We have $Q/2$ complete orbits, from which we take one representative of each of any $M$ orbits.

\paragraph{Half period.}
Instead take rows $f(au)+\Tr(bu)+t+e$ with $a\ne0$, $b\in\F_Q$, $e\in\F_2$. The shift is $(a,b,e)\mapsto(\gamma a,\gamma b,e+1)$, giving $Q$ parameter orbits of size $N$. Any $n$ consecutive coordinates traverse $\F_Q^*$ once. The half-period inner product for unequal first parameters is at most $\sqrt{2Q}+1$. For equal first parameters and unequal $b$ it is at most one, and for a difference only in $e$ it is $-n$. Again the rows are distinct. Since $\sqrt{2Q}-\sqrt N=2/(\sqrt{N+2}+\sqrt N)<1/\sqrt N<0.01$, both long-window assertions follow.

\paragraph{A short window.}
Fix $s\in\cD$ and choose $MN$ independent uniform signs. For two distinct shifted labels the products of corresponding signs over $s$ positions are independent uniform signs. For different original words this follows from disjointness. For one word, with relative shift $j\ne0$, join each position in the interval to its translate by $j$ with a directed edge. Each vertex has indegree and outdegree at most one. A cycle would require the interval to contain a full coset modulo $\gcd(N,j)$, which needs at least $N-\gcd(N,j)+1>s$ positions. This also excludes two opposite edges. The undirected graph is a forest, and assigning a root sign in each tree determines all signs from any prescribed edge products. Hence the products have the asserted law.

For the sum $Z_s$ of the $s$ products and $x>0$ we have
$\E e^{x Z_s}=(\cosh x)^s\le e^{sx^2/2}$. Markov's inequality with
$x=3\sqrt{\ell_N/s}$ gives
$\Pr(Z_s>3\sqrt{s\ell_N})\le e^{-9\ell_N/2}=N^{-9/2}$. There are at most $N^4$ ordered pairs of labels. The union bound therefore gives a realization with every sum at most $3\sqrt{s\ell_N}<s$, which excludes repeated rows. Here $s\ge N/(384\ell_N)>9\ell_N$.
In fact $T=MN\le N^2$, and $N/\ell_N^2$ already exceeds
$9\cdot384$ at $m=81$ and increases thereafter. The other endpoint
gives $3\sqrt{s\ell_N/N}\le3/\sqrt{324}=1/6$. The construction
may vary with $s$ because the estimate is for the separate minimum.
\end{proof}

\begin{theorem}[Unbounded true gap]\label{th:unbounded}
In \eqref{eq:par} take
\[
 2^{27}\sqrt N\,\ell_N^2\le M\le Q/2,\qquad
 \rho=\frac{\sqrt N}{2^{26}\ell_N^2}.
\]
For any fixed FHS set write $e_L^*=\ph{L}-\hs(L)$. For $a=n,N$ define
\[
 W_a=\sum_{L=1}^N(\rho-|L-a|)_+\, w_L .
\]
For every nonnegative weight vector,
\begin{equation}\label{eq:unbounded}
 \gap(\wt)\ \ge\
 \min\left\{\frac{\sqrt N}{240}\sum_{s\in\cD} w_s,\ W_n,\ W_N\right\}.
\end{equation}
In particular, for any $s\in\cD$, $e_s^*+e_n^*+e_N^*\ge\rho$. Thus three unit weights suffice for an unbounded gap.
\end{theorem}
\begin{proof}
At $m=81$ we have $\ell_N<57$ and $N>2^{58}\cdot57^4$.
The function $e^{x/2}/x^2$ increases for $x>4$, hence
$\sqrt N/\ell_N^2\ge2^{29}$ throughout. In particular,
$2^{27}\sqrt N\,\ell_N^2\le N/4<Q/2$ and $\rho\ge8$. The interval
defining $\cD$ has width $N(1/324-1/384)/\ell_N>1$ and therefore
contains an integer.

Fix $\cS$. The two normalizations satisfy
\[
 G_L=G_L^*+\frac{2e_L^*}{\sqrt N},\qquad
 \sum_L w_L e_L^*=\sum_L w_L\ph{L}-\sum_L w_L\hs(L).
\]
Minimizing the second expression over $\cS$ gives $\gap(\wt)$.
We first prove a disjunction for this one fixed set,
\[
 \big[e_s^*\ge\sqrt N/240\ \text{for every }s\in\cD\big]
 \quad\text{or}\quad e_n^*>\rho\quad\text{or}\quad e_N^*>\rho .
\]
If $G_s\ge7/40$ throughout $\cD$, then
$e_s^*\ge(\sqrt N/2)(7/40-1/6)=\sqrt N/240$ by Lemma~\ref{lem:wit}.
Otherwise choose one $s\in\cD$ with $G_s<7/40$. Since $1-4\alpha>3/10$
and $z\ge1/(384\ell_N)$, squaring \eqref{eq:slide} yields
$\epsilon\ell_N^2\ge9/(400\cdot384^2)$.
Suppose now that $e_n^*,e_N^*\le\rho$. Lemma~\ref{lem:wit} gives
\[
  (h-1)\ell_N^2\le 1.01\,\ell_N^2/\sqrt N+
             2\rho\ell_N^2/\sqrt N\le1.01\cdot2^{-29}+2\cdot2^{-26}.
\]
Hence $(1+h)^2\le4.01$. Also $(K-1)(K+1)^2\le1.01K^3$
since $K=\sqrt N\ge2^{40}$. Using $T=MN$ and the lower bound
on $M$ in the definition of $\epsilon$, we obtain
\begin{align*}
 \epsilon\ell_N^2
 &\le (1+h)^2\left(\frac{1.01\ell_N^2}{\sqrt N}
                  +\frac{2\rho\ell_N^2}{\sqrt N}\right)
               +\frac{1.01\sqrt N\,\ell_N^2}{M}\\
 &\le4.01(1.01\cdot2^{-29}+2\cdot2^{-26})+1.01\cdot2^{-27}\\
 &=\frac{722501}{10000\cdot2^{29}}
 <\frac{819200}{10000\cdot2^{29}}=\frac9{400\cdot384^2},
\end{align*}
a contradiction. So $e_a^*>\rho$ for $a=n$ or $a=N$. Both $P(L)$ and $\hs(L)$ have increments in $\{0,1\}$. For $\hs$
this follows by taking minima on both sides of
$P(L)\le P(L+1)\le P(L)+1$. Consequently
\[
 |e_L^*-e_a^*|\le |L-a|,\qquad
 e_L^*\ge(\rho-|L-a|)_+ .
\]
Multiply by $w_L\ge0$ and sum. Whichever of the three alternatives
holds for the fixed set, its weighted excess is at least the minimum in
\eqref{eq:unbounded}. This quantity is independent of the set, so the
inequality survives minimization. Finally,
$8\le\rho<\sqrt N/240<N/5$ and $s\le N/5$. For unit weights at
$s,n,N$ alone this gives $W_n=W_N=\rho$, proving the last assertion.
\end{proof}

\begin{corollary}[Three proper windows]\label{cor:proper}
Under the hypotheses of Theorem~\ref{th:unbounded}, take $s\in\cD$
and any integer $1\le t<\rho$. Let $\mathbf1_E$ be the vector of
unit weights on $E$ and zero elsewhere. Then
\[
 \boxed{\gap(\mathbf1_{\{s,n,N-t\}})\ge \rho-t.}
\]
In particular, three proper windows with unit weights give an
unbounded excess over the sum of the true single-window minima.
For unit weights on all proper windows,
\[
 \gap(\mathbf1_{\{1,\ldots,N-1\}})
 \ge\sum_{1\le j<\rho}(\rho-j)\ge\frac{(\rho-1)^2}{2}.
\]
\end{corollary}
\begin{proof}
The first inequality follows by replacing $e_N^*$ by
$e_{N-t}^*\ge e_N^*-t$ and then minimizing over the set.
Take $t=1$ and let $m$ increase through odd integers.
For the second inequality, $W_N$ is the indicated sum and
$W_n\ge W_N$. Also
$|\cD|\ge N(1/324-1/384)/\ell_N-1\ge\rho$ for $m\ge81$,
and $\sqrt N/240\ge\rho$. Hence the first entry of the minimum
in \eqref{eq:unbounded} is at least $\rho^2$. Integrating the
decreasing function $\rho-x$ from one to $\rho$ gives the last
estimate.
\end{proof}

\subsection{Two proper windows suffice}\label{two:sub}
A fourth moment of the change in a half-period sum lets us remove the short window from the objective. The case $t=0$ below retains the full period for comparison. The case $t=1$ gives two proper windows.

\begin{theorem}[Unbounded gap on two proper windows]\label{th:twogap}
In \eqref{eq:par} take $M=Q/2$ and set $R=N^{1/4}/1100-0.505$.
For every nonnegative weight vector,
\begin{equation}\label{two:weighted}
 \gap(\wt)\ge \min_{a\in\{n,N\}}
    \sum_{L=1}^N w_L(R-|L-a|)_+ .
\end{equation}
For $t\in\{0,1\}$ we have
\[
 \gap(\mathbf1_{\{n,N-t\}})\ge\ceil R-t,\qquad
 \liminf_{\substack{m\to\infty\\m\ \mathrm{odd}}}
 \frac{\gap(\mathbf1_{\{n,N-t\}})}{N^{1/4}}\ge\frac1{900}.
\]
\end{theorem}
\begin{proof}
Use the independent labels and notation of Theorem~\ref{th:slide}.
Here $K=\sqrt N$, $T=N(N+2)/4$ and $\lambda_4=K^4/T<4$.
We derive two moment bounds under $\epsilon\le10^{-4}$.
This hypothesis will hold both in the finite contradiction argument
and eventually on the subsequences used for the limit. It gives
$h\le1+\epsilon/4\le1.000025$. The estimates
\eqref{eq:m1}--\eqref{eq:m3} thus apply without a restriction on $G_s$.

\paragraph{A lower bound from moving the halves.}
Choose an integer $1\le s\le N/5$ and put
$I=[0,s)\cup[n,n+s)$, $p_I=|I|/N=2s/N$,
$U=K^{-1}\sum_{i\in I}\xi_i$ and $M_4=\E U^4$. As before $D=X-X'$ is the same sum with the second block negated.
Termwise nonnegativity of product expectations gives $\E D^4\le M_4$.
The inequality $D^2\le |D|^3/h+F+F'$ in the proof of
Theorem~\ref{th:slide} and $2|D|^3\le D^2+D^4$ give
$D^4\ge D^2-2(F+F')$ off the diagonal.
As $\E_* F=\E_* F'\le2\sqrt\epsilon$, we get
\begin{equation}\label{two:lower}
 (1+h)M_4\ge\E_*D^4\ge p_I-2\epsilon-8\sqrt\epsilon .
\end{equation}

\paragraph{Controlling large negative inner products.}
Write $Z_{ab}=K\langle v_a,v_b\rangle$, where $v_a$ is the sign row of label $a$ divided by $K$. Fix $a$ and let $v'_a$ be its restriction to $I$, extended by zeros. For $l>\sqrt h$ set
$J=\{b: Z_{ab}<-l\sqrt K\}$,
$z_b=-Z_{ab}/K$ and $u_b=U_{ab}/K=\langle v'_a,v_b\rangle$.
Projecting $\sum_{b\in J}v_b$ onto $v_a$ gives
\[
  l^2|J|^2/K\le |J|+h|J|^2/K,\qquad |J|\le K/(l^2-h).
\]
For $J'\subseteq J$ and any same-sign real coefficients $c_b$ on $J'$
we have
\[
 \left\|\sum_{b\in J'}c_bv_b\right\|^2
 \le \sum_{b\in J'}c_b^2+\frac hK\left(\sum_{b\in J'}c_b\right)^2,
\]
by the off-diagonal bound on $Z$. Split $J$ into the two sign
classes of $u_b$, putting zeros in either class. For each class $J'$,
Cauchy--Schwarz and $\|v'_a\|^2=p_I$ give
\[
 \left(\sum_{J'}u_b^2\right)^2
 \le p_I\left\|\sum_{J'}u_bv_b\right\|^2
 \le p_I(1+h|J'|/K)\sum_{J'}u_b^2.
\]
Thus $\sum_Ju_b^2\le p_I(2+h/(l^2-h))$. Put $H=\sum_J z_b^2u_b^2$.
Since $\langle v_a,\sum_J z_bu_b^2v_b\rangle=-H$, the same
estimate with nonnegative coefficients and $|u_b|\le p_I$ yields
\[
 H^2\le\left\|\sum_J z_bu_b^2v_b\right\|^2
 \le p_I^2H+\frac hK\left(\sum_J z_bu_b^2\right)^2
 \le H\left(p_I^2+\frac hK\sum_Ju_b^2\right).
\]
This gives $H\le p_I^2+(h/K)\sum_Ju_b^2$, also when $H=0$.
Conditioned on $a$, the contribution of $J$ to $\E[Z^2U^2\mid a]$
is $K^4H/T$. The diagonal adds $K^4p_I^2/T$ since $Z=K$ and $U=p_I K$
there. Averaging over $a$, for $E=\{a=b\}\cup\{Z<-l\sqrt K\}$ we get
\begin{equation}\label{two:tail}
 \E[\mathbf1_E Z^2U^2]\le
 B_0:=\lambda_4\left(2p_I^2+\frac{hp_I}K\left(2+\frac h{l^2-h}\right)\right).
\end{equation}

\paragraph{A local fourth-moment upper bound.}
Let $g_h(x)=(h-x)(h+x)^2$ and
$\gamma=h^3-h+(K-h)(K+h)^2/T$.
Subtracting the diagonal term after expansion gives
\[
 \E[\mathbf1_{a\ne b}g_h(Z)]+hV=\gamma+h^2\mu-C\le\gamma,
\]
since $C\ge2\mu\ge h^2\mu$. In particular $V\le\gamma/h$, as
$g_h$ is nonnegative off the diagonal.
For $W=\mathbf1_{E^c}(Z^2-h^2)_+$ we obtain
\[
 \E W^2\le B_1:=(h+l\sqrt K)\gamma,\qquad
 \E W\le\sqrt{(h+K/T)\gamma}.
\]
Indeed $W>0$ implies $-l\sqrt K\le Z<-h$, and there
$W^2=(h-Z)g_h(Z)\le(h+l\sqrt K)g_h(Z)$.
The second estimate follows by Cauchy--Schwarz since
$\E[\mathbf1_{a\ne b}(h-Z)]\le h+K/T$.

The diagonal terms in $U^2$ give $p_I$ since $\xi_i^2=1$.
All remaining terms have nonnegative expectations with sum at
most $V$, so $p_I\le\E U^2\le p_I+V$. In $Z^2U^2$ retain $U^4$
and the terms of $(Z-U)^2U^2$ with both indices outside $I$
equal. The latter terms sum to $(1-p_I)U^2$. The omitted terms
have nonnegative expectations. On $E^c$ use $Z^2\le h^2+W$,
and on $E$ use \eqref{two:tail}. Thus
\[
 M_4+(1-p_I)\E U^2\le \E Z^2 U^2
   \le h^2\E U^2+B_0+\E WU^2.
\]
Writing $A_0=(p_I+h^2-1)(p_I+\gamma/h)+B_0$, we conclude that
\begin{equation}\label{two:upper}
 M_4\le A_0+\min\left\{\sqrt{B_1 M_4},\
             p_I\sqrt{(h+K/T)\gamma}+\sqrt{B_1(M_4-p_I^2)}\right\}.
\end{equation}
The second choice uses $U^2=p_I+(U^2-p_I)$ and
$\E(U^2-p_I)^2\le M_4-p_I^2$.

\paragraph{Finite bound.}
Suppose $h\le1+1/(550\sqrt K)$. Take $s=\floor{N/108}$ and $l=1.001$.
Then $K\ge2^{40}$, $h<1.000001$, $l^2-h>0.002$ and
$0.018518<1/54-2/K^2\le p_I\le1/54$.
For $y=1,h$ we have $(K-y)(K+y)^2/T\le4(1+y/K)^2/K\le4.001/K$.
Using $h^3-h=(h-1)h(h+1)$ gives
\[
 \epsilon\le\frac{4.001}{550\sqrt K}+\frac{4.001}K,\qquad
 \gamma\le\frac{2.001}{550\sqrt K}+\frac{4.001}K.
\]
It follows that $\epsilon<7\cdot10^{-9}$, $\sqrt\epsilon<0.000084$
and $\gamma<4\cdot10^{-9}$. In particular both moment bounds
apply. Substitution with outward rounding gives
\begin{align*}
 B_0&\le4\left(\frac2{54^2}+
        \frac{1.000001\cdot503}{54\cdot2^{40}}\right)<0.002744,\\
 A_0&\le (1/54+0.000003)(1/54+4\cdot10^{-9})+0.002744<0.0031,\\
 B_1&\le(1.001+1.000001/2^{20})(2.001/550+4.001/2^{20})<0.00365,\\
 M_4&\ge\frac{0.018518-14\cdot10^{-9}-8\cdot0.000084}{2.000001}
          >0.0089 \qquad\text{by \eqref{two:lower}.}
\end{align*}
This contradicts \eqref{two:upper}, since
$(x-0.0031)^2/x$ is increasing for $x\ge0.0089$ and exceeds $0.00365$ there.
Thus $h>1+1/(550\sqrt K)$. For $a\in\{n,N\}$ attaining $G_a=h$,
\eqref{eq:twolong} gives
\[
 e_a^*=\tfrac K2(h-G_a^*)\ge\tfrac K2(h-1)-0.505>R .
\]
The unit-step bound from Theorem~\ref{th:unbounded} gives
$e_L^*\ge(R-|L-a|)_+$ at every length. Summing with nonnegative
weights and minimizing gives \eqref{two:weighted}. For the two
unit weights, the excess at $n$ alone exceeds $R$ if $a=n$,
and the excess at $N-t$ alone exceeds $R-t$ if $a=N$. Integrality
gives the stated bound in either case.

\paragraph{Limiting constant.}
For any sequence of FHS sets take a subsequence on which
$\sqrt K(h-1)$ tends to its lower limit $c$. We show
$c\ge1/450$, so we may suppose $c$ finite.
Then $h\to1$, $\epsilon\to0$ and $\sqrt K\gamma\to2c$,
since the diagonal term of $\gamma$ is $O(1/K)$.
Write $r=1/102$, choose $s=\floor{rN}$ and fix any $l>1$.
Eventually $l>\sqrt h$ and $\epsilon\le10^{-4}$. Now $p_I\to2r$
and $\lambda_4\to4$, so $A_0,B_1$ are bounded. The first
alternative in \eqref{two:upper} gives $M_4\le 2A_0+B_1$.
Pass to a further subsequence
on which $M_4\to d$. Put
$W_+=\mathbf1_{a\ne b}(1+Z)_+/(1+h)$ and $W_-=1-W_+$.
Both weights lie in $[0,1]$. With $J_0=(-1-Z)_+$ we have
$\E J_0^2\le\epsilon/2$ by \eqref{eq:m1}. Therefore
\[
 \E W_+=\frac{1+\mu+\E J_0-(1+K)/T}{1+h}\to\tfrac12,
 \qquad \E W_-\to\tfrac12 .
\]
The estimates preceding \eqref{eq:m3} give $\E D^2\to2r$ and
$|\E ZD^2|\le C\to0$. Also
$\E[J_0D^2]\le\sqrt{\epsilon M_4/2}\to0$.
Since $D=0$ on the diagonal, we obtain
\[
 \E W_+D^2=\frac{\E D^2+\E ZD^2+\E[J_0D^2]}{1+h}\to r,
 \qquad \E W_-D^2\to r .
\]
Using $\E W_+D^4=\E_* D^4/(1+h)$ in \eqref{two:lower} and
applying Cauchy--Schwarz with $W_-$ gives
\[
 \liminf\E W_+D^4\ge r,\qquad
 \liminf\E W_-D^4\ge\lim\frac{(\E W_-D^2)^2}{\E W_-}=2r^2 .
\]
Since $M_4\ge\E D^4$, addition gives $d\ge r+2r^2>36r^2$.
As $B_0\to32r^2$, $A_0\to36r^2$ and $B_1\to2lc$,
\eqref{two:upper} gives $d\le36r^2+\sqrt{2lc(d-4r^2)}$.
The function $(x-36r^2)^2/(x-4r^2)$ is increasing for $x>36r^2$.
Both sides of $d-36r^2\le\sqrt{2lc(d-4r^2)}$ are nonnegative.
Consequently
\[
  2lc\ge\frac{(d-36r^2)^2}{d-4r^2}
       \ge \frac{(r+2r^2-36r^2)^2}{r+2r^2-4r^2}
       =\frac{r(1-34r)^2}{1-2r}=\frac{1}{225}.
\]
The last inequality no longer involves $d$ and holds for
every fixed $l>1$. Letting $l\downarrow1$ gives $c\ge1/450$.
Apply this to minimizers for the two selected lengths. By
\eqref{eq:twolong}, for all sufficiently large $m$ the sum of their
two excesses is at least $K(h-1)/2-0.505-t$.
Division by $\sqrt K=N^{1/4}$ proves the claim.
\end{proof}

\subsection{A power improvement for complementary windows}
\label{power:section}

We return to arbitrary alphabets and allow either parity of $N$.
We use $n$ for the shorter
of two complementary lengths. Let $N/4\le n\le N/2$ be an integer window length, $T=MN$, and $K=\sqrt{(q-1)N}$. Write $\beta_N=2n/N$. The maximum $P(L)$ includes all starting positions and all nontrivial comparisons. Put
\[
 G_L=\frac{qP(L)-L}{K},\qquad h=\max\{1,G_n,G_{N-n},G_N\}.
\]
The source of the improvement is the use of many disjoint pairs of short intervals. A quadratic test on their joint projection controls exceptional inner products.

\begin{theorem}[Complementary windows]\label{power:main}
Put $u=K^{2/9}$. If
\begin{equation}\label{power:scale}
 u\ge 10^6,\qquad N\ge 10^6u,\qquad T\ge 10^9u^{17},
\end{equation}
then every FHS set and every $N/4\le n\le N/2$ satisfy
\begin{equation}\label{power:finite}
 \frac{u^2(h-1)}{\beta_N}>\frac1{63}.
\end{equation}
Equivalently, at least one of $a=n,N-n,N$ satisfies
\[
 qP(a)>a+K+\frac{\beta_N K^{5/9}}{63}.
\]
Consequently, along any sequence with $N\to\infty$,
$K^{2/9}=o(N)$ and $K^{34/9}=o(T)$, we have
\[
 \liminf \frac{K^{4/9}(h-1)}{\beta_N}\ge\frac1{63}.
\]
\end{theorem}

\begin{proof}
Since $q\ge2$, we have $K\ge\sqrt N$, so the three growth
conditions imply \eqref{power:scale} eventually. It suffices to prove
\eqref{power:finite}. Write $\beta=\beta_N=2n/N$, so
$1/2\le\beta\le1$. Suppose to the contrary that
\[
 1\le h\le 1+\frac{\beta}{63u^2}\le 1.000001.
\]
All terminating decimals in this proof are exact rationals.

\paragraph{Block lengths and rounding.}
Let
\[
 k=\left\lceil\frac{\beta u}{8}\right\rceil,\qquad
 s=\lfloor n/k\rfloor,\qquad p=2s/N .
\]
Then $1\le k\le u$, and
$\beta-2k/N\le kp\le\beta$. Since
$2k\le\beta u/4+2\le\beta u$, we obtain
\begin{equation}\label{power:round}
 0.999999\beta\le kp\le\beta,\qquad
 7.9998\le up\le 8 .
\end{equation}
Indeed $up\le 8$ follows from $8k\ge\beta u$, and
\[
 \beta up\ge8kp-8p\ge7.999992\beta-64/u\ge7.9998\beta.
\]
In particular $s\ge1$ and $p\le 0.001$.

\paragraph{Averages over shifted sequences.}
Choose independently and uniformly two labels $a,b$ from the $T$ shifted sequences, including equal labels. Define
\[
 \xi_i=\frac{q{\bf1}_{x_a(i)=x_b(i)}-1}{\sqrt{q-1}},
 \qquad Z_B=\frac{1}{\sqrt N}\sum_{i\in B}\xi_i,
 \qquad Z=Z_{[0,N)} .
\]
Write $X=Z_{[0,n)}$ and $Y=Z-X$. The variables $Z,X,Y$ are at most $h$ for distinct labels, and equal $K,nK/N,(1-n/N)K$ on the diagonal. In particular, both diagonal partial sums are at least $K/4$. Expectations are invariant under common cyclic translation of all coordinate sets. Every monomial in the $\xi_i$ has nonnegative expectation, since the one-position kernel is a positive multiple of the Gram kernel of a regular simplex. Products are Gram kernels of tensor products, and the double average is a squared norm. Also
\[
 \xi_i^2=1+\frac{q-2}{\sqrt{q-1}}\xi_i .
\]
Consequently, with $\mu=\mathbb E Z$, $V=\mathbb E Z^2-1$ and $C_3=\mathbb E Z^3$,
\[
 \mu,V\ge0,\qquad C_3\ge(3-2/N)\mu\ge2\mu,
 \qquad \mathbb E XY\le V/2,\quad \mathbb E ZXY\le C_3/3 .
\]
For the first bound on $C_3$, the triples with exactly two
equal indices contribute at least $3(N-1)\mu/N$, using the
constant term in $\xi_i^2$. The triples with all three indices
equal contribute at least $\mu/N$. The last two bounds follow
by expanding $(X+Y)^2$ and $(X+Y)^3$, retaining the two
diagonal second moments and using positivity of the remaining
monomials.

\paragraph{Moving the two complementary windows.}
We give the moment estimates with constants uniform in $n$. Put
\[
 \begin{split}
 \epsilon&=(h-1)(1+h)^2+\frac{(K-1)(K+1)^2}{T},\\
 \gamma&=h^3-h+\frac{(K-h)(K+h)^2}{T},
 \qquad g_v(z)=(v-z)(v+z)^2 .
 \end{split}
\]
We will use the bounds
\begin{equation}\label{power:noise}
 \epsilon\le e^2,\qquad 0\le\gamma\le0.03175\beta/u^2,
 \qquad e=0.25198/u .
\end{equation}
In fact, both diagonal corrections are bounded by
$4K^3/T\le 4\cdot10^{-9}/u^2$, since $K=u^{9/2}$.
Multiplying the two definitions by $u^2$ gives
\[
 \begin{aligned}
 u^2\epsilon&\le 4.000010\beta/63+4\cdot10^{-9}
                   < (0.25198)^2,\\
 u^2\gamma&\le 2.000010\beta/63+4\cdot10^{-9}
                   <0.03175\beta .
 \end{aligned}
\]
Here $(1+h)^2\le4.000010$ and
$h^3-h=(h-1)(h^2+h)$ with $h^2+h\le2.000010$.
Thus $0\le\gamma\le \min(p,10^{-7})$, and
$e\le 0.0315p$ by \eqref{power:round}.

The expected negative part of $g_1(Z)$ is at most $\epsilon$. Expanding gives
\[
 \mathbb E(g_1(Z))_+ +V+C_3-\mu\le\epsilon,
 \qquad V+C_3/2\le\epsilon .
\]
Similarly $g_h$ is nonnegative off the diagonal and
\begin{equation}\label{power:gh}
 \mathbb E[{\bf1}_{a\ne b}g_h(Z)]+hV=\gamma+h^2\mu-C_3\le\gamma ,
\end{equation}
where $h^2<2$. Hence $V\le\gamma$. Define $B=(h-X)(h-Y)$ and write
$\mathbb E_* W=\mathbb E[{\bf1}_{a\ne b}(1+Z)_+ W]$.
Then $B\ge0$ for distinct labels, and also on the diagonal since $K/4>h$. Thus dropping the diagonal from the average with weight $1+Z$ cannot increase it. We have
\[
 \mathbb E[(1+Z)B]\le h(h-1)(1+\mu)-(h-1/2)V+C_3/3\le\epsilon.
\]
The last step uses $\mu\le C_3/2\le\epsilon$, $h-1\le\epsilon/4$,
$h\le1.000001$ and $\epsilon\le10^{-4}$.
On $Z=-1-t<-1$ we have $4B\le(2h+1+t)^2$ and
\[
 4tB\le(2h+1)^2 t +(2h+1)(2+t)t^2.
\]
Here $(2+t)t^2=g_1(Z)$ and $\mathbb E(-1-Z)_+\le\sqrt{\epsilon/2}$.
Combining both estimates gives
\[
 \mathbb E_* B
 \le\epsilon+\frac{(2h+1)^2}{4}\sqrt{\epsilon/2}
           +\frac{2h+1}{4}\epsilon
 \le 2e ,
\]
using $2h+1\le3.01$, $\sqrt{\epsilon/2}\le3e/4$ and $e\le0.01$.

For $0\le j<k$ let
\[
 I_j=[js,(j+1)s)\cup[n+js,n+(j+1)s),\qquad U_j=Z_{I_j}.
\]
These sets are pairwise disjoint since $ks\le n$ and $2n\le N$. Translate both windows by $s$, using primes for their translates. The change $D=X-X'$ is the signed version of $U_0$ that negates its second block. Thus
\[
 \mathbb E D^4\le\mathbb E U_0^4,\qquad
 \mathbb E D^2\ge p-V,\qquad |\mathbb E ZD^2|\le C_3 .
\]
For the first and third estimates, expand the products and
discard signs using positivity. For the second, the constant
terms in $\xi_i^2$ give $p$, and the other terms in absolute
value are bounded in expectation by $V$. Since $D=0$ on the
diagonal,
\[
 \mathbb E_*D^2\ge \mathbb E[(1+Z)D^2]\ge p-V-C_3\ge p-2\epsilon.
\]
For distinct labels, $h-X$ and $h-X'$ belong to $[0,J]$ with $J=2h-Z\ge h$. Since their absolute difference is $|D|$, concavity of $v(J-v)$ gives $B+B'\ge |D|(J-|D|)$. Multiplication by $|D|/J$ yields $D^2\le |D|^3+B+B'$. It follows from $2|D|^3\le D^2+D^4$ that
$D^4\ge D^2-2(B+B')$. By translation invariance
$\mathbb E_*B'=\mathbb E_*B$, so
\begin{equation}\label{power:low}
 (1+h)\mathbb E U_0^4\ge\mathbb E_* D^4\ge p-2e^2-8e .
\end{equation}

\paragraph{Averaging the local second moments.}
Define
\[
 A=\frac1k\sum_{j=0}^{k-1}U_j^2,\qquad F=A-p,\qquad G=Z^2-1,\qquad x=\mathbb E GF .
\]
Expand $F$ and $G$ using the identity for $\xi_i^2$. The coefficients of $F$ are nonnegative and at most $1/k$ times those in $G$ because the $I_j$ are disjoint. Positivity of all product expectations gives
\begin{equation}\label{power:average}
 0\le\mathbb E F^2\le x/k,\qquad p\le\mathbb E A\le p+V .
\end{equation}
Retaining $U_0^4$ and terms with two equal indices outside $I_0$ yields
$\mathbb E Z^2 U_0^2\ge\mathbb E U_0^4+(1-p)\mathbb E U_0^2$.
Translation invariance gives
$x=\mathbb E[Z^2U_0^2]-\mathbb E U_0^2-pV$. Thus
\begin{equation}\label{power:xlow}
 x\ge\mathbb E U_0^4-p^2-2pV,\qquad x/p\ge 0.37 .
\end{equation}
Indeed \eqref{power:low}, $e\le0.0315p$ and $V\le\gamma$ give
\[
 \begin{aligned}
 \frac{x}{p}&\ge
 \frac{1-2(0.0315)^2p-8(0.0315)}{1+h}-p-2\gamma\\
 &\ge \frac{1-2(0.0315)^2(0.001)-0.252}{2.000001}
       -0.001-2\cdot10^{-7}>0.37.
 \end{aligned}
\]

\paragraph{A quadratic projection estimate.}
Represent each symbol by a unit simplex vector with distinct inner products $-1/(q-1)$. Let $v_a$ be the concatenation for row $a$ divided by $\sqrt N$, so $\|v_a\|=1$, $Z_{ab}=K\langle v_a,v_b\rangle$ and $U_{j,ab}=K\langle v_a|_{I_j},v_b\rangle$, with zero extension understood. Fix $a$, and let $\Pi$ project onto the span of the $k$ orthogonal vectors $v_a|_{I_j}$, each of squared norm $p$. For $r_b=\|\Pi v_b\|$ we have
\begin{equation}\label{power:proj}
 A_{ab}=\frac{pK^2}{k}r_b^2 .
\end{equation}
Introduce two thresholds
\[
 D_0=1.69u^2,\qquad c=6.70pu^2/\beta .
\]
We have $cD_0\ge4pK/\sqrt k$. Indeed
$(\beta cD_0)^2=(11.323)^2p^2u^8>128p^2u^8$, and
$8k\ge\beta u\ge\beta^2u$.
Let $\mathcal J$ consist of $b\ne a$ with $Z_{ab}<-h$ and
$A_{ab}>cD_0$. By \eqref{power:proj}, every $b\in\mathcal J$
satisfies $r_b^2>4\sqrt k/K$. We claim
\begin{equation}\label{power:size}
 |\mathcal J|\le\frac{kK}{2-h}.
\end{equation}
For $b\in\mathcal J$ let $w_b=\Pi v_b/r_b$, put $t_{bd}=\langle w_b,w_d\rangle$, and sum over ordered pairs $b,d\in\mathcal J$. The matrix of $t_{bd}$ has rank at most $k$ and trace $|\mathcal J|$, so $S=\sum t_{bd}^2\ge |\mathcal J|^2/k$.
The polynomial $f(t)=(1+\sqrt k\,t)^2$ is nonnegative and the
matrix of $f(t_{bd})$ is positive semidefinite, being the
Gram matrix of the tensor squares of $(1,k^{1/4}w_b)$. We have
\[
 \sum f(t_{bd})\le4kS,\qquad \sum t_{bd} f(t_{bd})\ge2\sqrt k\, S ,
\]
by $(1+v)^2\le 2+2v^2$ and the nonnegative sums of the first and third powers of the inner products.
Take the entrywise inner product with the Gram matrix of $v_b/r_b-w_b$. Since $\langle v_b,v_d\rangle\le h/K$ for $b\ne d$,
\[
 \begin{split}
 0&\le \sum\left(\frac{\langle v_b,v_d\rangle}{r_b r_d}-t_{bd}\right)f(t_{bd})\\
 &\le \frac{K|\mathcal J|}{4\sqrt k}f(1)+\frac{h}{4\sqrt k}\sum f(t_{bd})-\sum t_{bd}f(t_{bd})
\\
 &\le K\sqrt k |\mathcal J|-(2-h)\sqrt k\,S .
 \end{split}
\]
Here $f(1)\le4k$. Combining the last inequality with
$S\ge |\mathcal J|^2/k$ proves \eqref{power:size}.

\paragraph{The cost of the exceptional pairs.}
Fix $j$, write $u_b=U_{j,ab}/K$ and $z_b=-Z_{ab}/K$ for $b\in\mathcal J$. For nonnegative coefficients one has
\[
 \left\|\sum_{b\in\mathcal J}d_b v_b\right\|^2
 \le \sum d_b^2+\frac hK\left(\sum d_b\right)^2 .
\]
For each sign class $\mathcal C$ of $u_b$, take
$d_b=|u_b|{\bf1}_{b\in\mathcal C}$. Writing
$S_{\mathcal C}=\sum_{b\in\mathcal C}u_b^2$, Cauchy--Schwarz gives
\[
 S_{\mathcal C}^2=
 \left\langle v_a|_{I_j},\sum d_bv_b\right\rangle^2
 \le p S_{\mathcal C}(1+h|\mathcal C|/K).
\]
Adding the resulting bounds gives
$\sum u_b^2\le p(2+h|\mathcal J|/K)$. For $H=\sum z_b^2u_b^2$, take $d_b=z_b u_b^2$ and project onto $v_a$. As $|u_b|\le p$, we get
\[
 H^2\le\sum z_b^2 u_b^4+\frac hK\left(\sum z_b u_b^2\right)^2
 \le H\left(p^2+\frac hK\sum u_b^2\right).
\]
Let $E$ be the event $a=b$ or $b\in\mathcal J$. For each fixed $a,j$ the exceptional off-diagonal sum of
$Z_{ab}^2 U_{j,ab}^2$ equals $K^4H$, and the diagonal contributes
$p^2K^4$. Dividing by $T$, averaging over $a,j$ and using
\eqref{power:size} gives
\begin{equation}\label{power:exception}
 \mathbb E[{\bf1}_E Z^2A]\le
 \frac{K^4}{T}\left(2p^2+\frac{hp}{K}
             \left(2+\frac{hk}{2-h}\right)\right)
 \le \frac{p}{1000}.
\end{equation}
Indeed, $h\le 3/2$ and $k\ge1$ give
$h(2+hk/(2-h))\le 12k$. After division by $p$ the bound
is at most $(2pK^4+12kK^3)/T$. Since $up\le8$, $k\le u$,
$K^4=u^{18}$ and $K^3\le u^{15}$, this is at most
$28u^{17}/T\le 28\cdot10^{-9}$.

\paragraph{The remaining pairs.}
On $G<0$ we have $GF\le p(1-Z^2)_+$. Such pairs are off the
diagonal. Since $(1-Z^2)^2\le(h-Z)g_h(Z)\le(h+1)g_h(Z)$
for $|Z|\le1$, their contribution to $x$ is at most
$p\sqrt{(h+1)\gamma}$ by \eqref{power:gh} and Cauchy--Schwarz.
On $E$ we have $G\ge0$, hence $GF\le Z^2A$.
For all other pairs with $G\ge0$, the bound
\[
 GF\le(h^2-1)A+{\bf1}_{Z<-h}(Z^2-h^2)F_+
\]
follows from $Z\le h$. For the second term write
$y=-Z-h>0$ and $W=Z^2-h^2=(h-Z)y$. Here $A\le cD_0$.
If $y>D_0$, then $WF_+\le c g_h(Z)$.
If $y\le D_0$, then $W^2\le(2h+D_0)g_h(Z)$.
Using Cauchy--Schwarz, \eqref{power:gh}, \eqref{power:average}
and \eqref{power:exception}, we get
\[
 x\le p\sqrt{(h+1)\gamma}+(h^2-1)(p+\gamma)
       +0.001p+c\gamma+\sqrt{(2h+D_0)\gamma x/k}.
\]
The first term is at most $0.001p$, and the second is at most
$0.000006p$ because $h^2-1\le0.000003$ and $\gamma\le p$.
Also \eqref{power:round} and \eqref{power:noise} give
\[
 \begin{aligned}
 c\gamma&\le 6.70(0.03175)p\le0.213p,\\
 (2h+D_0)\gamma&\le1.70u^2\gamma
       \le1.70(0.03175)\beta\le0.054kp .
 \end{aligned}
\]
Thus $d=x/p$ satisfies $d\le0.218+\sqrt{0.054d}$.
For $d\ge0.37$ the polynomial
$(d-0.218)^2-0.054d$ is positive and increasing, contradicting
\eqref{power:xlow}. This proves \eqref{power:finite}.
\end{proof}

\paragraph{Application to two proper windows.}
We return to the binary parameters of \eqref{eq:par}, so that
$n=N/2$. The two separate long-window witnesses in
Lemma~\ref{lem:wit} allow us to compare with true minima.
\begin{corollary}[Growth of the true two-window gap]\label{cor:power}
Take the binary parameters in \eqref{eq:par} with $1\le M\le Q/2$.
Assume
$N^{8/9}=o(M)$ as $m$ tends to infinity. Put
$R=N^{5/18}/126-0.505$. For all sufficiently large $m$ and any
nonnegative weights,
\[
 \boxed{\gap(\wt)\ge
 \min_{a\in\{n,N\}}\sum_{L=1}^N w_L (R-|L-a|)_+.}
\]
Explicitly, this bound holds whenever $N^{1/18}\ge 10^3$ and
$M\ge 10^9 N^{8/9}$. In particular,
\[
 \liminf_{\substack{m\to\infty\\m\ \mathrm{odd}}}\frac{\gap(\mathbf1_{\{n,N-1\}})}{N^{5/18}}
 \ge\frac1{126}.
\]
\end{corollary}
\begin{proof}
For $K=\sqrt N$ we have $u=N^{1/9}$,
$\beta_N=1$ and $u^{17}/T=N^{8/9}/M$. Hence
\eqref{power:scale} holds under the displayed size conditions,
which hold eventually by the growth assumption. By
Theorem~\ref{power:main}, some $a\in\{n,N\}$ satisfies
$2P(a)>a+\sqrt N+N^{5/18}/63$.
The corresponding excess $P(a)-h^*(a)$ exceeds $R$
by \eqref{eq:twolong}. Both $P(L)$ and $h^*(L)$ have successive increments
in $\{0,1\}$. Their difference changes by at most one per step.
This gives the displayed bound, which is at least $R-1$ for
the indicated two proper lengths. Divide by $N^{5/18}$ and take the lower limit.
\end{proof}

For $M=Q/2$ this improves the asymptotic exponent $1/4$ in
Theorem~\ref{th:twogap}. The finite bound \eqref{two:weighted}
applies without the asymptotic qualification. The optimal
exponent for the two-window gap remains open.

\subsection{An explicit weighted bound for arbitrary alphabets}

We drop the binary specialization of Corollary~\ref{cor:power}
and use $K,u,\beta_N$ from Theorem~\ref{power:main}.
That theorem yields a finite bound for every weight vector. The key is to use one of the three alternatives
for all target lengths before minimizing over the alternatives.

\begin{corollary}[Transfer to all lengths]\label{cor:r7transfer}
Under \eqref{power:scale}, fix $N/4\le n\le N/2$ and put
$\mathcal A=\{n,N-n,N\}$. For $a\in\mathcal A$ set
\[
 t_a=1+\left\lfloor\frac{a+K+\beta_N K^{5/9}/63}{q}\right\rfloor.
\]
For each $1\le i\le N$ write $a=ri+d$, $0\le d<i$, and let
\[
 D_a(i)=\max\left\{
 \left\lceil\frac{(t_a-d)_+}{r}\right\rceil,
 \left\lceil\frac{t_a}{r+1}\right\rceil\right\},
\]
with the first term set to zero if $r=0$.
For any lower bounds $b_i\le\hs(i)$ and nonnegative weights,
\begin{equation}\label{eq:r7transfer}
 \OPT(\wt)\ge \min_{a\in\mathcal A}
         \sum_{i=1}^N w_i\max\{b_i,D_a(i)\}.
\end{equation}
In particular $\gap(\wt)\ge\min_{a\in\mathcal A}
\sum_i w_i(D_a(i)-\hs(i))_+$.
\end{corollary}
\begin{proof}
Take any set. The strict inequality in Theorem~\ref{power:main}
gives $P(a)\ge t_a$ for some $a\in\mathcal A$.
Use a comparison and starting position attaining $P(a)$.
Cut the window into $r$ pieces of length $i$ and a remainder
of length $d$. The remainder contributes at most both $d$
and $P(i)$, by extension to a full $i$-window. Hence
\[
 t_a\le rP(i)+d,\qquad t_a\le(r+1)P(i).
\]
The same $a$ gives $P(i)\ge D_a(i)$ for every $i$. Sum with
weights and minimize. Taking $b_i=\hs(i)$ and subtracting
the weighted baseline gives the last assertion.
\end{proof}

\section{Minimal incompatible collections of windows}\label{sec:conj}
For a length $L$ let $\mathcal M_L$ be the set of all sequence sets with parameters $(N,M,q)$ attaining $\hs(L)$. Theorem~\ref{th:unbounded} concerns the \emph{size} of a gap. Its proof does not require all three lengths to be indispensable. We ask which sizes are possible for an inclusion-minimal
incompatible collection. Other collections at the same parameters
may already be incompatible with fewer lengths.

\begin{conjecture}[Arbitrary-order incompatibility]\label{conj:main}
For every integer $k\ge2$, there exist parameters $(N,M,q)$ and $k$ distinct lengths $L_1,\ldots,L_k$ such that
\[
       \bigcap_{i=1}^k\mathcal M_{L_i}=\varnothing,\qquad
       \bigcap_{i\ne j}\mathcal M_{L_i}\ne\varnothing
                 \quad\text{for every }1\le j\le k .
\]
\end{conjecture}
The witnesses after different deletions may be different sequence sets. Equivalently, the gap with unit weights on all $k$ lengths is positive, whereas deleting any one weight makes it zero. Example~\ref{ex:14} already gives $k=2$ using lengths $3$ and $14$. Theorems~\ref{th:thirteen} and~\ref{th:five} give $k=2$ with multiple sequences and two proper windows. Corollary~\ref{cor:order} establishes the arbitrary-order assertion for the projection relaxation only.

\subsection{Three indispensable lengths for two binary sequences}\label{tri:sec}

Already for two sequences, pairwise compatibility need not imply
simultaneous attainability. All three windows in the following
example are shorter than the period.

\begin{theorem}\label{tri:three}
For $(N,M,q)=(13,2,2)$ the single-window minima at lengths $5,8,10$
are $4,6,7$, respectively. Every two of them can be attained together.
For all nonnegative weights supported on these three lengths,
\begin{equation}\label{tri:opt}
 \boxed{\OPT(\wt)=4w_5+6w_8+7w_{10}+\min\{w_5,w_8,w_{10}\}.}
\end{equation}
In particular, Conjecture~\ref{conj:main} holds for $k=3$.
\end{theorem}

\begin{proof}
Each entry in the last three columns is a string of three digits
giving the peaks at $5,8,10$ in that order. For example, $468$
denotes the vector $(4,6,8)$. The entries follow by subtracting from each length the
least weight of a window in the corresponding binary difference words,
using shifts $1$ through $6$ for autocorrelation and $0$ through $12$
for cross-correlation.
\begin{center}\normalsize
\begin{tabular}{@{}ccccc@{}}\toprule
$X$&$Y$&$P_X^{\mathrm a}$&$P_Y^{\mathrm a}$&$P_{X,Y}^{\mathrm c}$\\\midrule
$1111101011100$&$1100010100000$&468&468&468\\
$1011011111000$&$1110100100000$&467&467&477\\
$1111100101000$&$1101011000000$&467&567&567\\\bottomrule
\end{tabular}
\end{center}
Taking the coordinatewise maximum in each row gives
$(4,6,8)$, $(4,7,7)$ and $(5,6,7)$. Once the three individual
lower bounds are proved, each length can therefore carry the entire
loss of one unit.

\paragraph{The first two lower bounds.}
If $P(5)\le3$, puncturing one of the five columns leaves $26$
distinct binary words of length four. If $P(8)\le5$, appending a
parity bit to the eight columns gives $26$ words of length nine whose
pairwise distances belong to $\{4,6,8\}$. Put
\[
 K_j(d)=\sum_{v=0}^j(-1)^v\binom dv\binom{9-d}{j-v},
 \qquad F(d)=10+6K_1(d)+3K_2(d)+K_3(d).
\]
Summed over all ordered pairs, including the diagonal, $K_j(d)$
is nonnegative. Indeed, for each $j$-subset of columns, sum $(-1)$
to the power of the restricted weight over all words, square the
sum and add over the subsets. Direct substitution gives
$F(0)=256$ and $F(4)=F(6)=F(8)=0$, forcing
$10\cdot26^2\le256\cdot26$. Both assumptions are impossible.

\paragraph{Two tests on a single word.}
Write $D_t(i)=X(i)+X(i+t)$ in $\F_2$ and let $m_t$ be its weight.
This weight is even and $D_{13-t}$ is a rotation of $D_t$.
All blocks, runs and gaps below are cyclic. Apply the following
tests at each $t=1,\ldots,6$.
\begin{itemize}
\item Test A requires $m_t\ge8$, or $m_t=6$ with no block $111$.
\item Test B forbids $00000$ and requires $m_t\ge4$. For $m_t=6$
it also forbids $11111$. For $m_t=4$ it requires the four gaps
between successive ones to be $3,3,3,4$ in some order.
\end{itemize}
Passing A at all shifts is equivalent to $P_X^{\mathrm a}(10)\le6$.
Passing B is equivalent to autocorrelation peaks at most $4,6,7$.
Indeed the windows of lengths ten and eight omit three and five
consecutive bits, respectively. In B, deleting five bits leaves
at least three ones if $m_t\ge8$. If $m_t=6$, at least two remain
after every such deletion exactly when $11111$ is absent.
With four ones, every three
consecutive bits must contain at most one of them, giving exactly
the stated gaps. Those gaps suffice for the other two windows.

\paragraph{Reduction to run lengths.}
A nonconstant word has $2a$ alternating runs. Let $b$ count the
runs of length at least two. Then $m_1=2a$ and $m_2=2b$, since
$D_1$ has $b$ runs of zeros and $D_2(i)=D_1(i)+D_1(i+1)$.
Test A requires $a,b\ge3$. For B, both are at least two.
If $a=2$, the run lengths are $3334$ up to rotation, giving
$m_6=2$. If $b=2$, the gaps of $D_2$ are the run lengths of
$D_1$. Since $m_1$ is even, its one-runs both have length three
and its zero-runs have lengths three and four. This gives the
run tuple $114115$ for $X$.

It remains to consider $a,b\ge3$, $2a+b\le13$, together with
$114115$. For uniformity the table retains the entire multiset
$541111$, including $111145$ and $111415$ as well as $114115$.
A run tuple determines a word up to rotation
and complementation, and reversing the tuple allows reversal of the
word as well. For each multiset of lengths below, take the least
tuple in each orbit under rotations and reversal and sort these
representatives lexicographically. The entries in each test column
give the \emph{first failing shift} for each representative in order,
with $7$ denoting passage at every shift.
\begin{center}\normalsize
\begin{tabular}{@{}lrrrl@{}}\toprule
Multiset&Count&Test A&Test B&Survivors of B\\\midrule
322222&1&4&4&\\
332221&6&445454&445454&\\
333211&6&116444&653444&\\
422221&3&444&446&\\
432211&16&1111113333343334&7656673337447754&1--5\\
433111&6&111114&664454&\\
442111&6&111113&767573&6--8\\
522211&6&113333&463333&\\
532111&10&1111111113&7767764773&9--14\\
541111&3&111&127&15\\
622111&6&111113&111111&\\
22222111&5&43333&43333&\\
32221111&19&4533333433333333343&4533577475333336363&16--18\\
33211111&12&224225422444&227445466347&19--20\\
42211111&12&222222233233&223575533633&21\\
2221111111&8&22232333&22225333&\\\bottomrule
\end{tabular}
\end{center}
Here is an independent check of completeness. For
$a=3,4,5$ subtract one from each run length, leaving sum $13-2a$.
Set $R_j=1+y^jz^j/(1-z^j)$, so one free entry repeated $j$ times
contributes $j$ powers of $y$ if positive. Write $[\,\cdot\,]_a$
for the sum of coefficients with $z$-degree $13-2a$ and $y$-degree
at least three. Before identifying rotations and reversals, the
number of tuples is $A_a=[R_1^{2a}]_a$. A nontrivial rotation
cannot fix a tuple because $13$ is coprime to $2a$. A reflection
without fixed positions is excluded by the odd sum. Each of the
$a$ other reflections fixes $B_a=[R_1^2 R_2^{a-1}]_a$ tuples.
Summing stabilizer sizes counts each orbit $4a$ times. Hence
\[
\begin{array}{c|rrr}
 a&3&4&5\\\hline
 A_a&696&672&120\\
 B_a&32&24&8\\
 (A_a+aB_a)/(4a)&66&48&8
\end{array}
\]
Including the three representatives for $541111$ gives $125$.

For a direct check of the table, fix a length of multiplicity one
at the start and pair each ordering of the remaining lengths with
its reverse. In the two rows without a singleton, the three occurrences
of one length delimit three groups of the other length. Split the
latter multiplicity into three unordered nonnegative summands.
Rotate and reverse to the least tuple in each case.
Mark the last bit of every run to obtain the ones of $D_1$ and use
$D_{t+1}(i)=D_t(i)+D_1(i+t)$. For instance, the row $333211$ has
representatives $112333,113233,121333,123133,123313,131323$.
For $121333$ the successive differences are
\[
\begin{array}{lll}
1011001001001 & 1101011011010 & 0001111111100\\
1000110110001 & 1010100101010 & 1110000011100 .
\end{array}
\]
The sixth difference has weight six and contains $111$. The third
has five consecutive cyclic zeros. These give the first failures of
A and B, respectively.
There is no $7$ in column A, proving $P(10)\ge7$.

\paragraph{Checking the cross-correlations.}
For the $21$ survivors of B, write $U_i$ for the word starting
with a zero-run of the indicated length. Let $B_i$ consist of its
thirteen five-bit blocks, read as binary integers with the first
bit most significant. Denote $10,\ldots,31$ by the letters
\texttt{A},\ldots,\texttt{V}. For example, $U_1=0100110001111$
has initial block $01001$, contributing $9$.
\begin{center}\normalsize
\begin{tabular}{@{}rrl@{\qquad}rrl@{}}\toprule
$i$&Runs&$B_i$&$i$&Runs&$B_i$\\\midrule
1 & 112234 & \texttt{3679CFHJKOQTU} & 12 & 112153 & \texttt{0134789EGIKQT}\\
2 & 113224 & \texttt{3678CFHJKPQTU} & 13 & 113125 & \texttt{24789FHJKQTUV}\\
3 & 122134 & \texttt{3478CFHIMPRTU} & 14 & 113215 & \texttt{368DFHKNQRTUV}\\
4 & 123124 & \texttt{2479CFHJMORTU} & 15 & 114115 & \texttt{1258BFGKNQTUV}\\
5 & 123142 & \texttt{123468CDGHMOR} & 16 & 11122123 & \texttt{479BCEIJLMPQT}\\
6 & 111244 & \texttt{137BCFGLMOQTU} & 17 & 11122132 & \texttt{3468BCDHILMPQ}\\
7 & 112144 & \texttt{134789FGIKQTU} & 18 & 11211223 & \texttt{579BCEIJKMPQT}\\
8 & 114124 & \texttt{124789FGJKQTU} & 19 & 11112133 & \texttt{34789AEHIKLQT}\\
9 & 111235 & \texttt{37BCFHLMOQTUV} & 20 & 11213113 & \texttt{24589BEHIKNQT}\\
10 & 111253 & \texttt{0137BCEGLMOQT} & 21 & 11112214 & \texttt{69ADFJKLNQRTU}\\
11 & 112135 & \texttt{34789FHIKQTUV} & & &\\\bottomrule
\end{tabular}
\end{center}
Swap the words if necessary to have $i\le j$. Independent rotations
and simultaneous reversal or complementation preserve all peaks.
Thus the pair has the form $U_i,gU_j$ with $g$ one of the identity,
reversal $\rho$, complementation $\kappa$ and $\rho\kappa$.
On the block indices $\rho$ reverses five bits and $\kappa(z)=31-z$.
The five-window condition requires $B_i\cap gB_j=\varnothing$.

Here is a short intersection check. Put $S_z=\{i:z\in B_i\}$.
Starting with the $231$ pairs $i\le j$ for each $g$, strike out the
unordered pairs in $S_z\times S_{g(z)}$, allowing $i=j$.
Both orientations may be deleted because $g^2=1$, so
$z\in B_i\cap gB_j$ implies $g(z)\in B_j\cap gB_i$.
The following lists suffice, with the remaining counts after
successive deletions. The first deletion for the identity, for
example, removes $19\cdot20/2$ pairs.
\begin{center}\normalsize
\begin{tabular}{@{}cll@{}}\toprule
$g$&Indices $z$ in order&Remaining counts\\\midrule
$1$ & $29,8,12,6$ & $41,16,2,0$\\
$\rho$ & $11,15,9,3,17,13,1,23$ & $115,54,28,12,7,4,2,1$\\
$\kappa$ & $2,11,4,7,14,12,15,8,10,13$ & $127,69,49,30,21,16,12,9,8,7$\\
$\rho\kappa$ & $20,3,4,12,16$ & $75,19,6,3,0$\\\bottomrule
\end{tabular}
\end{center}
For every remaining pair the next table gives two windows of
length $L$ violating a cross-correlation bound. Both starts and
the mismatch offsets are numbered from zero, with the second start
in $gU_j$ and $(\rho U_j)(s)=U_j(12-s)$.
\begin{center}\normalsize
\begin{tabular}{@{}rrcrcr@{}}\toprule
$i$&$j$&$g$&$L$&Starts&Mismatch offsets\\\midrule
1&14&$\kappa$&8&$(0,12)$&3\\
2&11&$\kappa$&8&$(7,11)$&3\\
2&12&$\rho$&8&$(2,4)$&3\\
6&17&$\kappa$&8&$(8,7)$&4\\
7&19&$\kappa$&10&$(5,11)$&$2,5$\\
9&17&$\kappa$&8&$(1,6)$&4\\
11&11&$\kappa$&10&$(5,9)$&$3,5$\\
12&12&$\kappa$&8&$(4,9)$&4\\\bottomrule
\end{tabular}
\end{center}
The resulting peaks are at least seven at length eight or at least
eight at length ten. Hence simultaneous equality is impossible.
Integrality forces a loss of at least the smallest weight. Assigning
that loss to the corresponding word pair at the start of the proof
gives equality in \eqref{tri:opt}.
\end{proof}

\subsection{Four and five indispensable lengths}
The next table lists examples for the actual sequence problem.
In each row the gap on the indicated support $I$ equals
$\min_{L\in I} w_L$ for arbitrary nonnegative weights. In particular,
every proper subcollection is compatible. The two period-$13$
examples in this paper use different alphabets.
\begin{center}\normalsize
\begin{tabular}{@{}cllll@{}}
\toprule
$|I|$&$(N,M,q)$&$I$&Minima in order&Proof\\
\midrule
2 & $(31,4,5)$ & $\{5,10\}$ & $2,3$ & Theorem~\ref{th:five}\\
3 & $(13,2,2)$ & $\{5,8,10\}$ & $4,6,7$ & Theorem~\ref{tri:three}\\
4 & $(18,1,2)$ & $\{5,7,9,14\}$ & $4,5,6,9$ & Appendix~\ref{app:order4}\\
5 & $(23,1,2)$ & $\{5,8,10,12,17\}$ & $4,6,7,8,11$ & Appendix~\ref{app:order5}\\
\bottomrule
\end{tabular}
\end{center}
The last two rows use only autocorrelation, since $M=1$.
Establishing the same orders with $M\ge2$ would strengthen these
examples. The distinction between actual sequence sets and projection
counts in Section~\ref{sec:sharp} matters here. A distribution
satisfying all those counts need not come from a collection of
cyclic shifts.

\section{Joint bounds attained by decimation}\label{sec:sample}
Conjecture~\ref{conj:main} concerns compatibility of exact individual minima.
We now ask when decimation attains a weighted joint lower bound.
We first give an infinite family in which some individual minima
need not be known. We then determine the exact gap for every weight
vector for a ternary pair.
\subsection{An infinite family}
Decimation of $m$-sequences has been used to construct sequence families with optimal partial correlation under a low-hit-zone constraint \cite{Han}. We use all relative shifts and consider a collection of observation lengths simultaneously. We first prove a bound that applies without an algebraic assumption. Here $p$ again denotes $c_q$ from \eqref{eq:constants}.

\begin{theorem}[Windows at multiples of a common length]\label{th:mult}
Suppose $T>q^2$, $N=cn$ and $Np=ch$ for integers $c,n,h$ with $c\ge2$, $h\ge1$ and $2h<n$. For nonnegative weights $a_k,b_k$ indexed by $1\le k<c$,
\begin{align}
 &\sum_{k=1}^{c-1}\big[a_kP(kn)+b_kP(kn+2)\big]\nonumber\\
 &\quad\ge\sum_{k=1}^{c-1}\big[a_k kh+b_k(kh+1)\big]
 +\min_{g\mid c}\left(\sum_{\substack{1\le k<c\\g\nmid k}}a_k+
                       \sum_{\substack{1\le k<c\\g\mid k}}b_k\right).
 \label{eq:divisor}
\end{align}
\end{theorem}
\begin{proof}
By \eqref{eq:avg}, the respective baselines are $kh$ and $kh+1$. Let $I$ be the indices with $P(kn)=kh$. If $I$ is empty, $P(kn)\ge kh+1$ for every listed $k$. Taking $g=c$ proves the bound in this case, since $c$ divides none of the listed indices. Suppose now $I\ne\varnothing$. Every coincidence word has $R\le ch$ by averaging for any $k\in I$. Equality of the mean forces $R=ch$ for each pair. Each length-$kn$ interval for $k\in I$ has exactly $kh$ ones, since this is both the average and an upper bound. Differencing successive windows shows that $kn$ is a period of each coincidence word.

Put $g=\gcd(c,\{k:k\in I\})$. By the period relations, $gn$ is a period of every word. Hence every length-$kn$ interval with $g\mid k$ contains exactly $kh$ ones. Since $T>q^2$, some two distinct labels agree in two adjacent positions. In their coincidence word, prepend a length-$kn$ interval to this pair of ones. We obtain $P(kn+2)\ge kh+2$ for every multiple of $g$. For each remaining $k$, $P(kn)\ge kh+1$ by the definition of $I$. This proves the inequality.
\end{proof}

\begin{theorem}[An infinite equality family]\label{th:sample}
Let $q$ be a prime power and $m\ge3$. Choose a divisor $M$ of $q-1$ with $1<M<q-1$ and $\gcd(M,m)=1$. Set
\[
 c=\frac{q-1}{M},\quad n=\frac{q^m-1}{q-1},\quad
 h=\frac{q^{m-1}-1}{q-1},\quad N=cn.
\]
For a primitive element $\gamma\in\F_{q^m}$ define
\begin{equation}\label{eq:sample}
 X_j(t)=\Tr_{\F_{q^m}/\F_q}(\gamma^{Mt+j}),\qquad
 0\le j<M,\quad 0\le t<N .
\end{equation}
These $M$ subsequences obtained by decimating one $m$-sequence with step $M$ satisfy
\[
             P(kn)=kh,\qquad P(kn+2)=kh+2\quad(1\le k<c).
\]
Consequently \eqref{eq:divisor} is sharp whenever $a_k\ge b_k$ for all $k$. In particular the exact minimum for all $2(c-1)$ unit weights is $(c-1)(ch+2)$.
\end{theorem}
\begin{proof}
Here $T=q^m-1$, $Np=ch$ by \eqref{eq:constants}, and $n=qh+1$. The shifted labels are indexed bijectively by the nonzero coefficients $a=\gamma^{Mi+j}$ in the rows $\Tr(a\gamma^{Mt})$. For $a\ne a'$, the two corresponding rows agree at $t$ exactly when the nonzero linear functional $u\mapsto\Tr((a-a')u)$ vanishes at $u=\gamma^{Mt}$. The trace pairing is nondegenerate since the trace polynomial is nonzero of degree $q^{m-1}<q^m$ and multiplication by a nonzero element is bijective.

The quotient $\F_{q^m}^*/\F_q^*$ has order $n$. Since $n\equiv m\bmod M$, $\gcd(M,n)=1$. Any $n$ successive powers $\gamma^{Mt}$ therefore represent the one-dimensional $\F_q$-subspaces exactly once. The kernel of the functional contains precisely $h$ such subspaces. This proves the first assertion about the peaks and shows that the shifted rows are distinct. Every $kn+2$ interval has at most $kh+2$ ones and some interval achieves that number by the adjacent-column argument. For $g=1$ the correction in \eqref{eq:divisor} equals
$\sum_k b_k$. For any other divisor it increases by
$\sum_{k:g\nmid k}(a_k-b_k)\ge0$ under the stated weight condition.
The construction pays exactly $\sum_k b_k$ above the baseline.
\end{proof}

For instance, $q=7$, $m=3$, $M=2$ give $N=171$. The four peaks at $57,59,114,116$ are $8,10,16,18$, and the joint minimum of their sum is $52$. This proves optimality of a sum without identifying all its separate optima.

\subsection{A ternary recurrence forced by one short window}\label{sec:last}
To determine the full weighted optimum for two ternary sequences,
we first show how a short window can force a recurrence. We will
use an analogous argument over five symbols in Section~\ref{sec:five}.
\begin{theorem}[Ternary rigidity]\label{th:rigid}
Let $q=3$, $MN=3^m-1$, $m\ge2$, $N\ge m+1$, and $\ord_N(3)=m$, where $\ord_N(3)$ denotes the multiplicative order of $3$ modulo $N$. If $P(m+1)\le m-1$, then after a common relabeling of the alphabet, the shifted rows are exactly
\begin{equation}\label{eq:rigid}
       \big(\Tr_{\F_{3^m}/\F_3}(a\beta^t)\big)_{t=0}^{N-1},
                     \qquad a\in\F_{3^m}^*,
\end{equation}
for an element $\beta$ of order $N$ whose minimal polynomial has no zero coefficient. Conversely, any such $\beta$ yields a set satisfying $P(m+1)=m-1$ by taking one representative of each shift orbit in \eqref{eq:rigid}.
\end{theorem}
\begin{proof}
Any $m$ of $m+1$ consecutive columns separate the $3^m-1$ labels, since equality in those $m$ positions would violate the peak constraint. Exactly one tuple is missing. At any single column its symbol occurs $3^{m-1}-1$ times and each other symbol occurs $3^{m-1}$ times. All columns have the same symbol frequencies because the labels include every shift. After naming the deficient symbol zero, the missing tuple is always $0^m$.

Adjoin the all-zero row. For any $m$ of $m+1$ consecutive columns we now see each tuple exactly once. In particular, the last coordinate of such a block is a function $f$ of the first $m$, and $f$ is a permutation in each variable separately with the others fixed. It is the same function at each starting position by closure under shifts.

Every permutation of $\F_3$ is affine. Fix all variables except two, say $x,y$. For each $y$, write $f$ as an affine function of $x$. The lines for different $y$ cannot intersect since $f$ is a permutation in $y$. Hence the slope in $x$ is independent of $y$. Varying each of the other variables in turn makes this slope constant. Applying the argument in every coordinate and using $f(0)=0$ gives the recurrence
\begin{equation}\label{eq:rec}
 x_{i+m}=a_0x_i+\cdots+a_{m-1}x_{i+m-1},\qquad a_j\in\F_3^* .
\end{equation}

Let $C$ be its state transition matrix. All $3^m$ states occur and $C^N=I$. No nonzero state is fixed by $C^j$ for $0<j<N$, since all original labels are separated by the first $m$ coordinates. Every eigenvalue of $C$ therefore has order $N$. Indeed, if its order were smaller, $C^j-I$ would have determinant zero and hence a nonzero kernel already over $\F_3$. The degree of such an eigenvalue over $\F_3$ is $\ord_N(3)=m$, by the Frobenius orbit. Thus the characteristic polynomial $x^m-\sum_{j=0}^{m-1}a_j x^j$ is irreducible.

For a root $\beta$, the rows in \eqref{eq:rigid} satisfy the recurrence by $\F_3$-linearity of the trace. Nondegeneracy of the trace pairing and the basis $1,\beta,\ldots,\beta^{m-1}$ show that they give all nonzero states. Conversely, if the polynomial has all coefficients nonzero, knowledge of any $m$ symbols of the recurrence block determines the remaining symbol. All nonzero states have orbit length $N$. This proves the stated upper bound, and $3^m-1>3^{m-1}$ gives the reverse inequality by projection.
\end{proof}

\subsection{All thirteen lengths for a ternary pair}
\begin{theorem}[Exact ternary optimum]\label{th:thirteen}
For $(N,M,q)=(13,2,3)$ the true single-window minima in increasing order of length are
\begin{equation}\label{eq:h13}
 (\hs(1),\ldots,\hs(13))=(1,2,2,2,3,3,3,4,4,4,4,4,4).
\end{equation}
For all $w_1,\ldots,w_{13}\ge0$,
\begin{equation}\label{eq:exact}
 \boxed{\displaystyle
 \OPT(\wt)=\sum_{L=1}^{13} w_L\hs(L)+\min(w_4,w_7).}
\end{equation}
Both choices for the smaller term are realized by twofold decimations of ternary $m$-sequences of degree three.
\end{theorem}

\begin{proof}
Here $T=26$, $p=4/13$ and $v=1/13$. In particular $P(2)=2$, $P(13)\ge4$ and $P(7)\ge3$. We need information at lengths $4,5,7,8$.

\paragraph{The bound at length eight.}
Suppose $P(8)\le3$. Then \eqref{eq:avg} gives $P(13)\le\floor{39/8}=4$. Thus every coincidence word has weight four by \eqref{eq:lag}. Also $\E J_t\ge1$ for each of the twelve nonzero lags, and $\sum_{t=1}^{12}J_t=12$. Hence $\E J_t=1$ for every nonzero $t$.

The four positive cyclic gaps between consecutive ones sum to $13$
and none exceeds $5$. Otherwise all four ones lie in eight consecutive positions. Two gaps equal to one would give a total at most $12$. Thus $J_1\le1$, so $J_1=1$ for every word. With exactly one unit gap, $J_2$ counts gaps of size two. Two such gaps would give a total at most $1+2+2+5=10$. Thus $J_2\le1$, again with equality in every word. The gaps must be $1,2,5,5$ in some order, forcing $J_5\ge2$ and contradicting $\E J_5=1$. We have proved $P(8)\ge4$.

\paragraph{The constraint at length four.}
Since $\ord_{13}(3)=3$, Theorem~\ref{th:rigid} applies whenever $P(4)\le2$. Over $\F_3$ one has
\begin{align*}
 x^{13}-1={}&(x-1)(x^3-x-1)(x^3+x^2-1)\\
 &\hspace{12mm}\cdot(x^3-x^2-x-1)(x^3+x^2+x-1).
\end{align*}
This identity follows by multiplication, and every nonidentity thirteenth root has degree three. The possible recurrences are of the form
\begin{equation}\label{eq:bc}
           x_{i+3}=x_i+b x_{i+1}+c x_{i+2}.
\end{equation}
Only the last two cubic factors have no zero coefficient.

For each cubic factor let $x$ be the solution starting with $(0,0,1)$. Its thirteen shifts and their negatives give the $26$ nonzero rows. Indeed the shift orbits have length thirteen, and a negative cannot be a shift since the order is odd. Differences of distinct rows are nonzero solutions, and every nonzero solution occurs as a difference, since $2y-y=y$ for every nonzero solution $y$. Consequently the supports of coincidences are exactly the translates of the zero positions of $x$.

The table is obtained by ten successive applications of \eqref{eq:bc}. Here $\sigma_j$ is the shortest window containing $j$ zeros. For a cyclic list of zeros, $\sigma_j$ is one plus the least sum of $j-1$ consecutive gaps.
\begin{center}
\begin{tabular}{@{}cclccc@{}}
\toprule
$(b,c)$ & $x$ & Zero positions & $\sigma_2$ & $\sigma_3$ & $\sigma_4$\\
\midrule
$(1,0)$   & \texttt{0010111220121} & $\{0,1,3,9\}$   & 2&4&8\\
$(0,-1)$  & \texttt{0012102211101} & $\{0,1,5,11\}$  & 2&4&8\\
$(1,1)$   & \texttt{0011211102021} & $\{0,1,8,10\}$  & 2&5&7\\
$(-1,-1)$ & \texttt{0012020111211} & $\{0,1,4,6\}$   & 2&5&7\\
\bottomrule
\end{tabular}
\end{center}
Therefore $P(4)=2$ forces $P(5)\ge3$ and $P(7)\ge4$. If $P(4)>2$, monotonicity gives $P(5)\ge3$ directly. Together with the bound at length eight and $P(7)\ge3$, this proves all lower estimates in \eqref{eq:h13} and the disjunction
\[
                     P(4)\ge3\qquad\text{or}\qquad P(7)\ge4 .
\]

\paragraph{Equality by twofold decimation.}
For each cubic, choose a root $\beta$ and put $\gamma=-\beta^7$. Then $\gamma^2=\beta$ and $\gamma^{13}=-1$, so $\gamma$ is primitive in $\F_{27}$. The initial state $(0,0,1)$ specifies a unique nonzero $\xi$ such that $x_i=\Tr_{\F_{27}/\F_3}(\xi\beta^i)$. The sequence
\[
              S(t)=\Tr_{\F_{27}/\F_3}(\xi\gamma^t)
\]
is a ternary $m$-sequence of period $26$. Its even and odd subsequences $S(2i),S(2i+1)$ are $x_i,-x_{i+7}$, respectively. They realize precisely the two shift orbits used in the table. In particular, the first and last rows of the table give the following two frequency-hopping sequence sets.
\begin{center}
\begin{tabular}{@{}cllc@{}}
\toprule
Set & Even subsequence & Odd subsequence & $(P(4),P(7))$\\
\midrule
$\cS_4$ & \texttt{0010111220121} & \texttt{1102120020222} & $(3,3)$\\
$\cS_7$ & \texttt{0012020111211} & \texttt{2221220021010} & $(2,4)$\\
\bottomrule
\end{tabular}
\end{center}
Their profiles are precisely the vector in \eqref{eq:h13} plus one in coordinate $4$ or $7$, respectively. This proves both the individual minima and \eqref{eq:exact}.
\end{proof}

With unit weights the sum of the thirteen separate minima is $40$, whereas the minimum total is $41$. Either displayed set attains $41$. For nonuniform weights, choose $\cS_4$ if $w_4\le w_7$ and $\cS_7$ otherwise.

\section{Quinary FHS sets of length 31 and size four}\label{sec:five}
Throughout Sections~\ref{sec:five}--\ref{sec:sampling} we take
$(N,M,q)=(31,4,5)$ unless explicitly stated otherwise. The transition
table results in Sections~\ref{sec:lags}, \ref{sec:slide}
and~\ref{sec:cuts} specify when they apply to arbitrary parameters.
As for the ternary pair in Section~\ref{sec:last}, a short-window equality forces a recurrence.
Here $P(5)=2$ fixes the entire profile. This gives the two-window
optimum \eqref{eq:first} independently of the longer-window analysis.
The new difficulty is to minimize the sum over all lengths while
three of the individual minima are still unknown.
We start with the array result needed to pass from $P(5)=2$ to a recurrence.
An array of $125$ rows and five quinary columns in which any three columns display every triple exactly once is a $(5,125,3)_5$ maximum distance separable code. Its equivalence to a linear code is known from the classification of Graeco-Latin cubes and of small-alphabet MDS codes \cite{KKO,KO}. We give an elementary proof of the specific statement we need. The distinction between separate relabelings in each column and a single relabeling of the alphabet will be important.

\begin{theorem}\label{th:linear5}
Let $\mathcal A$ be such an array. There are bijections from the five column alphabets to $\F_5$, one per column, under which its rows form a three-dimensional linear subspace of $\F_5^5$.
\end{theorem}

An elementary proof is given in Appendix~\ref{five}. Although this theorem
permits separate relabelings of the columns, cyclic shifts will force
a single common relabeling.

The constructions below give the following pointwise reference
profile $b$. It is an upper bound on the individual minima.
We will prove equality separately at the lengths where it is known.
\begin{equation}\label{baseline}
\begin{array}{c|rrrrrr}
 L&1&2\text{--}5&6\text{--}10&11\text{--}14&15\text{--}21&22\text{--}31\\ \hline
 b(L)&1&2&3&4&5&6
\end{array}
\qquad \sum_L b(L)=135 .
\end{equation}

\begin{theorem}[Quinary incompatibility and the exact sum]\label{th:five}
For every set,
\begin{equation}\label{qinc}
 P(5)\ge3\quad\text{or}\quad
 \big(P(10)\ge4,\ P(14)\ge5,\ P(18)\ge6\big).
\end{equation}
The optima in \eqref{eq:first} and \eqref{eq:firstwt} hold. For all nonnegative weights
\begin{equation}\label{eq:qjoint}
 \gap(\wt)\ge
 \min\{w_5,w_{10}+w_{14}+w_{18}+w_{19}+w_{20}+w_{21}\}.
\end{equation}
Let $\mathcal E=\{11,15,16\}$. Then $\hs(L)=b(L)$ for $L\notin\mathcal E$.
For $L\in\mathcal E$, $b(L)-1\le \hs(L)\le b(L)$.
Among $(31,4,6;5)$-FHS sets, the separate minima equal $b(L)$ for
all $31$ lengths. Without any restriction on $\lambda$,
\[
 \boxed{\min_{\cS}\sum_{L=1}^{31}\ph{L}=141.}
\]

Three fourfold decimations of quinary $m$-sequences attain this sum.
\end{theorem}
The distinction between the total and the gap is important here.
Since $\sum_L b(L)=135$, the excess over the reference profile is
exactly six. The true gap for the all-ones vector is
\[
 \gap(\mathbf 1_{\{1,\ldots,31\}})
 =6+\sum_{L\in\mathcal E}\bigl(b(L)-\hs(L)\bigr)\in[6,9].
\]
The identity follows by subtracting the sum of the individual minima
from the joint minimum $141$. The interval uses the three one-unit
bounds and does not require a common witness for the open lengths.

The proof of Theorem~\ref{th:five} proceeds in three stages.
First, the constructions and Lemma~\ref{rigid} give the two-window
optima \eqref{eq:first} and \eqref{eq:firstwt}, as well as the
joint bound \eqref{eq:qjoint}. Second, Section~\ref{sec:individual}
settles the claims about the reference profile $b(L)$.
Finally, Section~\ref{unit} proves the minimum total $141$.
Only then do we classify the minimizers in Theorem~\ref{main}.

For the total, Lemma~\ref{rigid} and Appendix~\ref{five} settle
$P(5)=2$. When $P(5)\ge3$, averaging suffices for $\lambda\ge8$.
For $\lambda=7$ we also use the individual bounds and the pair inequalities of Appendix~\ref{additional}. For $\lambda=6$ we use
the bounds of Proposition~\ref{k6}, the pair of lengths $8,21$
from Appendix~\ref{additional}, tests IV and V of
Appendix~\ref{checks} and tests F0--F2 of
Appendix~\ref{app:stability}. These tests are proved independently
of the stability conclusion.
\subsection{Cyclic gaps and pair counts}\label{sec:gaps}
With the notation of Section~\ref{sec:setup}, $J_t=J_{31-t}$ and
$\sum_{t=1}^{15}J_t=\binom R2$.
For $1\le t\le15$, $J_t$ counts unordered pairs of hits at circular distance $t$.
When $R=r>0$, let $a_1,\ldots,a_r$ be the positive gaps in cyclic order,
with sum $31$. For $1\le j<r$ let $d_j$ be the smallest sum of $j$ consecutive
gaps. Set $d_j=31$ for $j\ge r$, including every $j\ge1$ if $r=0$. For an FHS set let $s_j$ be the minimum
$d_j$ over all pairs of distinct labels. A shortest window containing $j+1$ hits
has length $d_j+1$ when $r>j$. As in Section~\ref{sec:phc}, $\lambda=\ph{31}=P(31)$ is the maximum periodic Hamming correlation. Thus
\begin{equation}\label{positions}
 P(L)\le j\ \Longleftrightarrow\ L\le s_j,\qquad
 P(L)=1+\sum_{j=1}^{\lambda-1}\1_{\{L>s_j\}},\qquad
 \sum_LP(L)=31\lambda-\sum_{j=1}^{\lambda-1}s_j.
\end{equation}
Here the threshold equivalence holds for every $j\ge1$.
Indeed, $P(1)=1$, and $P(2)=2$ by the pigeonhole principle on $25$
ordered pairs of symbols, so $s_1=1$.
Since $P$ increases by at most one at a step,
$s_j\ge j$ for $1\le j\le\lambda$ and
$s_{j+1}\ge s_j+1$ for $1\le j<\lambda$, including $s_\lambda=31$.
Sliding a window around a word of
weight $\lambda$ gives $P(L)\ge\ceil{L\lambda/31}$ and $s_j\le\floor{31j/\lambda}$ for
$j<\lambda$.

Let $\nu_b$ count the occurrences of symbol $b$ in any one column
of the $124$ shifted rows. These multiplicities do not depend on
the column. The transition table $B_t(b,c)$ counts labels with
symbols $b,c$ in columns $0,t$. Its row and column margins are
both $\nu=(\nu_b)_b$. Since $124\cdot123=31\cdot492$, counting
ordered pairs of labels agreeing in one or two fixed columns gives
\begin{equation}\label{mom}
\begin{aligned}
 D_0&=\sum_b(\nu_b-25)^2-1=492(\E R-6),\\
 D_t&=\sum_{b,c}(B_t(b,c)-5)^2-1=492(\E J_t-1)
                     &&(1\le t\le30).
\end{aligned}
\end{equation}
For example, $\sum_{b,c}B_t(b,c)(B_t(b,c)-1)=492\,\E J_t$
because shifting both labels makes each of the $31$ starts equally
frequent. Substituting $B_t(b,c)=5+(B_t(b,c)-5)$ and using total
$124$ gives the second formula. The same argument with the five
single-symbol classes gives the first.
Each array of deviations has sum $-1$, so all $D_t$ are even
nonnegative integers. In particular $\lambda\ge6$. If $\lambda=6$, the first
identity forces $R=6$ for every comparison. The second gives
$\E J_t\ge1$ for every nonzero $t$. Summing over these lags gives
$30=\E[R(R-1)]$, hence $\E J_t=1$ at each of them.
At lag zero $J_0=R$. In what follows, pair counts $J_t$ always
refer to nonzero lags unless otherwise stated.
\begin{lemma}\label{centering}
Put $U=I_5-\mathbf1\mathbf1^{\mathsf T}/5$. If an integer array $Z$ of
shape $5\times\cdots\times5$ with $k$ indices has total indivisible by
five, then $\|U^{\otimes k}Z\|^2\ge(4/5)^k$ for the sum-of-squares norm.
Consequently, writing $\eta=\E R-6\ge0$,
\begin{equation}\label{center}
                       \E J_t\ge1+2\eta/5\qquad(t\ne0).
\end{equation}
\end{lemma}
\begin{proof}
For $k=0$ the assertion is the integer square bound. Apply
$U^{\otimes(k-1)}$ to the five slices along the last axis to obtain
$v_1,\ldots,v_5$. Centering this axis gives squared norm
$\frac15\sum_{i<j}\|v_i-v_j\|^2$. The five slice totals cannot all be
congruent modulo five. At least four unordered pairs of slices have
incongruent totals. Apply induction to the corresponding differences.
For $Z=B_t-5\mathbf1\mathbf1^{\mathsf T}$, the squared norm after
centering both axes is
\[
 D_t+1-\tfrac25(D_0+1)+\tfrac1{25}\ \ge\ \tfrac{16}{25}.
\]
This gives $D_t\ge2D_0/5$, as required.
\end{proof}

For $1\le i<d<31$ define
$T_{d,i}=\sum_jY_jY_{j+d}(Y_{j+i}+Y_{j+d-i})$, retaining both
terms even if they give identical sums. The same centering argument
gives
\begin{equation}\label{triple}
 \E T_{d,i}\ge\tfrac25(\E J_i+\E J_{d-i}+\E J_d-3)-\tfrac6{25}\eta .
\end{equation}
Indeed, if $Z$ counts the triples on columns $0,i,d$, then
$\|Z-1\|^2=1+492\E\sum_jY_jY_{j+i}Y_{j+d}$ by counting equal
ordered pairs. Centering all three indices of $Z-1$ subtracts
the sum of the squared norms of its three pair marginals divided
by five, adds $3(D_0+1)/25$ and subtracts $1/125$.
Applying Lemma~\ref{centering} and \eqref{mom} gives half of
the right side of \eqref{triple} for the first term in $T_{d,i}$.
Explicitly, if $H=\sum_jY_jY_{j+i}Y_{j+d}$ then
\[
  1+492\E H-\frac{D_i+D_{d-i}+D_d+3}{5}
       +\frac{3(D_0+1)}{25}-\frac1{125}
       \ge\frac{64}{125}.
\]
The constant terms on the two sides are equal.
The estimate with $i$ replaced by $d-i$ supplies the other half.

We will also use $s_i+s_j\le s_{i+j}$ for $i+j<\lambda$.
Indeed, $s_i+s_j\le31(i+j)/\lambda<31$ by averaging. Split an interval
of that sum of lengths at position $s_i$.

\subsection{Five constructions and the effect of the shortest windows}\label{constr}
Take $(b,c)$ from the following table, where $b$ as a field element
is separate from the reference function $b(L)$. The polynomial
$F_{b,c}(z)=z^3-cz^2-bz-1$ has no root in $\F_5$, as recorded by its five
values. Define $x_0=x_1=0$, $x_2=1$ and
$x_{i+3}=x_i+b x_{i+1}+c x_{i+2}$. The last two columns follow by the
recurrence and by adding consecutive gaps between zeros.
\begin{center}
\normalsize
\begin{tabular}{@{}ccccc@{}}
\toprule
 &$(b,c)$&$F_{b,c}(0),\ldots,F_{b,c}(4)$&Zero positions of $x$&$(s_2,s_3,s_4,s_5)$\\
\midrule
A&$(2,1)$&$4,2,4,1,4$&$0,1,8,11,13,17$&$(5,9,13,17)$\\
B&$(1,1)$&$4,3,1,4,3$&$0,1,15,20,22,28$&$(4,10,12,17)$\\
C&$(3,0)$&$4,2,1,2,1$&$0,1,3,10,14,26$&$(3,8,14,19)$\\
D&$(1,3)$&$4,1,3,1,1$&$0,1,4,6,13,21$&$(4,6,13,21)$\\
E&$(4,0)$&$4,1,4,4,2$&$0,1,3,8,12,18$&$(3,8,12,18)$\\
\bottomrule
\end{tabular}
\end{center}
For each row take the four sequences
\begin{equation}\label{trace}
                     X_j(i)=2^j x_{i+8j}\quad(0\le j\le3),
                  \qquad i\in\Z_{31}.
\end{equation}
Indeed, a root $\beta\in\F_{125}$ of the irreducible cubic has norm one
and order $31$. The trace pairing and the basis $1,\beta,\beta^2$ give
a unique $\xi\ne0$ with $x_i=\Tr_{\F_{125}/\F_5}(\xi\beta^i)$ for the
three initial positions and hence for all $i$. The element
$\gamma=2\beta^8$ has order $124$ and $\gamma^4=\beta$. Thus
\eqref{trace} is the fourfold decimation of the $m$-sequence
$\Tr(\xi\gamma^t)$. The shifted rows have all $124$ possible nonzero
trace coefficients since $\F_{125}^*=\F_5^*\langle\beta\rangle$
and the two factors have coprime orders. Their differences exhaust
$\F_{125}^*$, since $y=2y-y$ for every $y\ne0$. Write each difference as
$u\xi\beta^v$ with $u\in\F_5^*$ and $v\in\Z_{31}$. Its trace at
time $i$ vanishes exactly when $x_{i+v}=0$. Every coincidence set
is therefore a translate of the displayed zero set. This proves the thresholds in the table and $\lambda=6$. In particular
the pointwise minimum of A through D is $b$, and their totals are
$141,142,141,141$, respectively. Indeed a length $L$ has peak at
most $j$ for at least one row precisely when $L$ does not exceed the
largest $j$th threshold in the four rows. These largest thresholds
are $1,5,10,14,21$ in order. Each row has total
$185-(s_2+s_3+s_4+s_5)$ by \eqref{positions}.

Appendix~\ref{wordlist} gives the sixteen words in A through D.
We keep E in the table because it is needed to exhaust the possible
recurrences. Its peaks are at least those of C at every length.
\begin{lemma}\label{rigid}
If $P(5)=2$ then the profile is A. More generally, suppose there is
a step $u\in\Z_{31}^*$ such that any three columns amongst
$0,u,2u,3u,4u$ distinguish the $124$ labels. Then the profile is
one of A through E. All five examples have this property.
\end{lemma}
\begin{proof}
Any two distinct shifted labels agree in at most two of the first
five columns if and only if every three of these columns separate
the labels. By \eqref{eq:shifted} and $P(2)=2$ this is equivalent to
$P(5)=2$. The proof of rigidity at length five is given in Appendix~\ref{five}. It shows that $P(5)=2$ forces a common symbol
relabeling after which the shifted rows are precisely the nonzero
solutions of the recurrence for A or its reversal.
If a step $u$ exists, apply this fact to $X_j(ui)$ and then restore
the old ordering. This replaces the root of order $31$ by another
generator of the same cyclic group. There are $30/3=10$ irreducible
cubics of these generators because $5$ has order three modulo $31$.
The five cubics displayed above and their reciprocals
$(b,c)\mapsto(-c,-b)$ are ten distinct such polynomials. Reversal
preserves the profile. Conversely any root used in the table can be
raised to a power $u$ giving a root of A. The sampled rows then have
profile A, so the required separation holds.
\end{proof}
Since $P(1)=1$ and $P(2)=2$, monotonicity and A give the individual
minima through length five. For $6\le L\le10$, either $P(5)=2$ and
the profile of A forces $P(6)=3$, or $P(L)\ge P(5)\ge3$. Row B
attains three throughout this interval. This proves the minima
through length ten.

\begin{proof}[Proof of \eqref{qinc}, \eqref{eq:first}, \eqref{eq:firstwt} and \eqref{eq:qjoint}]
By Lemma~\ref{rigid}, $P(5)=2$ forces the profile of A. Its peaks at $10,14$ and
$18$ through $21$ exceed the reference values by one. Since $\hs(L)\le b(L)$, each of these excesses is a lower
bound on $P(L)-\hs(L)$. At all other lengths the latter difference
is nonnegative. In the complementary case $P(5)\ge3$, the excess
at length five alone is at least one.
This proves \eqref{qinc} and \eqref{eq:qjoint}. The two profiles A
and B have $(P(5),P(10))=(2,4),(3,3)$, respectively, proving
\eqref{eq:first}. The lower bound in \eqref{eq:qjoint} with
support $\{5,10\}$ and the cheaper of these two profiles give
\eqref{eq:firstwt}.
\end{proof}

It is useful to compare this argument with Theorem~\ref{th:prime}.
For $(L_1,L_2)=(5,10)$, $(\ell_1,\ell_2)=(2,3)$ and $d=6$,
\eqref{eq:radii} gives $\Gamma_1=96$ and $\Gamma_2=99$.
Thus both $\Lambda(\Gamma_i)$ vanish, and \eqref{eq:main} gives
only $2u+3v$. The additional $\min(u,v)$ in \eqref{eq:firstwt}
comes from rigidity of the shifted rows.
\subsection{Single-window lower bounds}\label{sec:individual}
The next two results use weighted counts of pairs and triples of hit
positions. Their proofs are in Appendix~\ref{singles}. In particular,
they allow $P(31)>6$.
\begin{proposition}\label{p12}
Every set satisfies $P(12)\ge4$ and $P(17)\ge5$.
\end{proposition}
\begin{theorem}\label{p22}
Every set satisfies $P(22)\ge6$.
\end{theorem}

We can do more if the full-period minimum is attained.
\begin{proposition}\label{k6}
If $\lambda=6$, then $P(11)\ge4$ and $P(15)\ge5$.
\end{proposition}
\begin{proof}
Every coincidence word has six hits and $\E J_t=1$ for $t\ne0$. Write
$b_i=a_i+a_{i+1}$ for the sums of adjacent gaps.

Suppose $P(11)\le3$. Each three-gap sum lies in $[11,20]$
by complementation, so $a_i\le18$ and $b_i\le19$. Set
$Q=\sum_{t=1}^{10}(26-t)J_t$. Only forward arcs of one or two gaps
can contribute. The singles contribute at most $156-31=125$, with a
loss of at least eight if some gap exceeds ten. Each parity class
of the $b_i$ sums to $31$, so at most four of the six terms are at
most ten. If at most three contribute, their contribution is at most
$3\cdot24=72$. Otherwise let $B$ be the sum of the two omitted terms.
The four contribute $104-(62-B)$. If every gap is at most ten, then
$B\le30$, since disjoint pairs use at most $29$ and overlapping pairs
use a triple plus the common gap. Otherwise $B\le38$ and the singles
lose at least eight. Thus $Q\le197$, contradicting $\E Q=205$.

Suppose $P(15)\le4$. Then $b_i\le16$ by complementation. The number
$C$ of $b_i$ equal to sixteen is at most two, as no two are disjoint
and three edges of a six-cycle cannot be pairwise intersecting.
Each $a_i$ is at most fifteen. A two-gap arc of length sixteen
contributes fifteen to the sum of circular distances, while all
shorter arcs keep their lengths. Thus the first two successor ranks
have distance sum $31+62-C=93-C$.
For the three pairs of opposite hits let $S$ be the sum of their shorter
arcs. The three starting indices select one of each opposite pair of
indices. Of the $2^3$ choices, two alternate and six are consecutive.
Summing the three-gap arcs starting at $1,3,5$ or at $1,2,3$
respectively gives, up to rotation,
\[
 S=31+a_1+a_3+a_5\quad\text{or}\quad
 S=62-(a_6+a_1)-(a_6+a_5)+a_3 .
\]
In the first case $S\ge34$. In the second both subtracted
sums are at most $16$ and $a_3\ge1$, so $S\ge31$. Hence
$\sum_{t=1}^{15}tJ_t=93-C+S\ge122$, contradicting its mean $120$.
\end{proof}
For unrestricted sets, monotonicity gives the lower values $3,4,4$
at $11,15,16$ from lengths $10,12,12$, respectively. For $\lambda=6$
the preceding proposition and monotonicity raise them to $4,5,5$.
Together with the constructions and the lower bounds at $12,17,22$,
this proves every
single-window statement in Theorem~\ref{th:five}. In particular any
improvement at $11,15$ or $16$ would require $\lambda\ge7$.
\subsection{Window inequalities needed for stability}\label{sec:tradeinputs}
We collect four consequences of cyclic gap and projection counts
before minimizing the total. Their proofs use the single-window
bounds just established and do not assume a lower bound on
$\sum_LP(L)$. The first two concern pairs of windows.
\begin{proposition}\label{trade}
For arbitrary sets,
\[
 P(11)\le3\ \Longrightarrow\ P(20)\ge6,\ P(26)\ge7,
 \qquad
 P(16)\le4\ \Longrightarrow\ P(26)\ge7.
\]
In particular the following three joint optima are exact, all attained
by D,
\[
 \min(P(11)+P(20))=9,\quad
 \min(P(11)+P(26))=10,\quad
 \min(P(16)+P(26))=11 .
\]
\end{proposition}

The proof is in Section~\ref{ap:trade}.
The next result gives three more pairs of proper windows with incompatible true minima.
\begin{proposition}\label{pair821}
For every $L\in\{8,9,10\}$ and $u,v\ge0$,
\begin{equation}\label{eq:821}
 \min_{\cS}\big(u\ph{L}+v\ph{21}\big)=3u+5v+\min(u,v).
\end{equation}
\end{proposition}
\begin{proof}
The proof of the key inequality $P(8)+P(21)\ge9$ is in
Section~\ref{pairproof}. Monotonicity gives the other two inequalities.
The separate minima are $3,5$, and B and D give the pairs $(3,6)$ and
$(4,5)$, respectively. Hence one pays at least $\min(u,v)$ above $3u+5v$,
and the cheaper of B and D attains equality.
\end{proof}

The next two results restrict which upper bounds on different windows can hold simultaneously. Their proofs in Appendix~\ref{app:window} use
pair and triple counts.
\begin{theorem}\label{th:elevencost}
Suppose $P(11)\le3$. Then $\lambda\le8$ and
\begin{align}
 P(18)\le5 &\ \Longrightarrow\ \lambda=8, \label{eq:elevenfirst}\\
 P(19)\le5 &\ \Longrightarrow\
 P(4)\ge3,\quad P(15)\ge5,\quad P(23)\ge7,\quad P(27)\ge8 .
 \label{eq:elevensecond}
\end{align}
\end{theorem}
\begin{proposition}\label{prop:newmixed}
The following implications hold for every set.
\begin{align*}
 P(15)\le4,\ P(26)\le6&\quad\Longrightarrow\quad P(3)\ge3,\ P(5)\ge4,\\
 P(16)\le4,\ P(25)\le6&\quad\Longrightarrow\quad P(4)\ge3,\ P(7)\ge4,\\
 P(11)\le3,\ P(15)\le4&\quad\Longrightarrow\quad P(24)\ge7,\\
 P(11)\le3,\ P(16)\le4&\quad\Longrightarrow\quad P(23)\ge7.
\end{align*}
\end{proposition}

The last line of Proposition~\ref{prop:newmixed} records what
the pair-count argument gives. In Section~\ref{sec:openweights}
we exclude the two hypotheses together using the triple counts
of Appendix~\ref{ap:weights}.
\subsection{The exact total and stability}\label{unit}
\begin{proof}[Completion of Theorem~\ref{th:five}]
We give a direct proof of the total, using only Propositions~\ref{trade} and~\ref{pair821}, Lemma~\ref{twosix},
and tests F0--F2 of Lemma~\ref{exclude} in addition to the preceding
single-window analysis. Neither of those lemmas assumes a total bound.

Write $\mathcal T=\sum_{L=1}^{31}P(L)$. Profile A has $\mathcal T=141$,
and by Lemma~\ref{rigid} it covers the case $P(5)=2$. Otherwise put
\[
 (a,b,c,d,z)=(s_2,s_3,s_4,s_5,s_6).
\]
Here $b$ is a threshold, distinct from the function $b(L)$.
Our case assumption gives $a\le4$, since $P(5)\ge3$.
With the single-window lower bounds at $12,17,22$ we obtain
\[
 a\le4,\qquad b\le11,\qquad c\le16,\qquad d\le21 .
\]
Also $b\ge8$ implies $d\le20$ by Proposition~\ref{pair821} at $L=8$.

\emph{Case $\lambda\ge8$.}
Keep the first eight levels in \eqref{positions}. Using
$s_j\le\floor{31j/8}$ for $3\le j\le7$ gives
\[
 \mathcal T\ge 8\cdot31-(1+4+11+15+19+23+27)=148.
\]

\emph{Case $\lambda=7$.}
Here $\mathcal T=216-(a+b+c+d+z)$ and $z\le26$.
If $b\le7$ the sum of the five thresholds is at most
$4+7+16+21+26=74$. If $b=11$, Proposition~\ref{trade} gives
$d\le19$ and $z\le25$, so the sum is at most $75$.
For $8\le b\le10$ the upper bound is $4+10+16+20+26=76$.
Equality would require $c=16$ and $z=26$, which the same proposition
excludes. Thus $\mathcal T\ge141$.

\emph{Case $\lambda=6$.}
Now $\mathcal T=185-(a+b+c+d)$ and Proposition~\ref{k6} gives
$b\le10$, $c\le14$. If $d=21$, then $b\le7$ and
Lemma~\ref{twosix} gives $c\le13$ and $(a,b)\ne(4,7)$.
Hence $a+b+c+d\le44$.

Suppose $d\le20$ and $a+b+c+d\ge45$. Then $2\le a\le4$,
$7\le b\le10$ and $25-a-b\le c\le14$.
For fixed $a,b,c$ it suffices to exclude $d_0=45-a-b-c$,
since the tests exclude all coordinatewise larger vectors.
More explicitly, for $i=0,1,2$ let $d_i^{\mathrm F}(a,b,c)$ be the smallest
fourth coordinate in row $\mathrm F i$ whose first three coordinates
are at most $(a,b,c)$ componentwise. Use $+\infty$ for an empty
choice. An entry $i$ is justified precisely by
$d_i^{\mathrm F}(a,b,c)\le d_0$. This comparison involves just the $1,6,8$
vectors of F0, F1 and F2, respectively.
Each entry in the table lists, for consecutive $c$ starting at
$25-a-b$ and ending at $14$, a test number $i$ such that
$(a,b,c,d_0)$ dominates a vector in row $\mathrm F i$ of Lemma~\ref{exclude}.
A dash means that the interval for $c$ is empty.
\[
\begin{array}{c|cccc}
 a\backslash b&7&8&9&10\\ \hline
 2&-&-&(0)&(2,0)\\
 3&-&(2)&(2,0)&(2,2,0)\\
 4&(1)&(1,1)&(2,1,0)&(2,2,1,0)
\end{array}
\]
For example, at $(a,b)=(4,9)$ the three vectors are
$(4,9,12,20)$, $(4,9,13,19)$ and $(4,9,14,18)$.
They dominate $(2,9,12,20)$ in F2, $(4,9,13,18)$ in F1
and $(2,9,14,15)$ in F0, respectively.
The table exhausts all possibilities, so $\mathcal T\ge141$.
Since $\lambda\ge6$, this completes the proof.
\end{proof}

\paragraph{Stability near the minimum.}
The preceding argument gives the minimum. We now classify the
minimizing profiles and control the possible savings at other profiles.
Let $\cS_Y$ be the FHS set in row $Y$ of Section~\ref{constr}.
Write $P_Y(L)=P_{\cS_Y}(L)$
and let $t_j^Y$ denote its $j$th threshold. Put
$\mathcal Y=\{\mathrm A,\mathrm C,\mathrm D\}$. These three profiles all have total $141$.
\begin{theorem}[Stability]\label{main}
For every set put $\sigma=\sum_{L=1}^{31}P(L)-141$. There is a
row $Y\in\mathcal Y$ such that
\begin{equation}\label{stability}
 \boxed{\sum_{L=1}^{31}\big(P_Y(L)-P(L)\big)_+\le\min(\sigma,5).}
\end{equation}
The total $\sum_L P(L)$ is at least $144$ if $\lambda=7$ and at least $148$ if $\lambda\ge8$.
Exactly the profiles A, C and D attain total $141$.
\end{theorem}

Appendix~\ref{app:stability} proves the theorem using
Section~\ref{sec:tradeinputs} and Lemma~\ref{twosix}.
The key identity converts a comparison of profiles into a
comparison of their thresholds,
\begin{equation}\label{gain}
 g_Y:=\sum_L(P_Y(L)-P(L))_+
     =\sum_{j=2}^{5}(s_j-t_j^Y)_+ .
\end{equation}
Both sides count pairs $(L,j)$ with $P(L)\le j<P_Y(L)$, equivalently
$t_j^Y<L\le s_j$. Thus the only possible savings are the integer
intervals $(t_j^Y,s_j]$. If $P(5)=2$ take A. Otherwise
$(s_2,s_3,s_4,s_5)\le(4,11,16,21)$, so by the displayed thresholds
of A, C and D all savings are confined to
\begin{equation}\label{gainset}
 \mathcal J=\{4,7,8,9,10,11,14,15,16,18,19,20,21\}.
\end{equation}

This classifies the peak profiles only. It does not assert uniqueness
of the sets realizing a given profile.

\section{Weighted quinary bounds and equality regions}\label{weighted}
We now keep the constructions fixed and let the weights vary.
Stability first determines the optimum near equal weights.
For arbitrary weights we then compare a lower bound obtained from
the thresholds with an upper bound supplied by the four constructions.
The reference profile $b$ is their pointwise minimum. It may exceed
$\hs$ at $11,15,16$, so an excess over its weighted sum must be
distinguished from the gap in \eqref{eq:gap}.

Write $W_{i:j}=\sum_{L=i}^j w_L$ (zero for an empty range),
$V=\sum_Lw_Lb(L)$ and define
\begin{equation}\label{cost}
\begin{aligned}
 A_w&=w_{10}+w_{14}+W_{18:21},&
 B_w&=w_5+w_{13}+w_{14}+W_{18:21},\\
 C_w&=w_4+w_5+w_9+w_{10}+w_{20}+w_{21},&
 D_w&=w_5+W_{7:10}+w_{14}.
\end{aligned}
\end{equation}
The sums on the right are the costs in excess of $V$ of the four
constructions. In particular, none of these excesses presumes the
unknown single-window minima.

For each $Y\in\{\mathrm A,\mathrm B,\mathrm C,\mathrm D\}$ write
$C_Y=\sum_L w_LP_Y(L)=V+Y_w$, with $Y_w$ as in \eqref{cost}.
Thus $C_Y$ denotes a full cost, and $Y_w$ its excess over $V$.
Put $U_w=\min(C_{\rm A},C_{\rm B},C_{\rm C},C_{\rm D})$.
\subsection{Two smallest weights and a sharp factor of two}\label{twosmall}
The stability inequality in Theorem~\ref{main} gives a simple test
that allows a zero weight. The first two coordinates are fixed
for all sets and play no role.
\begin{theorem}[Two smallest weights]\label{box}
Let $\mu_1\le\mu_2$ be the two smallest weights with multiplicity
among $w_3,\ldots,w_{31}$. Using $\mathcal J$ from \eqref{gainset}, put
\[
 W=\max_{L\in\mathcal J}w_L,\qquad
 U_{\mathcal Y}=\min(C_{\rm A},C_{\rm C},C_{\rm D}).
\]
Then
\begin{equation}\label{twolb}
             \OPT(\wt)\ge U_{\mathcal Y}-5(W-\mu_1-\mu_2)_+ .
\end{equation}
In particular,
\begin{equation}\label{twocone}
 W\le\mu_1+\mu_2\quad\Longrightarrow\quad
 \boxed{\OPT(\wt)=U_{\mathcal Y}=U_w.}
\end{equation}
The condition holds if $\max_{3\le L\le31}w_L\le2\min_{3\le L\le31}w_L$.
If $\mu_1>0$ and $W<\mu_1+\mu_2$, the minimizing profiles are
precisely the least-cost profiles among A, C and D.
\end{theorem}
\begin{proof}
Choose the row $Y$ of Theorem~\ref{main}. Write $r_L=P(L)-P_Y(L)$
and $g=\sum_L(-r_L)_+$. Then $g\le\min(\sigma,5)$ and
$\sum_L(r_L)_+=\sigma+g\le2\sigma$.
Each coordinate of the positive part is at most $\sigma$.
Indeed, if $r_L=k\ge1$, then $L\ge3$ and $r_{L-1}\ge k-1$
because a peak increases by at most one at each step.
Thus $2k-1\le2\sigma$, and integrality gives $k\le\sigma$.

Take an index $i\ge3$ of weight $\mu_1$ and put $d_i=(r_i)_+$.
Since $0\le d_i\le\sigma$, the weighted cost of all increases is at least
\[
 \mu_1 d_i+\mu_2(\sigma+g-d_i)
 =\mu_1\sigma+\mu_2g+(\mu_2-\mu_1)(\sigma-d_i)
 \ge\mu_1\sigma+\mu_2g .
\] All savings occur in $\mathcal J$ by \eqref{gainset}.
Consequently
\[
 \sum_L w_L P(L)-C_Y
 \ge\mu_1\sigma+\mu_2g-Wg
 =\mu_1(\sigma-g)+(\mu_1+\mu_2-W)g .
\]
This proves \eqref{twolb} and the lower bound in \eqref{twocone}.
The constructions give the reverse inequality. Under the strict
hypotheses equality requires $\sigma=g=0$, which forces $P=P_Y$.
\end{proof}

\subsection{Changing a single weight}\label{sec:one}
Set $w_i=t$ and $w_L=1$ at every other length. Write $F_i(t)$ for the
joint optimum and $p_i^+=\max_{Y\in\mathcal Y}P_Y(i)$.
\begin{theorem}[One variable weight]\label{rays}
For every $i$ and $0\le t\le1$,
\[
                  F_i(t)=141+(t-1)p_i^+.
\]
For $i\notin\{10,11,15,16\}$ and $t\ge1$,
$F_i(t)=141+(t-1)b(i)$. At length ten, for every $t\ge0$,
\begin{equation}\label{ray10}
 \boxed{ F_{10}(t)=\min\{137+4t,\ 139+3t\}. }
\end{equation}
In particular the factor two in the sufficient ratio condition
of Theorem~\ref{box} is best possible for the three-profile formula.
\end{theorem}
\begin{proof}
When $0\le t\le1$ we have $W\le1\le\mu_1+\mu_2$.
Among the three profiles of total $141$ we choose one with the
largest $i$th entry. For $t\ge1$ outside the four listed lengths,
one of these profiles attains the true minimum $b(i)$, so the
lower bounds for the total and for the $i$th coordinate add with
equality. At length ten all three profiles have peak four, so
Theorem~\ref{box} gives $137+4t$ up to $t=2$. For $t\ge2$,
\[
 F_{10}(t)\ge F_{10}(2)+3(t-2)=139+3t
\]
because $P(10)\ge3$. The fourth profile B has total $142$ and
$P_{\rm B}(10)=3$, giving equality. For every $t>2$ its cost
is strictly smaller than those of A, C and D.
\end{proof}

For example, the weight at length five gives
$F_5(t)=\min(138+3t,139+2t)$.
The four displayed constructions each have a weight vector at which
they are uniquely cheapest among the four. For A, C and D raise the
weight at $5,14,21$, respectively, from one to $3/2$. For B raise
the weight at ten to three. Each of these four minima is global.

\subsection{Bounds for arbitrary nonnegative weights}
\begin{theorem}\label{general}
Let $\wt$ be any nonnegative weight vector.
The minimum for the sets admitting a step as in Lemma~\ref{rigid}
is exactly $U_w$. For unrestricted sets put
\[
 \Psi_{\wt}(x_2,\ldots,x_k)=W_{1:31}+W_{2:31}
             +\sum_{j=2}^k W_{x_j+1:31},
\quad
 M_{\wt}(c,m)=\min_{\substack{0\le z_j\le c_j,\ z_j\in\Z\\ \sum z_j=m}}
                \Psi_{\wt}(c-z).
\]
Then
\begin{align}
 \min\big\{ V+A_w,\ M_{\wt}((4,10,14,21),5),\
   &M_{\wt}((4,11,16,21,26),6),\nonumber\\[-2pt]
   &\Psi_{\wt}(4,11,15,19,23,27)\big\}
        \ \le\ \OPT(\wt)\ \le\ U_w .\label{generalbound}
\end{align}
Any equality of the two explicit bounds determines the optimum, with
an attaining set given by a minimizing row of \eqref{cost}.
\end{theorem}
\begin{proof}
All four constructions have the separation property, and E has
componentwise larger or equal peaks than C. Lemma~\ref{rigid} proves
the restricted formula and the unrestricted upper bound.
If $P(5)=2$, the cost is $V+A_w$. Otherwise $s_2\le4$. For
$\lambda=6,7$, Theorem~\ref{main} forces a total loss from the
respective caps of at least $49-44=5$ or $78-72=6$. Choose $z$ bounded
by those coordinate losses and with the stated sum. For example, take successive entries of $z$ equal to the smaller
of the available loss and the still required sum. The argument
of $\Psi_{\wt}$ need not be a threshold vector of a realizable profile.
The function $\Psi_{\wt}$ is nonincreasing in each coordinate. Thus replacing the thresholds by
$c-z$ can only decrease the cost in \eqref{positions}. For $\lambda\ge8$
retain the first seven thresholds, bounding $s_2$ by four, $s_3$ by
eleven and $s_j$ for $4\le j\le7$ by $\floor{31j/8}$. All discarded
terms are nonnegative. This proves \eqref{generalbound}.
\end{proof}

One can use the individual threshold exclusions as well.
For $\lambda=6,7$ let $\mathcal Q_\lambda$ be the tuples retained in
Section~\ref{reduction} of Appendix~\ref{app:stability}, taking the
largest permissible last coordinate $z$ for each quadruple.
A last entry of $31$ contributes zero for $\lambda=6$. Write
$\mathbf s^+=(4,11,15,19,23,27)$ and put
\begin{equation}\label{lower}
 B(\wt)=\min\left\{C_{\rm A},\Psi_{\wt}(\mathbf s^+),
       \min_{x\in\mathcal Q_6\cup\mathcal Q_7}\Psi_{\wt}(x)\right\}.
\end{equation}
Then $B(\wt)\le\OPT(\wt)\le U_w$ by the same monotonicity of
$\Psi_{\wt}$. In particular, $B(\wt)=U_w$ certifies the exact optimum.
Since the true single-window minima are bounded above by $b(L)$,
\[
              \gap(\wt)\ge\max(0,B(\wt)-V).
\]
\subsection{An explicit sufficient region allowing zero weights}
For $Y\in\mathcal Y$ and $k=6,7,8$ define
\[
 G_{Y,k}=\bigcup_{j=2}^5[t_j^Y+1,c^{(k)}_j],\qquad
 c^{(6)}=(4,10,14,21),\
 c^{(7)}=(4,11,16,21),\
 c^{(8)}=(4,11,15,19).
\]
These vectors are indexed from two. Empty intervals contribute nothing.
Let $m\ge0$ satisfy
\begin{equation}\label{av}
 W_{a:t_j^Y}\ge m(t_j^Y-a+1)
 \quad(Y\in\mathcal Y,\quad 2\le j\le5,\quad j+1\le a\le t_j^Y).
\end{equation}
For example $m=\min_{3\le L\le21} w_L$ suffices. Put
\[
 E_{Y,k}=\sum_{L\in G_{Y,k}}(w_L-2m)_+,\qquad
 \zeta_7=\min_{6\le z\le26}\{ W_{z+1:31}-(31-z)m\},\qquad
 \zeta_8=W_{24:31}+W_{28:31}-10m .
\]
\begin{theorem}\label{region}
With the preceding notation,
\begin{equation}\label{explicit}
 \OPT(\wt)\ \ge\
 \min\left\{
 \min_{Y\in\mathcal Y}(C_Y-E_{Y,6}),\
 \min_{Y\in\mathcal Y}(C_Y+\zeta_7-E_{Y,7}),\
 C_{\rm C}+\zeta_8-E_{{\rm C},8}
 \right\}.
\end{equation}
In particular, $\OPT(\wt)=\min_{Y\in\mathcal Y} C_Y$ if $\zeta_7,\zeta_8\ge0$
and $w_L\le2m$ for all
\[
 L\in\{4,7,8,9,10,11,14,15,16,18,19,20,21\}.
\]
\end{theorem}
\begin{proof}
Profile A already suffices when $P(5)=2$. Otherwise first take $\lambda=6$
or $7$ and a row minimizing $g_Y$ in \eqref{gain}. Each interval where
$s_j>t_j^Y$ saves at most $2m$ per position plus its contribution
to $E_{Y,\lambda}$. For fixed $Y$ the four possible saving intervals are
disjoint, by the displayed caps. The opposite intervals end at $t_j^Y$
and cost at least $m$ per position on average by \eqref{av}. When
$\lambda=7$ the additional loss interval $[s_6+1,31]$ contributes at least
$(31-s_6)m+\zeta_7$. By \eqref{positions} and \eqref{gain}, the saving intervals have
total length $g_Y$, and the loss intervals, including the extra
interval for $\lambda=7$, have total length $\sigma+g_Y$.
The resulting lower bound on cost minus $C_Y$ is
$m(\sigma+g_Y)-2mg_Y-E_{Y,\lambda}$ plus $\zeta_7$ if present.
Apply stability to $g_Y$.
For $\lambda\ge8$ compare $\mathbf s^+$ to C. Its first four entries save five
units and incur no loss, and its last two entries cost
$W_{24:31}+W_{28:31}$. This proves the last term. The union of
the displayed gain sets over all $Y,k$ gives the specified lengths.
\end{proof}
For instance, let $w_L=1$ on $[3,21]$, take $w_{31}=10$ and put
all other weights zero. Then $m=1$, $\zeta_7=0$, $\zeta_8=10$ and the
optimum is $141-1-2-60+60=138$. The first two weights can vary arbitrarily, adding $w_1+2w_2$ to this optimum.
\subsection{Increasing the weights at the three open lengths}\label{sec:openweights}
In this subsection $\mathcal T$ denotes the total $\sum_{L=1}^{31}P(L)$. Here and in
Appendix~\ref{ap:weights} let $\mathcal A_i$ denote the class defined by the corresponding cap
\[
 \mathcal A_{11}:\ P(11)\le3,\quad
 \mathcal A_{15}:\ P(15)\le4,\quad
 \mathcal A_{16}:\ P(16)\le4 .
\]
By monotonicity $\mathcal A_{16}\subseteq\mathcal A_{15}$.

\begin{corollary}\label{bump}
Every set satisfies
\begin{equation}\label{jointcaps}
 P(11)+P(16)\ge8,\quad
 \mathcal A_{11}\Longrightarrow \mathcal T\ge148,\quad
 \mathcal A_{15}\Longrightarrow \mathcal T\ge147.
\end{equation}
For weights $w_L=1$ except $w_{11}=1+x$, $w_{15}=1+y$,
$w_{16}=1+z$ with $x,y,z\ge0$, we have
\[
 \boxed{\quad x+y\le7,\quad y+z\le6
 \quad\Longrightarrow\quad \OPT(\wt)=141+4x+5y+5z .\quad}
\]
Each of A, C and D attains equality throughout this region.
\end{corollary}
\begin{proof}
Appendix~\ref{ap:weights} proves \eqref{jointcaps} by counting
pairs and triples of hits and applying \eqref{positions}. In
particular, the caps in $\mathcal A_{11}$ and $\mathcal A_{16}$ cannot
hold on a common set. Under $\mathcal A_{11}$ the saving on the
extra terms relative to $4x+5y+5z$ is at most $x+y$ by
Theorem~\ref{th:five}. Outside $\mathcal A_{11}$ the saving is at
most $y+z$ under $\mathcal A_{15}$ and at most zero otherwise.
In every case $\mathcal T-141$ covers the saving. The three stated
rows have $\mathcal T=141$ and $(P(11),P(15),P(16))=(4,5,5)$.
\end{proof}
For instance $(x,y,z)=(7,0,6)$ gives the exact minimum $199$.
The first inequality in \eqref{jointcaps} excludes a pair of
values. Its interpretation as incompatibility of \emph{true}
minima would require proving the two separate attainments.

\paragraph{The remaining cases for arbitrary increments.}
Write $F(x,y,z)$ for the minimum in Corollary~\ref{bump}, now for
all $x,y,z\ge0$. For a three-digit string $ijk$ let $\tau_{ijk}$
be the least $\mathcal T-141$ among sets with
$(P(11),P(15),P(16))=(i,j,k)$, with the value $+\infty$ for
an empty class. Then
\begin{align*}
 141+4x+5y+5z-F(x,y,z)
 =\max\big\{&0,\ x+y-\tau_{345},\ y+z-\tau_{444},\ y-\tau_{445},\\
 &x-\tau_{355},\ x-z-\tau_{356},\ x-y-z-\tau_{366}\big\}.
\end{align*}
Indeed, under $\mathcal A_{11}$ we have $P(5)\le P(11)\le3$,
so $P(16)\le P(11)+P(5)\le6$. Equation~\eqref{jointcaps} gives
$P(16)\ge5$. Since $P(15)\ge4$ and
$P(15)\le P(16)\le P(15)+1$ by \eqref{eq:windowops},
the only possibilities are $345,355,356,366$. Under
$\mathcal A_{15}$ outside $\mathcal A_{11}$ we have $P(11)=P(15)=4$ and
$P(16)\le5$. The other sets cannot lower the cost of the construction.
This proves the formula. By \eqref{jointcaps}, the four costs
whose indices start with three are at least seven. The other two
are at least six.
In particular $\mathcal A_{16}$ is possible precisely when $\tau_{444}$
is finite. Feasibility of a string in this formula is still a condition
on four actual words.

\paragraph{A finite test using positive weights only.}
For $i\in\mathcal E$ let $\tau_i$ be the minimum of
$\sum_L P(L)-141$ subject to $P(i)=b(i)-1$, taking $\tau_i=+\infty$
if no such set exists. For $t\ge1$ split into the cases $P(i)\ge b(i)$ and $P(i)=b(i)-1$. This gives
\begin{equation}\label{switch}
 F_i(t)=141+(t-1)b(i)-\big(t-1-\tau_i\big)_+ ,
\end{equation}
with the last term interpreted as zero for an empty class.
Indeed a row of total $141$ attains $b(i)$, and the entire second
class saves exactly $t-1$ on the increment in weight.
The proof of Corollary~\ref{bump} gives the lower limits below.
If $\tau_i$ is finite, it also satisfies the upper limits shown.
\[
\begin{array}{c|ccc}
 i&11&15&16\\\hline
 \text{lower limit for }\tau_i&7&6&6\\
 \text{upper limit if finite}&23&35&19\\
 t_i&25&37&21
\end{array}
\]
For the upper limits put $k=b(i)-1$. If $P(i)=k$, averaging and
partition into blocks of length $i$ give
\[
 P(L)\le\min\left\{\floor{31k/i},
 k\floor{L/i}+\min(k,L\bmod i)\right\}.
\]
The sums of these upper bounds are $164,176,160$, respectively.
Consequently $\hs(i)=b(i)$ if and only if
$F_i(t_i)=141+(t_i-1)b(i)$. These tests reduce the three unknown
minima to three specific strictly positive weight vectors. They do
not assert equality at those vectors.

\subsection{Exact formulas on selected supports}
The following simpler estimate often gives equality without either
finite minimum in \eqref{generalbound}. Put
\[
       \rho=(w_{11}+w_{15}+w_{16}-W_{27:31})_+ .
\]
Then
\begin{equation}\label{rho}
                 \OPT(\wt)\ge V+\min(A_w,w_5-\rho).
\end{equation}
Indeed, if the profile differs from A, Lemma~\ref{rigid} gives $P(5)\ge3$, costing at least $w_5$ above the baseline at length five. When $\lambda=6$ there is no saving
relative to $b$. When $\lambda\ge7$, the only possible savings are at the
three unresolved lengths, and $P(L)\ge7$ for $27\le L\le31$ by
averaging. In particular A attains the unrestricted optimum whenever
$w_5\ge A_w+\rho$.
\paragraph{Arbitrary weights on specified supports.}
If $\rho=0$, equality in \eqref{rho} also holds when one of
$B_w,C_w,D_w$ equals $w_5$. In particular, with $[i,j]$ denoting
integer lengths, the following rows allow arbitrary nonnegative
weights on their supports. In each row take the cheaper of the two indicated constructions. Both attain equality in case of a tie.
\begin{center}
\normalsize
\begin{tabular}{@{}llc@{}}
\toprule
Allowed support & $\OPT(\wt)-V$ & Candidate rows\\
\midrule
$[1,10]\cup\{12,17\}\cup[22,31]$ & $\min(w_5,w_{10})$ & A,B\\
$[1,6]\cup\{12,13\}\cup[17,31]$ & $\min(w_5,W_{18:21})$ & A,D\\
$[1,3]\cup[5,8]\cup[12,14]\cup[17,19]\cup[22,31]$
 & $\min(w_5,w_{14}+W_{18:19})$ & A,C\\
\bottomrule
\end{tabular}
\end{center}
Each support may be enlarged by $\mathcal E$ provided $\rho=0$. In addition,
if A, C or D attains the minimum for $\wt$, it also attains the minimum
for $\wt+\xi\mathbf1$ for every $\xi\ge0$, and
\[
       \OPT(\wt+\xi\mathbf1)=\OPT(\wt)+141\xi .
\]
This follows by adding the two lower bounds and using the common
minimizer. In particular the last two rows yield formulas for strictly
positive weights on all 31 lengths.

\paragraph{Larger supports.}
Combining Propositions~\ref{trade} and~\ref{prop:newmixed} with
\eqref{jointcaps}, we may replace $\rho$ in \eqref{rho} by
\[
\begin{aligned}
 \rho'=\max\big\{&0,\ w_{15}-W_{27:31},\
 w_{15}+w_{16}-W_{26:31},\\
 &w_{11}-W_{20:21}-W_{26:31},\
 w_{11}+w_{15}-W_{20:21}-W_{24:31}\big\}.
\end{aligned}
\]
Indeed, a saving at $11$ rules out a saving at $16$ and forces
losses at $20,21$ and from $26$ onwards. A simultaneous saving
at $15$ moves the latter losses back to $24$. Without a saving
at $11$, a saving at $16$ requires losses from $26$ onwards.
A saving only at $15$ requires $\lambda\ge7$, forcing losses from $27$
onwards. Thus each of the three supports above can be enlarged
by $\mathcal E$ whenever $\rho'=0$.
For example, for $u,v\ge0$ and $t\ge\max(u,v)$,
\[
 \boxed{\min_{\cS}\{u\ph{11}+v\ph{16}+t\ph{26}\}=4u+5v+6t.}
\]
Here $\rho'=0$, and all four constructions attain the right side.

\section{Optimality on small collections of windows}\label{local}
The weighted results describe when one of the four constructions
is optimal for a prescribed objective. We now fix a construction and
look for short lists of lengths on which it is optimal. In particular, one can ask for each length $L$ how small a
collection $I$ containing $L$ suffices for a given set to attain
$\OPT(\mathbf1_I)$. The singleton case is ordinary single-window optimality.
For a pair, the two lengths must be distinct and both weights are one.

\begin{theorem}[Small collections for two quinary sets]\label{localD}
The sets A and D of Section~\ref{constr} both minimize the sum over
all $31$ lengths. For every length $L$ there is a set of lengths $I$
containing $L$ on which A attains $\OPT(\mathbf1_I)$ with $|I|\le2$.
For D, one can take $|I|\le2$ at $29$ lengths, $|I|=3$ at length $14$
and $|I|=4$ at length $7$.
\end{theorem}
\begin{proof}
The following table gives a choice of $I$ at each length where the
individual minimum is unknown or the indicated set exceeds it.
At the other $22$ lengths in each case take $I=\{L\}$.
\begin{center}
\begin{tabular}{@{}cccl@{}}
\toprule
Set & $L$ & $I$ & $\OPT(\mathbf1_I)$\\
\midrule
A & $10,14,18,19,20,21$ & $\{5,L\}$ & $3+b(L)$\\
A, D & $11$ & $\{11,26\}$ & $10$\\
A, D & $15$ & $\{15,27\}$ & $11$\\
A, D & $16$ & $\{16,26\}$ & $11$\\
D & $5$ & $\{5,21\}$ & $8$\\
D & $8,9,10$ & $\{L,21\}$ & $9$\\
D & $14$ & $\{14,21,31\}$ & $16$\\
D & $7$ & $\{4,7,21,31\}$ & $17$\\
\bottomrule
\end{tabular}
\end{center}
For pairs involving length five use \eqref{eq:qjoint}. For $11,16$ use
Proposition~\ref{trade}. At $15$, either $\lambda=6$ and $P(15)\ge5$ or
$\lambda\ge7$ and $P(27)\ge7$, while $P(15)\ge4$ always. For lengths
$8$ through $10$ in D use Proposition~\ref{pair821}.

In the last two rows, the sum of the separate minima is one below the
claimed value. Attaining it would force $\lambda=6$, and therefore $R=6$
for every comparison and $\E J_t=1$ at every nonzero distance. In the penultimate
row we would have $s_4\ge14$ and $s_5\ge21$. In the last row we
would have $s_2\ge4$, $s_3\ge7$ and $s_5\ge21$. Both possibilities
are excluded by Lemma~\ref{twosix}.
The displayed profiles of A and D give all the asserted equalities.
\end{proof}

The collection sizes above are sufficient. Whether D admits a pair
at each of $7,14$ remains open here. One reason that length seven is
different can already be seen in the projection relaxation of
Section~\ref{sec:sharp}. Choose one of the following cyclic gap lists
uniformly and apply a uniform rotation to its six-hit word.
\[
\begin{array}{cc}
 (9,6,5,8,1,2)&(10,6,8,4,2,1)\\
 (10,9,4,1,2,5)&(10,9,4,2,1,5)\\
 \multicolumn{2}{c}{(10,10,4,4,1,2)} .
\end{array}
\]
Every list has $d_3\ge7$ and $d_5\ge21$. Counting distances by
\eqref{tablecalc} gives a total of five occurrences of each
$t=1,\ldots,15$ across the five lists. Hence $\E J_t=1$ and
$\E R=6$. These suffice for \eqref{eq:proj} since $124<5^3$.
The distribution permits $P(7)\le3$ and $P(21)\le5$ together.
This particular distribution cannot come from four words.
The five lists are distinct up to cyclic rotation and each would
have probability $1/5$. The $\binom{124}{2}$ unordered comparisons
split into $246$ translation orbits of length $31$, each giving
one cyclic gap list. Since $5\nmid246$, the specified probabilities
are impossible. This leaves open whether a different distribution
from actual words satisfies the two caps.

\subsection{A weighted formula with three competing constructions}
The small collections give another exact region in the weight space.
\begin{corollary}\label{cone}
Suppose $w_{13}=w_{14}=w_{18}=w_{19}=w_{20}=0$, with all other
weights nonnegative. If
\[
 w_4\ge w_7,\qquad W_{27:31}\ge w_7+w_{11}+w_{15}+w_{16},
\]
then
\begin{equation}\label{eq:cone}
 \boxed{\OPT(\wt)=V+\min\{w_{21}+\min(w_5,w_{10}),\ w_5+W_{7:10}\}.}
\end{equation}
The three linear costs are attained by A, B and D.
\end{corollary}
\begin{proof}
When $\lambda\ge7$, the excess at $27$ through $31$ covers any savings at
$11,15,16$ and leaves at least $w_7$. For $\lambda=6$ there are no savings.
If $P(21)\ge6$, the conflict at $5,10$ therefore forces an excess of at
least $w_{21}+\min(w_5,w_{10})$. Otherwise $P(21)=5$, so $P(5)\ge3$
and $P(8),P(9),P(10)\ge4$. For $\lambda=6$, Lemma~\ref{twosix} with $s_5=21$ forces $P(4)\ge3$ or $P(7)\ge4$, costing at least $w_7$.
For $\lambda\ge7$ the same amount was already available. This gives the second
cost. Substituting the weights into \eqref{cost} proves equality.
\end{proof}

\subsection{Consequences for short sums}
The following additional minima all have witness B. Each row denotes
the minimum sum over the indicated lengths.
\begin{center}
\begin{tabular}{@{}lc@{}}\toprule
Lengths & Minimum\\\midrule
$3,15,26$ & 13\\
$L,15,26\quad(6\le L\le10)$ &14\\
$4,16,25$ &13\\
$L,16,25\quad(7\le L\le10)$ &14\\
$11,15,24,27$ &21\\
$11,16,23,26$ &21\\\bottomrule
\end{tabular}
\end{center}
The first four follow from Proposition~\ref{prop:newmixed} and
monotonicity. In the fifth, a saving at either $11$ or $15$ forces
$\lambda\ge7$ and hence $P(27)\ge7$. Saving at both also forces
$P(24)\ge7$. In the last row \eqref{jointcaps} permits at most
one saving, which costs a unit at $26$ by Proposition~\ref{trade}.
Substituting B proves equality.

\begin{corollary}\label{cor:elevencost}
For the quinary parameters the following minima are attained by D.
\begin{align*}
 \min(P(4)+P(11)+P(19)) &=11,\\
 \min(P(11)+P(L)+P(U)) &=15
 \qquad(18\le L\le21,\ 24\le U\le31),\\
 \min(P(11)+P(19)+P(23))&=15.
\end{align*}
\end{corollary}
\begin{proof}
Use the single-window bounds $P(4)\ge2$, $P(11)\ge3$,
$P(18)\ge5$, $P(23)\ge6$. Theorem~\ref{th:elevencost}
forces a unit increase in at least one term of each sum.
In the middle line, $\lambda=8$ implies $P(U)\ge7$ by averaging.
Substitution of the profile of D gives equality.
\end{proof}

Row F0 of Lemma~\ref{exclude} gives another exact weighted equality. For
$u,v,w\ge0$ and $w\ge\min(u,v)$,
\[
 \min_{\cS}\big(u\ph{9}+v\ph{14}+w\ph{31}\big)
       =3u+4v+6w+\min(u,v).
\]
Indeed, $P(9)=3$ and $P(14)=4$ would give $s_3\ge9$, $s_4\ge14$,
and $s_5\ge15$. F0 forces $\lambda\ge7$. The two other alternatives cost
at least $u$ or $v$, and C and A attain these two costs.

\subsection{When do four constructions suffice for every weight vector?}\label{sec:nine}
The preceding examples leave a converse question. Could some
nonnegative weights make a fifth profile strictly cheaper than
A through D? The next criterion reduces this question to nine
explicit feasibility tests.
\begin{proposition}\label{criterion}
The identity $\OPT(\wt)=U_w$ holds for every nonnegative weight
vector on unrestricted sets if and only if no set satisfies any one
of the following nine conditions. Conditions on the same line within
a numbered entry are simultaneous.
\begin{equation}\label{nine}
\begin{array}{rl@{\qquad}rl}
 (1)&s_3\ge11 & (2)&s_4\ge15\\
 (3)&s_2\ge4,\ s_4\ge14 & (4)&s_2\ge4,\ s_3\ge7,\ s_5\ge18\\
 (5)&s_3\ge7,\ s_5\ge20 & (6)&s_3\ge9,\ s_5\ge18\\
 (7)&s_3\ge9,\ s_4\ge14 & (8)&s_3\ge10,\ s_4\ge13\\
 (9)&s_4\ge14,\ s_5\ge20 .
\end{array}
\end{equation}
\end{proposition}
\begin{proof}
If an entry holds, put unit weight on the lengths appearing on its
right-hand sides, zero elsewhere. For every listed inequality
$s_j\ge L$ the set has $P(L)\le j$. In (1) and (2), $j=b(L)-1$,
so each of A through D costs at least one more. In (3)--(9), each
$j=b(L)$, and each of A through D exceeds at least one of these
values by \eqref{cost}.
Thus the optimum is strictly below $U_w$.

Conversely suppose the nine entries are impossible. For $s_2\ge5$
use Lemma~\ref{rigid}. Otherwise $s_2\le4$, $s_3\le10$,
$s_4\le14$, $s_5\le21$. It suffices to dominate the four thresholds
coordinatewise from above by one of the constructed rows, since that
row has $\lambda=6$.
If $s_3=10$, exclusions (8) and (6) give $s_4\le12,s_5\le17$, so use B.
If $s_3=9$, use (7) and (6) to obtain A.
For $s_3\le8$ and $s_4=14$, exclusions (3) and (9) give C.
There remains $s_3\le8$, $s_4\le13$. Use A for $s_5\le17$
and D for $s_3\le6$. In the remaining case (4) and (5) force
$s_2\le3$ and $s_5\le19$, giving C. This proves the assertion.
\end{proof}
The proposition is a reduction. The two single-window exclusions and
the seven mixed exclusions in \eqref{nine} have not been established
here for unrestricted sets. In particular, the exact sum for unit
weights does not settle the four-term formula.

\section{Moment and transition constraints on window peaks}\label{sec:moments}
The first two tests in \eqref{nine} ask whether $P(11)\le3$ or
$P(15)\le4$ is possible. The stronger cap $P(16)\le4$ implies
the second and deserves a separate test. In each case we now
ask how far a possible witness must be from the class $\lambda=6$.

We first count comparisons in the full set and in each of its
three-word subsets. We then retain the symbols at specified
positions. The same four words must produce all the resulting
tables. For the general joint bound, Sections~\ref{sec:slide}
and~\ref{sec:cuts} may be read together after the definition of
$B_s$ in Section~\ref{sec:lags}. Section~\ref{sec:propagate}
between them is a quinary application.

\subsection{Necessary frequency of large full-period correlations}
Simultaneous translation acts freely on unordered pairs of distinct
labels. A nonidentity translation has odd prime order $31$ and
cannot exchange the two labels or fix either one. Each of the
$\binom{124}{2}/31=246$ orbits therefore has $31$ comparisons.
Their coincidence words are translates with the same hit count
$R$. For any statistic invariant under translation and exchange
of labels, its mean over the ordered pairs of Section~\ref{sec:setup}
equals its mean over these $246$ orbits. We use $\nu_b$ for symbol
totals as in \eqref{mom}, and $n_j$ for orbit frequencies. Put
\[
 n_j=\#\{R=j\},\qquad e=\sum_j (j-6)n_j=246\eta,\qquad
 X=\sum_j(j-6)^2 n_j.
\]
Here $e$ measures the excess in the sum of the hit counts and $X$ measures their squared deviation from six. Both are integers, $e\ge0$, and $X\equiv e\pmod 2$.
\begin{proposition}\label{prop:newfreq}
The following inequalities are necessary.
\[
\begin{array}{c|c|c}
 &\text{large correlations}&\text{second moments}\\\hline
 P(15)\le4 & 845n_7+2270n_8\ge 24600+1431e &145X\ge12300+438e\\
 P(16)\le4 & 995n_7\ge 73800+1531e &170X\ge36900+438e
\end{array}
\]
In particular, $P(15)\le4$ requires $n_7+n_8\ge11$ and $X\ge86$,
with $n_7\ge30$ if $n_8=0$. The stronger condition $P(16)\le4$
forces $n_8=0$, $n_7\ge75$ and $X\ge218$.
\end{proposition}
\subsection{A second-moment obstruction at length eleven}
Use $e,X,n_j$ defined above. In particular,
$X$ is the sum of squared deviations from six over the $246$ orbits.
\begin{proposition}\label{energy}
If $P(11)\le3$, then
\[
 575 X\ge184500+2759e,\qquad
 375 n_7+660 n_8\ge24600+481e .
\]
In particular $X\ge322$, $n_7+n_8\ge38$, and if $\lambda=7$ then
$n_7\ge66$.
\end{proposition}

The proofs of Propositions~\ref{prop:newfreq} and~\ref{energy}
are given in Appendix~\ref{app:mom}.
Write $N_7$ for the number of orbits with $R=7$ comparing distinct words.
The estimate for $N_7$ below uses the distinction between autocorrelation
and cross-correlation orbits.
\[
\begin{array}{c|c|l}
\text{Condition}&\text{Second moment}&\text{Further requirements}\\\hline
 P(11)\le3& X\ge368& n_7+n_8\ge44\\
 P(15)\le4& X\ge126& n_7+n_8\ge23,\quad 246-n_6\ge34\\
 P(16)\le4& X\ge220& n_7\ge75,\quad N_7\ge29
\end{array}
\]
Theorems~\ref{new:fifteen} and~\ref{new:sixteen} in
Appendix~\ref{app:analytic} give direct counting proofs for the
last two rows, with $124$ in place of $126$ in the second row.
Appendix~\ref{ap:weights} proves the first row, the improvement
to $126$, and $X\ge604$ when the first two conditions hold together.
For $n_7\ge75$ use Proposition~\ref{prop:newfreq}.

Thus if we restrict to sets with $X<126$, all $31$ separate minima
are $b(L)$, since the four constructions have $X=0$. None of these
necessary conditions decides the existence of a set improving a
single open length.

\subsection{Restrictions after deleting any one sequence}

A large value of $X$ could in principle come entirely from comparisons
involving a single word. To rule this out, delete a word and retain
the $3\cdot15+3\cdot31=138$ orbits in the remaining triple $\cT$.
Denote their squared deviation by $X_{\cT}$ and their hit frequencies
by $n_j(\cT)$. No peak can increase on deletion.

\begin{theorem}[Three-word restrictions]\label{loc:main}
For any three quinary sequences of period $31$ the following
implications hold.
\[
\begin{array}{c|l}
\toprule
\text{Condition on }\cT&\text{Necessary orbit counts in }\cT\\\midrule
P_{\cT}(11)\le3&X_{\cT}\ge4\\
P_{\cT}(15)\le4&X_{\cT}\ge2\\
P_{\cT}(16)\le4&X_{\cT}\ge12,\qquad n_7(\cT)\ge1\\\bottomrule
\end{array}
\]
In particular, if $\cS$ satisfies one of these peak constraints,
the corresponding conclusion holds in each of its four triples.
\end{theorem}

Appendix~\ref{app:triples} proves Theorem~\ref{loc:main} using the
rank of the matrix of $93$ shifted labels and the integer margins of
its two-column tables. Applying it to each deletion gives the
following restrictions on the full set.

\begin{corollary}\label{loc:global}
For word $i$ let $a_i$ be the sum of $(R-6)^2$ on its $15$
autocorrelation orbits. Let $c_{ij}$ be the analogous sum on the
$31$ cross-correlation orbits of words $i,j$. Under the three
respective constraints on $\cS$ in Theorem~\ref{loc:main}, put
$B=4,2,12$, respectively. Then
\[
 a_i+a_j+a_k+c_{ij}+c_{ik}+c_{jk}\ge B
 \qquad(0\le i<j<k\le3).
\]
For $P(16)\le4$ these four inequalities also hold with
$(R-6)^2$ replaced by $[R=7]$ and $B=1$. In particular, no
single word can be incident with every seven-hit orbit.
\end{corollary}
\begin{proof}
The left side is the sum over exactly the orbits of the indicated
triple. For the last assertion delete the proposed common word.
\end{proof}

Each autocorrelation orbit occurs in three triples and each
cross-correlation orbit in two. The four separate inequalities in
Corollary~\ref{loc:global} constrain the distribution of deviations
even when the total $X$ is large.

There is also a restriction on the shape of the hit sets across
the six unordered word pairs. Recall that $N_7$ counts only the
seven-hit cross-correlation orbits.

\begin{theorem}[Two types of cross-correlation orbit]\label{loc:jointth}
Among the $186$ cross-correlation orbits let $C_4$ count those whose
entire hit set consists of four cyclically consecutive positions.
Then
\[
             P(16)\le4\quad\Longrightarrow\quad
             \boxed{189N_7+20C_4\ge6076.}
\]
In particular, the lower bounds on $C_4$ at $N_7=29,30,31,32$
are $30,21,11,2$, respectively.
\end{theorem}
The proof in Appendix~\ref{app:analytic} strengthens the estimate
$N_7\ge29$ by keeping track of the four-hit orbits that fail to
have this particular form.

\subsection{How many symbols must be changed?}
For $\cS=\{X_0,\ldots,X_3\}$ define its distance to the class
$\lambda=6$ by
\[
 \min_{\substack{\{Y_0,\ldots,Y_3\}\\P_{\{Y_0,\ldots,Y_3\}}(31)=6}}
 \ \min_{\pi\in S_4}\sum_{i=0}^3 d_{\rm H}(X_i,Y_{\pi(i)}).
\]
Here the first minimum runs over four distinct quinary sequences
of length $31$, $S_4$ permutes their four indices, and $d_{\rm H}$
is ordinary Hamming distance. This counts single-symbol replacements.
The minimum is invariant under reordering and independent cyclic
shifts of the input words whenever they remain distinct. Indeed,
apply the same shifts to the paired target words. Their shifted labels
are merely permuted, and no two target words can be cyclic shifts of
one another since the target has $\lambda=6<31$.

\begin{corollary}[Distance from full-period minimizers]\label{edits}
Among sets at distance at most $j$ from the class $\lambda=6$,
the single-window minima at the indicated radii are as follows.
\[
\begin{array}{c|ccc}
 L&11&15&16\\\hline
 j&3&2&3\\
 \text{minimum of }P(L)&4&5&5
\end{array}
\]
Consequently all $31$ single-window minima within radius two are
$b(L)$. The same statement holds in the class of sets obtained by
replacing at most one entire word of any full-period minimizer.
\end{corollary}

The one-word conclusion follows directly from Theorem~\ref{loc:main}.
Every orbit of the original minimizer has $R=6$ since $e\ge0$ and
$R\le6$. Replacing one word leaves a triple with $X_{\cT}=0$.
Appendix~\ref{app:triples} proves the bounds for changes spread over
several words. In both classes the constructions in Section~\ref{constr} give the upper bounds,
and Theorem~\ref{th:five} settles the other $28$ lengths. Each minimum is
taken separately, so the incompatibility in \eqref{eq:first} persists.

For a concrete example, replace the initial zero of the first word of
A by $2$ or $3$. At the center of this edit the original word is
\[
 \texttt{0011313304203014101244413412331}.
\]
For $1\le i\le15$, no pair of positions $i,-i$ has both symbols zero or
both symbols two. Exactly one such pair has both symbols three,
at $i=7$. No symmetric pair has symbols $0,2$ or $0,3$ in either
order. The edit toggles $23+25=48$ pairs. The resulting $(\lambda,X)$
are therefore $(7,48)$ and $(8,50)$, respectively. Both sets lie
outside the class of full-period minimizers.

\subsection{How the four words constrain all 246 orbits}\label{sec:lags}

The full-period hit counts cannot be assigned independently to the word pairs
and lags. We first record an identity for arbitrary parameters.
Let $\cS=\{X_0,\ldots,X_{M-1}\}$ be an $(N,M;q)$-FHS set. For each
$s\in\Z_N$ form its periodic Hamming correlation matrix and its
transition table,
\[
 \mathsf R_s(i,j)=H_{X_i,X_j}(s),\qquad
 B_s(a,b)=\sum_{i,p}[X_i(p)=a,\ X_i(p+s)=b].
\]
Here $a,b\in F$, $0\le i,j<M$ and $p\in\Z_N$. In particular,
$\mathsf R_0(i,i)=N$, although these diagonal entries are excluded
from $\ph{N}$. The second matrix appears in \eqref{mom}. Write
$J^{(k)}$ for the all-ones matrix of size $k$ and put
$\Pi=I_q-J^{(q)}/q$. Use the entrywise inner product and its norm.

\begin{proposition}\label{lag}
For every lag $h$,
\begin{equation}\label{lag0}
 \sum_s\langle \mathsf R_s,\mathsf R_{s+h}\rangle
 =\sum_s\langle B_s,B_{s+h}\rangle .
\end{equation}
Let $\mathsf Y_s=\mathsf R_s-\xi[s=0]I_M$ and
$\mathsf D_s=B_s-\xi[s=0]\Pi$ for any real $\xi$. Then
\begin{align*}
 &\sum_s\|\mathsf Y_{s+h}-\mathsf Y_s\|^2
 -\sum_s\|\mathsf D_{s+h}-\mathsf D_s\|^2\\
 &\hspace{35mm}=2\xi^2(M-q+1)[h\ne0].
\end{align*}
\end{proposition}
\begin{proof}
The left side of \eqref{lag0} counts $(i,j,p,p',s)$ satisfying
$X_i(p)=X_j(p+s)$ and $X_i(p')=X_j(p'+s+h)$.
Replace $p',s$ by $t=p'-p$ and $v=p+s$. The ordered symbols at
$p,p+t$ of word $i$ are now the ordered symbols at $v,v+t+h$
of word $j$. This is the right side. Taking differences uses
\eqref{lag0} at lags zero and $h$. The linear terms in $\xi$
cancel since $\operatorname{tr}\mathsf R_s=\operatorname{tr}B_s$
and every $B_s$ has total $MN$. The squared norms of $I_M$ and
$\Pi$ are $M$ and $q-1$, respectively, proving the formula.
\end{proof}

At $(31,4,5)$ the right side vanishes. Take $\xi=25$ and
subtract from $\mathsf Y_s$ and $\mathsf D_s$ the constant
matrices $6J^{(4)}$ and $\operatorname{diag}(\nu)-25\Pi$,
respectively. Denote the resulting matrices by $\widehat Y_s$
and $\widehat D_s$. Trivial comparisons now contribute zero
and each of the $246$ other orbits contributes twice, giving
$\sum_s\|\widehat Y_s\|^2=2X$.

Suppose $e=0$ and name the unique symbol of multiplicity $24$
by $\star$. Let $m_{i\star}$ count this symbol in word $i$.
For every $h$ we have
\begin{equation}\label{eq:wordlag}
 \sum_s\langle\widehat Y_s,\widehat Y_{s+h}\rangle
 =\sum_s\langle\widehat D_s,\widehat D_{s+h}\rangle
       -2\sum_i(m_{i\star}-6)^2 .
\end{equation}
Indeed $\widehat D_0=0$ and
$\widehat D_s=B_s-5J^{(5)}+E_{\star\star}$ for $s\ne0$,
where $E_{\star\star}$ is the single-entry matrix.
Thus $\|\widehat D_s\|^2=D_s+2(B_s(\star,\star)-4)$.
By \eqref{mom},
$\sum_{s\ne0}D_s=492(\E[R(R-1)]-30)=2X$.
Also $\sum_{s\ne0}(B_s(\star,\star)-4)=
\sum_i m_{i\star}(m_{i\star}-1)-120=\sum_i(m_{i\star}-6)^2$.
Expand the two equal sums of squared differences to get \eqref{eq:wordlag}.

For instance, put $E=\{s\ne0:D_s>0\}$. If $s\ne0$ and $D_s=0$,
the margins force the unique deficient cell to be
$(\star,\star)$, so $\widehat D_s=0$. For any $h\notin E-E$
the inner products on the right of \eqref{eq:wordlag} vanish.
If some $m_{i\star}\ne6$, the left side is therefore negative.
For each such $h$ there is an ordered word pair with correlations
on opposite sides of six at two shifts differing by $h$. The pair
may depend on $h$.

\paragraph{A local constraint on each word.}
A second identity works at each position of each individual word.
In this paragraph let $x,z$ denote phase labels and $x(u),z(u)$
the symbols of their rows at $u$. Fix $x$. For every $z\ne x$ let $I_z(u)$
be the indicator of equality with $x$ at $u$, write $r_z=\sum I_z$
and $m_r=\#\{z:r_z=r\}$. Define directly from the transition tables
\[
 \omega(u)=\sum_{t=1}^{30}B_t(x(u),x(u+t))-5\nu_{x(u)}-25.
\]
This uses the actual letters in $x$ along with tables common to all
four words. Counting the labels agreeing at both $u$ and $u+t$ gives
\begin{equation}\label{eq:local}
 \omega(u)=\sum_{z\ne x}(r_z-6)I_z(u).
\end{equation}
Indeed, among all $\nu_{x(u)}$ labels agreeing at $u$, the sum of
their correlations with $x$ is $\nu_{x(u)}+\sum_{t\ne0} B_t(x(u),x(u+t))$.
Subtract six per label and then remove the self-contribution 25.
For an $L$-window $I$ and cap $P(L)\le k$, this implies both inequalities
\[
 \sum_{u\in I}(\pm \omega(u))_+
 \le \sum_r (\pm(r-6))_+\,\min(k,r)\,m_r .
\]
Every fixed word has 30 other phases of itself
and 31 phases of each of the three other words. Each autocorrelation
orbit of that word occurs twice in the list of $r_z$ and each incident
cross orbit once.

Assume $P(15)\le4$. To isolate the comparisons with eight hits, define
\[
 \mathsf Lf(u)=\sum_{j=0}^{30}(-1)^j f(u-15j),\qquad
 g(u)=\sum_{z:\,r_z\ne8}(r_z-6)I_z(u).
\]
Then, for every position,
\begin{equation}\label{eq:dom}
 \mathsf L(\omega-g)(u)\ \in\
 4\{0,1,\ldots,B_{15}(x(u),x(u+15))-1\}.
\end{equation}
To prove this, the eight hits in any such comparison have four
opposite pairs in cyclic order. Each four-gap sum is at least 15
and its complement is at least 15, so each pair has a unique
orientation $(v,v+15)$. Count the pairs starting at $u$ across
all eight-hit neighbors by $c(u)$. Thus $\omega(u)-g(u)=2(c(u)+c(u-15))$.
Alternating summation on the odd cycle gives $4c(u)$, and the
two-letter cell contains at most $B_{15}(x(u),x(u+15))-1$ other labels.
This proves \eqref{eq:dom}.

For example, without specifying the comparisons with fewer than eight hits,
one still has the necessary test
\[
 \mathsf L\omega(u)\ge-\sum_{r\ne8}r|r-6|m_r .
\]
The analogous upper bound adds $4(B_{15}(x(u),x(u+15))-1)$ to
the positive error term. These restrictions involve individual positions of the same
four words. They give necessary tests on the arrangement of the
$246$ correlations even after their frequency distribution has been fixed.

\subsection{Two overlapping windows and four specified columns}\label{sec:slide}

We return briefly to arbitrary $(N,M,q)$. The two columns that
leave and enter a sliding window need not have independent
coincidence patterns. We quantify this restriction by fixing two
of the columns that stay in the window. The resulting inequality
uses peaks at three consecutive lengths. It also gives a test on
the entries of the original transition tables.

Put $T=MN$ and, for $m=qs+r$ with $0\le r<q$, write
\[
 u_q(m)=q\binom{s}{2}+rs .
\]
This is the least possible number of equal unordered pairs in a
column of $m$ symbols. For $3\le L<N$ and $2\le h\le L$, set
\[
 d_{L,h}(m)=(h-2)\binom m2-(L-2)u_q(m),\qquad
 c_{L,h}(m)=\bigl(u_q(m)-d_{L,h}(m)\bigr)_+ .
\]
We take $\binom{j}{2}=0$ for $j=0,1$.

\begin{theorem}[Four-column counts]\label{th:fourcounts}
Suppose $P(L)\le h$. For $1\le t<L$ every cell
$m=B_t(a,b)$ satisfies $d_{L,h}(m)\ge0$.
Let $\mathcal Q_L(i,t)$ count unordered pairs of distinct labels agreeing
in all four columns $0,i,i+t,L$, where $1\le i<i+t<L$.
Then
\begin{equation}\label{eq:slidecell}
 \mathcal Q_L(i,t)\ \ge\ \sum_{a,b\in F} c_{L,h}(B_t(a,b)).
\end{equation}
In particular, with
$k=\max\{0,\min\{P(L-1),h-1,P(L+1)-2\}\}$,
\begin{equation}\label{eq:slidesum}
 \sum_{t=1}^{L-2}(L-1-t)\sum_{a,b\in F}c_{L,h}(B_t(a,b))
 \ \le\ \binom{k}{2}\sum_{a,b\in F}\binom{B_L(a,b)}{2}.
\end{equation}
\end{theorem}
\begin{proof}
Take the labels with symbols $a,b$ in columns $i,i+t$.
Their number is $m=B_t(a,b)$ by translation. In either of the
windows $[0,L-1]$ and $[1,L]$, every pair in this cell has at
most $h-2$ further agreements. Every other column contributes
at least $u_q(m)$ equal pairs. The sum, over these pairs, of
the unused allowances in either window is thus between zero and
$d_{L,h}(m)$. The same one-window argument applies to $t=L-1$
by taking the two endpoints as the fixed columns.

A pair agreeing in column $0$ and disagreeing in column $L$
uses at least one unit of the unused allowance in the second
window. At least $u_q(m)$ pairs agree in column $0$, so at least
$c_{L,h}(m)$ agree in both outer columns. Summing over cells
proves \eqref{eq:slidecell}.

Now sum over the two interior columns. A pair agreeing in the
outer columns and having $j$ interior agreements contributes
$\binom j2$ times. The interior interval, either length-$L$
window, and the whole interval give $j\le P(L-1)$,
$j+1\le h$, and $j+2\le P(L+1)$, respectively. Counting pairs
in the two outer columns proves \eqref{eq:slidesum}.
\end{proof}

Fix two interior columns $1\le i<i+t<L$ shared by both windows.
For a cell of size $m\ge2$ with $d_{L,h}(m)=0$, the unused allowance
vanishes for each pair in each window. Thus every pair has exactly $h$ agreements in
both windows. The two outer columns therefore define identical
partitions of the cell into symbol classes. One column is obtained
from the other by a permutation of the alphabet on this cell.

\begin{corollary}[A parameter-only joint bound]\label{cor:slide}
For $3\le L<N$ put
\[
 C_{L,h}=\min\left\{\sum_{j=1}^{q^2} c_{L,h}(m_j):
 \ m_j\in\Z_{\ge0},\quad \sum_jm_j=T,\quad
 d_{L,h}(m_j)\ge0\ \text{for every }j\right\},
\]
with an empty minimum equal to infinity. For $2\le K\le N$
and $2\le b\le K$, define
\[
 m^*(K,b)=\max\{1\le m\le T:
       (K-2)u_q(m)\le(b-2)\tbinom m2\}.
\]
Set $m^*(K,b)=1$ for $b=0,1$.
Let $p=(p_1,\ldots,p_N)$ be a candidate peak vector. For every
$L$ with $p_L\ge2$ in the above range put
\[
 m_* = \min_{\min(L,N-L)< K\le N}m^*(K,p_K),
 \quad T=s m_*+r,\quad 0\le r<m_* .
\]
Every attainable vector satisfies
\begin{equation}\label{eq:slideprofile}
 \binom{L-1}{2}C_{L,p_L}
 \le \binom{\max\{0,\min(p_{L-1},p_L-1,p_{L+1}-2)\}}{2}
       \left(s\binom{m_*}{2}+\binom r2\right).
\end{equation}
Consequently, for any $\wt\ge0$,
\[
 \OPT(\wt)\ge\min_{p\in\mathcal V}\sum_{L=1}^N w_L p_L,
\]
where $\mathcal V$ consists of integer vectors $0\le p_L\le L$
satisfying \eqref{eq:windowops} and \eqref{eq:slideprofile}
whenever applicable. One may impose any established pointwise
lower bounds in this minimum.
\end{corollary}
\begin{proof}
If $p_K<2$ for some $K>\min(L,N-L)$, the two outer columns
fit in that window along the shorter arc, so no two labels can
agree in both. This explains the convention for $p_K<2$.
Otherwise fix the two outer columns in a window of length $K$
containing them. For a cell of size $m$, counting the other $K-2$
columns as in the proof of Theorem~\ref{th:fourcounts} gives
$(K-2)u_q(m)\le(p_K-2)\binom m2$. This one-window count is valid
also for $K=2,N$. Minimizing over the indicated $K$ bounds every
cell of $B_L$ by $m_*$.
For a fixed total $T$, the sum of binomial coefficients of the
cell sizes is maximized by filling cells to capacity one at a
time. This follows by moving a unit from the smaller of two
partially filled cells to the larger one. Applying this upper
bound and the definition of $C_{L,h}$ to \eqref{eq:slidesum}
gives \eqref{eq:slideprofile}. The actual peak vector of every set
is included in the minimum.
\end{proof}

\paragraph{The three quinary windows.}
For $q=5$, direct substitution gives the following complete list
of positive contributions. Each entry $m\mapsto c$ gives the
contribution of one cell in \eqref{eq:slidecell}.
\[
\begin{array}{ccc l}
\toprule
 L&h&\text{largest possible cell by the count}&m\mapsto c_{L,h}(m)\\
\midrule
11&3&10&8\mapsto2,\ 9\mapsto4,\ 10\mapsto5\\
15&4&16&16\mapsto12\\
16&4&15&12\mapsto3,\ 13\mapsto9,\ 14\mapsto13,\ 15\mapsto15\\
\bottomrule
\end{array}
\]
Indeed the values of $d_{L,h}$ at the first excluded sizes are
$-8,-1,-12$. Any larger cell would have a subset of the excluded
size. For example, at $L=11$ a cell of size ten has nine free
columns in a window containing the two fixed columns. Each free
column gives five disjoint pairs, and these nine matchings
partition all $45$ pairs. Sliding the window while retaining the
two fixed columns must preserve the matching on the column
that is replaced.

\subsection{When one large deviation forces eight balanced tables}
\label{sec:propagate}

Return to $(31,4,5)$ and write $\delta_t=D_t/2$ for $t\ne0$.
If $\delta_t=0$ for even one lag, \eqref{mom} shows that $B_t$
has one entry $4$ and all others $5$. Its row and column margins
coincide, so the entry $4$ is diagonal, the multiplicities are
$24,25,25,25,25$ in some order, and $e=0$. Denote the deficient
symbol by $\star$, put $E=E_{\star\star}$, and abbreviate
$J^{(5)}$ to $J$. For these multiplicities $\delta_t=0$ is
equivalent to $B_t=5J-E$.
For positive $i,j$ with $i+j<31$, let $F_{i,j}$ count unordered
pairs of distinct labels agreeing in columns $0,i,i+j$. Define
\[
 \alpha_{ij}=5F_{i,j}-\delta_i-\delta_j-\delta_{i+j},
 \qquad \beta_{ij}=\alpha_{ij}+\alpha_{ji}.
\]
The next proposition links a large deviation at distance nine to
the deviations at every smaller distance. Its conclusion is conditional
on the stated moment constraints as well as the peak bound.

\begin{proposition}\label{prop:propagate}
Suppose $P(11)\le3$, $\delta_9>150$, $\delta_1=0$, and
$\beta_{1,8}\le1$. If for $t=2,3,4$,
\[
 \beta_{t,9-t}\le3,\qquad
 \delta_t+\min\{\alpha_{t,9-t},\alpha_{9-t,t}\}\le6,
\]
then $B_t=5J-E$ for $1\le t\le8$ and
$\mathcal Q_{11}(1,9)\ge\delta_9/5$, where the last count is the
four-column count in \eqref{eq:slidecell}.
\end{proposition}
\begin{proof}
Consider any three columns in a chosen order, which need not
be chronological. Subtract one from each of the $125$ triple
counts and call the result $S_{abc}$. Its two-index margins
$A_{ab},D_{bc},C_{ac}$ are the corresponding pair tables minus
$5J$. Write $d_A,d_D,g$ for the three deviations $\delta$,
respectively, and let $F'$ be the number of agreeing pairs
on all three columns. Put $\alpha=5F'-d_A-d_D-g$.
Every margin matrix has row and column sums $-\mathbf e_\star$.
Its squared norm is one plus twice its deviation, and
$\|S\|^2=1+2F'$. Expanding gives
\[
 \sum_{a,b,c}(5S_{abc}-A_{ab}-D_{bc}-C_{ac})^2=16+10\alpha.
\]
The entries being squared are integers with sum ten, so $\alpha\ge0$.

For each middle symbol $b$, put
$Z_b(a,c)=5S_{abc}-A_{ab}-D_{bc}$ and
$Z^*(a,c)=[a=\star]+[c=\star]-5E_{ac}$. Summing and expanding as
above gives
\begin{equation}\label{eq:slideZ}
 \sum_b\|Z_b\|^2=17+10(\alpha+g),\qquad
 \sum_b Z_b=Z^*+5(C+E),\qquad
 \Big\|\sum_b Z_b\Big\|^2=17+50g.
\end{equation}
The rows and columns of $Z_b$ sum to $[b=\star]$.
Any two rows of $Z_\star$ differ by a vector of sum zero
whose entries are congruent modulo five. If nonzero, its
squared norm is at least $20$. Indeed, a nonzero common residue
$r$ gives at least $5r(5-r)$ by balancing, and residue zero
gives at least $50$. The five rows cannot all coincide because
the column sums are one. At least four row pairs differ, and
the sum of the ten squared distances is $5\|Z_\star\|^2-5$.
Thus $\|Z_\star\|^2\ge17$.

The two nonnegative integers $\alpha_{1,8},\alpha_{8,1}$
are congruent modulo five. Both vanish. Apply \eqref{eq:slideZ}
to each triple, ordering the columns so that the two at
distance one are the outer columns. Now $g=\alpha=0$.
Hence $Z_\star=Z^*$ and the other slices vanish. In particular,
\begin{equation}\label{eq:slidemod}
 (A+E)_{ab}+(D+E)_{bc}\equiv0\pmod5.
\end{equation}
One ordering makes $B_9+E$ constant modulo five along each row,
and the other does the same along each column. Thus all entries
have one common residue.

Each row of $B_9+E$ sums to $25$. By Theorem~\ref{th:fourcounts}
only the $\star,\star$ entry can exceed ten, and it is at most
eleven. For common residues $1,2,3,4$, the largest possible
squared distances of an ordinary row from $(5,5,5,5,5)$ are
$20,30,30,20$, respectively. For the exceptional row the
corresponding bounds are $70,30,30,20$. These follow by writing
each entry as the common residue plus a multiple of five.
Consequently $2\delta_9\le150+8$, a contradiction.
Write $B_9+E=5M'$ and $W=M'-J$. The entries of $M'$ lie in
$\{0,1,2\}$ and $M'_{\star\star}\ge1$. Since
\[
 \delta_9=25\#\{(a,b):M'_{ab}=2\}-5W_{\star\star},
\]
there are at least seven twos. Each row and column contains
at most two of them. Thus $W$ has at least four nonzero rows
and at least four nonzero columns.

Whenever $g=\alpha=0$ and one adjacent table is $B_9$ or its
transpose, the other adjacent table must equal $5J-E$.
Indeed, after exchanging the outer columns if needed, write
$A=5W-E$ with a possible transpose on $W$. By
\eqref{eq:slidemod} we have $D=5V-E$ for an integral $V$.
The slice identities give
\[
 S_{abc}=W_{ab}+V_{bc}-[a=b=c=\star].
\]
A nonzero column $b$ of $W$ and a nonzero row $b$ of $V$ would
each contain a negative entry, giving $S_{abc}\le-2$ for some
$a,c$. Thus at most one row of $V$ is nonzero. Its column
sums vanish, so $V=0$. This proves the assertion for $B_8$.

Finally, for each $t=2,3,4$, choose the direction with the
smaller $\alpha$ and take the distance-$t$ pair as the outer
columns. Thus $g=\delta_t$, $\alpha\le1$, and $g+\alpha\le6$.
For $b\ne\star$, a nonzero $Z_b$ now costs at least $40$ in
squared norm. Indeed, the adjacent distance-nine table makes
each line in one direction constant modulo five. At least two
such lines must be nonzero by the perpendicular zero sums, and
each costs at least $20$. By \eqref{eq:slideZ} at most one
ordinary slice is nonzero. Cauchy--Schwarz gives
\[
 17+50g\le 2\bigl(17+10(g+\alpha)\bigr),
 \qquad 30g\le17+20\alpha\le37.
\]
Now $g\le1$, so no ordinary slice can be nonzero. Equating
the two squared norms in \eqref{eq:slideZ} yields $\alpha=4g$.
Hence $g=\alpha=0$. The adjacent-table argument gives
$B_{9-t}=5J-E$. This covers all eight distances. Finally,
each two in $M'$ contributes five to the lower bound in
\eqref{eq:slidecell}, except that a two in the exceptional
cell contributes four. This gives $\delta_9/5$ as claimed.
\end{proof}

\subsection{A common system of transition tables}\label{sec:cuts}

We return to the general bound of Corollary~\ref{cor:slide}.
Its minimum uses one peak vector, but the estimates of the two
sides of \eqref{eq:slidesum} allow separate choices of cell sizes.
One can keep the same transition tables for every length.
The following inequalities test whether two intermediate symbols
can occur together on the rows counted by an endpoint event.

For arbitrary $(N,M,q)$ use the $T=MN$ shifted rows. Given
$U,V\subseteq F$, put
\[
 B_t(U,V)=\sum_{a\in U,\,b\in V} B_t(a,b)
\]
and omit braces for singletons. All delays are read modulo $N$.
For three nonnegative steps $r,s,t$, set
\[
 \ell_c=\min\{B_r(U,c),B_{s+t}(c,V)\},\qquad
 u_e=\min\{B_{r+s}(U,e),B_t(e,V)\}.
\]

\begin{proposition}[Four-column cuts]\label{prop:r7cuts}
For all $U,V,I,J\subseteq F$,
\begin{equation}\label{eq:r7cut}
 B_{r+s+t}(U,V)\le
 \sum_{c\notin I}\ell_c+\sum_{e\notin J}u_e+B_s(I,J).
\end{equation}
Let $\mathcal V_{\rm c}$ consist of the vectors in $\mathcal V$
of Corollary~\ref{cor:slide} admitting a common family of
nonnegative integer tables $B_t$ with the following properties.
\begin{enumerate}
\item The tables have mass $T$, common row and column margins
and $B_{-t}=B_t^{\mathsf T}$.
\item For $0<t<N$ every cell of $B_t$ is at most
$\min_{\min(t,N-t)<K\le N}m^*(K,p_K)$.
\item They satisfy \eqref{eq:slidesum} with peaks $p$ and
$h=p_L$ for $3\le L<N$, $p_L\ge2$, and all the cuts
\eqref{eq:r7cut}.
\end{enumerate}
Then for $\wt\ge0$,
\[
 \OPT(\wt)\ \ge\ \min_{p\in\mathcal V_{\rm c}}\sum_L w_Lp_L
 \ \ge\ \min_{p\in\mathcal V}\sum_L w_Lp_L .
\]
\end{proposition}
\begin{proof}
Among rows whose symbols in columns $0,r+s+t$ lie in $U,V$,
respectively, let $c,e$ denote the symbols at $r,r+s$.
For fixed $c$ their number is at most $\ell_c$, by counting
the pairs of columns $(0,r)$ and $(r,r+s+t)$ separately.
The analogous count at $r+s$ gives $u_e$. Count first the rows
with $c\notin I$, then those with $e\notin J$. Any row still
unaccounted for has $(c,e)\in I\times J$, giving the last term.
This proves the cut even when some columns coincide.
Translation permutes all labels, giving the common margins and
the transpose rule. The cell cap follows by the shorter arc
argument of Corollary~\ref{cor:slide}. Theorem~\ref{th:fourcounts}
gives the required inequalities for the same tables. Thus every
actual profile belongs to $\mathcal V_{\rm c}\subseteq\mathcal V$,
which proves the weighted statement.
\end{proof}

\paragraph{Why two intermediate columns matter.}
Consider proposed tables for $(N,M,q)=(4,3,3)$, with
$F=\{0,1,2\}$, $B_0=4I_3$ and every nonzero lag having
zeros on the diagonal and twos elsewhere. On any three
distinct columns these data can be realized by taking each
permutation of the alphabet twice. Yet with $r=s=t=1$,
$U=\{0\}$, $V=\{1\}$ and $I=J=\{2\}$, the cut reads $2\le0$.
Both intermediate symbols would have to equal $2$, whereas
$B_1(2,2)=0$. Thus separate three-column tables need not have
a common extension. This example separates the consistency
tests on tables. It does not by itself show a strict improvement
in the minimum weighted cost.

\section{Exact optima under structural conditions}\label{sec:structure}
We resume the quinary problem with $(N,M,q)=(31,4,5)$.
The nine tests of Proposition~\ref{criterion} concern unrestricted
sets. Section~\ref{sec:moments} gave necessary conditions for an
improvement at the three open lengths.
We now give sufficient conditions for the four-construction formula
to hold for every nonnegative weight vector. Each class for which
we assert this formula contains A through D. For the four-column
criterion this means the class allowing a change of sampling step.
\subsection{A six-point criterion}
Call $D\subset\mathbb Z_{31}$ a difference set if it has size six
and each nonzero residue occurs exactly once among its ordered
differences. We allow the comparison to have additional hits.

\begin{theorem}[One comparison suffices]\label{block}
Suppose that the coincidence positions of at least one pair of
distinct labels contain a difference set. Then at least one row $Y$ among A, B, C and D has $P_Y(L)\le P(L)$ simultaneously for all $L$.
Over the class of sets satisfying this hypothesis, the minimum
weighted cost is exactly $U_w$ for every $\wt\ge0$ and the individual
minima are $b(L)$ at all 31 lengths.
\end{theorem}
\begin{proof}
We first classify the possible six points by an elementary multiplier
argument. In $\mathbb Z[X]/(X^{31}-1)$ put
$f(X)=\sum_{a\in D}X^a$ and $J=\sum_{i=0}^{30}X^i$. Then
\[
 f(X)f(X^{-1})=5+J,\qquad
 f(X^5)f(X^{-1})\equiv f(X)^4J\equiv J\pmod5.
\]
The coefficients on the left of the congruence are nonnegative
and sum to $36$. Each of the $31$ coefficients is one modulo five,
so the excess of five over their minimum total lies in one coefficient.
That coefficient is six and the others are one. Consequently $5D=D+t$ for some $t$. Translating $D$ by
$-t/4$ in $\mathbb Z_{31}$ makes it invariant under multiplication
by five. Apart from zero the orbits have size three, so after
scaling the set is $U\cup kU$ with $U=\{1,5,25\}$ and $k\in\mathbb Z_{31}^*\setminus U$.
We may replace $k$ by any member of $kU$ or $k^{-1}U$.
The following five rows exhaust the nine nonidentity cosets.
\[
\begin{array}{c|c|c|c}
 k & kU & k^{-1}U &\text{a repeated difference}\\\hline
 2 & 2,10,19 & 16,18,28 & 8\\
 3 & 3,13,15 & 12,21,29 & 2\\
 4 & 4,7,20 & 8,9,14 & 3\\
 6 & 6,26,30 & 6,26,30 & 1\\
 11& 11,24,27 & 17,22,23 & \text{none}
\end{array}
\]
In the last row $U\cup11U=12Z+24$, where
$Z=\{0,1,8,11,13,17\}$ is the zero set for A. Its fifteen
unordered circular distances, grouped by the smaller endpoint
in $Z$, are
\[
 (1,8,11,13,14),\quad (7,10,12,15),\quad
 (3,5,9),\quad (2,6),\quad (4).
\]
Thus precisely the affine images $vZ+a$ are possible.

The peak profile of $vZ+a$ is that of the trace zero set with
root $\beta^{v^{-1}}$, where $\beta$ is the root for A and the
inverse is taken modulo $31$. By the five reciprocal pairs in
Section~\ref{constr}, this profile is one of A through D or the fifth profile,
which is bounded below by C. Simultaneously shifting both labels
rotates the support, so the full comparison gives at least these
peaks. Finally, all four constructions have such a comparison
because each root is a unit power of $\beta$. They supply equality
for the minimum, with the choice of row depending on the weights.
\end{proof}

It follows that any strict improvement on $U_w$, including an
improvement at a single one of $11,15,16$, must avoid all these
six-point subsets in every one of the $246$ comparison orbits.
Equivalently, none of the $31\cdot10$ distinct translates of the
ten dilates can occur. Indeed a nonzero translation cannot fix a
six-set, and the stabilizer of $U\cup11U$ under multiplication is
$U$ since $11^2\notin U$. Any affine symmetry fixes its centroid
zero.

\subsection{Seven edits to a pair}

The next criterion guarantees a surviving six-point subset. It permits arbitrary
changes of symbols and places no algebraic condition on two of the
four words.

\begin{theorem}[A surviving comparison]\label{survive}
Let $x$ be the first word of A. Suppose two distinct members of a
set have a combined Hamming distance of at most seven from
\[
       \big(\pi(x_{ui+s}),\ \pi(-x_{ui+t})\big)_{i\in\mathbb Z_{31}},
       \qquad u\in\mathbb Z_{31}^*,\quad s,t\in\mathbb Z_{31},
\]
where $\pi$ is any one permutation of the five symbols. Then its
profile dominates one of A, B, C and D at every length.
Consequently, over the class admitting such a pair, for all
nonnegative weights, the exact optimum is $U_w$ and all individual
minima are $b(L)$.

This conclusion also holds over the union of the radius-$15$
neighborhoods of the four constructions. Here radius counts arbitrary
symbol changes in the four words combined. Reordering the words,
shifting them independently and applying a common symbol permutation
are allowed without charge.
\end{theorem}

The proof is given in Appendix~\ref{app:edits}. It counts comparisons
whose six original hits all survive, independently of the new symbols.
In particular, an improvement on even one of the three open lengths
would have to avoid \emph{every} such pair, with arbitrary choices
of the step, both phases and the common permutation. This is a
necessary condition on a counterexample to the full weighted
formula as well.

\subsection{A criterion from four consecutive columns}
\begin{theorem}[Four-column rigidity]\label{four}
Suppose $P(4)\le2$. Any three of the first four columns contain
$124$ distinct triples. Exactly one symbol has multiplicity $24$
in each column, and it is the same symbol by shift invariance.
Name that symbol zero and adjoin the all-zero row.
Suppose that the first four columns can be made linear
by separate symbol permutations and that the two-column projections at
lags $4,5,6$ in the enlarged array are uniform. Then, up to one common symbol permutation, the shifted rows are
$\big(\Tr_{\F_{125}/\F_5}(a\beta^i)\big)_{i\in\Z_{31}}$ for all
$a\in\F_{125}^*$ and a fixed $\beta$ of order $31$.
The profile is A, B or D. If $P(4)\le2$ and $P(31)=6$,
the four-column linearizability assumption suffices because
the required pair projections are then uniform.

\end{theorem}

See Appendix~\ref{app:four} for a proof.
\begin{corollary}[An exact formula under a four-column condition]\label{cor:fourstructure}
For any nonnegative weights, the minimum equals $U_w$ over the class of
sets admitting some $u\in\mathbb Z_{31}^*$ such that the sampled
words $X_j(ui)$ satisfy the hypotheses of the preceding theorem. In that class all individual
minima are $b(L)$.
\end{corollary}
\begin{proof}
Apply the trace representation of Theorem~\ref{four} in the new order. Restoring the original
order replaces a trace root by another root of order $31$.
As in Lemma~\ref{rigid}, A through E cover all five reciprocal
pairs and $P_{\rm E}\ge P_{\rm C}$.
Conversely each of the four witnesses can be sampled with a step
that changes its root to a root for A. In that order every three of
the first four columns determine the state and all the required
pair projections are uniform after completion. Indeed any two
distinct powers of the root in the period are linearly independent
over $\F_5$. This proves both statements.
\end{proof}
\section{Constraints from changes of sampling step}\label{sec:sampling}
\subsection{Unrestricted constraints on the three windows}
Let $G=\mathbb Z_{31}^*/\{\pm1\}$. For a unit $u$ define the
sampled FHS set $\cS^{(u)}=\{X_j^{(u)}:X_j\in\cS\}$ by
$X_j^{(u)}(t)=X_j(ut)$. Write $P_u(L)=P_{\cS^{(u)}}(L)$. Reversing time preserves every
peak, so the index $u$ belongs to a group of size $15$. Represent its
elements by $1,\ldots,15$. We use the subgroups
\[
 U_3=\langle5\rangle=\{1,5,6\},\qquad
 U_5=\langle2\rangle=\{1,2,4,8,15\}.
\]
These are the only subgroups of prime order since $G$ is cyclic.
The preceding criterion used a sampling step at which a short
window forces a recurrence. Here we compare several steps on the
same four words, even when no such recurrence is assumed.

For $U=U_3,U_5$ write $P^U(L)=\max_{u\in U}P_u(L)$ and let
$s_j^U$ be its thresholds. Thus $s_j^U$ is the minimum of the
corresponding thresholds over the steps.

We use the nine conditions in \eqref{nine}, now applied to the
thresholds of $P^U$.
\begin{lemma}\label{stepcert}
For $U_5$ all nine conditions are impossible for $P^{U_5}$.
For $U_3$ conditions $1,2,5,6,7,8,9$ are impossible for $P^{U_3}$.
Moreover, $P_1(11),P_k(11)$ cannot both be at most three for
$k=2,3,4,5,7,11,12$. The analogous exclusion with bound four
at length sixteen holds for $k=2,4,7,11,12$.
\end{lemma}
Appendix~\ref{app:step} proves the lemma by bounding weighted counts
of distances in each hit set. We now translate the excluded ratios of
steps into bounds on the number of exceptional steps.
\begin{theorem}[Exceptional sampling steps]\label{steps}
For any set of four words, put $E_L=\{u\in G:P_u(L)<b(L)\}$.
Then
\[
 \boxed{|E_{11}|\le1,\qquad |E_{15}|\le10,\qquad |E_{16}|\le2.}
\]
No $E_L$ for these three lengths contains a coset of either $U_3$
or $U_5$. If $u\ne v$ are in $E_{16}$, then
$v/u\in\{3,5,6,10\}$ in $G$.
\end{theorem}

\begin{proof}
Begin at any step in place of $1$ and interchange two steps if
necessary. The seven ratios at eleven represent all nonidentity
elements of $G$ up to inversion. At sixteen the unexcluded ratios
are $3,10$ and $5,6$. Among the six pairs from these four residues
only $5,6$ have quotient in that same list. Hence any three such
exceptional steps would form a coset of $U_3$. This is impossible
even at fifteen by condition 2 and monotonicity. The same condition
prevents all three steps of each of the five cosets of $U_3$ from
being exceptional at fifteen, giving $|E_{15}|\le10$. It also
excludes any coset of $U_5$ there.
\end{proof}
\begin{corollary}[A class with all individual minima known]\label{sym}
Consider the class $\mathcal D_{\rm sym}$ of sets for which there is a nontrivial
subgroup $U$ of $G$ with
\begin{equation}\label{stepcon}
                 P_u(L)\le P_1(L)\quad(u\in U,\ 1\le L\le31).
\end{equation}
Over $\mathcal D_{\rm sym}$ the exact single-window minima are $b(L)$ at
every length. In particular the three values are $4,5,5$.
This applies also to the subclass in which a nonidentity sampling
step permutes the four words up to separate shifts, a common
permutation of the alphabet and a common time reversal.
\end{corollary}
\begin{proof}
An improvement would put all of $U$ into $E_L$. A nontrivial
subgroup contains $U_3$ or $U_5$, contradicting Theorem~\ref{steps}.
For a symmetry of the stated kind the equality of profiles persists
on taking every power of the step. All four witnesses have this
symmetry for step five. For any coefficient $a\in\F_{125}^*$,
$\Tr(a\beta^{5i})=\Tr(a^{25}\beta^i)$ by Frobenius invariance.
Since $(a^{24})^{31}=1$, we have $a^{24}=\beta^j$ for some $j$.
The new word is therefore a shift of the original one.
\end{proof}

The hypothesis for one individual length can be weakened to
\eqref{stepcon} at that length alone. At length eleven it even suffices that $P_u(11)\le P_1(11)$ for one $u\ne1$. Also, for
every unrestricted set, at least four of the fifteen sampling
steps satisfy $P_u(L)\ge b(L)$ simultaneously at all $31$ lengths,
since $E_{16}\subseteq E_{15}$ and
$|E_{11}\cup E_{15}|\le1+10$. The other $28$ lengths are covered
by Theorem~\ref{th:five} for every step.

\subsection{Joint cost under a sampling condition}
Put
\[
 m_2=\min\{w_7+w_8,w_{13}+w_{14},w_{18}+w_{19},
           w_8+w_{14},w_8+w_{19},w_{14}+w_{19}\},\quad
 m_*=\min(m_2,W_{27:31}).
\]
\begin{theorem}\label{symw}
For every nonnegative weight vector,
\[
 \min\{U_w,C_{\rm C}-w_4+m_*\}
 \ \le\ \min_{\cS\in\mathcal D_{\rm sym}}\sum_Lw_L\ph{L}
 \ \le\ U_w .
\]
In particular, if $w_4\le C_{\rm C}-U_w+m_*$, the answer in
$\mathcal D_{\rm sym}$ is $U_w$ with the four witnesses as candidates.
This includes all nonnegative weights with $w_4=0$.
The same bounds and equality test hold for the minimum of
$\sum_Lw_L P^{U_3}(L)$ over all sets.
For $P^{U_5}$ one always has $\sum_L w_LP^{U_5}(L)\ge U_w$.
\end{theorem}

\begin{proof}
In \eqref{stepcon} take a subgroup of order three or five.
Its maximum profile equals the original one. We may therefore
work directly with $P^U$. It has the same full peak $\lambda$ as $P_1$.
Write $(a,b,c,d)=(s_2^U,s_3^U,s_4^U,s_5^U)$. If $a\ge5$,
then $P_u(5)=2$ for every $u\in U$, so each profile is A by
Lemma~\ref{rigid}. Otherwise $a\le4$. Excluding (1) and (2) by
Lemma~\ref{stepcert} gives $b\le10$ and $c\le14$.
Theorem~\ref{p22} gives $d\le21$ for every step.

If $b=10$, conditions 6 and 8 force $c\le12,d\le17$, giving
$P^U\ge P_{\rm B}$. If $b=9$, conditions 6 and 7 give
$P^U\ge P_{\rm A}$. Suppose $b\le8$. For $c\le13$ we may use
A when $d\le17$, or D when $b\le6$. In the remaining cases
$d\le19$ by condition 9 if $c=14$ and condition 5 otherwise.
Thus we may use C whenever $a\le3$. If $a=4$ and $c=14$,
condition (3) holds. If $a=4$ and $c\le13$, the remaining case
has $b\ge7$ and $d\ge18$, giving (4). Both are impossible for $U_5$.

For $U_3$ this last possibility gives
$(a,b,c,d)\le(4,8,14,19)$. Relative to C the only possible saving
is $w_4$. If $\lambda\ge7$, the added cost is at least $W_{27:31}$ by
averaging. For $\lambda=6$, counting levels as in \eqref{positions}
gives $\sum_L P^U(L)=185-(a+b+c+d)$, since $s_1^U=1$.
This sum is at least $\sum_L P_1(L)\ge141$, so $a+b+c+d\le44$.
Equality forces $P^U=P_1$ pointwise. Theorem~\ref{main} would then
give A, C or D, none of which fits the present case.
Hence $a+b+c+d\le43$.
Therefore $(8-b)+(14-c)+(19-d)\ge2$. Two units lost at a single
threshold or one each at two thresholds cost at least $m_2$,
as is seen from the six terms defining $m_2$. This proves the
lower bounds. For all four witnesses $P^{U_3}=P_1$, yielding
the upper bounds.
\end{proof}

\par
\section{Conclusions and open questions}\label{sec:conclusions}
The optimum for a weighted sum and the excess over the sum of
the individual minima answer different questions. Attainment of
a joint lower bound determines the first quantity. To determine
the second we also need the weighted sum of the individual minima.
For the ternary pair of period $13$, Theorem~\ref{th:thirteen}
gives both quantities for all weights. For four quinary sequences
of period $31$, the excess at lengths five and ten is exactly the
smaller weight by \eqref{eq:firstwt}. With unit weights at all
lengths, Theorem~\ref{th:five} gives the exact minimum $141$,
while the excess lies in $[6,9]$.

Theorem~\ref{fam:main} gives an excess of one for two unit weights
in infinite families over every nonbinary finite field.
For sufficiently large $r$, Theorem~\ref{th:nb} can improve
the lower bound in \eqref{fam:gap} even when $w_A=0$. The full gap function on $[1,B]$ remains open in
general. For binary sets, \eqref{hy:exact} gives the exact cost of
trading one short length against many longer ones. For two growing
intervals, the question remains when the two bounds in
\eqref{eq:band} differ.

The excess can also grow without bound. The binary family of
Corollary~\ref{cor:proper} has unbounded excess on three proper
windows and excess of order at least $N/(\log N)^4$ over all
proper windows. Theorem~\ref{th:twogap} shows that two proper
windows already suffice. For $N/2,N-1$, Corollary~\ref{cor:power}
gives a lower bound of $(1/126-o(1))N^{5/18}$.
The finite thresholds in \eqref{power:scale} also give the
explicit weighted bound \eqref{eq:r7transfer} from a choice of
individual lower bounds.

At $(31,4,5)$ the three individual questions left open are
\[
 \hs(11)\in\{3,4\},\qquad
 (\hs(15),\hs(16))\in\{(4,4),(4,5),(5,5)\}.
\]
The two lower alternatives at $11$ and $16$ cannot occur on one set, by \eqref{jointcaps}. This still permits different sets to
attain them separately. Any improvement would have to satisfy the moment
bounds of Section~\ref{sec:moments} on the full set and on each of
its four triples. In particular, replacing one word of a full-period
minimizer leaves a triple with $X_{\cT}=0$, which rules out an
improvement by Theorem~\ref{loc:main} and Corollary~\ref{edits}.

Further restrictions come from the common transition tables in
Theorem~\ref{th:fourcounts} and Proposition~\ref{prop:r7cuts}.
A zero deviation $\delta_1=0$ implies balance, and under the
additional hypotheses of Proposition~\ref{prop:propagate} we have
$B_t=5J-E$ for $1\le t\le8$. A set improving an open length
must avoid a six-point difference set in every comparison by
Theorem~\ref{block}. Its sampling steps are constrained by
Theorem~\ref{steps}.

By Proposition~\ref{criterion}, the four-construction formula for
unrestricted sets and all weights is equivalent to the nine
exclusions in \eqref{nine}. The first two would settle all three
single-window questions, since $\hs(16)\ge\hs(15)$. To establish the formula
for all weights one must also rule out the seven mixed conditions.

Conjecture~\ref{conj:main} remains open in general. We have proved
orders two through five under the convention $M\ge1$, and orders
two and three with $M\ge2$. An additional quinary test is whether
the minima at $14$ and $21$ are compatible. If so, $\{14,21,31\}$
would give an order-three example with four sequences. Indeed C
and D realize the minima on the other two pairs, while
the proof of Theorem~\ref{localD} gives a minimum sum of
$16>4+5+6$ on the triple. If they are incompatible,
the sum at lengths $14$ and $21$ must be at least
$4+5+1=10$, and D attains it.

\par
\appendix
\section{Five-column rigidity over the quinary alphabet}\label{five}
\subsection{Proof of Theorem~\ref{th:linear5}}
\begin{proof}
We use two facts about permutations of $\F_5$. Each permutation is affine or has the form
\[
                      u\longmapsto a(u-b)^3+c,\qquad a\ne0 .
\]
Indeed cubing is bijective, and the $20$ affine permutations and $100$ displayed cubics are distinct as functions, by the root bound for polynomials. If $\pi(u)$ and $\pi(u)+\kappa u$ are permutations for some $\kappa\ne0$, then $\pi$ is affine. Otherwise a translation and scaling would make $u^3+d u$ a permutation for some $d\ne0$. For $d=1,2,3,4$ the image is $\{0,\pm2\},\{0,\pm2\},\{0,\pm1\},\{0,\pm1\}$, respectively.

\paragraph{A single slice.}
Fix one column at a particular symbol. The other four columns give $25$ rows, and every pair of columns lists all ordered pairs once. Hence they have the form $(x,y,S(x,y),T(x,y))$ with two orthogonal Latin squares. Each symbol of $T$ gives a transversal of $S$, a selection using every row, column and symbol once.

There is no two-by-two Latin subsquare in $S$. Every transversal would have to meet it, since a transversal missing it would use four different cells in its two rows and two columns, all with symbols outside the two in the subsquare. Only three such symbols are available. Five disjoint transversals cannot all meet four cells. Thus the permutation taking one row to any other at corresponding columns is a $5$-cycle. It has no fixed point, and the other possible cycle type $(2,3)$ would give the forbidden subsquare.

Normalize the first two rows to $y$ and $y+1$. Each remaining row $p(y)$ has $p(y)-y\in\{2,3,4\}$. The permutation $p(y)-3$ moves each vertex of the cycle $\Z_5$ to itself or a neighbor. Apart from the two one-step rotations, its cycles are fixed points and disjoint adjacent transpositions. It is even because $p$ and translation by $-3$ are even. Hence the number of fixed points is $0,1$ or $5$. The sum of these numbers over the three rows is five, as the entry $y+3$ occurs once in each column. They must therefore be $5,0,0$. Relabeling rows gives $S=x+y$.

Each transversal has $y=\pi(x)$ with both $\pi(x)$ and $x+\pi(x)$ permutations. By the permutation fact these are lines, parallel because they are disjoint. Relabeling $T$ gives the following form for one slice, in a suitable order of its four columns,
\begin{equation}\label{eq:plane}
                 s=x+y,\qquad t=x+r y,\qquad r\ne0,1 .
\end{equation}
The same normalization is possible in any order of the four columns, since any two serve as independent variables.

\paragraph{Two different slices.}
Use the labels of \eqref{eq:plane} in the first slice. A second slice is a plane of the same type after four coordinate permutations. The projections of the two slices on \emph{any three} of the four columns are disjoint. In each projection the first slice has a linear equation with all coefficients nonzero. The second has a linear equation in the three permuted coordinates, again with all coefficients nonzero.

Suppose two of the four coordinate permutations are cubic. In a triple containing these two, the third cannot be affine. Eliminating an affine third variable would give an equation
\[
 A(x-b)^3+B x+C(y-d)^3+D y=E,\qquad ABCD\ne0 .
\]
Each of the two one-variable terms takes three values. Two three-element subsets of $\F_5$ have every element in their sumset, contradicting disjointness. Consequently all four changes would have to be cubic.

Translate the four variables by the respective centers of these cubics. The first slice then has equations $s=x+y+c_1$, $t=x+r y+c_2$. The second has equations
\[
 s^3=A x^3+B y^3+c_3,\qquad t^3=C x^3+D y^3+c_4 .
\]
In general, two disjoint triples with equations $\sum_i a_i u_i=c$ and $\sum_i b_i u_i^3=d$, all coefficients nonzero, require the ratios $b_i/a_i^3$ to be equal. Indeed, set $a_1u_1=z$, $a_2u_2=-z$, $a_3u_3=c$. Unequal first two ratios make the cubic expression run through the entire field, and the indices can be permuted. Applied first to $(x,y,s)$ and $(x,y,t)$, this gives $A=B=C=1$ and $D=r^3$. Eliminating $y$ and applying the same test to $(x,s,t)$ would require
\[
                   1-r^3=(1-r)^3 ,
\]
impossible since $3r(1-r)\ne0$.

There is thus at most one nonaffine change. Put this possible exception in column $t$, using affine renormalizations of the first plane as necessary. In $(x,y,s)$ the two planes must be parallel, since otherwise they intersect. The second slice therefore has the form
\[
               s=x+y+c,\qquad t=p(x+r' y),\qquad c\ne0
\]
with $p$ a permutation. Disjointness on $(x,y,t)$ forces $r'=r$, since two independent linear forms could be prescribed arbitrarily. Comparing the projections on $(x,y,t)$, $(x,s,t)$ and $(y,s,t)$ in turn gives
\[
                 p(w)-w\notin\{0,rc,c\}\quad(w\in\F_5).
\]
For example, fixing $x,s$ decreases $y$ by $c$ in the second slice and decreases the argument of $p$ by $rc$. There are only two allowed displacements. Their sum over the five arguments is zero in $\F_5$, so the displacement is constant. Thus all coordinate changes are affine. The two slices have the same direction subspace, a property unchanged by undoing any common affine normalizations.

\paragraph{Combining the slices.}
With the labels of the first slice held fixed, every slice has equations
\[
                 s=x+y+c_z,\qquad t=x+r y+d_z ,
\]
where $z$ denotes the fixed fifth symbol. Disjointness of the projections on $(x,y,s)$, $(x,y,t)$ and $(y,s,t)$ implies that $c_z,d_z,d_z-c_z$ are permutations of the five symbols as $z$ varies. Taking $c_z$ as the new label of $z$, we see that $d_z$ is affine in $c_z$ by the permutation fact. The first slice has both constants zero, so this dependence is linear. The result follows.
\end{proof}

\subsection{A common labeling under the cyclic shift}
Suppose $P(5)=2$. Any three of five successive columns separate all $124$ shifted labels. Exactly one of the $125$ triples is missing. The symbol occurring $24$ times in each column is independent of the column, by shift invariance. Call it $0$. As the other four symbols occur $25$ times, the missing triple is always $(0,0,0)$. Adjoin the zero row.

Apply Theorem~\ref{th:linear5} to the first five columns. By subtracting the image of the zero row, choose the five bijections $\phi_0,\ldots,\phi_4$ to fix zero. We claim that a single common bijection suffices. The projections on the first four and on the last four columns are equal as sets of ordered quadruples by cyclic shift. Each projection is a hyperplane in its own labels, with all coefficients nonzero since any three coordinates are independent. Thus the two equations
\[
              \sum_{i=0}^3 a_i\phi_i(u_i)=0,\qquad
              \sum_{i=0}^3 b_i\phi_{i+1}(u_i)=0
\]
describe the same quadruples. Put
$\psi_i(z)=b_i\phi_{i+1}(\phi_i^{-1}(z/a_i))$.
Then $\sum z_i=0$ implies $\sum\psi_i(z_i)=0$. Taking entries $z,-z$ in arbitrary pairs of places and zeros elsewhere shows that all $\psi_i$ coincide and are odd. Taking $x,y,-x-y,0$ shows additivity. Over the prime field the common map is multiplication by a nonzero scalar. Hence successive bijections differ only by scaling.

Use $\phi_0$ throughout. The first four coordinates give a homogeneous linear recurrence of order three with nonzero coefficients. It holds at every starting position. All $125$ states occur once, and each nonzero state has orbit length $31$ since the first three columns separate the original shifted labels. The state transition has $31$st power equal to the identity and has no nonzero fixed vector. Hence every eigenvalue has order $31$. Since $\ord_{31}(5)=3$, the characteristic polynomial is irreducible of degree three. The norm of any root $\beta$ is $\beta^{1+5+25}=1$. Thus the polynomial and recurrence are
\begin{equation}\label{eq:qrec}
 F_{b,c}(z)=z^3-cz^2-bz-1,\qquad
 x_{i+3}=x_i+b x_{i+1}+c x_{i+2}.
\end{equation}
The first five columns as linear forms on the initial state have coefficient vectors
\[
 e_1,\quad e_2,\quad e_3,\quad (1,b,c)^{\mathsf T},\quad
 (c,1+bc,b+c^2)^{\mathsf T},
\]
where $e_i$ are the standard basis vectors. Independence of every three requires
\[
        bc(1+bc)(b+c^2)(b^2-c)\ne0 .
\]
The last factor is the minor of the last two vectors on coordinates two and three. Also $F_{b,c}(1)F_{b,c}(-1)\ne0$ excludes $b=-c$ and $b=c+2$. Substitution in $\F_5$ gives
\[
\begin{array}{c|c|c}
 c& b\text{ after the minor test}& b\text{ also passing the root tests at }\pm1\\ \hline
 1&2,3&2\\
 2&3,4&\varnothing\\
 3&2,4&4\\
 4&\varnothing&\varnothing
\end{array}
\]
The remaining polynomials are reciprocal up to a scalar. Reversing each row gives the reciprocal recurrence and preserves all peaks. Thus $P(5)=2$ determines the whole peak profile, which is A by the table for $(b,c)=(2,1)$.

\section{Single-window estimates for the quinary parameters}\label{singles}
\subsection{Proof of Proposition~\ref{p12}}
\begin{proof}
\textbf{The length-twelve obstruction.}\enspace
Assume $P(12)\le3$. Assign weights $w(t)=53-4t-\mathbf1_{\{t=7\}}$ for $1\le t\le11$ and zero otherwise. Their sum is $318$. For any coincidence word with $r$ ones put $S=\sum_t w(t)J_t$. We show
\[
 S\le53 r-\mathbf1_{\{r>0\}}.
\]
Indeed, $r\le7$ by averaging. For $1\le r\le3$, each unordered pair contributes at most $49$, giving the claim. For $r\ge4$, let $a_i$ be the positive cyclic gaps, $b_i=a_i+a_{i+1}$. Each triple of consecutive gaps sums to at least $12$. Only the first two successors can contribute to $S$, so
\[
 S=\sum_i(w(a_i)+w(b_i))
 \le106r-372+\sum_i(e(a_i)+e(b_i))-J_7,
 \qquad e(t)=(4t-53)_+,
\]
using $\sum_i a_i=31$ and $\sum_i b_i=62$.
\begin{itemize}
\item $r=4$. Each $a_i\le19$, so $\sum e(a_i)\le23$ (two positive terms give at most $4\cdot29-106=10$). Each of the two parity classes of $b_i$ sums to $31$ with both entries at least $2$, giving excess at most $4\cdot29-53=63$ per class. The total excess is at most $149<159$.
\item $r=5$. Each $b_i\le19$ and $a_i\le18$. Hence $\sum e(a_i)\le19$ (two positive terms give at most $4\cdot28-106=6$). If $k$ entries $b_i$ have positive excess, their total excess is at most $46$ for $k\le2$, and otherwise at most $4(62-2(5-k))-53k\le73$. Hence total excess is at most $92<106$.
\item $r=6$. Each $a_i\le17$ and at most one can be at least $14$, so $\sum e(a_i)\le15$. Each $b_i\le18$. The two parity classes of $b_i$ each consist of three entries summing to $31$. A class has excess at most $19$, since two positive terms give at most $4\cdot29-106=10$. Hence total excess is at most $53$.
\item $r=7$. Each gap is at most $7$ since the other six form two triples. The only source of excess is a pair of successive sevens, contributing $3$. If such a pair occurs, write the gaps in order as $7,7,a,b,c,d,e$. Then $a+b+c+d+e=17$ and $a+b+c,c+d+e\ge12$, forcing $c=7$, $a+b=d+e=5$. The pair of sevens is therefore unique and $J_7\ge3$. Thus the excess is canceled.
\end{itemize}
Finally $\Pr(R>0)\ge\E R/7\ge6/7$. Taking expectations gives
\[
 318(1+2\eta/5)\le\E S\le318+53\eta-6/7,
\]
impossible since $636/5>53$. Therefore $P(13)\ge P(12)\ge4$ as claimed.

\paragraph{The length-seventeen obstruction.}
Suppose $P(17)\le4$. Then the number $r$ of ones of each coincidence word satisfies $r\le7$. Assign an unordered pair of ones at circular distance $t$ the cost $g(t)=t+\mathbf 1_{\{t=14\}}-8\mathbf 1_{\{t=15\}}$, and let $G=\sum_{t=1}^{15}g(t)J_t$. We claim
\[
 F=15\binom r2-G\le111.5+15.5(r-6).
\]
For $r\le3$, use $F\le14\binom r2$. For $r\ge4$, let $a_i$ be the positive cyclic gaps with indices read modulo $r$.
\begin{itemize}
\item $r=4$. If a distance is at least five, its cost is at least five and the other five costs are positive. Otherwise the four points lie in an interval of diameter at most four. Indeed, taking one as origin, all lie in $[-4,4]$ and the extremes are at most four apart. Their pairwise distances sum to at least $3+4+3=10$. Thus $G\ge10$.
\item $r=5$. Each gap is at most $14$ as all five points cannot lie in a length-$17$ interval. The other five distances are $b_i=\min(A_i,31-A_i)$ for $A_i=a_i+a_{i+1}$. We have
$\sum b_i=62-\sum(2A_i-31)_+$. At most two $A_i$ exceed $15$, since any two such pairs of gaps must intersect. A single excess is at most $25$ since $A_i\le28$. Two excesses sum to at most $24$, twice the shared gap minus twice the sum of the two unused gaps. Consequently $\sum b_i\ge37$. Equality forces two gaps of size $14$, and a sum of $38$ forces a shared gap of size $14$. Thus $\sum b_i+J_{14}\ge39$. If $J_{15}\le2$, then $G\ge31+39-16=54$. Otherwise at least three $b_i$ cost seven each and every other $b_i$ costs at least two, so $G\ge31+21+4$.
\item $r=6$. Each pair of adjacent gaps sums to at most $14$, since its complementary four-gap sum is at least $17$. The distances at the first two ranks sum to $31+62=93$. The three shorter arcs between opposite points sum to at least $34$. Indeed, their starting points alternate or are consecutive because one start is chosen from each opposite pair. Up to rotation the respective sums are $31+a_1+a_3+a_5$ and $62-(a_6+a_1)-(a_6+a_5)+a_3$. Thus $G\ge114$ when $J_{15}\le1$ or $J_{15}=3$.

For $J_{15}=2$, let $s=a_1+a_2+a_3$ be the remaining shorter opposite arc. We need $s+J_{14}\ge7$. For $s\le6$, the four adjacent sums starting at gaps $3,4,5,6$ total $2(31-s)+a_1+a_3\ge64-2s$, hence at least $12-2s$ of them equal $14$. This suffices for $s\le5$. If $s=6$ and $J_{14}=0$, all four sums must equal $13$, forcing the gaps $(1,4,1,12,1,12)$. But $a_3+a_4+a_5=14$, a contradiction. Hence $G\ge93+2\cdot7+7=114$ here too.
\item $r=7$. Each three-gap sum is at most $14$ by complementation. The first three successor ranks count every unordered pair once, with distance sum $31(1+2+3)=186$. At least two three-gap sums equal $14$ since they total $93>7\cdot13+1$. Thus $G\ge188$.
\end{itemize}
These estimates give $F\le80,96,111,127$ for $r=4,5,6,7$, proving the claim. All $15-g(t)$ are nonnegative and sum to $112$. Therefore
\[
 112(1+2\eta/5)\le\E F\le111.5+15.5\eta ,
\]
a contradiction.
\end{proof}

\subsection{Proof of Theorem~\ref{p22}}
\begin{proof}
\textbf{Three inequalities for length twenty-two.}\enspace

Suppose $P(22)\le5$. Use the counts in Section~\ref{sec:five}.
For $d\in\{8,9\}$ and $1\le i\le3$ put
\[
 T_{d,i}=\sum_t Y_tY_{t+d}(Y_{t+i}+Y_{t+d-i}).
\]
We verify the following pointwise inequalities separately. Each
row of the two arrays specifies one inequality
\begin{equation}\label{eq:22point}
 a(R-6)+F\le \Omega,\qquad
 F=\sum_{d=1}^{15} f_dJ_d+
       \sum_{d=8}^9\sum_{i=1}^3g_{d,i}T_{d,i}.
\end{equation}
\[
\begin{array}{c|rrrr|rrr|rrr}
 &a&\Omega&\sum f_d&\Omega-\sum f_d &g_{8,1}&g_{8,2}&g_{8,3}&g_{9,1}&g_{9,2}&g_{9,3}\\ \hline
 \mathrm{I}   &230&2361&2349&12&0&0&0&113&44&54\\
 \mathrm{II}  &2760&1784&1786&-2&32&0&60&370&132&198\\
 \mathrm{III} &1645&1650&1648&2&24&0&40&241&84&131
\end{array}
\]
{\normalsize\setlength{\arraycolsep}{2.3pt}
\[
\begin{array}{c|rrrrrrrrrrrrrrr}
d &1&2&3&4&5&6&7&8&9&10&11&12&13&14&15\\ \hline
 f_d^{\mathrm{I}} &274&282&235&179&174&178&145&76&0&145&143&139&117&116&146\\
 f_d^{\mathrm{II}} &503&521&373&223&184&181&53&-154&-400&69&50&53&18&22&90\\
 f_d^{\mathrm{III}} &361&375&275&176&150&150&68&-70&-231&78&68&68&43&45&92
\end{array}
\]}

\paragraph{Constraints from the full set of shifted labels.}
Write $\xi_d=\sum_{b,c}(B_d(b,c)-5)_+$. A cell of size $m$ in the
two-column array splits into five parts of sizes $m_j$ upon adjoining
a third column. It contributes $\sum_j m_j(m_j-1)\ge2(m-5)_+$
ordered coincidences on all three columns, since $k(k-1)\ge2(k-1)$
for positive integers $k$. Applying this to both terms in $T_{d,i}$ yields
\begin{equation}\label{eq:22cell}
 492\,\E T_{d,i}\ge4\xi_d.
\end{equation}
If $D_0>0$ some $\nu_b$ is at least $26$, so a row of each $B_d$
contains an entry greater than $5$. Consequently $\xi_d\ge1$ and
$D_d\ge2$ for all $1\le d\le15$.

If $D_0=0$, we have the additional estimate
\begin{equation}\label{eq:22quad}
 D_d\le \xi_d(\xi_d+1).
\end{equation}
To see this, put $z=\xi_d$. In the matrix with entries $B_d(b,c)-5$
the positive entries sum to $z$ and the absolute values of the negative
entries sum to $z+1$. Every row and column sum is $0$ or $-1$.
An entry $p>0$ requires negative entries of total magnitude at least
$p$ in its row and at least $p$ in its column. These entries are
disjoint, so $2p\le z+1$. Similarly, an entry $-h<0$ requires
$2(h-1)\le z$. Hence, for each sign, the magnitudes sum to some
$s\in\{z,z+1\}$ and each is at most $\lceil s/2\rceil$. Their squares
sum to at most $\lceil s^2/2\rceil$, since transferring one unit from
a smaller positive magnitude to a larger one until the cap is reached
can only increase the sum of squares. Adding the bounds for the two
signs gives $D_d+1\le z(z+1)+1$.

\paragraph{A constraint involving three lags.}
Take $(d,i)=(9,1)$ in \eqref{triple}, multiply by $5\cdot492/2$
and use \eqref{mom}. This gives
\begin{equation}\label{eq:22three}
 \frac52\cdot492\,\E T_{9,1}
 \ \ge\ D_1+D_8+D_9-\frac35D_0 .
\end{equation}
\paragraph{Exhaustion of the possible cell counts.}
Set $x=\xi_8$ and $y=\xi_9$. For each row of \eqref{eq:22point},
taking expectations and multiplying by $492$ gives
\[
 L:=aD_0+\sum_{d=1}^{15} f_dD_d+
       492\sum_{d=8}^9\sum_{i=1}^3g_{d,i}\E T_{d,i}
 \le 492\Big(\Omega-\sum_{d=1}^{15}f_d\Big).
\]
The upper bounds for rows I, II and III are $5904,-984,984$,
respectively.

In row I all coefficients are nonnegative. If $D_0>0$, then
\eqref{eq:22cell} implies
$L\ge2(230+2349)+4(113+44+54)=6002>5904$.
If $y\ge7$, we get $L\ge4\cdot7(113+44+54)=5908>5904$.
We may thus use \eqref{eq:22quad} and assume $0\le y\le6$.

If $0\le x\le3$, row II and \eqref{eq:22cell}--\eqref{eq:22quad}
give
\begin{align*}
 L&\ge -154x(x+1)-400y(y+1)+4\cdot92x+4\cdot700y\\
  &=x(214-154x)+400y(6-y)\ge-744>-984.
\end{align*}
If $x\ge4$, use $175$ of the coefficient $241$ of $T_{9,1}$ in
row III. Since $D_0=0$, inequality \eqref{eq:22three} gives
$175\cdot492\,\E T_{9,1}\ge70(D_1+D_8+D_9)$. This cancels
the coefficient of $D_8$ and leaves $-161$ on $D_9$. Thus
\begin{align*}
 L&\ge4\cdot64x+4(66+84+131)y-161y(y+1)\\
  &=256x+y(963-161y)\ge1024-18=1006>984.
\end{align*}
The quadratic minima used here occur at endpoints by concavity.
These contradictions establish $P(22)\ge6$ once \eqref{eq:22point}
has been verified.

\paragraph{Verification of the three inequalities.}
By averaging $r\le7$. In this paragraph compare score vectors in the
order I, II, III, coordinate by coordinate. If $r\le4$, at most six
pairs and four unordered triples contribute. A triple contributes at most
once, since its supporting arc of length at most nine has uniquely
determined extreme points. Thus
\[
 (F^{\rm I},F^{\rm II},F^{\rm III})
 \le 6(282,521,375)+4(113,370,241)
 =(2144,4606,3214),
\]
below the required $(2821,7304,4940)$ for $r=4$.

For $r=5$, group each triple bonus with the pair of its endpoints. We show that pairs at distances at least three contribute in total at most $(235,373,275)$ times their number. This is immediate for distances other than eight and nine. The adjusted score for distance eight is at most $(76,26,50)$, since there are at most three interior points. For distance nine, at most two interior points give at most $(226,340,251)$. If all three are interior but at most one is adjacent to an endpoint, the bound is $(221,366,272)$. In the remaining case, after translation the five points lie in $[0,9]$ and include $0,1,8,9$. Then there is only one distance-nine pair and its score is at most $(280,538,382)$. The total for this pair and one distance-eight pair is at most twice $(235,373,275)$, as required.

If $m=J_1+J_2\le5$, the total is therefore at most
$5(282,521,375)+5(235,373,275)=(2585,4470,3250)$.
Otherwise let $x,y$ be the numbers of cyclic gaps of size one and two, respectively, and $z$ the number of adjacent pairs of unit gaps. Then $m=x+y+z\ge6$, $x+y\le4$, and necessarily $x>0$. Thus $z\le x-1$, forcing $x\ge3$. For $x=4$ the points are consecutive, giving $(2591,4544,3295)$. For $x=3$ we need $y=1$ and $z=2$, so up to translation and reflection the points are $0,1,2,3,5$. Compared with five consecutive points this replaces one distance-one pair by a distance-five pair and strictly decreases all three scores.

For $r=7$, every sum of two consecutive gaps is at most nine by
complementation, since $d_5\ge22$. The seven sums total $62$,
so six are nine and one is eight. Subtracting successive equations
gives the gaps $(4,4,5,4,5,4,5)$ up to rotation. The only nonzero
pair counts are
\[
 (J_4,J_5,J_8,J_9,J_{13},J_{14})=(4,3,1,6,5,2).
\]
There are no triple terms with a nonzero coefficient, giving
$(2131,-976,3)\le(2131,-976,5)$.

For $r=6$ every gap is at most nine. The table in Appendix~\ref{checks} gives the least value of $\Omega-F$ in each of the three rows for each alternating sum. Every value is nonnegative. This proves
\eqref{eq:22point} in the last case, completing the contradiction.
\end{proof}
\section{Additional quinary trade-offs}\label{additional}
\subsection{Proof of Proposition~\ref{trade}}\label{ap:trade}
\begin{proof}
\textbf{Conditional extension to length eleven.}\enspace
Suppose $P(11)\le3$ and $P(20)\le5$. Then $r\le7$ and, when $r\ge4$, every three consecutive gaps sum to at least $11$. Put $S=\sum_{t=1}^{10}(11-t)J_t$. We claim $2S\le15r+18$. For $r\le3$, use $S\le 10\binom r2$. For $4\le r\le7$ we have
\[
 S=22r-93+T,\qquad T=\sum_i ((a_i-11)_++(b_i-11)_+),
 \qquad b_i=a_i+a_{i+1}.
\]
\begin{itemize}
\item $r=4$. The gaps are at most $20$ and at most two exceed $11$, so their excess totals at most $9$. Opposite $b_i$ sum to $31$, giving excess at most $18$ per pair, with equality requiring entries $2,29$. Equality in both pairs would require three unit gaps, impossible. Thus $T\le44$.
\item $r=5$. We have $b_i\le20$, $a_i\le19$ and total single-gap excess at most eight. With at most two $b_i>11$, their excess is at most $18$. With four or five it is at most $60-44=16$. With exactly three it is at most $58-33=25$. If also $a_i=A>11$, there is only one such gap since two of them cannot be adjacent and would force four large $b_i$. The third large pair avoiding $A$ is at most $29-A$, and $T\le A-11+40+29-A-33=25$. Hence $T\le26$.
\item $r=6$. The complementary window gives $a_i\le11$. Each parity class of the $b_i$ consists of three entries summing to $31$, each at most $19$. Its excess is at most eight, with equality only if it contains a $19$. Two pairs summing to $19$ must overlap, making their common gap at least $38-20=18$ since their three-gap union sums to at most $20$. This contradicts $a_i\le11$, so $T\le15$.
\item $r=7$. Every length-eleven window has at least two hits, so $b_i\le11$ and $T=0$.
\end{itemize}
Consequently $55(1+2\eta/5)\le \E S\le54+15\eta/2$, impossible.

\paragraph{A further trade-off.}
We prove that $P(11)\le3$ implies $P(26)\ge7$. Assume otherwise. Then $r\le7$ by averaging and every three consecutive gaps sum to at least $11$ when $r\ge4$. Define
\[
 w(t)=\begin{cases}14-t&1\le t\le5,\\23-2t&6\le t\le10,\\0&t\ge11.\end{cases}
 \qquad S=\sum_{t=1}^{10}w(t)J_t.
\]
We show $S\le15r-\mathbf1_{\{r>0\}}$. This is immediate for $r\le3$ from $S\le13\binom r2$. Otherwise set $b_i=a_i+a_{i+1}$, where $a_i$ are the cyclic gaps. Then $S=\sum_i(w(a_i)+w(b_i))$. For $r=7$ every complementary length-five interval contains a hit, so $a_i\le5$ and $6\le b_i\le10$ since the other five gaps total at most $25$. Thus $S=7\cdot37-31-2\cdot62=104$.

Call $b_i$ short if $b_i\le10$, and let $k$ be their number and $T$ their sum. Regard a pair $b_i$ as the edge joining two successive gaps. Set
\[
 d(t)=17-t-w(t)=\begin{cases}3&t\le5,\\ t-6&6\le t\le10,\\17-t&t\ge11,\end{cases}
 \qquad D=\sum_i d(a_i).
\]
The single gaps contribute $17r-31-D$. The short pairs contribute at most $\min(12k,23k-2T)$, since $b_i\ge2$. In the second estimate each $b_i\le5$ allows a further saving $9-b_i$.

For $r=4$, the opposite pairs sum to $31$, so $k\le2$. If $k\le1$, the singles contribute at most $\max(3\cdot13,4\cdot17-31)=39$, according as any gap exceeds ten or none does. If $k=2$, the short pairs must be $x+y,y+z$ where $11\le x+y+z\le19$. The remaining single gap contributes zero. At least one of $x,y,z$ is at most five. Using $w(t)\le17-t$ for the five contributing terms, with a saving of three for this small gap, gives $S\le85-2(x+y+z)-y-3\le59$.

For $r=5,6$ each $b_i\le20$ by the complementary triple bound. Two gaps of size at least eleven must therefore be nonadjacent, in which case $S\le13(r-2)+12(r-4)$ suffices. Assume henceforth there is at most one such gap, and write $g=\max_i a_i$.

For $r=5$ we have $k\le3$ since $4\cdot10+20<62$. If $k=3$ then $T\ge62-2\cdot20=22$. Hence all pairs contribute at most $\max(24,69-44)=25$. It suffices to have $D\ge5$. When $g\le10$, one gap $s\le5$ gives $D=3+31-s-24\ge5$ if it is unique, and two or more give $D\ge6$. If no such gap occurs then $k=0$ and $S\le54$. When $g\in\{11,12\}$ we have $d(g)\ge5$. When $13\le g\le18$, at least two other gaps are at most five, giving $D\ge6-1=5$. When $g=19$, three are at most five, giving $D\ge9-2=7$.

For $r=6$ each triple sum lies in $[11,20]$, in particular $g\le18$. Each parity class of the $b_i$ sums to $31$, so $k\le4$. We must show that the pairs contribute at most $18+D$.

\emph{First suppose $g\le10$.} For $g=6$, either five gaps are six and the sixth is one (pair contribution $18$), or $D\ge6$. For $7\le g\le10$, we have $D\ge g$ since at least two gaps are at most five and $d(g)=g-6$. Thus $k\le2$ is settled. If $k=3$, three disjoint short pairs are impossible. Three consecutive short pairs have sum at least $22$ by adding the two constituent triple inequalities. Two consecutive and an isolated short pair have sum $31-a+b$, where $a$ is the unused gap and $b$ the doubly used gap, hence also at least $22$. The pair contribution is then at most $25$, sufficient for $g\ge7$. For $g=6$ instead use $T\ge62-3\cdot12=26$. If $k=4$ and the two long pairs are disjoint, their sum is at most $\min(29,4g)$, so the short contribution is at most $92-2(62-\min(29,4g))\le18+D$. If the long pairs meet, their sum is at most $20+g$ by the triple bound. The short contribution is at most $8+2g\le18+D$ when $g\ge7$. For $g=6$ the same estimate follows by bounding each long pair by $12$.

\emph{Now suppose $11\le g\le18$.} Write the gaps as $g,x,y,z,u,v$. Then $x+y,u+v,x+v\le20-g$, so $k=2,3$ or $4$. Put $D'=D-(17-g)$. Counting gaps at most five among the five totaling $31-g$ gives
\[
 D'\ge6\ (g=11),\quad D'\ge9\ (g=12,13),\quad D'\ge12\ (g\ge14),
\]
the last bound following from $x,y,u,v\le19-g$. Also $z\ge g-9$ from the two triples $x+y+z,z+u+v$. Thus $D\ge6$, settling $k=2$. For $k=3$ the short pairs are $x+y,u+v$ and one of $y+z,z+u$, so $T\ge32-g$ and their contribution is at most $5+2g$. For $k=4$ the other two pairs sum to $2g+x+v\le g+20$, so the short contribution is at most $8+2g$. Consequently it suffices that
\[
 D'+\text{additional savings}\ \ge\begin{cases}3g-30&k=3,\\3g-27&k=4.\end{cases}
\]
For $g\le12$ this holds directly. For $g\ge15$, $D'\ge12+g-15$ and each of $x+y,u+v\le20-g\le5$ saves at least $g-11$, as required.

Only $k=4$, $g\in\{13,14\}$ remains. Here there is a further saving $2(20-g-x-v)$ in the long-pair estimate. If $g=14$, either $x+y$ or $u+v$ is at most five, saving at least four, or both equal six, forcing $z=5$ and $D'\ge15$. If $g=13$, we need only consider $D'<12$. Then two of the five remaining gaps are at least six, with the other three totaling at most six. Adjacent gaps of size at least six are impossible since all four intervening pairs are short. Adjacent small gaps give a short pair of size at most five, saving at least four. Otherwise the small gaps are $x,z,v$, and $x+v\le5$ saves at least four in the long-pair estimate. This proves the claim.

Finally $\sum_t w(t)=90$ and $\Pr(R>0)\ge6/7$, so
$90(1+2\eta/5)\le\E S\le90+15\eta-6/7$, a contradiction.

\paragraph{A further joint obstruction.}
If $P(16)\le4$ then $P(26)\ge7$. Suppose to the contrary that $P(16)\le4$ and $P(26)\le6$, so every coincidence word has $r\le7$. For $t=1,\ldots,15$ let
\[
 p(1)=5,\quad p(4)=6,\quad p(5)=12,\quad p(9)=3,\quad p(10)=6
\]
and take the other $p(t)$ to be zero. We claim
\[
 D'=\sum_{t=1}^{15}(t+p(t)/3)J_t,\qquad F=15\binom r2-D'\le94+\tfrac{19}2(r-6).
\]
For $r\le3$ use $F\le14\binom r2$. For $r=4$ we need $D'\ge15$. If $D=\sum tJ_t<15$, all distances are at most nine, so the points lie in an interval of diameter nine (place them in $[-9,9]$ and compare the extreme points). For the three gaps $a,b,c$ in this interval, $D=3a+4b+3c<15$. All three are one, or exactly one is two, and both cases give $D'\ge15$. For $r=5$ each gap is at most $15$. As in the length-seventeen argument, the excess of the two-gap sums is at most $\max(25,2(15-2))=26$, whence $D'\ge31+62-26=67$.

For $r=7$ the gaps $a_i$ are at most five, so $D=186$. Each one-gap distance contributes at least $2(a_i-3)$ to $p/3$ and each two-gap distance contributes at least $a_i+a_{i+1}-8$. Thus $D'\ge186+20+6=212$.

It remains to prove $D'\ge131$ for $r=6$. Each adjacent sum is at most $15$, so the first two distance ranks sum to $93$. Let $S$ be the sum of the three shorter opposite arcs. If their starts alternate, $S=31+a_1+a_3+a_5$ up to rotation. A failure of $D'\ge131$ would require the three odd gaps, including their penalties $p/3$, to cost less than seven. Each costs at least two, so the odd gaps are $2,2,2$ or $1,2,2$, in either order. There can be no other penalty. Each even gap is at most twelve since it lies between two odd gaps in a shorter opposite arc, and borders a two. Neither this gap nor its sum with two may incur a penalty, leaving only $6,11,12$ as possibilities. Three such gaps cannot sum to $25$ or $26$.

If the starts are consecutive, denote the gaps by $a,b,c,d,e,u$ so the shorter arcs start with $a,b,c$. Set $x=15-u-a$, $y=15-u-e$, and $B=b-1-x$, $B'=d-1-y$. These four integers are nonnegative since $a+b+c,c+d+e\le15$ and $a+u,e+u\le15$. Then
\[
 S=32+c+x+y,\quad u=1+c+B+B',\quad b+c+d=u+1+x+y\le15.
\]
Define
\begin{align*}
 L_c(B,x)&=3x+p(B+1+x)+p(B+1+c+x)+p(15-B)+p(15-B-c),\\
 W&=p(u)+p(u+1+x+y)+p(15-u-x)+p(15-u-y).
\end{align*}
Collecting the distances by rank and discarding the two nonnegative penalties $p(15-x)$ and $p(15-y)$ from the adjacent pairs involving $u$, it suffices to prove
\[
 L_c(B,x)+L_c(B',y)+W\ge N_c:=18-3c-p(c).
\]
Only $c=1,2,3$ need checking, with $N_c=10,12,9$ respectively. The following small tables give a direct verification. In the first table the notation $B_x$ means $(B,x)$ and entries list all pairs whose $L_c$ can occur in a sum of two such values below $N_c$. They follow by substituting $0\le x\le3$ and $0\le B\le13-c-x$ in the four terms of $L_c$.
\[
\begin{array}{c|c|l}
 c&L_c&B_x\\\hline
1&0&1_0,12_0\\
1&3&6_0,7_0,0_1\\
1&5&0_0\\
1&6&2_0,11_0,3_2,8_2\\
1&9&5_0,8_0,1_1,4_1,6_1,8_1,11_1,2_3,3_3,7_3,8_3\\
2&5&0_0\\
2&6&1_0,5_0,6_0,7_0,11_0,4_1,7_1\\
3&3&1_1,9_1
\end{array}
\]
For each pair of rows of the same $c$ with sum below $N_c$, retain the choices with $B+B'+x+y\le13-c$. Substitution in $W$ gives the following minima. For instance, for $c=1$ and $L$ values $0,3$, the pair $12_0$ is excluded, and pairing $1_0$ with $6_0,7_0,0_1$ gives $W=9,30,12$.
\[
\begin{array}{c|cccccccc}
c=1&(0,0)&(0,3)&(0,5)&(0,6)&(0,9)&(3,3)&(3,5)&(3,6)\\
\min W&18&9&6&6&3&6&3&5\\\hline
c=2&(5,5)&(5,6)\\
\min W&6&3\\\hline
c=3&(3,3)\\
\min W&3
\end{array}
\]
This proves the claimed bound in all cases. The coefficients in $F$ are nonnegative with sum $283/3$, giving
\[
 \tfrac{283}3(1+2\eta/5)\le\E F\le94+\tfrac{19}2\eta,
\]
which is impossible.

The sharp sums follow from these implications, the single-window
bounds of Section~\ref{sec:individual} and the profile of D.
\end{proof}

\subsection{The key inequality for Proposition~\ref{pair821}}\label{pairproof}

\begin{proof}[Proof that $P(8)+P(21)\ge9$]
The separate minima are $3$ and $5$. Suppose for a contradiction
that $P(8)\le3$ and $P(21)\le5$. Fix a coincidence word and write $r$
for its number of hits. Averaging at length $21$ gives $r\le7$. Whenever $r\ge4$ every three consecutive
gaps sum to at least eight, and whenever $r\ge6$ every five consecutive gaps
sum to at least $21$.

We explain the choice of test. By \eqref{center}, any nonnegative
coefficients $f(t)$ with sum $S$ give
$\E\sum_t f(t)J_t\ge S(1+2\eta/5)$. It therefore suffices to bound
the same sum on each word by $A+B(r-6)$ for some $A<S$ and
$B\le2S/5$, since $\E(r-6)=\eta\ge0$. The following test uses a
linear weight on short arcs, a correction at distance one and a
constant weight on long arcs. Assign a pair at distance $t$ the score
\[
 f(t)=13(10-t)_+-3\mathbf1_{\{t=1\}}+33\mathbf1_{\{t\ge11\}}.
\]
For an arc longer than $15$ use $f(31-t)$ instead. Write $F=\sum_{t=1}^{15}f(t)J_t$.
We claim $F\le743+99(r-6)$. For $r\le3$ use $114\binom r2$.
In fact a triple has score at most $332$, since at most two distances
can be one and every other score is at most $104$.

\paragraph{Four hits.}
We show the stronger bound $F\le462$. If all gaps are at most ten,
the singles contribute at most $13(40-31)=117$ and the two other pairs
contribute at most $208$. Two gaps of size at least eleven split the
hits into two groups. Between groups each pair costs $33$, giving at most
$\max(332+3\cdot33,2\cdot114+4\cdot33)=431$.
With exactly one gap at least eleven, the other three gaps $x,y,z$ total
$u\in[8,20]$. The extreme pair costs at most $33$.
If $x+y$ or $y+z$ exceeds ten the total is at most
$13(30-u)+33+33+104\le456$. Otherwise $F\le13(50-2u-y)+33\le462$.

\paragraph{Five hits.}
The target is $644$. If all gaps are at most ten, at most three
adjacent sums are at most ten, since their total is $62>4\cdot10+20$.
Thus $F\le13(50-31)+3\cdot104+2\cdot33=625$.
Two gaps of size at least eleven again give two groups, with total at most
$\max(462+4\cdot33,332+114+6\cdot33)=644$.
Otherwise let $x,y,z,v$ be the four gaps of size at most ten in order,
with sum $u$ and $h=y+z$. Then $9\le u\le20$ and $u+h\ge16$
by the two triple bounds.
For $u\le10$, all ten pair scores arise from arcs in this interval,
giving $F\le1300-13(4u+2h)$. For $u=10$ this suffices,
and for $u=9$ we save a further six since $x=v=1$.

Suppose $u\ge11$. The four gaps contribute at most $13(40-u)$,
and both triple arcs and the whole interval each contribute at most $33$.
Thus the terms for $x+y,h,z+v$ may total up to $25+13u$.
If at least two of these exceed ten they contribute at most
$2\cdot33+104=170$, with $u\ge13$. If only $h$ exceeds ten the
bound is $33+13(20-u)$ and $u\ge13$. If only $x+y$ exceeds ten,
then $h+z+v\ge9$ and the bound is $33+13\cdot11=176$,
with $u\ge13$. The case of $z+v$ is symmetric.
If all three are at most ten they contribute at most $13(30-u-h)\le182$.
This suffices for $u\ge13$. For $u=11,12$ put $e=u+h-16$.
Each of the two triple arcs of size eight saves seven from its allowance
of $33$, and the two triple sums total $16+e$. The total saving is
at least $13e+7(2-e)_+\ge14$, sufficient even for $u=11$.

\paragraph{Six hits.}
All gaps are at most ten by complementation. The singles score
$377-3J_1$, and each of the three opposite pairs costs at most $33$.
Call an adjacent sum short if at most ten. Let $k$ be their number
and $T$ their total. Each parity class of the six sums totals $31$,
so $k\le4$. Since each longer sum is at most twenty,
\[
 F\le377-3J_1+99+13(10k-T)+33(6-k).
\]
For $k=0$ this suffices. For $k=1$ the bound suffices if $T\ge3$,
and if $T=2$ then $J_1\ge2$.
For $k=2$ disjoint short pairs of gaps give $T\ge11$.
Overlapping pairs give $T\ge9$. The bound suffices for $T\ge10$,
and $T=9$ requires a shared unit gap and a triple of sum eight, saving
three on the gap and seven on the opposite pair.
For $k=3$ three disjoint pairs are impossible. Two overlapping pairs
and a separate pair give $T\ge31-10+1=22$.
Three successive pairs give $T\ge16$ by adding the two triple bounds.
For $T\ge18$ the estimate suffices. For $T=16,17$ at least $18-T$
of these two distinct opposite pairs have distance eight, saving
$7(18-T)$ and giving $F\le743$.
For $k=4$ the two longer pairs total at most $33$.
Indeed if disjoint they use at most $29$, and otherwise the union is
a triple of sum at most $23$ and the shared gap is at most ten.
Thus $T\ge29$, as required.

\paragraph{Seven hits.}
Adjacent sums are at most ten by complementation, so triple sums are
at least eleven since four gaps total at most twenty.
The first two ranks contribute at most $13(140-31-62)$ and the third
contributes $7\cdot33$, giving $F\le842$.
Finally $f$ is nonnegative and $\sum_t f(t)=747$, so the centered
moment bound gives
$747(1+2\eta/5)\le\E F\le743+99\eta$, a contradiction.
\end{proof}

\section{Five inequalities for comparisons with six hits}\label{checks}
We give the remaining arithmetic for Theorem~\ref{p22} and two
additional exclusions used in the stability proof.
\begin{lemma}\label{twosix}
When $\lambda=6$ and $s_5=21$, one has $s_4\le13$ and
either $s_2\le3$ or $s_3\le6$.
\end{lemma}
\begin{proof}
We have $R=6$ and $\E J_t=1$ at every nonzero distance.
Use the following coefficient vectors, in order of increasing distance.
\begin{center}\begingroup\normalsize\setlength{\tabcolsep}{2.4pt}
\begin{tabular}{@{}crrrrrrrrrrrrrrrr@{}}\toprule
Test&1&2&3&4&5&6&7&8&9&10&11&12&13&14&15&$\sum v_t$\\\midrule
IV&43&43&42&45&42&30&14&0&$-13$&$-22$&$-13$&$-16$&$-19$&$-24$&$-23$&129\\
V&22&17&11&4&4&2&0&0&$-1$&$-5$&$-2$&$-1$&$-1$&$-1$&$-1$&48\\\bottomrule
\end{tabular}\endgroup\end{center}
In test IV assume $s_4\ge14$. In test V assume $s_2\ge4,s_3\ge7$.
These are the two ways to violate the conclusion. For $R=6$,
the five-gap minimum is $31-\max g_i$, and the four-gap minimum
is $31-\max(g_i+g_{i+1})$. Thus $s_5=21$ bounds each gap by ten
and test IV bounds each adjacent sum by seventeen.
The calculation below gives $\sum_t v_t(1-J_t)>0$ for every
comparison under each respective assumption. Its mean is zero.
This proves the two exclusions.
\end{proof}

\paragraph{Common reduction.}
Write the six cyclic gaps as $g=(a,b,c,d,e,f)$. Choose the
smaller alternating sum $h=a+c+e\le15$. Rotation by two and
reflection preserving the odd positions permute $a,c,e$ in all six
ways. Put $G=9$ for the three rows of \eqref{eq:22point}, since
$d_5\ge22$ there. Put $G=10$ for IV and V since $d_5\ge21$.
In both cases the ranges are
\[
 \max(3,31-3G)\le h\le15,\quad
 1\le a\le c\le e=h-a-c\le G,\quad
 1\le b\le G,\quad u=31-h-b .
\]
The remaining variable runs over
\begin{equation}\label{lastfree}
  \max(1,u-G)\le d\le\min(G,u-1),\qquad f=u-d .
\end{equation}
Put $B_i=g_i+g_{i+1}$, $C_i=B_i+g_{i+2}$, with cyclic indices,
and $\bar v(x)=v_{\min(x,31-x)}$. The pair sum is
\begin{equation}\label{tablecalc}
 Q_v(g)=\sum_{i=1}^6\big(\bar v(g_i)+\bar v(B_i)\big)
                          +\sum_{i=1}^3\bar v(C_i).
\end{equation}
The last sum counts the three opposite pairs once each.
For IV retain only $\max B_i\le17$. For V retain only
$\min B_i\ge4$ and $\min C_i\ge7$. The deficits in these tests are
$\sum_t v_t-Q_v(g)$.

For each of the three rows of \eqref{eq:22point} write
$\psi(t,x)=g_{t,\min(x,t-x)}$ when $t=8,9$ and $\min(x,t-x)\le3$,
and zero otherwise, using the coefficients of that row.
Four gaps sum to at least $13$ when $G=9$. Hence only arcs of
two or three gaps contribute triple terms. The deficit is
\[
 \Omega-Q_{f_\bullet}(g)-
 \sum_{i=1}^6\big(\psi(B_i,g_i)+\psi(C_i,g_i)+\psi(C_i,g_{i+2})\big).
\]
\paragraph{Reducing the three scores to sums of one-variable functions.}
Here is a shorter arithmetic check for I--III. It also accounts
for triple terms from either orientation of an opposite pair.
Write $v_t=f_t$ for the pair coefficients of the current test and
define
\[
 \begin{aligned}
 U_{ij}(x)={}&\bar v(x)+\bar v(i+x)+\bar v(x+j)+\bar v(i+x+j)\\
 &+\psi(i+x,i)+\psi(x+j,j)
    +\psi(i+x+j,i)+\psi(i+x+j,j).
 \end{aligned}
\]
For the three opposite pairs we have used the arcs
$a+b+c,c+d+e,e+f+a$ in their respective $U$ terms.
An opposite orientation can carry a triple term only if its
sum is eight or nine, so the chosen arc must have sum at least
$22$. Since the free gaps are at most nine, this would require
the two fixed gaps of the chosen arc to sum to at least $13$.
Only $c,e$ can do so. Indeed $a+e\ge13$ would give
$c\le2$ by $h\le15$, contradicting $a\le c$ and $e\le9$.

Fix $d$ and let $v'=31-h-d=b+f$. The only additional terms
are therefore $\psi(a+v',b)+\psi(a+v',f)$ from the arc $f+a+b$.
For each such $d$ the largest score is exactly
\[
 \begin{aligned}
 &\bar v(a)+\bar v(c)+\bar v(e)+U_{ce}(d)\\
 &\quad+\max_{\max(1,v'-9)\le x\le\min(9,v'-1)}
   \big\{U_{ac}(x)+\psi(a+v',x)
    +U_{ea}(v'-x)+\psi(a+v',v'-x)\big\}.
 \end{aligned}
\]
The maximum is over integers, and an empty interval discards $d$.
For instance, for $(a,c,e)=(1,6,7)$ the least deficits at each $d$
are as follows, with individual minima taken in the three tests.
\[
\begin{array}{c|rrrrrrrrr}
 d&1&2&3&4&5&6&7&8&9\\\hline
 \mathrm I&221&223&124&66&52&1&1&0&55\\
 \mathrm {II}&667&735&416&219&163&0&0&0&155\\
 \mathrm {III}&442&484&273&144&107&0&0&0&107
\end{array}
\]
At $d=8$ all three zero deficits are realized by $b=6,f=3$.
At $d=9$ the opposite arc $f+a+b$ has length nine and the
additional terms must be retained.

\paragraph{Assembly of the five tests.}
For example, take $(a,c,e)=(2,3,4)$, $b=7$ and $G=9$.
Then $u=15$ and $6\le d\le9$. In order of increasing $d$ the
deficit vectors are
\[
 (292,936,614),\ (167,576,377),\ (239,868,567),\ (252,850,559).
\]
Taking the minimum first over \eqref{lastfree}, then over $b,c,a$
gives the following entries. The last three columns count the retained
tuples before minimization, counting ties in the choice of orientation
according to the displayed ranges. A dash means an empty range.
\begin{center}\normalsize
\begin{tabular}{@{}r|rrr|rr|rrr@{}}\toprule
$h$ & I & II & III & IV & V & $n_{\rm I\text{--}III}$ & $n_{\rm IV}$ & $n_{\rm V}$\\\midrule
3 & -- & -- & -- & 176 & 9 & 0 & 6 & 6\\
4 & 244 & 925 & 594 & 139 & 6 & 1 & 10 & 10\\
5 & 164 & 658 & 419 & 99 & 8 & 6 & 30 & 30\\
6 & 102 & 429 & 269 & 46 & 9 & 18 & 63 & 63\\
7 & 95 & 366 & 233 & 4 & 9 & 40 & 112 & 111\\
8 & 86 & 300 & 198 & 3 & 6 & 75 & 180 & 176\\
9 & 74 & 279 & 180 & 3 & 4 & 147 & 315 & 298\\
10 & 52 & 192 & 122 & 3 & 2 & 224 & 421 & 393\\
11 & 7 & 19 & 11 & 2 & 2 & 360 & 577 & 543\\
12 & 3 & 0 & 0 & 2 & 2 & 495 & 715 & 701\\
13 & 0 & 0 & 0 & 1 & 2 & 624 & 816 & 808\\
14 & 0 & 0 & 0 & 1 & 2 & 684 & 880 & 901\\
15 & 0 & 0 & 0 & 1 & 2 & 780 & 957 & 973\\
\bottomrule\end{tabular}
\end{center}
The first three columns of deficits are nonnegative, and the last
two are strictly positive, as required.

\section{Additional mixed window inequalities}\label{app:window}
\subsection{Proof of Theorem~\ref{th:elevencost}}
\begin{proof}
Averaging gives $11\lambda\le93$. We rule out the following four cases,
always under $P(11)\le3$.
\[
\begin{array}{cl}
\mathrm{I}& P(18)\le5,\quad \lambda\le7\\
\mathrm{II}& P(19)\le5,\quad P(4)\le2\\
\mathrm{III}& P(19)\le5,\quad P(15)\le4\\
\mathrm{IV}& P(19)\le5,\quad (P(23)\le6\ \text{or}\ P(27)\le7).
\end{array}
\]
In each case use the corresponding row of coefficients below and put
\[
 F=\sum_{t=1}^{15}f_tJ_t+\sum_{(d,i)\in\mathcal I_{\rm tr}} b_{d,i}T_{d,i},
 \qquad \mathcal I_{\rm tr}=((12,1),(13,1),(14,1),(16,1),(13,2)).
\]
Here $T_{16,1}$ counts both choices of the interior point, even
though the two resulting triples are translates of one another.
Write $\delta(d)=\min(d,31-d)$, so $J_{16}=J_{15}$.
The assertion about a single coincidence word in each case is
\begin{equation}\label{eq:elevenword}
 F\le S+\kappa(r-6)-1,\qquad S=\sum_{t=1}^{15}f_t.
\end{equation}
\begingroup\normalsize
\setlength{\arraycolsep}{3pt}
\[
\begin{array}{c|rrrrrrrrrr}
 & f_1&f_2&f_3&f_4&f_5&f_6&f_7&f_8&f_9&f_{10}\\ \hline
\mathrm{I}&528&512&490&414&348&291&221&172&124&77\\
\mathrm{II}&67&57&47&35&27&28&15&12&7&5\\
\mathrm{III}&142&139&114&89&82&68&53&37&33&20\\
\mathrm{IV}&1356&1580&1356&1106&972&781&602&305&318&157
\end{array}
\]
\[
\begin{array}{c|rrrrr|rrrrr|rrr}
 & f_{11}&f_{12}&f_{13}&f_{14}&f_{15}&
 b_{12,1}&b_{13,1}&b_{14,1}&b_{16,1}&b_{13,2}&S&\kappa&5\mu\\\hline
\mathrm{I}&-60&-50&-46&0&0&80&45&0&0&70&3021&484&6276\\
\mathrm{II}&0&0&1&0&0&0&0&0&0&0&301&50&602\\
\mathrm{III}&-14&-14&4&7&0&35&0&0&0&0&760&112&1562\\
\mathrm{IV}&-166&-204&-41&-10&-32&415&95&25&40&0&8080&1262&16850
\end{array}
\]
\endgroup

To see why \eqref{eq:elevenword} suffices, apply \eqref{triple}
to every triple term. This adds $2b_{d,i}/5$ to the coefficient
of $\E J_t-1$ at each of $i,d-i,\delta(d)$, counting repetitions.
All resulting coefficients are nonnegative. For example, row IV at
$t=15$ gives $-32+2\cdot(2/5)40=0$. By \eqref{center} we obtain
\[
 \E F\ge S+\mu\eta,\qquad
 \mu=\frac25\left(S+\frac65\sum b_{d,i}\right)
               -\frac6{25}\sum b_{d,i}
      =\frac25S+\frac6{25}\sum b_{d,i}.
\]
Since $\mu>\kappa$ in every row, this contradicts the expectation
of \eqref{eq:elevenword}.

\paragraph{Finite arithmetic for \eqref{eq:elevenword}.}
The following verification uses only sums of gaps. Define the slack to be
$S+\kappa(r-6)-F$. For $r\le2$, use $F\le0$ when $r\le1$
and $F\le\max f_t$ when $r=2$. For $r=3$, order the gaps as
$x\le y\le31-x-y$, which suffices by rotation and reflection.
Take $1\le x\le10$ and $x\le y\le\lfloor(31-x)/2\rfloor$.
In row II also impose $x+y\ge4$. The minimum slacks in order are
$1,2,1,2$, attained at $(x,y)=(1,1),(1,3),(1,1),(1,1)$ respectively.
For the calculation, sum $f_{\delta(t)}$ over the three gaps $t$,
then add $b_{d,i}$ whenever the gap multiset is
$\{i,d-i,31-d\}$. For $(d,i)=(16,1)$ the gaps are $1,15,15$.
Both interior positions in the definition of $T_{16,1}$ contribute,
so add the coefficient twice.

For $r\ge4$ put $u_{k,j}=\sum_{h=0}^{j-1}a_{k+h}$ with indices
read cyclically, and write $m_j=\min_k u_{k,j}$ for $j<r$ and
$m_j=31$ otherwise. A word must have $m_3\ge11$. The further
conditions used to select the rows are
\[
\begin{array}{cl}
\mathrm{I} & r\le7,\quad m_5\ge18\\
\mathrm{II} & m_5\ge19,\quad m_2\ge4\\
\mathrm{III} & m_5\ge19,\quad m_4\ge15\\
\mathrm{IV} & m_5\ge19,\quad (m_6\ge23\ \text{or}\ m_7\ge27).
\end{array}
\]
For a fixed list of gaps extend $f_t$ by zero for $t>15$ and
$b_{d,i}$ by zero off $\mathcal I_{\rm tr}$. Then
\begin{equation}\label{eq:elevencalc}
 F=\sum_{k=1}^r\sum_{j=1}^{r-1}\left(
 f_d+\sum_{\ell=1}^{j-1}b_{d,\min(u_{k,\ell},\,d-u_{k,\ell})}
 \right),\qquad d=u_{k,j}.
\end{equation}
Indeed the outer sum counts the short orientation of each pair once
for the $f$ terms. The inner sum counts the specified interior points,
using the indicated orientation even when $d=16$.

Let $g$ and $a$ be the largest and smallest gaps, respectively.
The arrays below give the least slack over all lists and all applicable
rows at the given $r,g,a$. A dash denotes an empty class.
The ranges are short because every three-gap sum is at least eleven
and every five-gap sum is at least eighteen when $r\ge6$.
Thus $g\le20,19,13,9$ for $r=4,5,6,7$, respectively.
For $r=8$, every three-gap sum is $11$ or $12$ by complementation,
so $a_k=u_{k,3}+u_{k+3,3}+u_{k+6,3}-31$ lies in $[2,5]$.

Here are explicit arithmetic ranges for the entries. Fix $a_1=g$
and $a_j=a$ for one $2\le j\le1+\lfloor r/2\rfloor$ using rotation
and reflection. If $p$ places are unfilled and their sum is $v$,
the next entry ranges over the integers
\[
 \max\{a,v-(p-1)g\}\ \le x\le\
 \min\{g,v-(p-1)a\}.
\]
Any completed consecutive triple of gaps must sum to at least eleven.
A completed five-gap sum below eighteen when $r\ge6$ excludes the list.
For the last two gaps the same interval gives a single variable $x$
and the other gap is $v-x$. Minimize the applicable slacks
from \eqref{eq:elevencalc} first over this interval and then over the
earlier entries. As a count check, the numbers of distinct lists up to
rotation and reflection contributing to the arrays are
$490,1743,3542,1958,5$ for $r=4,5,6,7,8$, respectively.

\begingroup
\normalsize
\setlength{\arraycolsep}{3pt}
\[
\begin{array}[t]{c|rrrrrrr}
r=4 & \multicolumn{7}{c}{a}\\
 g & 1 & 2 & 3 & 4 & 5 & 6 & 7\\\hline
8 & - & - & - & - & - & - & 150\\
9 & - & - & - & 143 & 147 & 142 & 152\\
10 & 119 & 127 & 130 & 141 & 136 & 133 & 151\\
11 & 115 & 121 & 119 & 128 & 137 & 133 & -\\
12 & 90 & 102 & 104 & 119 & 133 & 128 & -\\
13 & 70 & 68 & 78 & 113 & 128 & 116 & -\\
14 & 51 & 51 & 79 & 111 & 118 & - & -\\
15 & 51 & 52 & 73 & 100 & 114 & - & -\\
16 & 52 & 51 & 72 & 99 & 110 & - & -\\
17 & 46 & 47 & 67 & 86 & - & - & -\\
18 & 39 & 44 & 58 & 84 & - & - & -\\
19 & 33 & 35 & 44 & 72 & - & - & -\\
20 & 24 & 30 & 40 & - & - & - & -\\
\end{array}
\qquad
\begin{array}[t]{c|rrrrrr}
r=5 & \multicolumn{6}{c}{a}\\
 g & 1 & 2 & 3 & 4 & 5 & 6\\\hline
7 & - & - & 134 & 137 & 135 & 122\\
8 & 98 & 108 & 110 & 122 & 127 & -\\
9 & 74 & 79 & 94 & 115 & 129 & -\\
10 & 64 & 69 & 79 & 109 & 127 & -\\
11 & 67 & 68 & 82 & 103 & 128 & -\\
12 & 54 & 55 & 73 & 101 & - & -\\
13 & 33 & 44 & 58 & 88 & - & -\\
14 & 33 & 43 & 55 & 87 & - & -\\
15 & 34 & 40 & 51 & 75 & - & -\\
16 & 29 & 36 & 40 & - & - & -\\
17 & 17 & 23 & 31 & - & - & -\\
18 & 10 & 15 & - & - & - & -\\
19 & 2 & - & - & - & - & -\\
\end{array}
\]
\[
\begin{array}[t]{c|rrrrr}
r=6 & \multicolumn{5}{c}{a}\\
 g & 1 & 2 & 3 & 4 & 5\\\hline
6 & 61 & 76 & 78 & 95 & 118\\
7 & 60 & 63 & 64 & 89 & -\\
8 & 54 & 55 & 64 & 91 & -\\
9 & 39 & 48 & 60 & 84 & -\\
10 & 31 & 35 & 43 & 85 & -\\
11 & 20 & 18 & 45 & 78 & -\\
12 & 1 & 1 & 29 & - & -\\
13 & 15 & 105 & 136 & - & -\\
\end{array}
\qquad
\begin{array}[t]{c|rrrr}
r=7 & \multicolumn{4}{c}{a}\\
 g & 1 & 2 & 3 & 4\\\hline
5 & 41 & 23 & 1 & 1\\
6 & 1 & 7 & 1 & 41\\
7 & 1 & 1 & 1 & 66\\
8 & 1 & 1 & 21 & -\\
9 & 1 & 1 & 15 & -\\
\end{array}
\qquad
\begin{array}[t]{c|rrr}
r=8 & \multicolumn{3}{c}{a}\\
 g & 1 & 2 & 3\\\hline
4 & - & - & 7\\
5 & - & 1 & 1\\
\end{array}
\]
\endgroup
For instance, $(1,3,8,1,5,5,8)$ in row I gives a pair contribution
of $3254$ and a triple contribution of $250$, hence slack
$3021+484-3254-250=1$. The five lists for $r=8$, with their
least applicable slacks, are
\[
 \begin{array}{cc}
 (2,5,4,3,5,3,4,5)&1\\
 (3,4,4,3,5,3,4,5)&1\\
 (3,4,4,4,4,3,4,5)&1\\
 (3,4,4,4,4,4,3,5)&2\\
 (3,4,4,4,4,4,4,4)&7.
 \end{array}
\]
All entries are positive, as required.
\end{proof}

\subsection{Proof of Proposition~\ref{prop:newmixed}}\label{ap:mixed}
\begin{proof}
In each row of the next table suppose $s_2\ge u$, $s_3\ge v$,
$s_4\ge m$ and $s_6\ge n$. Here the threshold $s_j$ is $31$ if
$\lambda\le j$. A zero imposes no condition. The four threshold inequalities
imply $R\le7$ by $R\le\min(124/m,186/n)$. With $f=(f_1,\ldots,f_{15})$,
$S=\sum_t f_t$, define $Q_f=\sum_t f_t J_t$. We will prove in each
row that
\begin{equation}\label{eq:run15}
                  Q_f\le S-1+k(R-6).
\end{equation}
Since $f_t\ge0$ and $k\le 2S/5$, averaging contradicts
$\E Q_f\ge S(1+2\eta/5)$ from \eqref{center}.

\begin{center}
\normalsize
\begin{tabular}{@{}c|rrrr|rr|rrrr@{}}
Row &$u$&$v$&$m$&$n$&$S$&$k$&$r=4$&$r=5$&$r=6$&$r=7$\\\hline
 I &0&5&15&26&422&70&281&351&421&491\\
 II&3&0&15&26&15461&2311&10838&13149&15460&17771\\
 III&0&7&16&25&182&26&129&155&181&207\\
 IV&4&0&16&25&2158&273&1611&1884&2157&2430\\
 V&0&11&15&24&421&70&280&350&420&490\\
 VI&0&11&16&23&949&158&632&790&948&1106
\end{tabular}
\end{center}
The last four columns are the right side of \eqref{eq:run15}.
The weights in the same order are
\begin{center}
\normalsize
\setlength{\tabcolsep}{2.1pt}
\begin{tabular}{@{}c|rrrrrrrrrrrrrrr@{}}
 &$1$&$2$&$3$&$4$&$5$&$6$&$7$&$8$&$9$&$10$&$11$&$12$&$13$&$14$&$15$\\\hline
 I&53&51&47&41&31&40&34&28&21&20&22&15&11&8&0\\
 II&2004&1953&1718&1441&1039&1408&1196&1068&772&832&791&578&343&318&0\\
 III&30&29&24&19&14&10&13&11&9&8&7&5&3&0&0\\
 IV&359&352&302&214&163&118&184&135&86&103&87&45&10&0&0\\
 V&71&68&64&57&48&38&27&23&15&9&1&0&0&0&0\\
 VI&159&156&149&130&106&82&61&39&38&22&7&0&0&0&0
\end{tabular}
\end{center}
For $r=0,1,2,3$ use $0,0,f_1,2f_1+f_2$ respectively, since
at most two distances of a triangle are one. For $4\le r\le7$
we give the finite arithmetic below.

\paragraph{Reduction to one-variable maxima.}
Let $p=\lfloor r/2\rfloor$. Rotate the gaps so that
$h=a_1+a_3+\cdots+a_{2p-1}$ is minimal among cyclic rotations.
Thus $p\le h\le\lfloor31p/r\rfloor$ by averaging.
If $r=4,5,6$, sort these $p$ gaps into nondecreasing order.
This is allowed by reflection for $p=2$, and by reflection and
two-step rotations for $r=6$. For $r=7$ take $a_1\le a_5$ by
reflection and also fix $a_7$ in $[1,31-n]$.
All fixed gaps are positive. Their first $p$ values have sum $h$.
The other two or three gaps have fixed sum $B$ equal to $31$ less
the sum of all the fixed gaps.

For each choice of the fixed gaps, impose three types of conditions. In detail,
every gap is positive, every rotated alternating sum of $p$ gaps is
at least $h$, and each cyclic sum of $2,3,4,6$ gaps is at least
$u,v,m,n$ respectively whenever that many gaps are fewer than $r$.
For $r=7$ each gap is thus at most $31-n$. A sum containing two
or more free gaps can be expressed as $31$ minus the complementary
sum. This complementary sum involves at most one free gap. The conditions
reduce to intervals $I_i$ of integers for the free gaps $x_i$,
together with $\sum x_i=B$. Discard an inconsistent choice.
The pair sum also reduces to a constant $C$ plus one function
$U_i(x_i)$ per free gap. Indeed, sum
$\bar f(z)=f_{\min(z,31-z)}$ over forward arcs of ranks $1$ through
$p$ at every start, taking just the first $p$ starts at rank $p$
when $r=2p$. Replace arcs containing at least two free gaps by their
complements, which does not change their weights.

For clarity, start $M_0(0)=0$ with all other initial entries
$-\infty$, and for successive free gaps form
\[
 M_i(b)=\max_{x\in I_i}\{U_i(x)+M_{i-1}(b-x)\},\qquad 0\le b\le B ,
\]
with entries outside the range read as $-\infty$. This is just the
largest sum for the first $i$ free gaps of total $b$, by conditioning
on the last of them. For $r=6$ and gaps $a,b,c,d,e,g$, for instance,
the fixed gaps are $a,c,e$, the constant is $f_a+f_c+f_e$, and
the three functions, for $b,d,g$ respectively, are $U_{a,c}$,
$U_{c,e}$ and $U_{e,a}$, where
\[
 U_{i,j}(x)=\bar f(x)+\bar f(i+x)+\bar f(x+j)+\bar f(i+x+j).
\]
Their intervals are
$[\max(1,u-i,u-j,v-i-j),\min(31-m-i,31-m-j,31-v-i-j)]$.
For example, at $h=3$ in row I all fixed gaps equal one, so the
intervals are $[3,15]$ and $B=28$. The list of values
of $U_{1,1}(x)$ in this order is
\[
 160,143,145,136,111,90,83,79,63,45,27,8,8 .
\]
Only the last two entries require distances beyond $15$.
At $x=14$ use $\bar f(16)=f_{15}$, and at $x=15$ use this identity
and $\bar f(17)=f_{14}$. The largest sum from three entries whose
gap values total $28$ is $262$, attained at $6,11,11$. Adding $3f_1$ yields $421$.

The table gives the largest $C+M_i(B)$ after the final free gap,
over the stated choices with $r,h$ fixed. A dash denotes an empty
range. For $r=7$ the same recurrence gives empty ranges for all
omitted rows with $3\le h<6$. Every entry is at most the corresponding bound in the first
table, proving \eqref{eq:run15} and the proposition.
\end{proof}

\begin{center}\normalsize
\setlength{\tabcolsep}{2.55pt}
\renewcommand{\arraystretch}{1.07}
\begin{tabular}{@{}rr|rrrrrr|rr|rrrrrr@{}}\toprule
$r$&$h$&I&II&III&IV&V&VI&$r$&$h$&I&II&III&IV&V&VI\\\midrule
4&2&266&10838&107&1611&176&407&6&3&421&15460&181&2157&292&691\\
&3&274&10108&115&1508&187&421&&4&417&15457&180&2145&307&698\\
&4&280&10385&123&1602&195&456&&5&421&15460&179&2130&326&728\\
&5&279&10242&128&1567&209&471&&6&421&15460&181&2157&349&792\\
&6&263&9518&129&1575&223&498&&7&421&15456&181&2157&382&858\\
&7&259&9190&123&1387&229&519&&8&418&15340&181&2142&410&866\\
&8&246&9051&122&1274&238&538&&9&421&15311&180&2108&406&875\\
&9&235&8771&117&1280&242&548&&10&418&15329&179&2084&412&879\\
&10&225&8306&113&1281&244&548&&11&418&15376&179&2058&411&914\\
&11&214&7857&109&1141&230&524&&12&418&15272&177&2038&415&924\\
&12&212&7641&104&1074&216&498&&13&421&15460&179&2065&414&935\\
&13&197&7362&97&1065&210&474&&14&421&15460&180&2047&420&938\\
&14&178&6596&92&1007&210&474&&15&418&15457&181&2072&420&948\\
&15&177&6549&89&930&210&474&7&6&---&---&---&---&468&---\\
5&2&316&12525&128&1743&281&633&&7&---&---&204&2425&482&1078\\
&3&327&12074&132&1698&292&630&&8&---&---&206&2430&486&1094\\
&4&333&12138&140&1750&300&647&&9&---&---&207&2430&490&1099\\
&5&337&12383&147&1750&309&654&&10&---&---&206&2425&490&1106\\
&6&331&12074&150&1716&312&677&&11&487&17709&207&2430&490&1106\\
&7&342&12299&151&1708&314&693&&12&491&17771&207&2426&490&1105\\
&8&324&12060&155&1665&310&684&&13&491&17771&203&2413&490&1104\\
&9&314&11805&148&1642&279&654&&&&&&&&\\
&10&305&11238&144&1571&262&615&&&&&&&&\\
&11&272&9970&124&1370&242&570&&&&&&&&\\
&12&261&9248&85&1071&186&417&&&&&&&&\\
\bottomrule\end{tabular}\end{center}

\section{Proof of the stability theorem}\label{app:stability}
Throughout this appendix $m_j$ denotes the local threshold $d_j$ of
one coincidence word, and $s_j$ the minimum over all comparisons.
\subsection{Excluding threshold vectors}
For two vectors of the same length, domination means coordinatewise
inequality $\ge$. We will use the following extra restrictions.
\begin{lemma}\label{exclude}
For $\lambda=6$, $(s_2,s_3,s_4,s_5)$ cannot dominate any vector in
F0--F6. For $\lambda=7$, $(s_2,s_3,s_4,s_5,s_6)$ cannot dominate any vector
in G1--G3. Each vector in the same row is excluded separately.
\end{lemma}
\begin{center}\begingroup\normalsize\setlength{\tabcolsep}{6pt}
\begin{tabular}{@{}cl@{}}\toprule
Test & Thresholds\\
\midrule
F0 & $(2,9,14,15)$\\
F1 & $(4,7,13,20)\quad (4,7,14,19)\quad (4,8,13,19)\quad (4,8,14,18)$\\
 & $(4,9,13,18)\quad (4,10,13,17)$\\
F2 & $(2,8,14,20)\quad (2,9,12,20)\quad (2,10,11,20)\quad (2,10,12,19)$\\
 & $(3,9,11,20)\quad (3,9,13,19)\quad (3,10,11,19)\quad (4,9,11,19)$\\
F3 & $(3,7,13,21)$\\
F4 & $(3,7,14,20)\quad (3,8,13,20)$\\
F5 & $(2,10,13,18)\quad (3,10,12,18)\quad (4,6,14,20)\quad (4,9,10,20)$\\
 & $(4,10,11,18)$\\
F6 & $(4,8,11,20)$\\
G1 & $(4,9,14,20,26)\quad (4,9,15,20,24)\quad (4,9,16,19,24)$\\
 & $(4,9,16,20,22)\quad (4,10,14,19,26)\quad (4,10,14,20,24)$\\
 & $(4,10,15,19,24)\quad (4,10,16,18,23)\quad (4,10,16,19,22)$\\
 & $(4,10,16,20,21)$\\
G2 & $(2,10,15,20,25)\quad (2,10,16,20,23)\quad (3,9,16,20,24)$\\
 & $(3,10,14,20,26)\quad (3,10,15,20,24)\quad (3,10,16,19,24)$\\
 & $(3,10,16,20,22)\quad (4,10,12,20,26)\quad (4,10,13,20,25)$\\
 & $(4,10,15,18,25)\quad (4,10,15,20,22)$\\
G3 & $(4,7,16,21,24)\quad (4,8,16,20,24)$\\
\bottomrule\end{tabular}\endgroup\end{center}

\begin{proof}
Each test uses one vector $f$, with $S=\sum_{t=1}^{15}f_t$, and one
slope $\kappa$. The entries in the columns numbered 1 to 15 are $f_t$.
\begin{center}\begingroup\normalsize\setlength{\tabcolsep}{2.1pt}
\begin{tabular}{@{}rrrrrrrrrrrrrrrrrr@{}}\toprule
Test & 1 & 2 & 3 & 4 & 5 & 6 & 7 & 8 & 9 & 10 & 11 & 12 & 13 & 14 & 15 & $S$ & $\kappa$\\
\midrule
F0 & -2 & -4 & -6 & -8 & -10 & -12 & -14 & -16 & -18 & -19 & -20 & -21 & -22 & -29 & -26 & -227 & 0\\
F1 & 412 & 323 & 218 & 108 & 91 & 78 & 1 & 0 & -19 & -53 & -75 & -83 & -169 & -138 & -119 & 575 & 0\\
F2 & 162 & 141 & 128 & 98 & 83 & 42 & 33 & 0 & -21 & -10 & -23 & -37 & -27 & -43 & -41 & 485 & 0\\
F3 & 30 & 28 & 20 & 21 & 15 & 12 & 2 & 0 & -5 & -7 & 0 & -3 & -5 & -4 & -5 & 99 & 0\\
F4 & 51 & 42 & 31 & 27 & 20 & 14 & 2 & -1 & 0 & -2 & -10 & -4 & -10 & -12 & -10 & 138 & 0\\
F5 & 139 & 116 & 97 & 76 & 55 & 36 & 20 & -6 & -29 & -54 & -57 & -55 & -64 & -72 & -67 & 135 & 0\\
F6 & 41 & 33 & 24 & 13 & 10 & 8 & 6 & 0 & 0 & -5 & -11 & -3 & -4 & -4 & -2 & 106 & 0\\
G1 & 559 & 453 & 365 & 244 & 208 & 151 & 136 & 103 & 87 & 56 & 39 & 11 & 0 & 0 & 0 & 2412 & 397\\
G2 & 65 & 56 & 50 & 44 & 37 & 28 & 22 & 17 & 11 & 6 & 1 & 0 & 3 & 2 & 0 & 342 & 51\\
G3 & 19 & 15 & 11 & 8 & 7 & 6 & 3 & 3 & 3 & 2 & 0 & 0 & 1 & 1 & 0 & 79 & 8\\
\bottomrule\end{tabular}\endgroup\end{center}

For an individual coincidence word write
\[
 Z=S+\kappa(r-6)-\sum_{t=1}^{15}f_tJ_t .
\]
If the set thresholds dominate a listed vector $v$, the local
thresholds $m_j$ dominate it for every word. We show $Z\ge1$ for every
such word in its test. In the F rows $R=6$ and $\E Z=0$. In the
G rows $f\ge0$ and $\kappa\le 2S/5$, so $\E Z\le0$ by \eqref{center}.
Either case yields the required contradiction.

For the G rows and $r=0,1,2,3$ the pair sums are at most $0,0,f_1$,
$2f_1+f_2$, respectively. In particular $S-6\kappa$ is $30,36,31$
in the three rows. These estimates suffice except for G1 at $r=3$.
In G1 we also have $m_2\ge4$. For the three circular distances
$x\le y\le z$ this implies $z\ge4$. Indeed, if all distances are
at most three, place the points in $[-3,3]$ about one of them.
The extreme points are then at most three apart, a contradiction.
If $x=1$, then $y\ge3$ by the triangle inequality, and
$F:=\sum f_tJ_t\le559+365+244=1168$.
If $x\ge2$, then $F\le2\cdot453+244=1150$.
Both bounds are below $2412-3\cdot397=1221$.

For $4\le r\le7$ use the reduction to one-variable
maxima in Section~\ref{ap:mixed}. For clarity, take
$p=\lfloor r/2\rfloor$ and
\[
 h=\min_i(a_i+a_{i+2}+\cdots+a_{i+2p-2}).
\]
Rotate to a minimum and fix these $p$ gaps, and for $r=7$ fix $a_7$
as well. All fixed gaps are positive with total at most $31-p$.
For each vector $v$ impose the lower bounds $v_j$ on all sums of
$j$ consecutive cyclic gaps with $j<r$, indexing entries starting at two. Also require
every rotated alternating sum to be at least $h$. There are at most
three free gaps of known total. Subtracting a sum involving two or
more free gaps from the total replaces it by a sum involving at most
one. Hence every restriction gives either a constant test or an
integer interval. The same substitution in the pair sum gives a sum
of functions of one gap, to which the preceding recurrence applies.
Take the least slack over all the fixed gaps and all alternatives
in the row.

For $r=6$, rotation and reflection induce all permutations of the
three alternating gaps. Write the cyclic list as $(i,x,j,y,k,z)$
with $i\le j\le k$ and $h=i+j+k\le15$. A free gap $x$ between
$i,j$ lies in
\[
 [\max(1,v_2-i,v_2-j,v_3-i-j),\
   \min(31-v_5,31-v_4-i,31-v_4-j,31-v_3-i-j)] .
\]
Also each fixed gap is at most $31-v_5$. With the analogous
intervals for $y,z$ and $x+y+z=31-h$, these conditions suffice.
Indeed a four-gap or five-gap sum is the complement of a pair or
a single gap, and a triple with two free gaps is the complement
of one with just one free gap. To check the F rows directly, put
\[
 \bar f(t)=f_{\min(t,31-t)},\qquad
 B_{ij}(x)=\bar f(x)+\bar f(i+x)+\bar f(x+j)+\bar f(i+x+j).
\]
The fifteen unordered pairs contribute exactly
\[
 \bar f(i)+\bar f(j)+\bar f(k)+B_{ij}(x)+B_{jk}(y)+B_{ki}(31-h-x-y).
\]
This counts six single gaps, six adjacent sums and one arc from
each complementary pair of three-gap arcs. For each $i,j,k$, the
interval for $y$ is intersected with the reflection of the interval
for $z$ about $(31-h-x)/2$. Maximizing over these two integer
intervals for $x,y$ and subtracting from $S$ yields the slack for
$r=6$. Thus the F rows require no estimates for other weights.

For example, F3 at $h=3$
fixes $i=j=k=1$. Since the free gaps sum to $28$ and are at most
$10$ each, their possible multisets are $\{8,10,10\}$ and
$\{9,9,10\}$. The contributions
$\bar f(x)+2\bar f(x+1)+\bar f(x+2)$ for $x=8,9,10$ are
$-17,-19,-10$. The largest pair sum is $90-17-20=53$,
giving the entry $99-53=46$.

The least slacks for $r=6$ are as follows.
\begin{center}\begingroup\normalsize\setlength{\tabcolsep}{4.8pt}
\begin{tabular}{@{}rrrrrrrrrrr@{}}\toprule
$h$ & F0 & F1 & F2 & F3 & F4 & F5 & F6 & G1 & G2 & G3\\
\midrule
3 & 7 & 2 & 139 & 46 & 24 & 110 & 5 & 57 & 49 & 3\\
4 & 7 & 3 & 116 & 44 & 16 & 90 & 10 & 77 & 37 & 4\\
5 & 1 & 14 & 87 & 35 & 16 & 40 & 12 & 131 & 36 & 3\\
6 & 2 & 23 & 70 & 9 & 12 & 30 & 7 & 190 & 26 & 4\\
7 & 1 & 3 & 44 & 5 & 6 & 22 & 4 & 92 & 24 & 3\\
8 & 1 & 10 & 12 & 7 & 2 & 21 & 2 & 103 & 19 & 3\\
9 & 1 & 11 & 4 & 1 & 1 & 2 & 6 & 85 & 20 & 3\\
10 & 1 & 24 & 16 & 1 & 2 & 1 & 5 & 138 & 11 & 1\\
11 & 1 & 5 & 1 & 1 & 3 & 1 & 2 & 135 & 11 & 3\\
12 & 1 & 3 & 1 & 1 & 1 & 1 & 2 & 20 & 1 & 4\\
13 & 1 & 2 & 1 & 1 & 2 & 2 & 3 & 26 & 5 & 4\\
14 & 3 & 7 & 1 & 1 & 1 & 2 & 3 & 4 & 2 & 4\\
15 & 5 & 2 & 1 & 1 & 1 & 1 & 3 & 15 & 4 & 4\\
\bottomrule\end{tabular}\endgroup\end{center}

For $r=4,5,7$ only the G rows are needed. A dash denotes an empty
range. At $r=7$ there are no feasible cases for $h=3,4$.
\begin{center}\begingroup\normalsize\setlength{\tabcolsep}{3.7pt}
\begin{tabular}{@{}rrrrr|rrrrr|rrrrr@{}}\toprule
$r$ & $h$ & G1 & G2 & G3 & $r$ & $h$ & G1 & G2 & G3 & $r$ & $h$ & G1 & G2 & G3\\
\midrule
4 & 2 & 71 & 43 & 3 & 4 & 14 & 400 & 49 & 23 & 5 & 12 & 1113 & 141 & 42\\
4 & 3 & 129 & 41 & 5 & 4 & 15 & 439 & 52 & 22 & 7 & 5 & 2 & 8 & --\\
4 & 4 & 145 & 32 & 5 & 5 & 2 & 50 & 19 & 6 & 7 & 6 & 55 & 4 & 2\\
4 & 5 & 173 & 22 & 4 & 5 & 3 & 98 & 12 & 7 & 7 & 7 & 1 & 2 & 2\\
4 & 6 & 52 & 16 & 3 & 5 & 4 & 109 & 4 & 7 & 7 & 8 & 3 & 2 & 2\\
4 & 7 & 37 & 13 & 7 & 5 & 5 & 155 & 7 & 8 & 7 & 9 & 2 & 1 & 4\\
4 & 8 & 4 & 2 & 9 & 5 & 6 & 3 & 10 & 6 & 7 & 10 & 2 & 1 & 4\\
4 & 9 & 107 & 20 & 14 & 5 & 7 & 3 & 17 & 9 & 7 & 11 & 3 & 1 & 4\\
4 & 10 & 172 & 36 & 18 & 5 & 8 & 170 & 20 & 11 & 7 & 12 & 126 & 2 & 5\\
4 & 11 & 249 & 47 & 19 & 5 & 9 & 341 & 34 & 16 & 7 & 13 & 380 & 3 & 7\\
4 & 12 & 307 & 50 & 19 & 5 & 10 & 432 & 68 & 20 &  &  &  &  & \\
4 & 13 & 355 & 49 & 22 & 5 & 11 & 526 & 94 & 22 &  &  &  &  & \\
\bottomrule\end{tabular}\endgroup\end{center}

Every nonempty entry is positive. This completes the proof.
\end{proof}

\subsection{From excluded vectors to stability}\label{reduction}
\begin{proof}[Proof of Theorem~\ref{main}]
For the gains in \eqref{gain} put
$g_{\min}=\min_{Y\in\mathcal Y}g_Y$. If $P(5)=2$ the profile is A and
we are done. Otherwise $s_2\le4$.

For $\lambda\ge8$, keep through $j=7$ in \eqref{positions}. The six
thresholds from $j=2$ to $7$ are bounded above respectively by
$(4,11,15,19,23,27)$, using $\lfloor31j/8\rfloor$ for $j\ge3$.
Thus the total is at least $247-99=148$ and $g_{\rm C}\le5$.
This proves the assertion in this case.

Now suppose $\lambda=6$ or $7$. Write
$(a,b,c,d,z)=(s_2,s_3,s_4,s_5,s_6)$, with $z=31$ if $\lambda=6$.
By \eqref{positions} we have
\[
 \sigma=75-(a+b+c+d+z),\qquad
 g_{\min}=\min\left\{
 \begin{aligned}
 &(b-9)_++(c-13)_++(d-17)_+,\\
 &(a-3)_++(b-8)_++(c-14)_++(d-19)_+,\\
 &(b-6)_++(c-13)_+
 \end{aligned}\right\}
\]
We prove
\begin{equation}\label{check}
 a+b+c+d+z+g_{\min}\le75 .
\end{equation}
Here are the precise ranges and reductions for the small arithmetic
table below. Denote by $[i,j]$ an integer interval.
\begin{itemize}
\item Take $2\le a\le4$, $a+1\le b\le10$ or $11$ for $\lambda=6$ or
$7$ respectively. Let $c$ run from $\max(2a,b+1)$ through $14$
or $16$ respectively. Take $\max(a+b,c+1)\le d\le21$, with
$d\le20$ if $b\ge8$ by Proposition~\ref{pair821}. The other restrictions
follow from Section~\ref{sec:five} and superadditivity of the thresholds.
\item For $\lambda=6$ discard $d=21$ if $c=14$ or if $a=4$ and $b\ge7$,
by Lemma~\ref{twosix}. Discard any quadruple dominating an F vector.
\item For $\lambda=7$ take $z\le26$ by averaging. If $b=11$ then $d\le17$, by
Theorem~\ref{th:elevencost}. Propositions~\ref{trade} and~\ref{prop:newmixed} give the following further caps.
\[
\begin{array}{c|l}
 z\le &\text{condition}\\\hline
25& b=11\text{ or }c=16\text{ or }(c\ge15\text{ and }(a\ge3\text{ or }b\ge5))\\
24& c=16\text{ and }(a=4\text{ or }b\ge7)\\
23& b=11\text{ and }c\ge15\\
22& b=11\text{ and }c=16
\end{array}
\]
Whenever the first four coordinates dominate the first four of a G
vector, also cap $z$ at one less than its last entry. Retain the
smallest cap for $z$, discarding it if below $\max(d+1,a+c,2b)$.
\end{itemize}
For fixed $a,b,c,d$ the largest permitted $z$ maximizes the left
side of \eqref{check}. Thus for each $a,b$ it suffices to take
the maximum over $c,d$. The entries are these maxima, with columns
indexed by $b$.
\begin{center}\begingroup\normalsize\setlength{\tabcolsep}{6pt}
\begin{tabular}{@{}rrrrrrrrrrr@{}}\toprule
$\lambda$ & $a$ & 3 & 4 & 5 & 6 & 7 & 8 & 9 & 10 & 11\\
\midrule
6 & 2 & 71 & 72 & 73 & 74 & 75 & 75 & 75 & 75 & --\\
6 & 3 & -- & 73 & 74 & 75 & 75 & 75 & 75 & 75 & --\\
6 & 4 & -- & -- & 75 & 75 & 75 & 75 & 75 & 75 & --\\
7 & 2 & 70 & 71 & 72 & 73 & 74 & 73 & 75 & 75 & 73\\
7 & 3 & -- & 72 & 73 & 74 & 75 & 74 & 75 & 75 & 74\\
7 & 4 & -- & -- & 73 & 74 & 75 & 75 & 75 & 75 & 75\\
\bottomrule\end{tabular}\endgroup\end{center}

For instance, with $\lambda=7$, $a=4$, $b=11$, the possible $c$ are
$12,\ldots,16$ and $15\le d\le17$. For $c=16$ one must have
$d=17$, $z\le22$, giving $g_{\min}=5$ and $4+11+16+17+22+5=75$.
The same bounds, grouping by $g_{\min}$ before adding it, give the following
maxima of $a+b+c+d+z$.
\[
\begin{array}{c|rrrrrr}
 g_{\min}&0&1&2&3&4&5\\ \hline
 \lambda=6&75&74&73&-&-&-\\
 \lambda=7&70&71&72&72&71&70
\end{array}
\]
This proves \eqref{check} and gives $\sigma\ge3$ when $\lambda=7$.
For completeness, $g_{\min}\le5$ follows directly from the third
expression for $g_{\min}$ whenever $\lambda=6$ or $b\le8$. For $\lambda=7$ and
$9\le b\le10$ we have $d\le20$. The second expression is
then at most five unless $(a,b,c,d)=(4,10,16,20)$, which is
excluded by G1 because $z\ge21$. For $b=11$, $d\le17$ makes
the first expression at most five.
Finally, if $\sigma=0$, \eqref{gain} gives $P(L)\ge P_Y(L)$
at every length for some $Y\in\mathcal Y$. Equality of the totals
forces equality throughout. The three profiles are distinct and
were constructed in Section~\ref{constr}.
\end{proof}

\section{Proofs of the moment restrictions}\label{app:mom}
\subsection{Proof of Proposition~\ref{prop:newfreq}}
\begin{proof}
In this proof the local variable $T$ counts translates of
$\{0,1,16\}$ among the hits. It replaces the earlier notation
$T=MN$ only in this calculation.
The bound from \eqref{triple}, using $T_{16,1}=2T$, gives
\[
 \mathbb E T\ge \tfrac15(2\mathbb E J_{15}+\mathbb E J_1-3)
                  -\tfrac3{25}\eta .
\]
Indeed, subtract the all-ones array from the triple frequency array,
whose resulting squared norm is $1+492\mathbb E T$. Centering
all three coordinates and using the lower bound $(4/5)^3$ leaves
the stated inequality on expanding in terms of the three pair
marginals and the three one-coordinate marginals.
Put $D=\sum_{t=1}^{15}tJ_t$ and
\[
 G=15\binom R2-D-J_1+T,\qquad \widetilde G=G-\tfrac25\binom R2 .
\]
Substitution shows that the coefficient of $\mathbb E J_{15}$
in the lower bound for $\mathbb E \widetilde G$ is zero. All others are
nonnegative, with sum $98+3/5$. Since $\mathbb E J_t\ge1+2\eta/5$,
\[
                     \mathbb E \widetilde G\ge98+\tfrac{983}{25}\eta .
\]

Write $m=15$ or $16$, $h=31-m$ and $r=R$. If $P(m)\le4$,
averaging forces $r\le\lfloor124/m\rfloor$. We claim the following
upper estimates on $G$.
\[
\begin{array}{c|rrrrrrr}
 r&0,1&2&3&4&5&6&7\phantom{,8}\\\hline
 m=15&0&14&42&77&84&102&132\\
 m=16&0&14&42&77&81&98&129
\end{array}
\qquad G\le174\quad(m=15,r=8).
\]
Use $T\le J_1$ throughout. For $r\le3$ there is nothing to prove.
If $r=4$ with $D\le12$, every distance is at most seven, so all
four points lie in an interval of diameter at most seven (place
them in $[-7,7]$ and compare the endpoints). Their three gaps
$a,b,c$ give $D=3a+4b+3c$, hence all gaps are one and $J_1-T=3$.

For $r=5$ every gap is at most $h$. One-gap arcs have distance
sum at least $31-(2h-31)_+$. For the two-gap arcs the sum is
$62$ minus $\sum (2A-31)_+$ over the five adjacent sums $A$.
At most two terms can be positive, since two disjoint pairs of
gaps cannot both total at least $16$. One positive term costs
at most $25$ (three unused gaps), and two cost twice the shared
gap minus twice the sum of the two unused gaps. This gives
$D\ge64$ for $h=16$ and $D\ge67$ for $h=15$. For $h=15$ a
single term at most $25$ can only give $D\ge68$, so we detail
the one exceptional case. Equality $25$ requires three unused
unit gaps. The end positions of the resulting block
$0,1,2,3$ leave one other point. It can complete at most one
of the triples at the three unit gaps, hence $J_1-T\ge2$.
With two positive terms, if the two unused gaps are not both
one or the shared gap is smaller than $h$, the two terms
cost at most $2(h-3)$, already sufficient. Otherwise rotate
to gaps $1,1,y,h,x$. Then $2+y\le15$ and $2+y+h\ge18$, so
neither of the first two unit gaps is completed to a counted
triple. Again $J_1-T\ge2$.

For $r=6$ each two-gap sum is at most $h$, so the first two
distance ranks contribute $93-C$, where $C=0$ for $h=15$
and $C\le2$ for $h=16$. Opposite pairs have shorter-arc
sum $S$. With alternating starts, $S\ge31+3=34$. With
consecutive starts, call the gaps $a,b,c,d,f,u$ so the shorter
arcs start at $a,b,c$. Then
\[
 S=62-(a+u)-(f+u)+c\ge 63-2h .
\]
Thus $D\ge122$ for $h=16$ and $D\ge126$ for $h=15$.
At the respective lower endpoints $c=1$.
Put the endpoints of that gap at $0,1$. The other four hits
are $-b,-a-b,1+d,1+d+f$. Since $a+b+1,1+d+f\le15$, none
equals $16$. Therefore $J_1-T\ge1$ in either extremal case.

For $r=7$ every three-gap sum is at most $h$. Thus the first
two distance ranks contribute $31+62$, and the third contributes
at least $93$ if $h=15$, or $93-3$ if $h=16$. Indeed the
three-gap sums equal to $16$ have pairwise intersecting
triples of indices and there are at most three of them
(their starts have pairwise circular distance at most two
modulo seven). For $r=8$ the four-gap sums lie in $[15,16]$,
so $D=31+62+93+4\cdot15=246$. This completes the table.

With $y=r-6$, direct subtraction of $(2/5)\binom r2$ gives
\[
\begin{array}{c|ll}
 &\text{first upper bound on }\widetilde G&\text{second upper bound on }\widetilde G\\\hline
 m=15&96+10.7y+16.9\mathbf1_{r=7}+45.4\mathbf1_{r=8}
      &96+21.8y+5.8y^2\\
 m=16&92+8.7y+19.9\mathbf1_{r=7}
      &92+21.8y+6.8y^2 .
\end{array}
\]
Taking expectations and applying the lower bound on $\mathbb E \widetilde G$
proves the claims.
\end{proof}

\subsection{Proof of Proposition~\ref{energy}}\label{app:f2}
\begin{proof}
Let $F_i=\sum_{t=1}^{15}f_{it}J_t$ for the two rows
\[
\begin{array}{c|rrrrrrrrrrrrrrr|r}
 i&1&2&3&4&5&6&7&8&9&10&11&12&13&14&15&\sum f_{it}\\\hline
 1&95&90&84&78&73&69&63&53&42&32&0&7&8&11&12&717\\
 2&25&24&23&22&21&20&18&16&14&12&0&1&1&1&1&199
\end{array}
\]
Averaging gives $r\le8$. The respective maxima for $r=0,\ldots,8$
are
\[
\begin{array}{c|rrrrrrrrr}
r&0&1&2&3&4&5&6&7&8\\\hline
 F_1&0&0&95&280&379&514&692&906&1158\\
 F_2&0&0&25&74&107&145&189&258&318 .
\end{array}
\]
At most two distances in a triangle can equal one, proving the entries
through $r=3$. For the remaining entries let $g$ be a largest gap.
Set $a_1=g$ and require each gap in $[1,g]$ and each three-gap sum
at least eleven. With $p$ gaps to be chosen of total $v$, the next
gap is between $\max(1,v-(p-1)g)$ and $\min(g,v-p+1)$.
The upper bounds on $g$ for $r=4,5,6$ are $20,19,18$ since the other
gaps include a triple. For $r=7,8$ they are $9,8$ by two disjoint
triples. In the latter case $g=8$ is impossible. If $a_1=8$,
the triples starting at $2,5$ force $a_8=1$, and those starting at
$3,6$ force $a_2=1$. Then $a_8+a_1+a_2=10$.
For the last three gaps use the one-variable maxima of
Section~\ref{ap:mixed}. More explicitly, let $B$ be their remaining
sum and let them be $x,y,z$. In every arc containing two of them
replace the arc by its complement, keeping the inequality direction
appropriate to the new length. An arc containing all three has
known length. Thus the gap bounds and triple conditions leave
three integer intervals and $x+y+z=B$. Each pair weight depends
on at most one free gap, since the weight of an arc and that of
its complement coincide. For a fixed prefix the maximum has the form
\[
 C+\max_x\left(U(x)+\max_y\{V(y)+W(B-x-y)\}\right),
\]
where the functions sum the weights assigned to the respective
gaps, $C$ collects constant weights and out-of-range choices are
discarded. Here are the maxima over prefixes for fixed $g$.
\begin{center}\begingroup\normalsize\setlength{\tabcolsep}{3.7pt}
\begin{tabular}{@{}rrrr|rrrr|rrrr@{}}\toprule
$r$ & $g$ & $F_1$ & $F_2$ & $r$ & $g$ & $F_1$ & $F_2$ & $r$ & $g$ & $F_1$ & $F_2$\\
\midrule
4 & 8 & 246 & 68 & 5 & 10 & 475 & 133 & 6 & 12 & 674 & 184\\
4 & 9 & 245 & 68 & 5 & 11 & 452 & 128 & 6 & 13 & 683 & 187\\
4 & 10 & 243 & 68 & 5 & 12 & 468 & 133 & 6 & 14 & 688 & 188\\
4 & 11 & 223 & 67 & 5 & 13 & 482 & 137 & 6 & 15 & 690 & 189\\
4 & 12 & 251 & 78 & 5 & 14 & 492 & 139 & 6 & 16 & 692 & 189\\
4 & 13 & 275 & 82 & 5 & 15 & 501 & 141 & 6 & 17 & 691 & 189\\
4 & 14 & 303 & 86 & 5 & 16 & 509 & 142 & 6 & 18 & 688 & 189\\
4 & 15 & 318 & 90 & 5 & 17 & 514 & 143 & 7 & 5 & 905 & 258\\
4 & 16 & 339 & 94 & 5 & 18 & 513 & 144 & 7 & 6 & 906 & 258\\
4 & 17 & 354 & 98 & 5 & 19 & 513 & 145 & 7 & 7 & 906 & 257\\
4 & 18 & 367 & 102 & 6 & 6 & 636 & 182 & 7 & 8 & 903 & 255\\
4 & 19 & 376 & 105 & 6 & 7 & 685 & 186 & 7 & 9 & 890 & 252\\
4 & 20 & 379 & 107 & 6 & 8 & 692 & 187 & 8 & 4 & 1157 & 318\\
5 & 7 & 433 & 122 & 6 & 9 & 686 & 188 & 8 & 5 & 1158 & 318\\
5 & 8 & 469 & 128 & 6 & 10 & 677 & 189 & 8 & 6 & 1147 & 317\\
5 & 9 & 475 & 132 & 6 & 11 & 655 & 180 & 8 & 7 & 1130 & 315\\
\bottomrule\end{tabular}\endgroup\end{center}

Put $y=r-6$. The rows give by subtraction
\begin{align*}
 6F_1&\le4152+1169y+115y^2,\\
 2F_2&\le378+63y+75{\bf1}_{r=7}+132{\bf1}_{r=8}.
\end{align*}
Apply \eqref{center} and multiply the expectations by $5\cdot246$.
The first bound gives $X>320$. If $e=0$, $X$ is even. For $e\ge1$
the stronger bound gives $X>325$. This proves the assertions.
\end{proof}

\section{Separating autocorrelation and cross-correlation orbits}\label{app:analytic}

We retain $n_r,e,X$ from Section~\ref{sec:moments}. Among the $246$
orbits, $4\cdot15=60$ are autocorrelation orbits and
$\binom42\cdot31=186$ compare different words. We give elementary
bounds that use this partition and the integer projections of the
four words.

\begin{theorem}\label{new:fifteen}
If $P(15)\le4$, then
\[
 200X\ge24600+354e,\qquad
 1100(n_7+n_8)\ge24600+684e,\qquad 246-n_6\ge34.
\]
In particular $X\ge124$ and $n_7+n_8\ge23$. If $246-n_6=34$, then
$e=0$ and $(n_0,n_4,n_6,n_8)=(8,1,212,25)$.
\end{theorem}

\begin{theorem}\label{new:sixteen}
If $P(16)\le4$, then $X\ge220$ and at least $29$ cross-correlation
orbits have $R=7$. Thus some pair of different words has at least
five such relative shifts.
\end{theorem}

\subsection{Two estimates for one comparison}

Fix a hit set of size $r$. Write $m_x$ for the number of hits in
$[x,x+15]$ on the circle, $u_i=\#\{x:m_x=i\}$ and
$T$ for the number of translates of $\{0,1,16\}$ in the hit set.
Throughout this appendix $T$ denotes this triple count.
Let $b=J_1-T$, the number of unit gaps $x,x+1$ for which $x+16$
is absent. Define
\[
 F=\sum_{t=1}^{15}(15-t)J_t=\sum_x\binom{m_x}2-\binom r2,\qquad
 G=F-b,\qquad V=G-3J_{15}+\tfrac32T .
\]
A pair at distance $t$ lies in $16-t$ of the indicated windows.
Each triple counted by $T$ gives two windows with hit endpoints,
starting at $x+1,x+16$. Their weights sum to $r+1$, and any
window can participate in at most two such triples. In particular
$T\le J_{15}$.

We claim the bounds
\begin{equation}\label{new:orbit}
\begin{array}{c|c|rrrrrrrrr}
\text{Condition}&\text{bound}&r=0&1&2&3&4&5&6&7&8\\\hline
P(15)\le4& V\le&0&0&13&39&77&81&96&129&162\\
P(16)\le4& G\le&0&0&13&39&77&81&98&129&-\\
P(16)\le4&15G-5b\le&0&0&195&575&1140&1205&1470&1935&-
\end{array}
\end{equation}
Averaging gives $r\le8$ or $r\le7$, respectively. We always have
$r-4\le m_x\le5$, and the last upper bound becomes four under
$P(16)\le4$. For $r\le4$, if $T>0$, two distances equal 15
and give no contribution to $F$. Otherwise $G$ assigns each
pair at most 13, and for $r=4$ some distance is at least three.
Equality at $r=3,4$ requires consecutive hits, giving $b=2,3$.
Indeed all distances are at most two or three, respectively,
so the points lie in an arc of that diameter by fixing one point
and comparing the extremes on its two sides.

\paragraph{Five hits.}
Put $q'=u_2+u_3$. Since $\sum_x m_x=80$ we have
$F=88-q'+2u_5$. For $q'\le7$, both 1 and 4 occur as weights.
Otherwise the total is at least $4\cdot24+2\cdot7$ or at most
$24+3\cdot7$, using that successive weights differ by at most one.
Thus $u_2,u_3\ge2$.

If an intermediate weight $k=2$ or $3$ occurs exactly twice,
a passage from 1 to 4 and a return force a double rise and a
double fall through $k$. Each gives a unit gap counted by $b$,
using the two entering or departing hits. For a double rise
with entering hits $x,x+1$, the departing positions $x-16,x-15$
are empty, so $x+16\equiv x-15$ is empty. For a double fall
with departing hits $x,x+1$, the first entering position $x+16$
is empty as well. The gaps must differ.
If both were $x,x+1$, the windows $[x-14,x+1]$ and $[x,x+15]$
would both have weight $k+1$, share exactly two hits and miss
only the empty position $x+16$. This would give an even total
number of hits. Thus $b\ge2$. If $k$ occurs exactly three times,
at least one passage still gives $b\ge1$.

When $u_5=0$ and $q'\le6$, the identity $3u_4=49-q'-u_3$
leaves only $(u_2,u_3)=(3,2),(2,4)$. Thus $q'+b\ge7$,
and equality requires $b\ge2$ since at $q'=7$ one intermediate
weight occurs at most three times. This proves all three bounds
when $u_5=0$. Otherwise $q'+b\ge6$, as $q'\le5$ forces an
intermediate weight to occur exactly twice. Every window of
weight five has hit endpoints by the length-15 cap. It cannot
participate in a triple counted by $T$, since the other window
would have weight one and two hit endpoints. Hence
$T\le J_{15}-u_5$, giving $V\le88-q'-b-u_5\le81$.

\paragraph{Six hits.}
Each sum of two consecutive cyclic gaps is at most 16, by
complementing the four-gap inequalities. Write $C$ for the number
of such sums equal to 16. Then $C\le2$, since two disjoint pairs
cannot both have sum 16. The six one-gap and six two-gap distances
sum to $93-C$. Let $S$ be the sum of the three remaining distances,
each obtained by taking the shorter of two opposite three-gap arcs.
Thus
\[
 G=132+C-S-b,\qquad V=132+C-S-b-3J_{15}+\tfrac32T.
\]
The three shorter arcs start either at alternating gaps or at three
consecutive gaps, since exactly one start is taken from each opposite
pair. In the first case $S$ equals 31 plus three alternating gaps.
Consequently $S+J_1\ge37$. As $T\le J_{15}$ and $C\le J_{15}$,
\[
 S+b+3J_{15}-\tfrac32T-C
 \ge37+\tfrac12 J_{15}-C\ge36 .
\]

In the second case call the gaps $a,d,c,f,g,h$ so the shorter arcs
start at $a,d,c$. Let $p_j$ count the windows with hit endpoints
and weight $j$. Then $\sum p_j=J_{15}$ and $C=p_5$. Moreover
\[
 S=62-(a+h)-(g+h)+c
 \ge34+c-p_3-2p_5 .
\]
Indeed, the two adjacent sums in parentheses can each exceed 14
only by being 15 or 16, contributing to $p_3$ or $p_5$, respectively.
We have $c+b\ge2$. If $c=1$, place that gap at $0,1$.
The other hits $-d,-a-d,1+f,1+f+g$ all miss 16 because
$a+d+1$ and $1+f+g$ are at most 15. Each triple counted by $T$
uses two windows with hit endpoints and weights $(2,5)$ or $(3,4)$
in some order. The former triples number at most $2p_2$ and the
latter at most $p_3+p_4$. Hence
\[
 S+b+3J_{15}-\tfrac32T-C
 \ge34+c+b+3p_2+2p_3+3p_4-\tfrac32T\ge36.
\]
This proves $V\le96$. For $P(16)\le4$ we have $C=0$, and
$a+h,g+h\le15$ in the second case. In the alternating case $S\ge31+3$.
In the consecutive case $S+b\ge62-30+c+b\ge34$. Thus $G\le98$.

\paragraph{Seven or eight hits.}
For $r=7$, weights range from three to five, giving $F=129+u_5$.
Since $u_5,T\le J_{15}$ this gives $V\le129$, and the length-16
cap forces $u_5=0$. For $r=8$, weights are four or five, with
$u_5=4$ and $F=174$. Each triple contributing to $T$ uses one
window of weight four with hit endpoints. Hence $T\le2(J_{15}-4)$,
so $V\le162$. This proves \eqref{new:orbit}.

\subsection{Summing the estimates}

Write $\sum_\omega$ for the sum over the 246 orbits. Set
\[
 \delta_t=\sum_\omega(J_t-1)=D_t/2,\qquad
 U=10T-2(J_1+2J_{15}-3),\qquad f=\ceil{2e/5}.
\]
We have $\delta_t\ge f$ and $\sum_\omega U\ge-6e/5$
by \eqref{center} and \eqref{triple}, using $T_{16,1}=2T$.
Also $2\sum_{t=1}^{15}\delta_t=X+11e$ by expanding $r(r-1)$.
For a vector $v$ and a scalar $l$ put
\[
 Q(v,l)=\sum_{t=1}^{15}v_t(J_t-1)+lU .
\]
The following choices give the displayed expansions by collecting
the coefficients of $J_t$ and $T$.
\[
\begin{array}{c|rcr|r|l}
 &v_1& v_t\ (2\le t\le14)&v_{15}&\sum v_t&Q(v,l)\\\hline
 v=\xi,\ l=1&62&4(15-t)+8&0&530&4V+8\binom r2-524\\
 v=\psi,\ l=1&128&10(15-t)-4&0&986&10G-4\binom r2-980\\
 v=\chi,\ l=2&186&15(15-t)-8&0&1447&15G-5b-8\binom r2-1435
\end{array}
\]
Use brackets for indicators and put $y=r-6$.

\begin{proof}[Proof of Theorem~\ref{new:fifteen}]
By the first row of \eqref{new:orbit} we have
\begin{align*}
 Q(\xi,1)&\le40y^2+140y-20,\\
 Q(\xi,1)&\le220[r\ge7]+74y-20,\\
 Q(\xi,1)&\le150[r\ne6]+109y-20-\sigma_r ,
\end{align*}
where $(\sigma_0,\ldots,\sigma_8)=(0,109,158,147,80,141,0,79,0)$.
Summing and using $\sum_\omega Q(\xi,1)\ge530 f-6e/5$
gives the two stated linear bounds and, with $m=246-n_6$,
\[
 150m\ge4920+\tfrac{509}5e+530(f-2e/5)+\sum_r\sigma_r n_r .
\]
For $X$ the case $e=0$ also uses $X\equiv e\pmod2$.
Suppose $m\le34$. Then $m\ge33$ and $e=0$, as the two terms
involving $e,f$ cost more than 180 if $e\ge1$. When $m=33$
only zero and eight could occur outside six, forcing $4\mid m$.
For $m=34$ we have $\sum_r\sigma_r n_r\le180$ and
\[
 \sum_{r\in\{1,2,3,4,5,7\}}(8-r)n_r\equiv 2m\equiv4\pmod8 .
\]
At most two terms occur with multiplicity, and the only possibility
is one orbit with $R=4$. Solving the count and sum equations
gives $n_0=8,n_8=25$.
\end{proof}

\begin{lemma}[Integer slices]\label{res}
For $t\ne0$ in $\Z_{31}$ let $F_t$ be the total number of translates of
$\{0,t,2t\}$ in the $246$ hit sets. If $e=\delta_{2t}=0$, then
\[
       5F_t-2\delta_t\le2\quad\Longrightarrow\quad \delta_t\in\{0,50\}.
\]
\end{lemma}
\begin{proof}
Since $e=0$, \eqref{mom} gives the five multiplicities $24,25,25,25,25$. Name the deficient symbol zero. By $\delta_{2t}=0$ and the margins, the pair counts at lag $2t$ are
five everywhere except for a four at $(0,0)$. Let $A$ be the
lag-$t$ counts less five and $S_{abc}$ the counts on $0,t,2t$ less
one. In this proof the three-index array $S_{abc}$ is local notation.
Its adjacent marginals both equal $A$ and $\sum_b S_{abc}=-[a=c=0]$.
Set
\[
 R_b(a,c)=5S_{abc}-A_{ab}-A_{bc}.
\]
Every row and column sum of $R_b$ equals $[b=0]$.
Counting equal ordered pairs gives $\|S_{\cdot\cdot\cdot}\|^2=1+2F_t$
and $\|A\|^2=1+2\delta_t$. Expansion gives
\[
 \sum_b\|R_b\|^2=25\|S_{\cdot\cdot\cdot}\|^2-10\|A\|^2+2
              =17+10(5F_t-2\delta_t)\le37 .
\]
The entries of any row difference are congruent modulo five
and sum to zero. A nonzero row difference has squared norm at least
$20$. For residue $j=1,2,3,4$, balancing gives the minimum $5j(5-j)$,
and for residue zero the minimum is $50$.
The sum of squared row distances equals five times the squared norm
after subtracting the mean row. If at least four row pairs differ
this sum is at least $80$. The five rows of
$R_0$ cannot be identical since column sums are one, so
$\|R_0\|^2\ge16+1=17$. If $b\ne0$ and $R_b\ne0$ then six or more
unequal row pairs give $\|R_b\|^2\ge24$. The only other possibility
has four equal rows and an exceptional row equal to minus four times
the common row. Its squared norm contribution gives
$\|R_b\|^2\ge20\cdot2=40$. Therefore $R_b=0$ for $b\ne0$ and
$R_0(a,c)=-5[a=c=0]+[a=0]+[c=0]$ by summing the slices.

Consequently $A'=A+E_{00}$, where $E_{00}$ is the single-entry
matrix, satisfies $A'_{ab}+A'_{bc}\equiv0\pmod5$ for every $a,b,c$.
Taking $a=b=c$ and then $a=b$ shows $A'=5W$ with $W$ integral.
Its row and column sums are zero and each entry is at least $-1$
by nonnegativity of pair counts. The triple counts equal
\[
                1+W_{ab}+W_{bc}-[a=b=c=0].
\]
The index sets of the nonzero rows and nonzero columns of $W$ are
disjoint. Otherwise one can choose a negative entry in a column
and a negative entry in the corresponding row, contradicting this
formula. If $W\ne0$ the two sets each have size at least two,
so the smaller has size two. Nonzero entries then come in opposite
pairs of magnitude one. The other set has even size at most three,
so it also has size two. Thus $W_{00}=0$ and $\|W\|^2=4$,
giving $1+2\delta_t=\|A\|^2=101$. If $W=0$ then $\delta_t=0$.
\end{proof}

\begin{proof}[Proof of Theorem~\ref{new:sixteen}, second moment]
The last row of \eqref{new:orbit} gives
$Q(\chi,2)\le96y^2+321y-85$. Summing yields
\[
 96X\ge20910+\tfrac{1277}5e+
 \sum_t \chi_t(\delta_t-2e/5)+2\Big(\sum_\omega U+6e/5\Big).
\]
A positive $e$ gives $X\ge221$. Otherwise parity leaves only
$X=218$ to exclude below 220. In this case the last two terms
sum to at most 18. Thus $\delta_1=\cdots=\delta_{13}=0$,
$k=\delta_{14}\le2$, and $\delta_{15}=109-k$.
Set $a=5\sum_\omega T-2\delta_{15}$. Then
$7k+4a\le18$ and $a\ge0$. For $k=0,1,2$ the residues of $a$
modulo five are $2,4,1$, respectively. The only possibilities are
$(k,a)=(0,2),(2,1)$.

However, $\{0,15,30\}$ is a translate of $\{0,1,16\}$,
so $F_{15}=\sum_\omega T$, and $\delta_{30}=\delta_1=0$.
Lemma~\ref{res} would give $\delta_{15}\in\{0,50\}$, impossible
for either $109$ or $107$.
\end{proof}

\begin{proof}[Proof of Theorem~\ref{new:sixteen}, cross-correlation orbits]
The middle row of \eqref{new:orbit} gives
\[
 Q(\psi,1)\le199[r=7]+87y-60-\tau_r,\qquad
 (\tau_0,\ldots,\tau_7)=(398,485,446,281,0,63,0,0).
\]
Write $N_7$ for the number of cross-correlation orbits with $R=7$,
$r_{it}$ for the full-period autocorrelation of word $i$ at lag $t$,
and $a_t=\#\{i:r_{it}=7\}$. Write $v=\psi$. Summing gives
\[
 199N_7\ge14760-\tfrac{441}5e-\sum_{t=1}^{15}g_t+
                \sum_{\rm cross}\tau_R,\qquad
 g_t=199a_t-v_t\delta_t-\sum_i\tau_{r_{it}} .
\]
The four autocorrelations are linked to the two-column counts by
$\sum_i r_{it}=\tr(B_t)$. Put $L=B_t-5\mathbf1\mathbf1^\top$.
By \eqref{mom} it has squared norm $1+2\delta_t$ and identical row
and column margins of squared norm $1+2e$.

If $a_t=4$, the trace of $L$ is three and its off-diagonal sum is
$-4$, forcing $\delta_t\ge3$. Equality requires three diagonal
units and four off-diagonal negative units. The latter form a
balanced directed graph without loops, with nonzero outdegrees
$(1,1,1,1)$ or $(2,1,1)$ by decomposition into cycles. Subtracting
these degrees from the three diagonal units gives squared norm at
most seven, hence $\delta_t\ge4$ when $a_t=4$ and $e\ge4$.

If $\delta_t=0$, $L$ consists of one diagonal negative unit,
so $a_t=3$ would leave one autocorrelation of three, costing 281.
If $\delta_t=1$ and $e>0$, $L$ has a positive unit and two negative
units. Its margins must be permutations of $(-1,-1,1,0,0)$, since
$(-2,1,0,0,0)$ would require both negatives in one cell. Thus the
positive unit is diagonal and the negative units either lie on
the diagonal or are transposes of one another. The trace of $B_t$
is 24 or 26. If $a_t=3$, the remaining autocorrelation costs at least
63, so $g_t\le534-v_t\le796-3v_t$.

Combining these cases with $\delta_t\ge f$ gives
\[
 g_t\le\max\big\{
 796-v_t\max(3+[e\ge4],f),\
 597-v_t\max(1+[e>0],f),\
 398-v_t f\big\}.
\]
Summing over $t$ yields
\[
\begin{array}{c|rrrrrr}
 e&0&1,2&3&4,5&6,7&\ge8\\\hline
 \sum_t g_t\text{ at most}&9138&8982&8982&8152&7996&11940-986f .
\end{array}
\]
In the last range use $986f-441e/5\ge(986-441/2)f$ and $f\ge4$.
Thus $N_7\ge29$ except possibly when $e=3$, $N_7=28$.
Here the unused allowance is $293/5$, whereas a lag with $a_t<4$
loses at least $199-v_t\ge71$. Therefore all 60 autocorrelations
are seven. The total number $60+28$ of seven-hit orbits is even
and $e$ is odd. Some cross-correlation orbit must have an odd hit count below seven,
costing at least 63, a contradiction. The six unordered pairs of
words now give the last assertion by averaging.
\end{proof}

\subsection{Counting four consecutive hits}
\begin{proof}[Proof of Theorem~\ref{loc:jointth}]
Assume $P(16)\le4$ and retain the notation of the preceding proof.
For four hits that are not cyclically consecutive we have $G\le75$.
If $T>0$, two pairs have distance 15 and this is immediate. Otherwise
$G$ is the sum of $\min(13,15-d)$ over the six pair distances $d$.
A distance of at least five suffices. If all distances are at most four,
lift the points to $[-4,4]$ about one of them. The difference of the
extremes is at most four, and must equal four when the hits are not
consecutive. A second pair then has distance at least three.
This proves the assertion. Since $Q(\psi,1)$ contains the term $10G$,
each such four-point orbit costs at least an additional $20$ units.

Let $a^{\rm auto}_4$ denote the number of autocorrelation orbits with four hits and $n_r$
the total number of orbits with $r$ hits. In the proof of Theorem~\ref{new:sixteen}, use
this extra cost for the $n_4-a^{\rm auto}_4-C_4$ cross-correlation orbits, giving
\[
 199n_7\ge14760-\tfrac{441}{5}e+\sum_t v_t\delta_t+
 \sum_r\tau_r n_r+20(n_4-a^{\rm auto}_4-C_4).
\]
Substitute $2n_4=n_7-e-\sum_{r\le5,\ r\ne4}(6-r)n_r$ and discard
the remaining nonnegative terms from cross-correlation orbits.
Indeed the coefficients $\tau_r-10(6-r)$ are positive for
$r=0,1,2,3,5$, and the term in $a^{\rm auto}_4$ concerns only autocorrelations.
This gives
\[
 189N_7+20C_4\ge14760-\tfrac{491}{5}e-\sum_t h_t,\qquad
 h_t=\sum_i\gamma_{r_{it}}-v_t\delta_t,
\]
where $(\gamma_0,\ldots,\gamma_7)=(-338,-435,-406,-251,20,-53,0,189)$.

As in that proof, $v=\psi$ and $r_{it}$ denotes the autocorrelation of word $i$ at lag $t$. Put $u=v_t$ and $f=\lceil2e/5\rceil$. With all four autocorrelations equal to seven,
$h_t\le756-u\max(3+[e\ge4],f)$ as before. With at most two sevens,
$h_t\le418-uf$. With three sevens we have $h_t\le587-uf$, with
these improvements. If $\delta_t=0$ then the fourth value is three,
giving $h_t=316$. If $e>0$ and $\delta_t=1$ then $e=1$ and the
trace is 24 or 26, giving $h_t\le514-u$.
Indeed the two negative and one positive unit of
$B_t-5\mathbf1\mathbf1^\top$ must have common margins
$(-1,-1,1,0,0)$ up to permutation. A margin of $-2$ would force
both negatives in one cell. These cases imply
\[
\begin{array}{c|c|r}
 e&h_t\text{ at most}&\sum_t h_t\text{ at most}\\\hline
0&\max(756-3u,587-u)&8684\\
1&\max(756-3u,587-2u,514-u)&8406\\
2,3&756-3u&8382\\
4,5&\max(756-4u,587-2u)&7698\\
6,7&756-4u&7396\\
\ge8&756-fu&11340-986f
\end{array}
\]
Here the sums use $v_1=128$, $v_t=10(15-t)-4$ for $2\le t\le14$, and $v_{15}=0$. The first row gives $14760-8684=6076$ and the subsequent rows give at least as much. In the last row use $e\le5f/2$ and $f\ge4$.
\end{proof}

\section{Joint restrictions at lengths 11, 15 and 16}\label{ap:weights}

We prove \eqref{jointcaps} and the remaining entries in the table
of Section~\ref{sec:moments}. First we separate the caps at 11 and
16 by counting pairs and triples. Then we exclude two lists of
thresholds for the total cost. Both arguments use the recurrence below.

\subsection{From one hit set to the entire collection}
Let $S$ run over the hit sets of the $246$ orbit representatives,
with multiplicities. Put $R=|S|$, $y=R-6$ and let $p_L(S)$ denote
the largest number of hits in a cyclic interval of length $L$.
For an individual $S$ the three classes $\mathcal A_{11},\mathcal A_{15},\mathcal A_{16}$ impose $p_{11}(S)\le3$, $p_{15}(S)\le4$ or $p_{16}(S)\le4$,
respectively.
For $\ell$ modulo $31$ write $|\ell|_{31}=\min(\ell\bmod31,-\ell\bmod31)$
and $J_\ell=J_{|\ell|_{31}}$ for nonzero $\ell$. Define
\[
 \delta_t=\sum_S(J_t-1),\qquad
 L_{ij}(S)=\sum_{x\in\Z_{31}}
 \1_S(x)\1_S(x+i+j)\big(\1_S(x+i)+\1_S(x+j)\big),
\]
where $i,j>0$ and $i+j<31$. If the two terms count translates of
the same pattern, both are retained. Put
\[
 U_{ij}=5L_{ij}-2(J_i+J_j+J_{i+j}-3),\quad
 \beta_{ij}=\sum_S U_{ij},\quad
 \rho_{ij}=\beta_{ij}+\tfrac65e .
\]
Extend $\delta_\ell=\delta_{|\ell|_{31}}$ to all nonzero lags. We will use the following identities and inequalities.
\begin{equation}\label{ineq}
 2\sum_{t=1}^{15}\delta_t=X+11e,\qquad X\equiv e\pmod2,\qquad
 \delta_t\ge 2e/5,\qquad \rho_{ij}\ge0 .
\end{equation}
Indeed the first two follow by summing $2\binom R2=30+11y+y^2$
and $y^2\equiv y\pmod2$.

The last two inequalities follow from \eqref{center} and \eqref{triple} since
$L_{ij}=T_{i+j,i}$ and $e=246\eta$.
Let $c(S)$ be an integer statistic in the table
below. A row with coefficients $(v,\kappa,\gamma,m,b)$ asserts
the following inequality on each allowed hit set.
\begin{equation}\label{score}
 m c(S)-b+\kappa y
 -\sum_{t=1}^{15}v_t(J_t-1)-\sum_{ij}\gamma_{ij} U_{ij}\ge0 .
\end{equation}
The coefficients $v_t,\gamma_{ij}$ are nonnegative integers. Write
$\alpha=2\sum v_t-5\kappa-6\sum\gamma_{ij}$.
Summing \eqref{score} gives
\begin{equation}\label{sum}
 m\sum_S c(S)\ \ge\ 246b+\frac{\alpha e}5+
 \sum_t v_t(\delta_t-2e/5)+\sum_{ij}\gamma_{ij}\rho_{ij}.
\end{equation}
For $\alpha\ge0$ and $m>0$, $\sum_S c(S)$ is at least
$\lceil246b/m\rceil$.
This is the last column below.
\begin{center}\normalsize
\begin{tabular}{@{}cclc@{}}
\toprule
Row&Condition&Statistic $c(S)$&$\lceil246b/m\rceil$\\\midrule
1&$\mathcal A_{11}$&$y^2$&366\\
2&$\mathcal A_{11}$&$[R\ge7]$&44\\
3&$\mathcal A_{11}$&$[p_{16}(S)\ge5]$&8\\
4&$\mathcal A_{11},\mathcal A_{15}$&$y^2$&604\\
5&$\mathcal A_{15}$&$y^2$&124\\
6&$\mathcal A_{16}$&$[p_{11}(S)\ge4]$&7\\
\bottomrule
\end{tabular}
\end{center}

After summation over all $246$ orbits, either row 3 or row 6 proves
that no FHS set lies in $\mathcal A_{11}\cap\mathcal A_{16}$.
In fact the first cap forces at least eight orbits violating
the second, and the second forces at least seven violating the first.
Since $P(11)\ge3$ and $P(16)\ge4$ by Theorem~\ref{th:five}, this
proves $P(11)+P(16)\ge8$. Under $\mathcal A_{11}$, $\lambda\le8$ by averaging,
so row 2 gives $n_7+n_8\ge44$. Row 4 gives the asserted simultaneous
second-moment bound.

It remains to sharpen rows 1 and 5. If $e>0$, keeping the term
$\alpha e/5$ in \eqref{sum} gives $X\ge371$ and $X\ge127$,
respectively. If $e=0$, then $X$ is even, and only one value
needs to be excluded for each row.
\paragraph{Length 11.}
At $X=366$ the sum of the two nonnegative remainder terms in
\eqref{sum} is at most $23274\cdot366-34572\cdot246=13572$.
Therefore $\delta_1,\ldots,\delta_{10}$ vanish. The sum of $\delta_{11},\ldots,\delta_{15}$
is $183$, and $v_t\ge2288$ on $12\le t\le15$. Put $d=\delta_{11}$,
so $178\le d\le183$. Put $a=5F_{11}-2d$ and $b'=5F_{10}-d$.
The triples with spacings $(9,11,11)$ and $(10,10,11)$ each
appear twice, giving $\beta_{9,11}=2a$, $\beta_{10,10}=2b'$.
Thus
\[
           2288(183-d)+2552a+1232b'\le13572 .
\]
Since $\delta_{22}=\delta_9=0$ and $d>50$, Lemma~\ref{res} gives $a\ge3$.
We also have $b'\ge0$. Taking the least allowed residues of $a,b'$
modulo five gives
\[
\begin{array}{c|rrrrrr}
 d&178&179&180&181&182&183\\\hline
 a\text{ at least}&4&7&5&3&6&4\\
 b'\text{ at least}&2&1&0&4&3&2
\end{array}
\]
Only $d=183$ survives, with at most $900$ left over.
But then $\delta_{12}=0$ and $\beta_{8,11}$ is a nonnegative integer congruent
to $-2d$ modulo five, hence at least four. Its coefficient is $1265$,
a contradiction.

\paragraph{Length 15.}
At $X=124$ the corresponding remainder is at most
$4922\cdot124-2480\cdot246=248$. All $\delta_t$ for $1\le t<15$ vanish,
so $\delta_{15}=62$. Now $\beta_{1,15}=2(5F_{15}-124)\ge2$, costing at
least $2\cdot139=278$.

Thus $X\ge368$ under $\mathcal A_{11}$ and $X\ge126$ under $\mathcal A_{15}$.

\subsection{Cost of a single-window improvement}\label{sec:cost}
Write $\mathcal T=\sum_L P(L)$ as in Section~\ref{sec:openweights}.
Either $\mathcal A_{11}$ or $\mathcal A_{15}$ forces $\lambda\ge7$ by
Proposition~\ref{k6}. Put $s_j=\max\{L:P(L)\le j\}$ for $1\le j<\lambda$.
The peaks start at one and increase by zero or one at each step.
Thus $s_j$ increase strictly and
$\mathcal T=31\lambda-\sum_{j=1}^{\lambda-1}s_j$. We have $s_1=1$ since $124>5^2$,
and $s_2\le4$ by Lemma~\ref{rigid}, since profile A violates
both caps.
For $\lambda\ge8$ count just the first eight levels in \eqref{positions}. Averaging gives
$s_j\le\lfloor31j/8\rfloor$ and hence
$\mathcal T\ge248-(1+4+11+15+19+23+27)=148$.

Suppose $\lambda=7$ and write $(a,b,c,d,z)=(s_2,s_3,s_4,s_5,s_6)$,
temporarily reserving $z$ for the last threshold.
For $i+j\le6$ we have $s_i+s_j\le31(i+j)/7<31$.
Splitting a window gives $s_{i+j}\ge s_i+s_j$.
The bounds at $12,17,22$ in Section~\ref{sec:individual} give
$b\le11,c\le16,d\le21$, and averaging gives $z\le26$. Thus
\begin{equation}\label{caps}
 \begin{gathered}
 2\le a<b<c<d<z,\qquad
 (a,b,c,d,z)\le(4,11,16,21,26),\\
 c\ge2a,\qquad d\ge a+b,\qquad z\ge\max(2b,a+c).
 \end{gathered}
\end{equation}
The vector inequality is coordinatewise. Since
$\mathcal T=216-(a+b+c+d+z)$, any counterexample would dominate a tuple in
one of the following lists, each subject to \eqref{caps}.
\[
\begin{array}{c|l|c|c}
\text{List}&\text{Additional conditions}&a+b+c+d+z&\text{Size}\\\hline
 A& b=11,\ c\le15&69&52\\
 B& b\le10,\ c\ge15&70&124
\end{array}
\]
Under $\mathcal A_{11}$, $b=11$ and the exclusion of
$\mathcal A_{11}\cap\mathcal A_{16}$ gives $c\le15$. A failure of $\mathcal T\ge148$
would give a threshold sum at least $69$. Under $\mathcal A_{15}$
outside $\mathcal A_{11}$ we have $b\le10,c\ge15$. A failure of $\mathcal T\ge147$
would give a sum at least $70$.
Reduce the coordinates one at a time from left to right until the
target sum is reached. Keep $b=11$ in list A and never take $c$
below $15$ in list B. The respective coordinatewise minima are
$(2,11,12,13,22)$ and $(2,3,15,16,17)$. Each decrease relaxes
the lower bounds on the later coordinates, preserving \eqref{caps}.
A dominated tuple imposes five caps on every single hit set.
Subsection~\ref{ap:caps} proves that each of the listed tuples is
impossible by \eqref{sum}. This proves both implications.

\subsection{Finite arithmetic for the six inequalities}\label{app:sixscores}
\paragraph{Admissible intervals.}
By averaging, $0\le r\le8$ under $\mathcal A_{11}$ or $\mathcal A_{15}$, and $0\le r\le7$ under $\mathcal A_{16}$. For $r=0,1$ use the empty set or $\{0\}$. For $r\ge2$, rotate a
smallest gap to the beginning. Write
$0=x_0<x_1=g<\cdots<x_{r-1}<x_r=31$, with
$1\le g\le\lfloor31/r\rfloor$. Each cap $p_L(S)\le k$ with $k<r$
is equivalent to every sum of $k$ successive gaps being at least $L$.
Its complement requires every sum of $r-k$ successive gaps to be
at most $31-L$. For $2\le i\le r-1$ the sole variable $x_i$ runs
through the integer interval
\begin{align*}
 \ell_i&=\max\big(\{x_{i-1}+g\}\cup
      \{x_{i-k}+L:\ k<r,\ i\ge k\}\big),\\
 u_i&=\min\big(\{31-(r-i)g\}\cup
      \{x_{i-r+k}+31-L:\ k<r,\ i\ge r-k\}\big).
\end{align*}
The terms in braces use all listed caps. Test the same gap
conditions at the prescribed endpoints $x_1$ and $x_r$.
These conditions include the cyclic wrap because every wrapping
arc is the complement of a nonwrapping one. Every valid set occurs, up to translation, in these intervals and
every completed list is valid. Extra appearances from ties for the
minimum gap do not affect a minimum.

\paragraph{Symmetry and a check on the ranges.}
All the scores in this appendix are invariant under translation
and reflection. Reflection interchanges the two terms of $L_{ij}$
after changing the summation index. One may retain only the
lexicographically least gap list among rotations and reversals.
The following are the resulting numbers of lists for the six
rows of \eqref{score}, grouped when the caps agree.
\[
\begin{array}{c|rrrrrrr}
\text{Row}&r=2&3&4&5&6&7&8\\\hline
1,2,3&15&80&490&1743&3713&2280&57\\
4&15&80&490&1678&3125&1294&10\\
5&15&80&560&2282&5516&4938&364\\
6&15&80&560&2100&3948&1368&0
\end{array}
\]
These counts can also be obtained without choosing representatives.
Let $A$ count all ordered gap lists from the indicated conditions,
dropping the minimum-gap convention, and $B$ those fixed by
$g_j\mapsto g_{-j}$ for indices modulo $r$. No nontrivial rotation
fixes a list, since $31$ is prime and $2\le r\le8$.
A reflection with no fixed index would give an even sum.
The other $r/\gcd(2,r)$ reflections fix $B$ lists each.
Summing stabilizer orders therefore gives
$(A+rB/\gcd(2,r))/(2r)$ classes. To obtain $A$ or $B$ by the
interval rule, choose $x_1$ freely, use one as the lower bound
on every gap, and for $B$ impose the indicated equalities.

For instance, at $r=8$ in row 1, put
$d_i=g_i+g_{i+1}+g_{i+2}-11$. The $d_i$ are nonnegative and
sum to five. The triples starting at $i,i+3,i+6$ cover all gaps
once and $g_i$ twice, so $g_i=2+d_i+d_{i+3}+d_{i+6}$.
Conversely this formula gives admissible gaps for every weak
composition of five into eight parts, as direct substitution shows.
Hence $A=\binom{12}7=792$. Reflection sends $d_i$ to $d_{-i-2}$,
leaving two fixed indices and three pairs. Consequently
$B=\sum_{j=0}^2\binom{j+2}2(6-2j)=30$, giving $(792+4\cdot30)/16=57$.

\paragraph{Evaluation.}
Let $f(S)$ be the left side of \eqref{score} for a fixed row,
including the statistic $c$. For a prefix $A$ of length $i$, define
$M_r(A)=0$ on a valid completed list with $i=r$.
For a shorter prefix take
\[
 M_r(A)=\min_{\ell_i\le x\le u_i}
 \big(f(A\cup\{x\})-f(A)+M_r(A\cup\{x\})\big) .
\]
Empty ranges or invalid endpoints give $+\infty$.
Here $f$ on a prefix uses the prefix size for $R$. The differences
telescope, so the entry at fixed $r,g$ is
$f(\{0,g\})+M_r(\{0,g\})$. Each increment uses only the pairs and
triples containing the new point and the change of $c$ and $y$.
For $p_L$ it suffices to start each interval at a hit.

For example, row 1 with prefix $0,1,2,11,12$ and $r=6$ allows
$x_5=13,\ldots,22$. The successive values of $f$ are
\[
1235,\ 0,\ 7218,\ 16518,\ 27842,\ 42625,\ 64281,\ 87528,\
81837,\ 73305 .
\]
The second value witnesses the zero for $r=6,g=1$.
The next tables give the inputs followed by the minima. A dash
denotes an empty range. The sign of each minimum proves
\eqref{score} over its stated domain.

\subsection*{Pair and triple coefficients}
The $15$ entries below are $v_1,\ldots,v_{15}$ in order.
\begin{center}\normalsize
\begin{tabular}{@{}rl@{}}\toprule
Row&Pair coefficients\\\midrule
1 & 110056,103051,95769,88706,82615,76992,69865,59058,47602,35196,0,2288,4129,5790,6769\\
2 & 384,356,336,316,296,272,245,207,164,143,0,0,11,3,0\\
3 & 648,607,547,474,395,333,266,199,133,81,0,0,0,0,0\\
4 & 4547,4131,3774,3290,2884,2645,2285,1885,1446,1014,0,0,0,0,0\\
5 & 8882,8644,7884,7284,6724,6164,5604,5044,4484,3924,3364,2804,2084,1324,0\\
6 & 1849,1753,1559,1365,1099,929,759,589,420,250,28,0,0,0,0\\
\bottomrule\end{tabular}
\end{center}
In the second table $i,j\!:\!a$ means $\gamma_{ij}=a$.
All unlisted coefficients vanish.
\begin{center}\normalsize
\renewcommand{\arraystretch}{1.04}
\begin{tabular}{@{}rl@{}}\toprule
Row&Triple coefficients\\\midrule
1 & $\begin{array}{@{}l@{}}1,11\!:\!58\quad 6,11\!:\!130\quad 7,11\!:\!607\quad 8,11\!:\!1265\quad 9,11\!:\!1276\\10,10\!:\!616\end{array}$\\
2 & $\begin{array}{@{}l@{}}1,11\!:\!4\quad 6,11\!:\!1\quad 7,11\!:\!5\quad 7,12\!:\!3\quad 8,11\!:\!9\\9,10\!:\!1\quad 9,11\!:\!6\quad 10,10\!:\!8\end{array}$\\
3 & $\begin{array}{@{}l@{}}1,10\!:\!6\quad 1,11\!:\!26\quad 1,12\!:\!16\quad 1,13\!:\!7\quad 2,11\!:\!16\\2,12\!:\!8\quad 3,11\!:\!10\quad 3,12\!:\!3\quad 4,11\!:\!9\end{array}$\\
4 & $\begin{array}{@{}l@{}}1,11\!:\!92\quad 1,12\!:\!34\quad 2,11\!:\!47\quad 3,11\!:\!32\quad 3,13\!:\!5\\4,12\!:\!3\quad 4,13\!:\!13\quad 6,10\!:\!10\quad 9,11\!:\!6\end{array}$\\
5 & $1,15\!:\!139\quad 2,14\!:\!20\quad 3,13\!:\!20$\\
6 & $\begin{array}{@{}l@{}}1,11\!:\!70\quad 1,12\!:\!59\quad 1,13\!:\!23\quad 2,11\!:\!48\quad 2,12\!:\!24\\3,11\!:\!48\quad 3,12\!:\!12\quad 4,11\!:\!48\end{array}$\\
\bottomrule\end{tabular}
\end{center}

\par
\subsection*{Scalar coefficients and minimum left sides}
The right-hand block gives the minimum of \eqref{score} for each
cardinality, including the endpoints $0,1$.
\begin{center}
\normalsize\setlength{\tabcolsep}{2.6pt}
\begin{tabular}{@{}r|rrrr|rrrrrrrrr@{}}\toprule
Row&$\kappa$&$m$&$b$&$\alpha$&$0$&$1$&$2$&$3$&$4$&$5$&$6$&$7$&$8$\\\midrule
1 & 202260 & 23274 & 34572 & 540760 & 353906 & 300152 & 183006 & 9357 & 0 & 0 & 0 & 0 & 0\\
2 & 392 & 903 & 158 & 3284 & 1 & 393 & 409 & 69 & 139 & 124 & 0 & 400 & 0\\
3 & 473 & 763 & 22 & 4395 & 217 & 690 & 604 & 1 & 234 & 311 & 1 & 0 & 3\\
4 & 6216 & 737 & 1807 & 23270 & 13878 & 11987 & 7275 & 0 & 101 & 2 & 2 & 0 & 0\\
5 & 18462 & 4922 & 2480 & 55044 & 137080 & 101400 & 66960 & 33760 & 2560 & 0 & 0 & 0 & 5100\\
6 & 1275 & 3317 & 81 & 12833 & 877 & 2152 & 1818 & 3 & 2 & 988 & 0 & 0 & --\\
\bottomrule\end{tabular}
\end{center}

\subsection{Certificates for the two threshold lists}\label{app:lists}\label{ap:caps}
Order each list lexicographically by $(a,b,c,d,z)$, starting at
index one. To generate it, take successively $a=2,\ldots,4$,
$b=a+1,\ldots,11$, $c=\max(2a,b+1),\ldots,16$,
$d=\max(a+b,c+1),\ldots,21$. Subtract $a+b+c+d$ from the target sum
to get $z$. Keep exactly the tuples satisfying \eqref{caps} and
the additional conditions of the list. The first letter of a row
specifies the list. The indices in that row are inclusive.

For each tuple, apply the preceding gap intervals
with $0\le r\le7$ and the five caps
\[
 p_a(S)\le2,\quad p_b(S)\le3,\quad p_c(S)\le4,\quad
 p_d(S)\le5,\quad p_z(S)\le6 .
\]
Use $m=0$ in \eqref{score} and denote the coefficient $b$ there by
$b_0$ to distinguish it from the second threshold. The column $b_0$
gives the minimum of
\[
 \kappa y-\sum_{t=1}^{15}v_t(J_t-1)-\sum_{ij}\gamma_{ij}U_{ij}
\]
over the union of the domains specified in the row. Thus every
tuple in the row satisfies \eqref{score} for every admissible $S$.
All $b_0$ are strictly positive and all $\alpha$ are nonnegative.
If a tuple were feasible, every orbit would obey its five caps.
Applying \eqref{sum} with the coefficients of the row containing
that tuple would give $0\ge246 b_0>0$. The two lists are
covered in full.
\begingroup
\setlength{\tabcolsep}{4pt}
\renewcommand{\theHtable}{vectors.\arabic{table}}
\begin{longtable}{@{}lrrrl@{}}
\toprule
Row&$b_0$&$\alpha$&$\kappa$&$v_1,\ldots,v_{15}$\\\midrule
\endhead
\bottomrule
\endfoot
A1 & 2 & 20344 & 2650 & 3125,2805,2531,2193,1852,1535,1275,1027,786,530,0,20,0,0,0\\
A2 & 1 & 135204 & 16970 & 20355,18341,16763,14830,12354,9774,7349,6091,4523,2788,0,0,0,0,258\\
A3 & 2 & 6986 & 936 & 1144,1020,902,755,667,540,417,263,201,125,0,0,0,0,0\\
A4 & 1 & 9067 & 1235 & 1412,1236,1117,956,852,719,517,471,343,193,0,0,0,6,0\\
A5 & 3 & 10126 & 1356 & 1478,1372,1257,1114,970,798,606,504,345,198,0,0,0,0,0\\
A6 & 1 & 154 & 18 & 21,18,16,14,12,13,12,10,6,3,0,0,0,0,0\\
B1 & 2 & 349934 & 44280 & \begin{tabular}[t]{@{}l@{}}59354,50224,41700,34034,28795,24360,20169,14335,7669,3699,\\1836,0,1975,352,0\end{tabular}\\
B2 & 1 & 10427 & 1391 & 1561,1254,1141,1018,896,782,660,538,407,316,215,102,0,92,0\\
B3 & 1 & 2300 & 202 & 330,282,245,210,172,137,100,67,34,33,0,33,23,13,0\\
B4 & 1 & 8185 & 447 & 1212,938,743,555,508,342,232,237,187,66,0,92,92,60,0\\
B5 & 1 & 1649 & 225 & 280,256,225,177,150,113,81,48,53,28,12,0,0,0,0\\
B6 & 1 & 9497 & 1277 & 1418,1189,1049,936,788,678,578,469,409,325,219,102,9,45,0\\
B7 & 1 & 3958 & 522 & 661,564,475,385,327,260,215,145,104,90,51,6,16,6,0\\
B8 & 1 & 4495 & 631 & 798,686,519,371,333,276,178,166,150,127,102,88,32,2,0\\
B9 & 3 & 25798 & 2468 & 3724,3147,2498,2094,1641,1335,924,996,895,706,587,259,418,148,0\\
B10 & 3 & 21465 & 3039 & 3276,3018,2842,2532,2088,1646,1107,924,573,212,106,64,32,0,0\\
B11 & 1 & 1906 & 264 & 296,275,239,198,160,121,86,79,58,45,38,24,13,5,0\\
B12 & 1 & 47076 & 6340 & \begin{tabular}[t]{@{}l@{}}6657,6420,5518,4646,3826,2940,2262,2126,2040,1804,\\1304,796,276,114,0\end{tabular}\\
B13 & 2 & 5561 & 735 & 828,749,690,598,503,418,331,262,165,79,52,0,15,0,0\\
B14 & 1 & 4952 & 298 & 728,598,488,392,286,227,118,164,138,87,0,10,17,7,0\\
B15 & 1 & 1705 & 109 & 242,200,163,117,98,62,55,52,51,35,11,24,20,7,0\\
B16 & 2 & 13236 & 292 & 1752,1479,1078,768,627,512,507,371,283,149,0,147,47,0,0\\
B17 & 1 & 1200 & 166 & 165,156,140,113,87,60,70,59,53,45,35,27,13,4,0\\
B18 & 1 & 7795 & 921 & 1045,929,813,617,474,331,449,353,328,270,213,177,120,84,0\\
B19 & 1 & 6806 & 624 & 846,771,643,472,440,327,362,288,214,141,257,108,59,62,0\\
B20 & 1 & 3987 & 147 & 401,361,322,281,248,242,255,157,65,0,54,35,9,0,0\\
B21 & 1 & 792 & 64 & 78,78,68,55,40,54,47,37,27,25,28,16,9,6,0\\
\end{longtable}
\addtocounter{table}{-1}
\endgroup

\par
\subsection*{Checking the lower bounds one cardinality at a time}
For the $27$ rows, one may first merge the pair terms. Denote
by $m_t(i,j)$ the multiplicity of $t$ in the three circular distances
$|i|_{31},|j|_{31},|i+j|_{31}$. Put
\[
 c_0=\sum_t v_t-6\sum_{ij}\gamma_{ij},\qquad
 q_t=v_t-2\sum_{ij}m_t(i,j)\gamma_{ij}.
\]
The expression to minimize before subtracting $b_0$ becomes
\[
 c_0+\kappa(r-6)
 -\sum_{\{u,v\}\subset S}q_{|u-v|_{31}}-5\sum_{ij}\gamma_{ij}L_{ij}(S).
\]
Thus at $r=0,1$ only the constant and linear terms remain. At
$r=2$ subtract $\max_t q_t$ as well, since no cap excludes a pair.
For larger $r$ use the intervals of Section~\ref{app:sixscores}. On adding $x$ to a prefix $A$, the pair
sum increases by $\sum_{u\in A}q_{|u-x|_{31}}$. To update $L_{ij}$
for either $h=i$ or $h=j$, the only translates of $\{0,h,i+j\}$
to count are those starting at $x,x-h,x-i-j$ with both other
positions in $A$. Use both choices even if $i=j$.
The resulting minima over the tuples of each row are
\begingroup
\renewcommand{\theHtable}{minima.\arabic{table}}

\normalsize
\begin{longtable}{@{}lrrrrrrrr@{}}\toprule
Row & $r=0$ & $1$ & $2$ & $3$ & $4$ & $5$ & $6$ & $7$\\\midrule\endhead\bottomrule\endfoot
A1 & 15 & 2665 & 2410 & 12 & 1254 & 363 & 5 & 2\\
A2 & 4808 & 21778 & 19583 & 3 & 10018 & 4237 & 1 & 4\\
A3 & 16 & 952 & 822 & 99 & 368 & 417 & 7 & 2\\
A4 & 10 & 1245 & 1114 & 10 & 570 & 583 & 1 & 1\\
A5 & 128 & 1484 & 1420 & 8 & 696 & 498 & 4 & 3\\
A6 & 11 & 29 & 26 & 10 & 12 & 11 & 1 & 1\\\midrule
B1 & 17152 & 61432 & 47298 & 8 & 8 & 19282 & 10804 & 2\\
B2 & 54 & 1445 & 1467 & 235 & 9 & 7 & 8 & 1\\
B3 & 419 & 621 & 505 & 107 & 7 & 16 & 3 & 1\\
B4 & 2474 & 2921 & 2156 & 1305 & 4 & 116 & 2 & 1\\
B5 & 1 & 226 & 173 & 1 & 13 & 29 & 4 & 1\\
B6 & 6 & 1283 & 1312 & 351 & 6 & 286 & 3 & 1\\
B7 & 131 & 653 & 514 & 7 & 7 & 89 & 1 & 1\\
B8 & 36 & 667 & 502 & 186 & 4 & 197 & 3 & 1\\
B9 & 3958 & 6426 & 5246 & 2145 & 4 & 868 & 3 & 3\\
B10 & 6 & 3045 & 2826 & 5 & 386 & 598 & 6 & 3\\
B11 & 5 & 269 & 249 & 3 & 1 & 30 & 3 & 1\\
B12 & 7 & 6347 & 6271 & 617 & 5 & 670 & 2 & 1\\
B13 & 136 & 871 & 812 & 8 & 176 & 160 & 6 & 2\\
B14 & 1394 & 1692 & 1276 & 500 & 2 & 51 & 2 & 1\\
B15 & 459 & 568 & 437 & 108 & 2 & 18 & 1 & 1\\
B16 & 5224 & 5516 & 4182 & 1991 & 5 & 38 & 4 & 2\\
B17 & 7 & 173 & 178 & 27 & 4 & 5 & 3 & 1\\
B18 & 671 & 1592 & 1470 & 419 & 3 & 5 & 2 & 1\\
B19 & 1192 & 1816 & 1602 & 617 & 4 & 50 & 2 & 1\\
B20 & 1410 & 1557 & 1313 & 785 & 9 & 147 & 3 & 1\\
B21 & 160 & 224 & 212 & 132 & 5 & 23 & 1 & 6\\
\end{longtable}
\addtocounter{table}{-1}
\endgroup
The smallest entry in each row is the corresponding $b_0$.
Thus positivity holds separately at every cardinality.

\par
\subsection*{A worked entry in list B}
For B21, the indices in the coefficient table for list B correspond, in order, to
\[
\begin{array}{llll}
(2,5,16,21,26)&(2,6,16,20,26)&(2,7,15,20,26)&(3,4,16,21,26)\\
(3,5,15,21,26)&(3,6,15,20,26)&(3,7,15,19,26)&(4,7,15,18,26).
\end{array}
\]
The three nonzero triple coefficients are $1,2,1$ at
$(1,14),(1,15),(2,14)$, respectively. Since $\sum v_t=568$,
we get $\alpha=2\cdot568-5\cdot64-6\cdot4=792$. Taking the
minimum of the preceding expression before subtracting $b_0$,
first over the gap intervals and then over these eight tuples,
gives the following intermediate values.
\[
\begin{array}{c|rrrrrrrr}
r&0&1&2&3&4&5&6&7\\ \hline
\text{minimum}&160&224&212&132&5&23&1&6
\end{array}
\]
For instance, the value at $r=0$ is $-6\cdot64+568-6\cdot4=160$.
At $r=6$ take $S=\{0,2,4,6,15,22\}$. The gap list
$(2,2,2,9,7,9)$ meets the fifth tuple above. Counting pairs gives
$\sum_t v_t(J_t-1)=5$, and the three $U_{ij}$ in the indicated order
are $2,-2,-4$. Thus this set attains $-5-2+4+4=1$.
It is the positive minimum across all sizes that permits the choice
$b_0=1$ in \eqref{score}.

\subsection*{Tuple indices and triple coefficients for list A}
In both tables $i,j\!:\!a$ means $\gamma_{ij}=a$. All unlisted
coefficients are zero. Match each row label with the same label
in the table of $b_0,\alpha,\kappa$ and $v_t$ in Section~\ref{app:lists}.
\begin{center}
\normalsize
\renewcommand{\arraystretch}{1.34}
\begin{tabular}{@{}lll@{}}\toprule
Row&Indices&Triple coefficients\\\midrule
A1 & \shortstack[l]{19--23,25--28,32--36,\\38--41,45--46,50,52} & $\begin{array}{@{}l@{}}1,11\!:\!84\quad 1,12\!:\!24\quad 1,13\!:\!2\quad 2,11\!:\!72\quad 2,12\!:\!32\\3,11\!:\!34\quad 3,12\!:\!6\quad 4,11\!:\!13\quad 4,12\!:\!6\quad 5,11\!:\!11\\7,10\!:\!7\quad 8,9\!:\!1\quad 9,11\!:\!2\end{array}$\\
A2 & 1--4,6--9,12--14,17--18,44 & $\begin{array}{@{}l@{}}1,11\!:\!368\quad 1,12\!:\!227\quad 2,11\!:\!359\quad 2,12\!:\!119\quad 3,13\!:\!14\\5,13\!:\!23\quad 8,9\!:\!23\end{array}$\\
A3 & 49,51 & $\begin{array}{@{}l@{}}1,11\!:\!23\quad 1,12\!:\!16\quad 2,11\!:\!15\quad 2,12\!:\!2\quad 3,11\!:\!3\\4,11\!:\!1\quad 5,13\!:\!1\quad 7,7\!:\!4\quad 8,9\!:\!2\end{array}$\\
A4 & 30--31,43,47--48 & $1,11\!:\!23\quad 2,13\!:\!7\quad 4,13\!:\!9\quad 8,11\!:\!15\quad 9,11\!:\!13$\\
A5 & 5,10--11,15--16,29 & $\begin{array}{@{}l@{}}1,11\!:\!16\quad 1,12\!:\!13\quad 2,11\!:\!12\quad 3,14\!:\!4\quad 7,10\!:\!7\\9,11\!:\!11\end{array}$\\
A6 & 24,37,42 & $8,11\!:\!1$\\
\bottomrule\end{tabular}
\end{center}

\par
\subsection*{Tuple indices and triple coefficients for list B}
Here again $i,j\!:\!a$ means $\gamma_{ij}=a$. These rows use the
indices of list B, starting at one.
\begingroup
\normalsize
\renewcommand{\arraystretch}{1.39}
\renewcommand{\theHtable}{listB.\arabic{table}}
\begin{longtable}{@{}lll@{}}\toprule
Row&Indices&Triple coefficients\\\midrule\endhead\bottomrule\endfoot
B1 & 73,77,116,120--121,124 & $1,11\!:\!470\quad 3,9\!:\!177\quad 7,12\!:\!298$\\
B2 & 23--25,33--34,67--68,76,115,123 & $1,14\!:\!96\quad 9,9\!:\!1$\\
B3 & \shortstack[l]{11--12,15--16,19--20,29--30,53--54,\\58--59,63--64,102--103,107,112} & $1,10\!:\!5\quad 1,15\!:\!1\quad 3,13\!:\!1\quad 4,7\!:\!1$\\
B4 & 85,89,93,97--98 & $5,6\!:\!4\quad 5,11\!:\!14$\\
B5 & 119,122 & $\begin{array}{@{}l@{}}1,13\!:\!1\quad 2,11\!:\!1\quad 2,14\!:\!1\quad 3,10\!:\!2\quad 4,9\!:\!2\\4,11\!:\!1\quad 8,8\!:\!3\quad 8,9\!:\!1\end{array}$\\
B6 & 75,114 & $1,14\!:\!81\quad 1,15\!:\!4\quad 8,8\!:\!6$\\
B7 & 72,108--109,111,117 & $2,14\!:\!5\quad 8,8\!:\!2$\\
B8 & 100--101,104--106,113 & $1,15\!:\!1$\\
B9 & 50,57,96 & $1,14\!:\!38\quad 2,13\!:\!38\quad 4,11\!:\!2\quad 7,9\!:\!23$\\
B10 & 71,74,118 & $1,14\!:\!9\quad 6,10\!:\!5\quad 6,11\!:\!14\quad 7,9\!:\!2$\\
B11 & 62,110 & $1,14\!:\!3\quad 1,15\!:\!3\quad 2,14\!:\!2$\\
B12 & 17,22,32,60,65--66 & $\begin{array}{@{}l@{}}1,14\!:\!206\quad 1,15\!:\!124\quad 2,13\!:\!2\quad 3,12\!:\!4\quad 4,11\!:\!1\\5,10\!:\!2\quad 6,9\!:\!27\quad 7,9\!:\!46\quad 8,8\!:\!35\end{array}$\\
B13 & 28,69--70 & $\begin{array}{@{}l@{}}1,11\!:\!6\quad 1,14\!:\!7\quad 1,15\!:\!4\quad 2,14\!:\!2\quad 3,9\!:\!1\\4,8\!:\!1\quad 7,12\!:\!3\end{array}$\\
B14 & 45--46,49,92 & $1,10\!:\!7\quad 2,9\!:\!4\quad 3,8\!:\!1\quad 3,13\!:\!1$\\
B15 & 9,84,88 & $1,14\!:\!1\quad 2,13\!:\!1\quad 3,12\!:\!2$\\
B16 & 42--43,78,81--82 & $\begin{array}{@{}l@{}}1,14\!:\!56\quad 1,15\!:\!7\quad 2,12\!:\!10\quad 3,12\!:\!27\quad 4,7\!:\!13\\9,11\!:\!11\end{array}$\\
B17 & \shortstack[l]{10,13--14,18,21,26--27,\\31,51--52,55--56,61,99} & $1,15\!:\!2\quad 3,13\!:\!1\quad 8,8\!:\!1$\\
B18 & 7--8,47--48,83,86--87,91,94--95 & $1,15\!:\!1$\\
B19 & 2,4,6,40,79--80 & $1,15\!:\!4\quad 4,12\!:\!5$\\
B20 & 37--38,41 & $\begin{array}{@{}l@{}}1,14\!:\!5\quad 2,8\!:\!1\quad 2,12\!:\!1\quad 3,12\!:\!2\quad 6,10\!:\!13\\7,7\!:\!1\end{array}$\\
B21 & 1,3,5,35--36,39,44,90 & $1,14\!:\!1\quad 1,15\!:\!2\quad 2,14\!:\!1$\\
\end{longtable}
\addtocounter{table}{-1}
\endgroup

\par
\section{Restrictions on overlapping triples and symbol changes}\label{app:triples}
Theorem~\ref{loc:main} uses both the distribution of hits within
each comparison and the fact that the same three words produce
all $138$ orbits. We first derive identities that will also apply
to the four words in the proof of Corollary~\ref{edits}.

For $m=3$ or $4$ words use one representative per orbit, retaining
multiplicities. There are $D=15m+31\binom m2$ orbits. For a hit
set $S$ put
\[
 r=|S|,\qquad y=r-6,\qquad J_t=|S\cap(S-t)|\quad(1\le t\le15).
\]
Write $p_L(S)$ for the most hits of $S$ in any cyclic window of
length $L$. For the current family abbreviate
\[
 e=\sum y,\quad X=\sum y^2,\quad Y_1=\sum |y|,\quad
 \delta_t=\sum (J_t-1),\quad n_j=\#\{S:r=j\},
\]
where all sums run over its $D$ orbits. In particular $X=X_{\cT}$
when the family is a triple $\cT$. In this case $e$ can be negative.
Write $\boldsymbol{\delta}=(\delta_1,\ldots,\delta_{15})$.

\subsection{A rank bound for an arbitrary triple of words}\label{loc:rank}
Let $\nu$ be the vector of symbol counts over the $31m$ labels at
coordinate zero. For $t\in\Z_{31}$ let $B_t(a,b)$ count rows
taking values $a,b$ at coordinates $0,t$. Both margins are $\nu$,
$B_{-t}=B_t^\top$, and $B_0=\operatorname{diag}\nu$.
Counting pairs in a column and in a pair of columns gives
\begin{equation}\label{loc:basic}\begin{gathered}
 \|\nu\|^2=31m+12D+2e,\qquad
 \|B_t\|_F^2=31m+2D+2\delta_t\quad(1\le t\le15),\\
 2\sum_{t=1}^{15}\delta_t=X+11e.\end{gathered}
\end{equation}
Indeed each orbit contributes $r$ and $J_t$ to the two collision
counts, respectively. The last identity follows from
$\sum_tJ_t=\binom r2$.

We take $m=3$ through Section~\ref{loc:sixteen}. Put
$\Pi=I_5-\1\1^\top/5$. For $t\ne0$,
writing $\delta_{-t}=\delta_t$, double centering gives
\begin{equation}\label{loc:center}
 \|\Pi B_t\Pi\|_F^2=\frac{384}{25}-\frac45e+2\delta_t,\qquad
 \delta_t\ge\max\left\{-9,\left\lceil\frac25e-\frac{184}{25}\right\rceil\right\}.
\end{equation}
The norm is $\|B_t\|_F^2-2\|\nu\|^2/5+93^2/25$.
For the bound, any integral $5\times5$ table of total 93 has
double-centered norm squared at least $16/25$. At least four unordered
row pairs have sums differing modulo five. Each corresponding row
difference after centering has norm squared at least $4/5$, by balancing
its integer coordinates before centering. Sum the squared distances
and divide by five. Also $\|B_t\|_F^2\ge18\cdot16+7\cdot9$ by
balancing all entries, giving $\delta_t\ge-9$.

\begin{lemma}\label{loc:project}
For $1\le l\le16$ define $A_l=\sum_{t=1}^{15}(l-t)_+\delta_t$, where
$u_+=\max(u,0)$. For the $138$ orbits one has
\[
 A_l\ \ge\ -C_l+\left(\frac{l^2}5-\frac l2\right)e-\frac{775}8 Y_1,
\quad
 C_l=\frac14\left(\frac{4384}{25}l+\frac{384}{25}l(l-1)
                       -\frac{625l^2}{31}\right).
\]
In particular $C_{15}<330$.
\end{lemma}
\begin{proof}
Encode a symbol $a$ by $\Pi e_a$ in the four-dimensional space
$\1^\perp$, where $e_a$ is its coordinate vector. Concatenate the
31 encodings for each row to form a $93\times124$ real matrix $W$
in orthonormal coordinates. Then
\[
 WW^\top=25I_{93}-\1\1^\top/5+Y,\qquad
 H=25I_{124}-W^\top W .
\]
The symmetric matrix $Y$ has zero diagonal and off-diagonal entry
$y$ for the orbit of that comparison. Let $H_-$ denote the negative
part of $H$ with its sign reversed. The nonzero eigenvalues of
$W^\top W$ and $WW^\top$ coincide, including multiplicities. Thus
$\tr H_-\le\tr(Y_+)\le31Y_1$. For the first inequality compare
$WW^\top-25I_{93}=Y-\1\1^\top/5$ with $Y$ and use
$\tr(K_+)=\max_{0\le E\le I}\tr(EK)$ for a symmetric $K$, by
diagonalization. For the second, each orbit consists of 31 unordered
pairs and each isolated symmetric pair of entries $y,y$ contributes
$|y|$ to the positive trace.

Take an orthogonal projection $\mathsf{Q}$ onto any 31-dimensional subspace
of $\ker W$, possible since $124-93=31$. The restriction of $H$ to
this kernel is $25I$, so $H=25\mathsf{Q}+K-H_-$ with $K,H_-$ positive semidefinite,
$\mathsf{Q}H_-=0$. For a cyclic interval $I$ of $l$ positions write $E$ for
the coordinate projection onto its $4l$ dimensions. Expanding the
square with $25\mathsf{Q}$ as the first summand gives
\[
 \|EHE\|_F^2\ge625\|E\mathsf{Q}E\|_F^2-50\tr(H_-E\mathsf{Q}E).
\]
On the range of $I_{124}-\mathsf{Q}$, the compression of $E\mathsf{Q}E$ is $D_0-D_0^2$
where $D_0=(I_{124}-\mathsf{Q})E(I_{124}-\mathsf{Q})$. It is bounded above by $I_{124}/4$.
Consequently $\tr(H_-E\mathsf{Q}E)\le\tr H_-/4$. The average of $\tr(E\mathsf{Q}E)$
over the 31 intervals is $l$ and $\operatorname{rank}(E\mathsf{Q}E)\le31$.
Cauchy--Schwarz gives an average squared norm at least $l^2/31$.

The block at positions $u,v$ of $W^\top W$ is the restriction of
$\Pi B_{v-u}\Pi$ to $\1^\perp$. The diagonal block of $H$ has squared
norm $4384/25+6e/5$ by \eqref{loc:basic}. Hence for every such interval,
\[
 \|EHE\|_F^2=l(4384/25+6e/5)
       +l(l-1)(384/25-4e/5)+4A_l.
\]
Combining the estimates proves the lemma.
\end{proof}

\subsection{The three-word bound at length eleven}
For $J=(J_1,\ldots,J_{15})$, use the second row of the proof in
Section~\ref{app:f2},
\[
 f=(25,24,23,22,21,20,18,16,14,12,0,1,1,1,1),\qquad \sum_t f_t=199 .
\]
The computation there concerns a single hit set, independently of
the number of sequences. For ease of reference it gives
\begin{equation}\label{loc:f}
 p_{11}(S)\le3\quad\Longrightarrow\quad r\le8,\qquad
 \begin{array}{c|rrrrrrr}
 r&2&3&4&5&6&7&8\\\hline
 f\cdot J\ \text{at most}&25&74&107&145&189&258&318 .
 \end{array}
\end{equation}
We combine this with two restrictions on the margins and trace
of the transition table $B_t$.

\begin{lemma}\label{loc:trace}
For a triple and $1\le t\le15$, write $C=4\1\1^\top-B_t$, $u=20\1-\nu$.
Both margins of $C$ equal $u$ and
\begin{equation}\label{loc:u}
 \sum u_a=7,\qquad \sum u_a^2=29+2e,\qquad \|C\|_F^2=25+2\delta_t .
\end{equation}
The following refinements of \eqref{loc:center} hold.
\begin{enumerate}
\item For $e=-2,3$ respectively one has $\delta_t\ge-7,-5$.
\item If $(e,\delta_t)=(-3,-8)$ or $(0,-7)$, then $\tr B_t\ne18$.
\end{enumerate}
\end{lemma}
\begin{proof}
The identities follow from \eqref{loc:basic}. For the first assertion,
equality at the lower integer bound in \eqref{loc:center} would give
$\|\Pi B_t\Pi\|_F^2=24/25$. Consider the residues of the five
margins modulo five. In the proof of \eqref{loc:center}, multiply the
norm squared by 25. A pair of rows with margin difference of residue
$j$ contributes at least $j(5-j)$ for $0\le j\le4$. Thus three or more
residue classes are impossible, since there would be at least seven
unequal pairs. In the two-class case with sizes three and two, all
six unequal pairs must attain the minimum four. Every pair in the same
class must have identical centered rows, and the same holds for
columns. An unequal pair of rows must differ by a constant vector
plus or minus one coordinate vector, since balancing is exact. But
their difference is constant on both column classes, each of size
at least two. This is impossible.
For sizes four and one the four margins in the larger class
must be congruent. None of the lists below has that property.
\[
\begin{array}{c|l}
 e&\text{possible sorted }\nu\\\hline
 -2&(16,17,20,20,20),\ (16,18,18,20,21),\ (17,18,18,18,22)\\
 3&(15,17,20,20,21),\ (15,18,18,21,21),\ (15,18,19,19,22),\\
   &(16,16,19,21,21),\ (17,17,18,18,23)
\end{array}
\]
These short lists follow by writing $\nu_i=19+x_i$, with
$\sum x_i=-2$ and $\sum x_i^2=20+2e$. To check them or the lists
below, choose the least remaining integer $z$ from
$[-\lfloor\sqrt Q\rfloor,\lfloor S/k\rfloor]$ for $k$ remaining
entries of sum $S$ and square sum $Q$, and continue in nondecreasing
order with $(k-1,S-z,Q-z^2)$. Retain only $(0,0,0)$ at the end.

For the second assertion, $\tr B_t=18$ would require $\tr C=2$.
We now list the deficit vector $u$ using \eqref{loc:u}.
Changing the order of the five symbols permutes the rows and
columns of $C$ simultaneously, preserving its trace.
For $e=-3$ the sorted margins in decreasing order are
$(4,2,1,1,-1)$ and $(3,3,2,0,-1)$. Since $\sum C_{ab}(C_{ab}-1)=2$,
there is just one negative unit, on the diagonal of the negative
margin, with all other cells binary. For $(4,2,1,1)$ the remaining
block has a full first row and column and an extra diagonal unit.
For $(3,3,2)$ its active part is all ones except one diagonal zero.
In both cases $\tr C=1$.

For $e=0$ the lists are
\[
 (5,2,0,0,0),\ (5,1,1,1,-1),\ (4,2,2,1,-2),\ (3,3,3,-1,-1).
\]
There are exactly two exceptional entries, each $-1$ or 2,
since $\sum C_{ab}(C_{ab}-1)=4$. The first list is impossible
since twice the sum of the first two margins is at most $7+4+2=13$,
by subtracting the complementary principal block from the first
two-by-two block and adding the total. The third list would need both
negative entries in one row and one column at once.
In the second list two negatives would force a full first row
and column, so the last row and column would each need both
negatives, again impossible. With one negative the last diagonal
entry is $-1$ and the remaining block has a 2 at its first diagonal
entry and ones on the rest of the first row and column, giving trace
one in total. In the last list the two negatives form a negative
permutation matrix and the positive block is a three-by-three
all-ones matrix. The trace is one or three. This proves the claim.
\end{proof}

\begin{proof}[Proof of Theorem~\ref{loc:main} at length 11]
Suppose $X\le3$. All deviations are $0,1,-1$. Let $p=n_7$ and
$z=n_5$, so $p+z\le3$, $e=p-z$. Equation~\eqref{loc:f} gives
\[
                f\cdot\boldsymbol{\delta}\le-1380+69p-44z .
\]
For $e=-3$ or 0, at most $p+z$ lags can have $\tr B_t\ne18$,
because $\tr B_t$ is the sum of the three autocorrelations at
lag $t$. Thus the second assertion of Lemma~\ref{loc:trace} costs
at most $25(p+z)$ below the bound obtained with trace 18 at every
lag. Using $\sum f_t=199$ gives the following incompatible bounds.
\[
\begin{array}{c|rrrrrrr}
 e&-3&-2&-1&0&1&2&3\\\hline
 \text{lower bound on }f\cdot\boldsymbol{\delta}&
 -1468&-1393&-1393&-1244&-1194&-1194&-995\\
 \text{upper bound on }f\cdot\boldsymbol{\delta}&
 -1512&-1468&-1399&-1355&-1286&-1242&-1173
\end{array}
\]
For example at $e=0$ one has $p=z\le1$ and at least 13 lags
satisfy $\delta_t\ge-6$. At $e=-1$ the largest upper bound occurs at
$(p,z)=(1,2)$. The other entries follow by the same substitution
in \eqref{loc:center} and Lemma~\ref{loc:trace}.
\end{proof}

\subsection{Two estimates for the longer windows}
The vectors $v,w$ below are coefficients indexed by lags. They
are independent of the window weights in \eqref{eq:objectives}.
Define $v_t=18-t-[t=1]-3[t=15]$ and
$w_t=16-t-[t=1]-[t=15]$ for $1\le t\le15$. Their sums are 146 and 118.
\begin{lemma}\label{loc:long}
The following upper bounds hold for a single hit set.
\[
\begin{array}{c|c|rrrrrrrrr}
 &r&0&1&2&3&4&5&6&7&8\\\hline
 p_{15}(S)\le4&v\cdot J&0&0&16&48&95&112&141&192&246\\
 p_{16}(S)\le4&w\cdot J&0&0&14&42&83&90&111&150&\text{--}
\end{array}
\]
\end{lemma}
\begin{proof}
Use $F,G,V,T,b$ and $m_x,u_j$ from Appendix~\ref{app:analytic}.
Collecting terms gives
\[
 v\cdot J=V+3\binom r2-\tfrac52 T,\qquad
 w\cdot J=G+\binom r2-T-J_{15}.
\]
Thus \eqref{new:orbit} gives all entries except those for $w$
at $r=5,6$. Assume $p_{16}(S)\le4$.

For $r=5$ put $q'=u_2+u_3$. The five-hit argument of
Appendix~\ref{app:analytic} gives $F=88-q'$ and $q'+b\ge7$,
with equality requiring $b\ge2$. We need
$q'+J_1+J_{15}\ge8$. Since $J_1\ge b$, failure would give
$q'\le5$ and $J_{15}=0$. The possibilities for $q'\le6$ there
are $(u_2,u_3)=(3,2),(2,4)$. For each hit the two windows
starting and ending there have weights summing to six, hence types
$(2,4),(4,2)$ or $(3,3)$. No window occurs twice since $J_{15}=0$.
This would require $u_2+u_3/2\ge5$, impossible for either pair.
Thus $w\cdot J=98-q'-J_1-J_{15}\le90$.

For $r=6$ use $S_3$ for the sum of the three opposite distances
called $S$ in the six-hit argument of Appendix~\ref{app:analytic}.
Each adjacent gap sum is at most $15$, so $F=132-S_3$. We need
$S_3+J_1+J_{15}\ge36$. In the alternating case
$S_3+J_1\ge37$ as proved there. In the consecutive case write
the gaps as $a,d,c,f',g,h$ with the three shorter arcs starting
at $a,d,c$. Then
\[
 S_3=62-(a+h)-(g+h)+c,\qquad c+J_1\ge2.
\]
Each of $a+h,g+h$ equal to $15$ contributes a distinct pair
to $J_{15}$. Hence $S_3+J_1+J_{15}\ge62-2\cdot14+2=36$.
This gives $w\cdot J\le111$.
\end{proof}

\begin{proof}[Proof of Theorem~\ref{loc:main} at length 15]
Assume $X\le1$ in the triple. Lemma~\ref{loc:long} gives the upper
bounds in the last column below. On the other hand
$v_t\ge(8/7)(15-t)$ and the residual coefficients sum to 26.
By Lemma~\ref{loc:project} and \eqref{loc:center},
\[
 v\cdot\boldsymbol{\delta}>\tfrac87\left(-330+\tfrac{75}2e-\tfrac{775}8Y_1\right)
 +26\left\lceil\tfrac25e-\tfrac{184}{25}\right\rceil .
\]
The resulting bounds contradict each other in each case.
\[
\begin{array}{rr|rr}
e&Y_1&\text{strict lower bound (rounded down)}&\text{upper bound}\\\hline
0&0&-560&-690\\
-1&1&-713&-719\\
1&1&-601&-639
\end{array}
\]
\end{proof}

\subsection{Seven-hit orbits in a triple at length sixteen}\label{loc:sixteen}
Here $m=3$ and $p=n_7$. The cap $P_{\cT}(16)\le4$ gives
$16r\le4\cdot31$, so $r\le7$. By Lemma~\ref{loc:long},
\begin{equation}\label{loc:p}
 118\min_t \delta_t\le w\cdot\boldsymbol{\delta}
 \le -966+25p+14e-7n_5,\qquad X\ge2p-e .
\end{equation}
Indeed the single-orbit upper estimate is
$111+14y+25[r=7]-7[r=5]$, and $X\ge\sum|y|=2p-e$.
We give the extra restrictions needed near the smallest margins.

\begin{lemma}\label{loc:def}
If $\delta_t=-9$ and $e=-5$ then $\tr B_t=19$.
If $\delta_t=-9$ and $e=-6$ then $\tr B_t\in\{17,19\}$.
\end{lemma}
\begin{proof}
Use $C,u$ in \eqref{loc:u}.
If $\delta_t=-9$, the entries of $C$ are zero or one.
For $e=-5$ the nonnegative margins, omitting zeros, are
$(4,1,1,1)$ or $(3,3,1)$. The latter would force two full rows on
the three active columns, contradicting the column sum one.
The first forces a full row and column on four indices and no
other entries, so $\tr C=1$. For $e=-6$ the only possibility is
$(3,2,2)$. Removing the full row and column leaves a two-by-two
permutation matrix, hence $\tr C=1$ or 3.

\end{proof}

\begin{proof}[Proof of Theorem~\ref{loc:main} at length 16]
Balancing 93 symbols gives $e\ge-9$. For $e\ge1$, \eqref{loc:center}
and \eqref{loc:p} give $25p\ge97.52+33.2e$, so $p>0$ and
$X\ge2p-e>11$ for $e\ge2$. At $e=1$ use $\delta_t\ge-6$ to obtain $p\ge10$.

For $e\le0$ write $D_*$ for the lower bound on each $\delta_t$
in \eqref{loc:center}, improved to $-7$ at $e=-2$ by
Lemma~\ref{loc:trace}. Put $Z=\sum_t w_t(\delta_t-D_*)$. Thus
\[
 0\le Z\le -966-118D_*+25p+14e-7n_5 .
\]
First $p=0$ is impossible. The inequality alone suffices except at
$e=-5,-6$. At $e=-5$ trace 19 is impossible without a seven, so
$Z\ge118>26$. At $e=-6$ every lag with $\delta_t=-9$ uses a non-six
autocorrelation by Lemma~\ref{loc:def}. There are at most six non-six
orbits since $\sum |y|=6$, so $Z\ge2+3+\cdots+9=44>12$.

Suppose $X\le11$. Then $p\le p_*=\lfloor(11+e)/2\rfloor$.
Each deficit $a=6-r>0$ satisfies $a^2\ge2a-[a=1]$, giving
$X\ge3p-2e-n_5$. Hence
\[
 Z\le -966-118D_*+25p_*+14e-7(3p_*-2e-11)_+ ,
\]
since the expression is increasing in $p_*$. Direct substitution gives
\[
\begin{array}{c|rrrrrrrrrr}
e&-9&-8&-7&-6&-5&-4&-3&-2&-1&0\\\hline
D_*&-9&-9&-9&-9&-9&-8&-8&-7&-7&-7\\
p_*&1&1&2&2&3&3&4&4&5&5\\
Z\text{ at most}&-75&-47&-15&13&45&-45&-13&-103&-71&-43
\end{array}
\]
At $e=-5$ at most three lags can have $\delta_t=-9$, since
$\tr B_t=19$ requires a seven. Then $Z\ge118-14-14-13=77$.
At $e=-6$ at most $2p+6\le10$ lags can have $\delta_t=-9$ by the
non-six count. Even if these lags take the ten largest weights,
$Z\ge2+3+4+5=14$. This eliminates the two remaining entries.
\end{proof}

\subsection{Changing symbols in full-period minimizers}
Return to $m=4$, $D=246$ and the $246$-orbit quantities of
Section~\ref{sec:moments}. We use $e\ge0$ and
$\delta_t\ge\lceil 2e/5\rceil$ from Appendix~\ref{app:analytic}.

\begin{proof}[Proof of Corollary~\ref{edits}]
Initially $e\ge0$ and $r\le6$ imply $r=6$ throughout. By
\eqref{loc:basic} and $\delta_t\ge0$ all $\delta_t=0$. Thus one symbol, named
zero, has total 24 and the others have total 25. Each initial $B_t$
for $t\ne0$ equals $5\1\1^\top-E_{00}$ by its margins and norm.
Replacing one word leaves a triple with $X_{\cT}=0$, so Theorem~\ref{loc:main}
excludes all three improvements after such a replacement.

Let $j$ positions be changed. One replacement toggles equality on
at most 49 pairs in the first step, at most 50 in the next, then
at most 51. Indeed the affected pairs join the changed position
to other occurrences of the old or new symbol, whose combined
total grows by at most one per step. Consequently in the final
family $Y_1=\sum|y|\le99$ for $j\le2$ and $Y_1\le150$ for $j\le3$.

At length 11 assume $j\le3$ and $P(11)\le3$. We can assume that
at most two edits occur in any word, by the one-word case. A cross-correlation orbit loses at most
three hits and an autocorrelation orbit at most four since each position
is incident with two edges in an autocorrelation orbit. Thus $2\le r\le8$.
Equation~\eqref{loc:f} yields
\[
 f\cdot J\le189+69y_+-38(-y)_+ .
\]
Summing gives
\[
 \frac{398}{5}e\le f\cdot\boldsymbol{\delta}\le-2460+\frac{31}2 Y_1+\frac{107}2 e,
\]
which is impossible for $Y_1\le150$ and $e\ge0$.

For the two longer windows we first bound each $\delta_t$ from above.
The change $\Delta$ of $B_t$ is a sum of $j$ matrices of form
$(e_b-e_a)e_c^\top$ and $j$ of form $e_{c'}(e_b-e_a)^\top$.
These are the two directed pairs at a changed position, using
current neighbor symbols at each step. The sum of each type has
squared norm at most $2j^2$ and each mixed inner product is at most
one. Therefore $\|\Delta\|_F^2\le6j^2$ and
\[
 \delta_t=\|\Delta\|_F^2/2-\Delta_{00}\le3j^2+2j .
\]

For length 15 take $(a,k,j_0)=(v,7,2)$ and for length 16 take
$(a,k,j_0)=(w,5,3)$. If the corresponding cap four holds and
$j\le j_0$, then
\begin{equation}\label{loc:sand}
 a\cdot\boldsymbol{\delta}-\tfrac k2 X
 \ \ge\ \tfrac{11k}2 e -(3j_0^2+2j_0)\sum_t(k-a_t)_+
\end{equation}
by \eqref{loc:basic}. The sums on the right are $7+3+2+1=13$ and
$5+3+2+1=11$. For the upper bound use Lemma~\ref{loc:long}, which
by subtraction gives
\[
 \begin{aligned}
 v\cdot J-\tfrac72 y^2&\le141+\tfrac{95}2 y_+-30(-y)_+,\\
 w\cdot J-\tfrac52 y^2&\le111+\tfrac{73}2 y_+-19(-y)_+.
 \end{aligned}
\]
Thus \eqref{loc:sand} implies
\[
 \begin{aligned}
 0&\le-1230+\tfrac{35}4 Y_1+\tfrac14e+208
      &&\text{at length 15},\\
 0&\le-1722+\tfrac{35}4 Y_1+\tfrac14e+363
      &&\text{at length 16}.
 \end{aligned}
\]
Both right sides are negative since $e\le Y_1$ and $Y_1$ is at most
99 and 150, respectively. Theorem~\ref{th:five} supplies equality
at each length and settles the other $28$ lengths in both restricted
classes.
\end{proof}

\section{A comparison surviving seven changes}\label{app:edits}
\begin{proof}[Proof of Theorem~\ref{survive}]
It is enough to show that at least one nontrivial comparison of
the two unmodified reference words, including their autocorrelations,
retains all its original hits after the edits. Indeed, each such
comparison originally has a translate of the trace zero set for
the root $\beta^u$, where $\beta$ is a root for A. A surviving
comparison can be rotated to attain every peak of that zero set.
The five possibilities up to reversal are A through D and the
fifth row $(4,0)$ dominated in performance by C, as in Section~\ref{constr}.

To decide whether all old hits of some comparison survive, we may
undo the common symbol permutation and index the positions of the
two words by $ui+s,ui+t$, respectively. This permutes the delay
classes and the positions within each class. We use this reindexing
only to locate unaffected hits. The window lengths are evaluated
in the original order. In the new indices the pair is $x,-x$.

Here are the fibers $B_j=\{i:x_i=j\}$.
\[
\begin{array}{c|l}
 j&B_j\\\hline
 0&0,1,8,11,13,17\\
 1&2,3,5,14,16,18,23,26,30\\
 2&10,19,27\\
 3&4,6,7,12,24,28,29\\
 4&9,15,20,21,22,25
\end{array}
\]
For a position $i$ let $D_i$ be the set of circular distances from
$i$ to the other positions in $B_{x_i}$. Editing $i$ can destroy an
old autocorrelation hit only at one of these distances. The table
shows that two edited positions cover at most twelve distances.
It also counts the triples covering all fifteen. The affine map
$\phi(i)=5i+8$ preserves each fiber by the displayed lists and
has order three. Thus only representatives of its position orbits
are needed.
\[
\begin{array}{c|rrrrrrrrrrr}
 i&0&1&2&3&4&6&9&10&14&15&29\\\hline
 |D_i|&5&5&7&7&6&6&5&2&6&4&6\\
 \max_j |D_i\cup D_j|&11&11&12&12&11&12&11&9&11&11&11\\
 \#\text{ covering triples through }i&0&0&3&5&2&2&0&0&1&0&6
\end{array}
\]
For explicit verification let $I_d=\{i:d\in D_i\}$ for $1\le d\le15$.
Form $I_d$ by keeping $i$ with $x_i=x_{i+d}$ or $x_i=x_{i-d}$.
For a fixed $i$ the last entry is
\[
 \frac12\sum_{j\ne i}
 \left|\bigcap_{d\notin D_i\cup D_j}I_d\right|
\]
where the intersection runs over $1,\ldots,15$. Neither $i$ nor
$j$ belongs to an intersection because the uncovered set is nonempty.
To shorten the calculation one can drop $j$ whenever
$|D_i\cup D_j|<8$, since no third position covers more than seven
distances. Multiplying the last row by the orbit sizes (three except
at $29$) and dividing by three gives fifteen covering triples.

If each word has lost some hit at every autocorrelation distance,
then one of the two has exactly three edits and the other at most
four. After exchanging the two words and negating both if needed,
let $A_0$ be the three edited positions in the first word.
The next table gives one representative of each of the seven
$\phi$-orbits of the fifteen possibilities.
Each listed triple covers all distances, and their orbits are
distinct with the indicated sizes, so the preceding count proves
completeness.

For a delay $d$ define $L_d=\{i:x_i=-x_{i+d}\}$ and $R_d=L_d+d$.
Both have six positions. Let
\[
 U_0=\{d:L_d\cap A_0=\varnothing\},\qquad
 C_j=\{d\in U_0:j\in R_d\}=U_0\cap (j-B_{-x_j}).
\]
An old cross-correlation hit on a delay in $U_0$ can be lost only
at an edited position of the second word. Thus four sets $C_j$
would have to cover $U_0$. The map $\phi$ multiplies delay indices
by five, preserving the calculation.
\[
\begin{array}{c|r|r|r|r|r}
 A_0 &\text{orbit size}& |U_0|&\nu& |\mathcal P|&\text{successful pairs}\\\hline
 (2,3,29)&3&19&9&0&0\\
 (2,5,18)&1&16&8&18&0\\
 (2,6,24)&3&20&10&10&0\\
 (3,7,30)&3&18&9&15&0\\
 (3,23,30)&1&16&8&18&0\\
 (3,26,29)&3&17&10&16&0\\
 (4,24,28)&1&22&11&3&0
\end{array}
\]
Here $\nu=\max_{i<j}|C_i\cup C_j|$ and $\mathcal P$ consists of
pairs covering at least half of $U_0$. A covering by four positions
has at least one such pair. A pair in $\mathcal P$ is successful if
its uncovered set $V_0=U_0\setminus(C_i\cup C_j)$ can be covered
by two more positions. The exact test in the last column is
\[
 \exists k\in R_{\min V_0}\quad
 \bigcap_{d\in V_0\setminus C_k}R_d\ne\varnothing.
\]
Indeed one of the two positions must hit the least uncovered delay.
This leaves just six choices for $k$. An intersection over no indices is the whole ground set.
To form $\mathcal P$ from the fibers it suffices to compare pairs with
$|C_i|+|C_j|\ge\lceil|U_0|/2\rceil$.

For $(2,5,18)$ the pair $(1,3)$ leaves
$V_0=\{5,6,8,11,26,27,29,30\}$. At $k=13,14,21,24,26,30$ in
$R_5$ the remaining sizes are $6,6,5,7,5,6$. The largest numbers
of these remaining delays hit by one position are respectively
$3,3,4,4,3,3$. All six intersections are empty.
This proves that at least one full comparison survives.

Finally each of the four constructions can be written using a
common step on $x$ with independently shifted versions of
$x,2x,-x,-2x$. Indeed the root is a power of $\beta$ and the
nonzero trace coefficient is a scalar times a power of $\beta$
times the original coefficient. The two opposite pairs partition
the four words. With at most fifteen edits one pair has at most
seven edits. The original four constructions themselves lie in
both classes, proving the exact statements.
\end{proof}

\section{Four-column rigidity}\label{app:four}
\begin{proof}[Proof of Theorem~\ref{four}]
As in the length-five argument of Appendix~\ref{five}, any three of four successive columns
contain every triple exactly once after completion. If $P(31)=6$,
the identities in \eqref{mom} give $\|\nu-25\|^2=\|B_t-5\|^2=1$ for each $t\ne0$. The one
deficient cell of each two-column projection is $(0,0)$, giving the
required uniformity upon completion. By subtracting the images of zero
and absorbing nonzero coefficients, linearizability gives permutations
$F_i$ of $\mathbb F_5$ fixing zero such that
\[
                 \sum_{i=0}^3 F_i(x_{t+i})=0
\]
for every row and every $t$. The same equation works at every starting
position because the enlarged array is closed under cyclic shifts.

We use two elementary facts. If $A$ is a nonlinear permutation fixing
zero and $a,b\ne0$, then $aA(x)+bx$ is not a permutation. Indeed
interpolate $A$ in degree at most four. Summing over $x$ removes
the quartic coefficient, since $\sum x^4=-1$ and the lower powers
sum to zero in $\mathbb F_5$. The degree cannot equal two, so it is
three. If $aA(x)+bx$ were a permutation, summing its square would give
$2ab\sum xA(x)=0$, impossible because $\sum xA(x)$ is the negative of
the leading coefficient. Also, for a primitive fifth root of unity
$\omega$, a function $\psi$ on $\mathbb F_5$ has $\sum_x\omega^{\psi(x)}=0$
precisely when it is a permutation. This follows from the minimal
polynomial $1+z+z^2+z^3+z^4$.

Choose a random row. The symbols $x_1,x_2,x_3$ are independent uniform,
and $x_0,x_4$ are independent uniform by the lag-four hypothesis. Thus
for every $a,b\ne0$,
\[
 0=\mathbb E\omega^{-aF_0(x_0)-bF_3(x_4)}
  =\prod_{i=1}^3\mathbb E\omega^{aF_i(x_i)+bF_{i-1}(x_i)} .
\]
In factor $i$, put $z=F_{i-1}(x_i)$. Vanishing is equivalent to
$a(F_i\circ F_{i-1}^{-1})(z)+bz$ being a permutation. By the two
facts just proved, $F_i\circ F_{i-1}^{-1}$ is then linear, since
it fixes zero. Thus $F_i$ and $F_{i-1}$ must be proportional.
A nonproportional pair therefore gives a nonzero factor at every
ratio $a/b$. If $F_i=\mu F_{i-1}$, its factor is nonzero exactly
when $a\mu+b=0$. Since the product vanishes for every nonzero
ratio, at least two of the three adjacent pairs must be proportional
with distinct values of $\mu$.

If the three pairs are not all proportional, two cases remain.
Write $(x,y,z,u,v,w,t)$ for seven successive symbols.
When the first and last pairs are proportional, use a common relabeling
to write $u=A(x)+bA(y)+cz$, with $b,c\ne0$ and $A$ nonlinear. The
distinct-ratio condition is $\chi=1+bc\ne0$. Then
\[
 w=\chi A(z)-\frac{c^2}{b}z+bA(u)+\frac{c\chi}{b}u-\frac cb A(x).
\]
Conditional on $x$, the variables $u,z$ are independent uniform.
Both univariate terms have nonzero character sums by the preceding facts.
Hence $w$ is not uniform conditional on $x$, contrary to lag five.

Otherwise, reversing time if necessary, use a common relabeling to
write $u=A(x)+by+cz$, where $A$ is nonlinear, $bc\ne0$ and
$\kappa=b+c^2\ne0$. We have
\[
 w=\kappa A(x)+cA(y)+b\kappa y+A(z)+c(2b+c^2)z .
\]
Lag five forces $2b+c^2=0$, since the first univariate term in $y$
is not a permutation. This gives
\[
 t=A(u)+\kappa A(y)+c A(z)+\kappa b z,\qquad u=A(x)+by+cz.
\]
As $A(x)$ ranges over the field, lag six would require
$\sum_{y,z}\omega^t=0$ at every $A(x)$. Multiply this identity by
$\omega^{-mA(x)}$ and sum over $x$. Changing variables from $x$ to $u$
gives
\[
 \left(\sum_u\omega^{A(u)-mu}\right)
 \left(\sum_y\omega^{\kappa A(y)+mby}\right)
 \left(\sum_z\omega^{cA(z)+(\kappa b+mc)z}\right)=0.
\]
Choosing $m\ne0,-\kappa b/c$ contradicts the same two elementary facts.

All four permutations are therefore proportional. One common labeling
makes the recurrence linear. The transition $A$ permutes the $125$ triples and satisfies
$A^{31}=I$ because all rows have period dividing $31$.
A nonzero state on a shorter orbit would give a constant original
row, contradicting $P(4)\le2$. Thus $A$ has order $31$.
The polynomial $z^{31}-1$ is square-free over $\F_5$, and all
its irreducible factors except $z-1$ have degree three since
$\operatorname{ord}_{31}(5)=3$. The characteristic polynomial
of $A$ must contain one such cubic, so it equals that cubic.
Every coefficient is nonzero by the proportionality just proved. Of the five reciprocal pairs obtained from Section~\ref{constr}, exactly A, B and D have all coefficients
nonzero. If $\beta$ is a root, the trace pairing and the basis
$1,\beta,\beta^2$ give a unique trace coefficient for every initial
triple. The added zero row has coefficient zero and the $124$
original rows exhaust the nonzero coefficients. Section~\ref{constr}
now gives the asserted profiles, including the reciprocal cases.
\end{proof}

\section{Sampling exclusions}\label{app:step}
\begin{proof}[Proof of Lemma~\ref{stepcert}]
In this appendix $T\subseteq\mathbb Z_{31}$ denotes the hit set of a
comparison. Rescaling the two starting indices gives the hit set
$u^{-1}T$ at step $u$.
Consequently a threshold $s_h\ge l$ for a list of steps $D$
requires
\begin{equation}\label{intersect}
 \#\big(T\cap\{a,a+u,\ldots,a+(l-1)u\}\big)\le h
 \qquad(a\in\mathbb Z_{31},\ u\in D).
\end{equation}
The test depends only on the step up to sign. Its size bound is
$r=|T|\le\lfloor31h/l\rfloor$. Use the minimum of these bounds if
several thresholds are imposed.

For a nonnegative integer vector $f$ of length fifteen put
\[
 F(T)=\sum_{\{i,j\}\subset T}f_{\delta(i-j)},\qquad
 S=\sum_t f_t,\qquad \delta(v)=\min(v\bmod31,-v\bmod31).
\]
We give integer inequalities
\begin{equation}\label{stepineq}
 F(T)<S+\kappa(r-6),\qquad 5\kappa\le 2S.
\end{equation}
If every comparison satisfies the strict inequality, averaging
and using \eqref{center} gives the contradiction
\[
 S+\tfrac{2S}{5}\eta\le\E F<S+\kappa\eta
 \le S+\tfrac{2S}{5}\eta .
\]
In a subgroup test the vector $f$ is constant
on each coset. In order, the distance classes for $U_3$ are
\[
 (1,5,6),\ (2,10,12),\ (3,13,15),\ (4,7,11),\ (8,9,14),
\]
and those for $U_5$ are
\[
 (1,2,4,8,15),\ (3,6,7,12,14),\ (5,9,10,11,13).
\]
The first table gives the coefficients in this order, with $M_r$
denoting the maximum $F(T)$ under the indicated conditions.
A dash denotes an empty family, including sizes above the averaging
bound. In all tables $M_0=M_1=0$ and $M_2=\max f_t$.
\begin{center}\begingroup\normalsize\setlength{\tabcolsep}{5pt}\begin{tabular}{@{}rrrrrrrrrrr@{}}\toprule
$D$ & No. & $f$ on cosets & $S$ & $\kappa$ & $M_{3}$ & $M_{4}$ & $M_{5}$ & $M_{6}$ & $M_{7}$ & $M_{8}$\\ \midrule
$U_3$ & 1 & $(4,1,0,0,0)$ & 15 & 0 & 12 & 12 & 11 & 12 & 12 & --\\
$U_3$ & 2 & $(8,3,0,4,0)$ & 45 & 0 & 24 & 44 & 38 & 42 & 42 & --\\
$U_3$ & 5 & $(7,2,3,1,0)$ & 39 & 0 & 21 & 31 & 38 & 38 & 27 & --\\
$U_3$ & 6 & $(5,1,0,2,0)$ & 24 & 1 & 15 & 21 & 22 & 23 & 24 & --\\
$U_3$ & 7 & $(17,9,4,9,0)$ & 117 & 19 & 51 & 78 & 88 & 114 & 135 & 150\\
$U_3$ & 8 & $(4,1,0,0,0)$ & 15 & 0 & 12 & 12 & 12 & 13 & 13 & 5\\
$U_3$ & 9 & $(10,3,0,6,0)$ & 57 & 0 & 30 & 56 & 56 & 54 & 54 & --\\
$U_5$ & 1 & $(2,1,0)$ & 15 & 0 & 6 & 7 & 10 & 10 & 12 & --\\
$U_5$ & 2 & $(3,2,1)$ & 30 & 0 & 9 & 17 & 25 & 25 & -- & --\\
$U_5$ & 3 & $(2,1,0)$ & 15 & 0 & 5 & 9 & 12 & 13 & -- & --\\
$U_5$ & 4 & $(3,1,0)$ & 20 & 1 & 7 & 12 & 16 & 19 & 20 & --\\
$U_5$ & 5 & $(4,3,1)$ & 40 & 1 & 12 & 22 & 35 & 38 & 40 & --\\
$U_5$ & 6 & $(2,1,0)$ & 15 & 1 & 6 & 8 & 10 & 13 & 15 & --\\
$U_5$ & 7 & $(2,1,0)$ & 15 & 0 & 6 & 8 & 10 & 13 & -- & --\\
$U_5$ & 8 & $(3,1,0)$ & 20 & 0 & 9 & 11 & 15 & 15 & 18 & --\\
$U_5$ & 9 & $(3,2,1)$ & 30 & 0 & 9 & 17 & 25 & 27 & -- & --\\
\bottomrule\end{tabular}\endgroup\end{center}

For example, in row $U_3,2$ the heaviest four points may be taken
as $\{0,1,5,6\}$. Five edges have weight eight and the sixth has
weight four. Six edges of weight eight are impossible since the
six neighbors of zero at distances $1,5,6$ induce a six-cycle
in this graph. Thus $M_4=44$. The other maxima in that row give
$F(T)\le44$ for all sizes, whereas $\E F\ge45$.

In the two-step tables each test uses $D=\{1,k\}$ and one threshold
$s_3\ge11$ or $s_4\ge16$, according to the column $l$. The first
table gives the individual $f_t$ in increasing order of distance.
\begingroup
\renewcommand{\theHtable}{twostep.\arabic{table}}
\begingroup\normalsize\setlength{\tabcolsep}{2.55pt}\begin{longtable}{@{}rrrrrrrrrrrrrrrrrrr@{}}\toprule
$l$ & $k$ & $f_{1}$ & $f_{2}$ & $f_{3}$ & $f_{4}$ & $f_{5}$ & $f_{6}$ & $f_{7}$ & $f_{8}$ & $f_{9}$ & $f_{10}$ & $f_{11}$ & $f_{12}$ & $f_{13}$ & $f_{14}$ & $f_{15}$ & $S$ & $\kappa$\\ \midrule\endhead\bottomrule\endfoot
11 & 2 & 3 & 19 & 1 & 18 & 1 & 16 & 0 & 13 & 0 & 9 & 0 & 5 & 1 & 3 & 2 & 91 & 10\\
11 & 3 & 4 & 1 & 6 & 3 & 0 & 6 & 3 & 0 & 5 & 2 & 0 & 3 & 2 & 0 & 2 & 37 & 6\\
11 & 4 & 39 & 31 & 37 & 41 & 22 & 12 & 26 & 28 & 5 & 0 & 5 & 12 & 0 & 0 & 9 & 267 & 44\\
11 & 5 & 8 & 2 & 2 & 5 & 6 & 5 & 0 & 2 & 2 & 5 & 2 & 0 & 0 & 0 & 4 & 43 & 7\\
11 & 7 & 51 & 42 & 54 & 47 & 32 & 33 & 45 & 19 & 9 & 31 & 1 & 0 & 7 & 22 & 0 & 393 & 65\\
11 & 11 & 5 & 9 & 3 & 8 & 6 & 4 & 5 & 0 & 7 & 0 & 6 & 0 & 4 & 1 & 3 & 61 & 10\\
11 & 12 & 6 & 19 & 11 & 7 & 20 & 2 & 18 & 0 & 6 & 10 & 0 & 17 & 0 & 14 & 3 & 133 & 22\\
16 & 2 & 0 & 22 & 0 & 21 & 0 & 20 & 1 & 18 & 2 & 16 & 2 & 14 & 1 & 12 & 0 & 129 & 0\\
16 & 4 & 17 & 3 & 15 & 18 & 10 & 0 & 12 & 15 & 5 & 0 & 10 & 11 & 1 & 0 & 0 & 117 & 10\\
16 & 7 & 242 & 171 & 251 & 188 & 72 & 154 & 242 & 128 & 80 & 188 & 132 & 0 & 75 & 122 & 0 & 2045 & 340\\
16 & 11 & 16 & 25 & 18 & 19 & 17 & 14 & 16 & 10 & 22 & 0 & 19 & 3 & 9 & 3 & 0 & 191 & 29\\
16 & 12 & 32 & 37 & 34 & 30 & 35 & 6 & 36 & 17 & 20 & 21 & 7 & 33 & 0 & 17 & 0 & 325 & 53\\
\end{longtable}
\addtocounter{table}{-1}\endgroup\endgroup

\paragraph{Finite arithmetic for the maxima.}
Here are the recurrences and intermediate counts for evaluating
the tables. Use $\Gamma=\{\pm1\}$ for a two-step test or the inverse
image of the subgroup in $\mathbb Z_{31}^*$ for a subgroup test.
For nonempty $T$ let $[T]$ be the lexicographically least sorted
list of residues in $v(T-a)$ for $a\in T$, $v\in\Gamma$. The tests
and $F$ are invariant under these changes. Begin with
$\mathcal B_1=\{(0)\}$. For each indicated $(l,h)$ and step $u$
write $I(a,u,l)=\{a+ju:0\le j<l\}$ and set
\[
 A(T)=\mathbb Z_{31}\setminus\left(
 T\ \cup\!
 \bigcup_{\substack{(l,h),\,u\in D,\,a\in\mathbb Z_{31}\\
              |T\cap I(a,u,l)|=h}} I(a,u,l)\right).
\]
Equivalently, in the cyclic list $u^{-1}T$ each string of $h$
successive points with first and last entries $p\le p^\prime<p+l$
on an unwrapped line forbids the interval $[p^\prime-l+1,p+l-1]$,
to be reduced modulo $31$ and multiplied by $u$.
This is the union of the length-$l$ intervals containing the string.
If $h>|T|$ it forbids nothing. Therefore, as ordinary finite sets,
\[
 \mathcal B_{j+1}=\{[T\cup\{x\}]:T\in\mathcal B_j,\ x\in A(T)\}.
\]
Indeed any admissible set remains admissible upon deleting a point.
Conversely an added point is prohibited exactly when it enters an
already full interval. The recurrence covers every possibility
by induction. Starting with value zero at a singleton, the value on
an extension is $F(T)+\sum_{i\in T}f_{\delta(x-i)}$.
For the last two positions one can directly use
\[
 M_{j+2}=\max_{T\in\mathcal B_j}
 \left[F(T)+\max_{x\in A(T)}
 \left(g_T(x)+\max_{y\in A(T\cup\{x\})}
         (g_T(y)+f_{\delta(y-x)})\right)\right],\qquad
 g_T(x)=\sum_{i\in T} f_{\delta(x-i)} .
\]
An empty inner maximum contributes $-\infty$.
For instance for $D=U_3$, $l=11,h=3$, the triple $\{0,1,6\}$
excludes $[-4,10]$ for step one. At step five the transformed triple is $\{0,25,26\}$, so use
$[21,35]$ before multiplying by five. At step six it is $\{0,1,26\}$,
so use $[22,36]$ before multiplying by six. The counts $N_j=|\mathcal B_j|$ and the two-step maxima
are displayed below. For the subgroup counts the first column
specifies the subgroup order and the second the condition number.
\begingroup
\renewcommand{\theHtable}{stepmaxima.\arabic{table}}
\begingroup\normalsize\setlength{\tabcolsep}{4.1pt}\begin{longtable}{@{}rrrrrrrrrrrrr@{}}\toprule
$l$ & $k$ & $M_{3}$ & $M_{4}$ & $M_{5}$ & $M_{6}$ & $M_{7}$ & $M_{8}$ & $N_{4}$ & $N_{5}$ & $N_{6}$ & $N_{7}$ & $N_{8}$\\ \midrule\endhead\bottomrule\endfoot
11 & 2 & 56 & 57 & 76 & 79 & 99 & -- & 427 & 1083 & 1196 & 342 & --\\
11 & 3 & 18 & 22 & 28 & 36 & 42 & -- & 428 & 1079 & 1124 & 102 & --\\
11 & 4 & 117 & 148 & 200 & 265 & 309 & -- & 429 & 1108 & 1241 & 145 & --\\
11 & 5 & 19 & 27 & 32 & 42 & 49 & 50 & 425 & 1043 & 1036 & 114 & 1\\
11 & 7 & 152 & 209 & 291 & 390 & 457 & -- & 427 & 1079 & 1142 & 111 & --\\
11 & 11 & 26 & 35 & 46 & 60 & 70 & -- & 423 & 1005 & 913 & 44 & --\\
11 & 12 & 57 & 75 & 99 & 132 & 154 & -- & 427 & 1075 & 1133 & 126 & --\\
16 & 2 & 65 & 128 & 107 & 128 & 128 & -- & 560 & 1566 & 1190 & 76 & --\\
16 & 4 & 51 & 95 & 102 & 115 & 125 & -- & 560 & 1566 & 1230 & 47 & --\\
16 & 7 & 681 & 1362 & 1701 & 2023 & 2384 & -- & 560 & 1572 & 1290 & 43 & --\\
16 & 11 & 69 & 129 & 158 & 188 & 216 & -- & 560 & 1551 & 1186 & 42 & --\\
16 & 12 & 108 & 214 & 268 & 324 & 375 & -- & 560 & 1551 & 1206 & 46 & --\\
\end{longtable}
\addtocounter{table}{-1}\endgroup\endgroup
\begin{center}\begingroup\normalsize\setlength{\tabcolsep}{2.95pt}\begin{tabular}{@{}rrrrrrrrrrrrrrrr@{}}\toprule
$|D|$ & No. & $N_{3}$ & $N_{4}$ & $N_{5}$ & $N_{6}$ & $N_{7}$ & $N_{8}$ & \hspace{10pt}$|D|$ & No. & $N_{3}$ & $N_{4}$ & $N_{5}$ & $N_{6}$ & $N_{7}$ & $N_{8}$\\ \midrule
3 & 1 & 30 & 125 & 200 & 101 & 6 & -- & 5 & 2 & 16 & 112 & 148 & 9 & -- & --\\
3 & 2 & 30 & 190 & 493 & 368 & 33 & -- & 5 & 3 & 14 & 77 & 148 & 45 & -- & --\\
3 & 5 & 30 & 177 & 718 & 376 & 1 & -- & 5 & 4 & 14 & 75 & 209 & 224 & 30 & --\\
3 & 6 & 30 & 157 & 459 & 446 & 47 & -- & 5 & 5 & 16 & 100 & 375 & 139 & 1 & --\\
3 & 7 & 30 & 157 & 385 & 348 & 52 & 1 & 5 & 6 & 16 & 83 & 210 & 205 & 40 & --\\
3 & 8 & 30 & 142 & 299 & 233 & 26 & 1 & 5 & 7 & 16 & 83 & 155 & 47 & -- & --\\
3 & 9 & 30 & 190 & 602 & 238 & 1 & -- & 5 & 8 & 16 & 70 & 116 & 62 & 6 & --\\
5 & 1 & 16 & 57 & 59 & 18 & 1 & -- & 5 & 9 & 16 & 112 & 242 & 38 & -- & --\\
\bottomrule\end{tabular}\endgroup\end{center}

For $U_3$ and $U_5$ the counts $N_2$ are five and three, respectively.
For two steps the counts $N_2,N_3$ are $15,80$.
Only condition 8 in the subgroup tests allows size nine by averaging.
For $U_5$ there is already no eight-set. For $U_3$ the sole eight-set
up to equivalence is $(0,2,4,11,13,15,22,24)$.
The three strings $(0,2,4)$, $(11,13,15)$ and $(22,24,31)$
for step one forbid $[-5,9]$, $[6,20]$ and $[22,31]$.
The missing position $21$ is forbidden by $(13,15,22)$.
Thus $N_9=0$.
Substituting the maxima at every permitted $r$ gives \eqref{stepineq}
in all rows. This proves the lemma.
\end{proof}

\par
\section{Four explicit \texorpdfstring{$(31,4,6;5)$}{(31,4,6;5)}-FHS sets}\label{wordlist}
The following sequences are obtained from \eqref{trace}. Each block
of four rows is one set. The rightmost column is the sum over all $31$
window lengths with unit weights.
\begingroup
\renewcommand{\arraystretch}{1.11}
\renewcommand{\theHtable}{FHS.\arabic{table}}
\begin{longtable}{@{}ccclc@{}}
\toprule
Set &$(b,c)$&$j$&$X_j(0)\cdots X_j(30)$&Sum\\ \midrule\endhead\bottomrule\endfoot
A&$(2,1)$&0&\texttt{0011313304203014101244413412331}&141\\*
&&1&\texttt{0340102320243332132411200221211}&\\*
&&2&\texttt{4043111421432240044242201302041}&\\*
&&3&\texttt{4231443003343440210403230312223}&\\\addlinespace[4pt]
B&$(1,1)$&0&\texttt{0011242344144420134302024122041}&142\\*
&&1&\texttt{3323334021310404324403200224341}&\\*
&&2&\texttt{4212030314330140044313211411130}&\\*
&&3&\texttt{2311023003312142232221034240101}&\\\addlinespace[4pt]
C&$(3,0)$&0&\texttt{0010314132042203244411242404421}&141\\*
&&1&\texttt{1403440143332243430334200201232}&\\*
&&2&\texttt{3111443131011340040241423013302}&\\*
&&3&\texttt{1202213003043234102110412223312}&\\\addlinespace[4pt]
D&$(1,3)$&0&\texttt{0013040412111022334310433141341}&141\\*
&&1&\texttt{2422204411312031123213200210303}&\\*
&&2&\texttt{2212401224142140042010143444033}&\\*
&&3&\texttt{4323423003402023133301144243024}&\\
\end{longtable}
\addtocounter{table}{-1}
\endgroup
For instance, the first word of D has cyclic zero gaps $1,3,2,7,8,10$.
Their shortest cyclic sums at ranks one through five are
$1,4,6,13,21$. The trace argument makes this the threshold list of
the entire set. Its full profile is therefore
\[
 \begin{array}{c|cccccc}
 L&1&2\text{--}4&5\text{--}6&7\text{--}13&14\text{--}21&22\text{--}31\\ \hline
 P_{\rm D}(L)&1&2&3&4&5&6
 \end{array}
\]
and the sum is $1+3\cdot2+2\cdot3+7\cdot4+8\cdot5+10\cdot6=141$.

This set also attains the sums on the triple and quadruple
specified for D in Theorem~\ref{localD}.

For A the gaps are $1,7,3,2,4,14$, giving thresholds $1,5,9,13,17$.
Thus
\[
 \begin{array}{c|cccccc}
 L&1&2\text{--}5&6\text{--}9&10\text{--}13&14\text{--}17&18\text{--}31\\ \hline
 P_{\rm A}(L)&1&2&3&4&5&6
 \end{array}
\]
and $1+4\cdot2+4\cdot3+4\cdot4+4\cdot5+14\cdot6=141$.
This profile exceeds the exact minimum at $10,14,18,19,20,21$.
Pairing each of those lengths with $5$ gives an optimal sum.
At $11,15,16$ pair the length with $26,27,26$, respectively.
At the other $22$ lengths, A attains the individual minimum.
Thus the single set A supplies all $31$ witnesses to the first
local optimality assertion of Theorem~\ref{localD}.
\par
\section{Four indispensable lengths at period 18}\label{app:order4}

\begin{theorem}\label{th:order4}
For $(N,M,q)=(18,1,2)$, let $I=\{5,7,9,14\}$. In increasing order of
length, the four single-window minima are $4,5,6,9$. Any three of the minima can
be attained simultaneously, but the four cannot. For all nonnegative
weights supported on $I$,
\[
 \boxed{\OPT(\wt)=4w_5+5w_7+6w_9+9w_{14}+\min_{L\in I} w_L.}
\]
\end{theorem}

\begin{proof}
For a binary word $x$, set $D_t(i)=x_i\oplus x_{i+t}$ with indices in
$\Z_{18}$, where $\oplus$ denotes binary addition. Write $d_t$ for
the weight of $D_t$ and $R_t=18-d_t$. The following four words give
the required upper bounds. In each column the nine digits are the
maximum hit counts for shifts $1,\ldots,9$ in order, with
$\mathrm a$ denoting ten. For each shift, subtract the minimum
window weight of $D_t$ from the window length. The negative shift
gives the same counts since $D_{-t}$ is a translate of $D_t$.
\begin{center}
\normalsize
\begin{tabular}{@{}lcccc@{}}
\toprule
$x$ & $5$ & $7$ & $9$ & $14$\\
\midrule
\texttt{000001001111011101}&444544333&555555334&666666344&999989467\\
\texttt{000001010011101011}&443344434&564455545&565566645&897799949\\
\texttt{000001011011110011}&444444334&555555434&667676444&989899668\\
\texttt{000001000111101011}&444444423&554555533&666666633&$\mathrm a98899946$\\
\bottomrule
\end{tabular}
\end{center}

\paragraph{Lengths five, seven and nine.}
Two of the $18$ shifts agree in their first four places since $18>2^4$,
so $P(5)\ge4$. If $P(7)\le4$, the $18$ seven-bit prefixes have
minimum distance at least three. Disjoint balls of radius one would
require $18(1+7)>2^7$ words. Thus $P(7)\ge5$.

Every $d_t$ is even, since a shift preserves weight. Counting ordered
pairs of equal symbols in a word of weight $w$ gives
\begin{equation}\label{eq:fourtotal}
  \sum_{t=1}^{17}R_t=w(w-1)+(18-w)(17-w)=144+2(w-9)^2 .
\end{equation}
Suppose $P(9)\le5$. Then $R_t\le10$ for every nonzero shift, so
at least four shifts have $R_t=10$. For each such $t$, every
nine-window has exactly five hits, by complementing the window.
Consecutive windows give $D_t(i)=D_t(i+9)$, or equivalently
$D_9(i)=D_9(i+t)$. As $D_9$ already has period nine, a shift $t$
not divisible by nine among these four gives period three.
If $D_9$ is nonconstant then $R_9$ is twelve or six. Twelve is
impossible. Six requires at least five shifts with $R_t=10$ by
\eqref{eq:fourtotal}, but only $3,6,12,15$ could qualify since
$D_9$ has least period three.

Thus $D_9$ is constantly one. For $1\le t\le8$ we have
$R_t+R_{t+9}=18$, so both terms belong to $\{8,10\}$.
The signs $y_i=(-1)^{x_i+i}$ have period nine and satisfy
\[
 \sum_{i=0}^{8} y_i y_{i+t}=(-1)^t(R_t-9)\in\{-1,1\}.
\]
The left side is $1\bmod4$ since the number of mismatches is even.
Summing the correlations, including shift zero, yields
$(\sum_{i=0}^8 y_i)^2=9+8=17$, a contradiction. Thus $P(9)\ge6$.

\paragraph{Length fourteen.}
Assume $P(14)\le8$. Averaging the weight of a fourteen-window gives
$d_t\ge18\cdot6/14$, hence $d_t\ge8$ at every nonzero shift.
If $d_t=8$, every complementary four-window has weight at most two.
For $t=1$ this would give a total weight $32$ over the $18$
four-windows, only four below $36$. At most four windows would
have odd weight. Their parities form $D_4$, contradicting $d_4\ge8$.
Thus $d_1\ge10$.

Some $t\in\{2,4,5,7,8\}$ must have $d_t=8$. Otherwise only
$3,6,9,12,15$ could have $R_t=10$, giving
$144+2(w-9)^2\le146$. By complementing $x$, take $w=8$ or $9$.
If $w=8$, all five shifts have $R_t=10$. With $u_j$ ones in
residue class $j\bmod3$, count unequal unordered pairs in each class
to get
\[
 \sum_{j=0}^{2}u_j(6-u_j)=d_3+d_6+d_9/2=20.
\]
Then $\sum_j(u_j-3)^2=7$, impossible modulo eight.
If $w=9$, the number $d_9/2$ of unequal antipodal pairs is odd,
so $R_9\le8$. Thus all four remaining candidates must attain ten
and all other nonzero shifts attain eight. If $v$ ones are in even
positions, then $9-v$ are in odd positions. Counting unequal
unordered pairs of the same parity gives
$2v(9-v)=d_2+d_4+d_6+d_8=38$, impossible modulo four.

For a candidate $t$, write the cyclic gaps between the eight ones
of $D_t$. Their sum is $18$ and each adjacent pair sums to at least
four. The left half of Table~\ref{tab:fourG} gives all types up to rotation and
reversal. To generate them, let $c$ count unit gaps and $b$ count
gaps of size at least three. Start with $b$ threes on a circle
and distribute $2+c-b$ extra units among them. Choose $c$ of the
$b$ intervening spaces for one unit gap each, since both neighbors
of a unit gap have size at least three. Distribute $8-b-c$ twos
over the other spaces, requiring $b=c=4$ when no space remains.
Use the lexicographically least representative.
To verify the gap tests, place the first one at zero
and add successive gaps to recover $D_t$. An entry with digit $j$
uses
\[
 D_{jt}(i)=\bigoplus_{a=0}^{j-1}D_t(i+at).
\]
The letter $\mathrm a$ indicates weight below eight,
$\mathrm c$ indicates weight eight with at least three ones in a
four-window, and $\mathrm b$ indicates weight eight with
$jt\equiv\pm4\pmod{18}$. Read the column for $t=4$ first to exclude
$d_4=8$ before using $\mathrm b$. A dash indicates an odd number of
ones in even positions, impossible for even $t$ since the shift then
permutes those positions. Reversing the gaps or changing the first
point preserves these tests. For example, with gaps $22222323$ and
$t=4$, the resulting $D_8$ is $000000001111011110$, giving
$2\mathrm c$.

The star at $t=2$ requires one further check.
Set $x_0=0$ by complementation and use $x_{i+2}=x_i\oplus D_2(i)$.
For $x_1=0,1$ the words are $001111011101111000$ and
$011010001000101101$. The former has $d_1=6$. The latter has
$d_5=8$ with four successive ones in $D_5$ at positions $1$ through
$4$. This proves $P(14)\ge9$.

\begin{table}[!t]
\centering\normalsize
\caption{Left, the $22$ cyclic gap types for $P(14)\le8$ and the
tests excluding them. Right, run indicators under simultaneous
equality and successive counts of possible fillings.}\label{tab:fourG}
\setlength{\tabcolsep}{3.5pt}
\begin{tabular}[t]{@{}ccrrrrr@{}}
\toprule
$(c,b)$ & Gaps & $t=4$&$2$&$8$&$5$&$7$\\
\midrule
(0,1) &\texttt{22222224}& 2a&2a&2a&4a&4a \\
(0,2) &\texttt{22222233}& --&--&--&6a&6a \\
 &\texttt{22222323}& 2c&2a&3c&2c&2b \\
 &\texttt{22223223}& --&--&--&2c&2a \\
 &\texttt{22232223}& 2c&2a&4a&2c&2a \\
(1,2) &\texttt{13222224}& --&--&--&6a&4a \\
(1,3) &\texttt{13222233}& 2a&2b&3c&4a&2b \\
 &\texttt{13222323}& --&--&--&2c&2b \\
 &\texttt{13223223}& 2c&2b&3c&2c&2a \\
(2,3) &\texttt{13132224}& 2a&3c&2c&6c&4a \\
 &\texttt{13222314}& 2a&*&2c&2c&4a \\
(2,4) &\texttt{13132233}& --&--&--&6c&2a \\
 &\texttt{13132323}& 2c&3c&2c&2a&6a \\
 &\texttt{13223133}& --&--&--&4c&2a \\
 &\texttt{13231323}& 2c&3c&4a&2c&6c \\
(3,4) &\texttt{13131324}& --&--&--&2c&4c \\
 &\texttt{13132314}& --&--&--&2a&4c \\
(3,5) &\texttt{13131333}& 2a&4a&2c&8a&2a \\
 &\texttt{13133133}& 2a&4a&2c&4c&2a \\
(4,4) &\texttt{13131315}& 2a&4a&2c&6c&4c \\
 &\texttt{13131414}& 2a&4a&2c&2a&4a \\
 &\texttt{13141314}& 2a&4a&4a&2a&4a \\
\bottomrule
\end{tabular}
\qquad
\begin{tabular}[t]{@{}rcrrr@{}}
\toprule
Type & $b$ & $f$ & $g$ & $h$\\
\midrule
1&$11100100$&24&12&0\\
2&$11010010$&4&3&1\\
3&$11110100$&12&12&6\\
4&$11101100$&24&24&8\\
5&$11110110$&7&4&2\\
6&$1110010000$&24&24&0\\
7&$1101000010$&12&7&1\\
8&$1100011000$&24&7&3\\
9&$1010010100$&12&4&4\\
10&$1111010000$&4&4&3\\
11&$1110110000$&8&8&4\\
12&$1110100100$&7&7&7\\
13&$1110010100$&14&7&7\\
14&$1101101000$&7&7&6\\
15&$1101100100$&7&4&3\\
16&$1111101000$&0&0&0\\
17&$1111100100$&2&1&1\\
18&$1111011000$&1&1&1\\
19&$1111010010$&1&1&1\\
20&$1110111000$&0&0&0\\
21&$1110110100$&2&2&2\\
22&$1110011100$&1&1&1\\
23&$1101101100$&4&3&3\\
24&$101001010000$&4&3&3\\
25&$111010010000$&1&1&1\\
26&$111010000100$&1&1&1\\
27&$111001010000$&2&2&2\\
28&$110110010000$&1&1&0\\
29&$110100011000$&1&1&1\\
\bottomrule
\end{tabular}
\end{table}

\paragraph{Run lengths under simultaneous equality.}
Now assume all four minima are attained. Since $P(14)=9$, averaging
and parity give $d_t\ge8$ at nonzero shifts. If $d_t=8$ then a
four-window of $D_t$ has at most three ones. Write $a_0,\ldots,a_{m-1}$
for the cyclic run lengths of $x$, and put
\[
 b_i=[a_i\ge2],\qquad c=\sum_i b_i,\qquad F_i=(b_{i-1},b_{i+1}).
\]
Here $c$ counts nonsingleton runs. The ones of $D_1$ are run ends,
so $m=d_1$ is even and at least eight. Since
$D_2(i)=D_1(i)\oplus D_1(i+1)$, each nonsingleton run gives two
ones of $D_2$, immediately before its start and immediately before
its end. Hence $2c=d_2\ge8$.

The five-bit factors are distinct by $P(5)=4$. The following
restrictions hold separately for each parity of the run index, which
fixes the symbol of the run.
\begin{enumerate}
\item A run has length at most five. At most one run has length
three and at most one has length at least four. For zero runs, two
such runs would repeat $10001$ or $10000$, respectively.
\item The $F_i$ of singleton runs are distinct. These two bits and
the run symbol determine the five-bit factor centered at the singleton.
\item Consider the runs of length two and the runs of length at least
three as separate classes. Within either class the left bits of
$F_i$ are distinct, as are the right bits. Indeed, take the two
preceding bits followed by three bits starting at the run. The run
symbol, class and left bit of $F_i$ determine this factor. Reverse
the word for the right bit.
\end{enumerate}
Thus $m-c\le8$ and $18\ge m+c+\max(0,c-4)$, since at most four
runs have length two. They imply $c\ge\max\{4,m-8\}$ and $m+2c\le22$, whence
$m\le12$ since $m$ is even. At $(m,c)=(8,7)$ equality forces four
runs of length two and three of length three, contrary to rule 1.
This leaves $m=8,10$ with $c=4,5,6$ and $m=12$ with $c=4,5$.

\paragraph{Generating the right half of Table~\ref{tab:fourG}.}
At a zero of the indicator string $b$ apply rule 2. At the ones,
each left bit and each right bit occurs at most twice in each parity
group by rule 3. When $m=8$, exclude three consecutive zeros in $b$,
which would give four consecutive ones in $D_1$.
Each parity group then contains at least two ones. In fact, if one
group had at most one, the other would have at least three. At most
one of these can have left neighbor one, and at most two can have
left neighbor zero. Hence there are exactly three, with the unique
one in the smaller group flanked by ones. In the group containing three ones,
every zero has neighbor pair $00$, so rule 2 gives $m/2\le4$.
For $m=8$ this leaves a zero flanked by zeros, already excluded.

In the group with fewer ones (either group in a tie), place
$e=2,\ldots,\floor{c/2}$ ones up to rotation and reflection.
For $e=2$ use their shorter cyclic distance. For $e=3$ the cyclic
gaps in that group are $112$ for $m=8$ and $113$ or $122$ for
$m=10$. Interleave with each placement of $c-e$ ones in the other
group. Apply the preceding tests and take the largest rotation or
reversal in lexicographic order. This gives the $29$ strings on the
right of Table~\ref{tab:fourG}.

\begin{table}[!t]
\centering\normalsize
\caption{Violations for all surviving run lengths.
An entry $u_{L,t,i}$ gives a length-$L$ window starting at $i$
with shift $t$ whose hit count exceeds the proposed minimum.
Start the first run of zeros at position zero.}\label{tab:fourU}
\setlength{\tabcolsep}{2.8pt}
\begin{tabular}[t]{@{}rlll@{}}
\toprule
Type & \multicolumn{3}{c}{$u_{L,t,i}$}\\
\midrule
2&$5252_{7,3,13}$&&\\
3&$23325_{7,5,17}$&$23424_{7,7,10}$&$33225_{14,9,1}$\\
&$42252_{7,3,8}$&$43224_{7,8,3}$&$52242_{9,3,11}$\\
4&$22434_{7,5,0}$&$22533_{7,6,0}$&$23352_{9,5,17}$\\
&$24252_{7,6,12}$&$24342_{7,6,9}$&$25242_{7,6,9}$\\
&$32424_{7,5,0}$&$42324_{7,5,16}$&\\
5&$332224_{9,5,12}$&$432223_{7,5,11}$&\\
7&$5232_{7,3,13}$&&\\
8&$4233_{7,6,8}$&$4242_{14,5,1}$&$4323_{7,7,7}$\\
9&$4224_{7,3,2}$&$4242_{7,5,7}$&$5223_{7,3,0}$\\
&$5232_{7,3,0}$&&\\
10&$22342_{7,5,6}$&$22432_{7,6,15}$&$32242_{7,4,16}$\\
11&$22243_{7,4,17}$&$23242_{7,5,14}$&$24232_{7,8,10}$\\
&$34222_{7,3,6}$&&\\
12&$22234_{7,4,0}$&$22243_{7,4,17}$&$22252_{7,4,17}$\\
&$23242_{9,5,0}$&$24232_{7,6,13}$&$32422_{7,3,7}$\\
&$42322_{7,3,7}$&&\\
\bottomrule
\end{tabular}
\qquad
\begin{tabular}[t]{@{}rlll@{}}
\toprule
Type & \multicolumn{3}{c}{$u_{L,t,i}$}\\
\midrule
13&$22252_{7,3,8}$&$23242_{7,3,11}$&$24232_{7,3,11}$\\
&$32224_{7,3,4}$&$32242_{7,5,7}$&$42223_{7,3,5}$\\
&$42232_{7,6,17}$&&\\
14&$22324_{7,5,8}$&$22423_{7,6,10}$&$23224_{7,3,3}$\\
&$24223_{7,3,4}$&$32242_{7,5,7}$&$42232_{7,5,11}$\\
15&$24322_{7,5,1}$&$32224_{7,3,2}$&$42223_{7,3,3}$\\
17&$233222_{7,5,0}$&&\\
18&$233222_{7,3,7}$&&\\
19&$322322_{7,3,8}$&&\\
21&$222332_{7,3,11}$&$322232_{7,7,1}$&\\
22&$232232_{7,7,1}$&&\\
23&$232232_{7,3,3}$&$322223_{7,3,2}$&$332222_{7,3,4}$\\
24&$2332_{7,5,10}$&$3223_{7,3,1}$&$3232_{7,4,13}$\\
25&$22232_{7,4,0}$&&\\
26&$22232_{7,4,0}$&&\\
27&$22223_{7,3,3}$&$22232_{7,7,2}$&\\
29&$22322_{7,4,17}$&&\\
\bottomrule
\end{tabular}
\end{table}

\paragraph{Filling in the lengths.}
Record only the lengths at ones of $b$, in order, as a digit
string $u$. At zeros the lengths are one. The three counts $f,g,h$
on the right of Table~\ref{tab:fourG} are obtained as follows.
\begin{enumerate}
\item Start with $c$ twos. Distribute $18-m-c$ extra units among
them, at most three per entry. Count the fillings satisfying rules 1
and 3 to get $f$. For rule 3, two runs in one class and parity
group must have complementary neighbor pairs.
\item Under rotations and reflections preserving $b$, retain the
lexicographically largest $u$ in each orbit to get $g$. Complement
if necessary to start with a zero run.
\item Use the gaps between successive ones of $D_1$ and of $D_2$.
The first list is the run sequence $a$. For the second, write for
each $b_i=1$ the pair
\[
 a_i-1,\qquad 1+\#\{\text{consecutive zeros of $b$ immediately after $i$}\}.
\]
Both lists must have every two consecutive gaps summing to at most
seven and every three to at most nine. Indeed, start a window
immediately after a one and use $P(7)=5$ and $P(9)=6$. In a list of
eight gaps, every three also sum to at least four, since four
consecutive ones are forbidden. The number left is $h$.
\end{enumerate}

For instance, in type 2 the four nonsingleton runs have indices
$0,1,3,6$. The two neighbor pairs are $01,00$ in the even group
and $10,00$ in the odd group. Each group therefore has one run of
length two and one of length five. The four fillings reduce to
$5522,5252,2255$. The first has adjacent fives, and the last has
three consecutive unit gaps in its $D_2$ list $11124342$.
Only $5252$ remains.

The totals of $f,g,h$ are $211,152,72$. Table~\ref{tab:fourU} gives
a violating window for each of the $72$ survivors. For example, in
type 3 the entry $23325_{7,5,17}$ gives run lengths $23321511$ and
$x=001110001101111101$. The seven-bit factors starting at positions
$17$ and $4$ are $1001110$ and $1000110$, giving six hits.

Thus at least one peak exceeds its individual minimum by at least
one. The weighted excess is at least $\min_{L\in I}w_L$. Choosing
the word in the opening table that loses one unit only at a
least-weight length attains this lower bound, including when a
weight vanishes.
\end{proof}

\par
\section{Five indispensable lengths at period 23}\label{app:order5}

The next example establishes the case $k=5$ of
Conjecture~\ref{conj:main} with $M=1$. Its proof uses two finite
classifications. Cyclic gaps give the single-window lower bounds,
and the unused five-bit blocks rule out simultaneous equality.

\begin{theorem}\label{th:order5}
For $(N,M,q)=(23,1,2)$ and $I=\{5,8,10,12,17\}$, the single-window
minima in increasing order of length are $4,6,7,8,11$. Every four
are simultaneously attainable. For all nonnegative weights supported
on $I$,
\begin{equation}\label{fivegap:eq}
 \boxed{\OPT(\wt)=4w_5+6w_8+7w_{10}+8w_{12}+11w_{17}
                       +\min_{L\in I} w_L.}
\end{equation}
\end{theorem}

\subsection{Witnesses and individual lower bounds}\label{fivegap:singles}
For a binary word $X$ indexed by $\Z_{23}$, write
$D_t(i)=X(i)\oplus X(i+t)$ and $m_t=\sum_iD_t(i)$.
Since $D_{-t}$ is a translate of $D_t$,
\begin{equation}\label{fivegap:peak}
 P(L)=L-\min_{\substack{1\le t\le11\\0\le a<23}}
                      \sum_{i=0}^{L-1}D_t(a+i).
\end{equation}
Equation~\eqref{fivegap:peak} gives the peaks in the table below.
Equivalently, each window of length $L$ in a nonzero difference
word contains at least $h$ ones if and only if the sum of every
$h$ consecutive gaps between ones is at most $L$. For the tightest
test start just after a one.
\begin{center}\normalsize
\begin{tabular}{@{}lrrrrr@{}}\toprule
$X$&$P(5)$&$P(8)$&$P(10)$&$P(12)$&$P(17)$\\\midrule
11011101011010011000000&5&6&7&8&11\\
11000101111001110100000&4&7&7&8&11\\
11011001010111000100000&4&6&8&8&11\\
11011101001011000100000&4&6&7&9&11\\
11011110100111000100000&4&6&7&8&12\\\bottomrule
\end{tabular}
\end{center}

\paragraph{Lengths five and eight.}
If $P(5)\le3$, any four of the first five columns distinguish
all $23$ shifts, contradicting $23>16$. If $P(8)\le5$, append a
parity bit to each length-eight row. The distances between distinct
rows are in $\{4,6,8\}$. Let $a_j$ be the average number of other
rows at distance $j$ from a row. Then $a_4+a_6+a_8=22$ and $a_8\le1$,
since two rows at distance eight from a common row have distance
at most two. Map bits to signs. Sum the squared column sums and,
separately, the squared sums of the entrywise products of pairs of
columns. Dividing by $23$ gives
\[
 9+a_4-3a_6-7a_8\ge0,\qquad 36-4a_4+20a_8\ge0 .
\]
Indeed the respective contributions at distance $d$ are $9-2d$
and $((9-2d)^2-9)/2$. Thus $a_6+2a_8\le31/4$ and $a_4-5a_8\le9$.
Adding yields $18\le22-4a_8\le67/4$, a contradiction.

\paragraph{Reduction for the other three lengths.}
Assume $P(L)\le L-h$ for any one of
\[
                  (L,h)=(10,4),\ (12,5),\ (17,7).
\]
The even weights $m_t$ satisfy $Lm_t\ge23h$, so each is at least
ten. For $w$ the weight of $X$, counting unlike pairs gives
$\sum_{t=1}^{11}m_t=w(23-w)\le132$. Hence either every $m_t$ is
twelve or some $m_t$ is ten.

\paragraph{All distances twelve.}
After complementation if needed, $w=11$. Let $S$ be the support of
$X$, $F(z)=\sum_{i\in S}z^i$ and $G=1+z+\cdots+z^{22}$. Work in
$\Z[z]/(z^{23}-1)$, so $C(z)G=C(1)G$. Each nonzero shift gives
five common ones, whence $F(z)F(z^{-1})=6+5G$.
For $U=F(z^2)F(z^{-1})$, squaring modulo two and raising to the
power $3^7\equiv2\pmod{23}$ modulo three give
\[
 U\equiv F(z)(6+5G)\equiv5G\pmod2,\qquad
 U\equiv F(z)^{3^7-1}(6+5G)\equiv5G\pmod3.
\]
Every coefficient of $U$ is between zero and eleven and is five
modulo six. Their sum is $121$, so exactly one is eleven, say at $u$.
Then $2S=S+u$ and $S-u$ is invariant under doubling. The two
nonzero doubling orbits are $Q=\{1,2,3,4,6,8,9,12,13,16,18\}$ and
$-Q$, each of size eleven. Up to rotation and reversal we have
$S=Q$. For $L=10,12,17$, respectively, the windows in
\eqref{fivegap:peak} at $(t,a)=(1,17),(2,14),(2,13)$ have weights
$3,4,6$. This rules out all three assumptions.

\paragraph{A distance of ten.}
Choose $1\le t\le11$ with $m_t=10$. The cyclic gaps of $D_t$ satisfy
\begin{equation}\label{fivegap:restr}
 g_i\ge1,\qquad\sum_i g_i=23,\qquad
 \sum_{v=0}^{h-1}g_{i+v}\le L\qquad(i\in\Z_{10}).
\end{equation}
Use the lexicographically least tuple under rotations and reversal.
The gaps are at most seven for $L=10$ and eight for $L=12$.
For $L=17$, every consecutive triple sums to at least six.
Splitting the other nine gaps into triples bounds each gap by five.

Given a representative $g$, put ones at
$0,g_0,g_0+g_1,\ldots,g_0+\cdots+g_8$ in a zero word $D$ of length
$23$. For any possible $t$ consider
\[
                 Y_{t,j}(i)=\bigoplus_{v=0}^{j-1}D(i+vt).
\]
If $D$ represents $D_t$, cancellation of intermediate symbols makes
$Y_{t,j}$ a rotation or reversal of $D_{jt}$. Reversing the direction
of the sum only translates its starting point. As $23$ is prime,
$jt$ is nonzero modulo $23$ for $1\le j,t\le11$.

Section~\ref{fivegap:certs} gives, for every representative
and each $1\le t\le11$, a pair $2\le j\le11$, $0\le a\le22$ with
\begin{equation}\label{fivegap:fail}
                   \sum_{v=0}^{L-1}Y_{t,j}(a+v)<h .
\end{equation}
For example, with $(L,h)=(17,7)$ and $g=1141141145$ we have
$D=11100011100011100010000$. At $t=1$, $Y_{1,2}=00100100100100100110001$
has only five ones in its first seventeen places.

The list can be checked without generating additional representatives.
Each displayed tuple must be canonical, satisfy \eqref{fivegap:restr}
and differ from the other entries for that length. The independent
orbit counts in Section~\ref{fivegap:counts} then prove completeness.
Alternatively one can form the list in increasing order by adjoining a
gap between $1$ and $23-s-(9-b)$ to a prefix of $b$ gaps of sum $s$,
discarding completed blocks that violate \eqref{fivegap:restr}.
The tenth gap is fixed by the sum. Check the blocks crossing the end
and retain only the least representative. The counts by initial pair
are as follows, with an independent count in Section~\ref{fivegap:counts}.
\begin{center}\normalsize
\begin{tabular}{@{}rrrrrrr@{}}\toprule
$L$&11&12&13&14&22&Total\\\midrule
10&0&293&47&0&8&348\\
12&115&115&17&0&5&252\\
17&118&295&44&1&14&472\\\bottomrule
\end{tabular}
\end{center}
Thus \eqref{fivegap:fail} excludes the remaining case and proves
the three single-window lower bounds.

\subsection{Excluding simultaneous equality}\label{fivegap:joint}
If $P(5)=4$, all $23$ five-bit blocks are distinct. View a five-bit
word as a directed edge from its first four bits to its last four.
The $23$ used edges form a closed trail. The other nine edges form
a set $H$ with equal indegree and outdegree at each vertex.

\paragraph{The missing edges.}
Write $h_v$ for the number of words in $H$ with prefix $v$. Balance
at four-bit vertices and summation over extensions give
\[
 h_{v0}+h_{v1}=h_{0v}+h_{1v}=h_v\quad(|v|<5),\qquad
 0\le h_v\le 2^{5-|v|}.
\]
First split $h_{\varnothing}=9$ into $h_0+h_1$. To pass from
length $d$ to $d+1$, for each $(d-1)$-bit word $v$ form the
$2\times2$ array $(h_{avb})_{a,b=0,1}$ with row sums
$h_{0v},h_{1v}$ and column sums $h_{v0},h_{v1}$. Write $x=h_{0v},y=h_{v0},z=h_v$ and $C=2^{4-d}$.
The array and exact integer range for its first entry are
\[
 \begin{pmatrix} i&x-i\\y-i&z-x-y+i\end{pmatrix},
 \quad
 \max(0,x-C,y-C,x+y-z)\le i\le \min(C,x,y,C+x+y-z).
\]
For different $v$ the choices are independent, and summing rows
recovers the parent array. Thus each parent contributes the product
of the interval sizes, counting an empty interval as zero.
The resulting numbers of arrays are grouped by $h_0$ below.
Complementation gives identical counts at $h_0$ and $9-h_0$.
\begin{center}\normalsize
\begin{tabular}{@{}crrrrrr@{}}\toprule
Level & $0$ & $1$ & $2$ & $3$ & $4$ & Total including complements\\\midrule
1&1&1&1&1&1&10\\
2&0&2&3&4&5&28\\
3&0&0&2&12&21&70\\
4&0&0&2&15&46&126\\
5&0&0&0&15&44&118\\\bottomrule
\end{tabular}
\end{center}
At level five the entries are indicators. Read words as integers,
most significant bit first, and choose the least sorted nine-tuple
under reversal, complementation and their product. Reversing or
complementing the original cyclic word preserves its peaks.
Neither complementation nor its product with reversal fixes a
five-bit word, so neither fixes a set of odd size. Among the $48$
distinct representatives listed below, $37$ are fixed by reversal
and $11$ are not. Thus the list covers $2\cdot37+4\cdot11=118$
different sets. This also checks completeness independently of
the choice of representatives.

\paragraph{Trails for a fixed complement.}
Start with the least edge outside $H$, with initial vertex $v_0$.
At every other vertex having outgoing edges in the complement,
choose the last outgoing edge, requiring that following the chosen
edges leads to $v_0$. This fixes every local ordering, as there are
at most two outgoing edges per vertex. Follow the prescribed order
until no edge is available. Balance forces the terminal vertex to
be $v_0$. If an edge remains unused, so does the last exit of its
initial vertex. The remaining edges are balanced, so continuing
along chosen exits would give an unused exit at $v_0$, a contradiction.
Conversely the last-exit times in a complete trail strictly increase
along the chosen edges until reaching $v_0$. Thus the rule counts
every trail exactly once with the prescribed first edge.

\paragraph{Counting trails independently.}
Discard isolated vertices and form a matrix $K$ with rows and
columns indexed by the remaining vertices other than $v_0$.
Write $e_v$ for a coordinate row, with $e_{v_0}=0$. The row at $v$
is $\sum_{v\to u}(e_v-e_u)$ over the available outgoing edges.
Then $c=\det K$ counts the trails. Indeed, expansion by multilinearity
chooses one last exit per nonroot vertex. A directed cycle gives
a zero determinant since its rows sum to zero. Otherwise every chain
leads to the root, and simultaneous ordering of rows and columns by
increasing distance to the root makes the matrix triangular with
diagonal entries one. This proves the formula even when $c=0$.

The table records $H$ by the hexadecimal expansion of
$\sum_{a\in H}2^a$. Column $c$ counts these trails. The other
columns count the trails left after deleting those with a listed
violation at length $8$, then $10$, then $12$ in
Section~\ref{fivegap:trails}. To verify the exclusion one need
check just one window per trail. Take the initial bit of each edge
in order and apply \eqref{fivegap:peak}. The required lower weights
in difference windows at these lengths are two, three and four,
respectively.
\begingroup
\renewcommand{\theHtable}{trailsummary.\arabic{table}}
\normalsize
\setlength{\tabcolsep}{4pt}
\begin{longtable}{@{}lrrrr@{\qquad}lrrrr@{\qquad}lrrrr@{}}\toprule
$H$&$c$&8&10&12&$H$&$c$&8&10&12&$H$&$c$&8&10&12\\\midrule\endhead\bottomrule\endfoot
\texttt{80210517}&64&10&0&0&\texttt{11224489}&12&8&4&0&\texttt{28814116}&0&0&0&0\\
\texttt{08412117}&24&2&2&0&\texttt{820C1251}&48&22&0&0&\texttt{11814826}&0&0&0&0\\
\texttt{80110527}&32&0&0&0&\texttt{120C4291}&24&4&2&2&\texttt{0105125A}&0&0&0&0\\
\texttt{01411827}&18&4&0&0&\texttt{08642611}&20&2&0&0&\texttt{0941304A}&0&0&0&0\\
\texttt{0121144B}&24&8&2&0&\texttt{04642A11}&8&4&2&0&\texttt{1121448A}&0&0&0&0\\
\texttt{9101408B}&28&2&0&0&\texttt{68848211}&0&0&0&0&\texttt{00160734}&32&12&6&0\\
\texttt{5101808B}&0&0&0&0&\texttt{08542621}&8&4&0&0&\texttt{120A4194}&4&2&2&0\\
\texttt{020A1155}&8&0&0&0&\texttt{04542A21}&0&0&0&0&\texttt{110A4294}&8&3&1&0\\
\texttt{010A1255}&16&3&0&0&\texttt{02641C21}&36&11&2&1&\texttt{08622514}&10&2&0&0\\
\texttt{88422115}&24&6&0&0&\texttt{52848821}&0&0&0&0&\texttt{04622914}&4&2&2&0\\
\texttt{28824115}&12&0&0&0&\texttt{2A885041}&8&0&0&0&\texttt{08522524}&4&0&0&0\\
\texttt{81421825}&18&3&0&0&\texttt{1A886041}&16&0&0&0&\texttt{04522924}&0&0&0&0\\
\texttt{11824825}&9&2&1&0&\texttt{52288481}&0&0&0&0&\texttt{01621C24}&18&5&2&0\\
\texttt{01061259}&8&4&0&0&\texttt{1A486081}&8&0&0&0&\texttt{11064298}&4&0&0&0\\
\texttt{81221449}&24&2&0&0&\texttt{02091156}&0&0&0&0&\texttt{022C1650}&20&2&0&0\\
\texttt{09423049}&24&2&2&0&\texttt{01091256}&0&0&0&0&\texttt{021C1660}&8&4&4&0\\

\end{longtable}
\addtocounter{table}{-1}
\endgroup
\paragraph{The three remaining candidates.}
The missing set for \texttt{120C4291} is $\{0,4,7,9,14,18,19,25,28\}$. Its least available edge is
$00001$, and the two survivors in this class appear below.
The column totals are $633,135,34,3$. No further identifications
within a fixed $H$ are made. For the three remaining words the
following $(t,a)$ give twelve coincidences in a window of length
seventeen.
\begin{center}\normalsize
\begin{tabular}{@{}llrr@{}}\toprule
$H$&$X$&$t$&$a$\\\midrule
\texttt{120C4291}&00001011111011010100011&2&0\\
\texttt{120C4291}&00001100010101101111101&2&8\\
\texttt{02641C21}&00001001111101110001101&5&8\\\bottomrule
\end{tabular}
\end{center}
Thus no word attains all five minima. Integrality forces a loss
of at least $\min_{L\in I}w_L$. Choosing the word in
Section~\ref{fivegap:singles} that loses one unit at a least-weight
length attains this bound, proving Theorem~\ref{th:order5}.\hfill$\square$

\subsection{Independent counts of the gap representatives}\label{fivegap:counts}
Let $A$ count the labelled solutions of \eqref{fivegap:restr} and
$B$ those fixed by $g_i\mapsto g_{-i}$. A nontrivial rotation
cannot fix a tuple since $\gcd(10,23)=1$. The five reflections
without fixed indices are excluded by the odd sum. Each of the
other five fixes $B$ tuples. Summing the stabilizer orders gives
$A+5B$, with each orbit contributing twenty. The required number
is therefore $(A+5B)/20$.

\paragraph{Length ten.}
With indices modulo five put $v_i=g_{2i}+g_{2i+1}$ and
$u_i=g_{2i+1}+g_{2i+2}$. The inequalities require both
$v_i+v_{i+1}\le10$ and $u_i+u_{i+1}\le10$.
Then $x_i=10-v_i-v_{i+1}$ sum to four and
$v_i=3+x_{i+1}+x_{i+3}$. Write $v=V(x)$, and likewise $u=V(y)$.
For $\beta_i=\sum_{j=0}^{i-1}(u_j-v_j)$ the two gaps in pair $i$
are $g_0+\beta_i$ and $v_i-g_0-\beta_i$. Thus the number of
possible $g_0$ is
\[
 n(v,u)=\max\{0,\min_i(v_i-1-\beta_i)+\min_i\beta_i\}.
\]
Reflection fixes the tuple precisely when $u_i=v_{-1-i}$, as
reflection exchanges and reverses the two pair-sum lists and fixes
$g_0$.

Group the $70$ nonnegative five-tuples of sum four into orbits
under rotation and reversal. Column $d$ is the orbit size.
For the indicated $x$, column $j$ sums $n(V(x),V(y))$ over $y$
in orbit $j$ in row order. Each sum is constant on the orbit of
$x$, since even rotations of $g$ and $g_i\mapsto g_{1-i}$ induce
all dihedral actions on $v$ while preserving the orbit of $u$.
The final column sums $n(v,v^{\rm rev})$ over the full orbit of
$x$, where $v^{\rm rev}_i=v_{-1-i}$.
\begingroup
\renewcommand{\theHtable}{fixedpoints.\arabic{table}}
\normalsize
\begin{longtable}{@{}lrrrrrrrrrrrr@{}}\toprule
$x$&$d$&1&2&3&4&5&6&7&8&9&10&Fixed\\\midrule\endhead\bottomrule\endfoot
00004&5&6&8&2&10&6&2&4&6&4&2&6\\
00013&10&4&12&6&10&14&7&5&12&6&7&12\\
00022&5&2&12&10&8&16&10&6&16&6&10&10\\
00103&10&5&10&4&11&10&5&5&10&5&6&10\\
00112&10&3&14&8&10&20&10&6&17&8&11&20\\
00121&5&2&14&10&10&20&12&6&18&8&12&12\\
00202&5&4&10&6&10&12&6&6&12&6&6&6\\
01012&10&3&12&8&10&17&9&6&17&8&10&18\\
01102&5&4&12&6&10&16&8&6&16&8&10&8\\
01111&5&2&14&10&12&22&12&6&20&10&14&14\\

\end{longtable}
\addtocounter{table}{-1}
\endgroup
Weighting the ten middle entries of each row by $d$ and summing
gives $A=6380$. The last column gives $B=116$, hence $348$ orbits.

\paragraph{Length twelve.}
Put $\delta_i=12-\sum_{j=0}^4 g_{i+j}$. Then
$\delta_{i+5}=1-\delta_i$, so the first five entries are binary.
If $\delta_0,\ldots,\delta_5$ change $2r-1$ times, there are
$r-\delta_0$ rises. Since $g_{i+5}=g_i+\delta_i-\delta_{i+1}$,
it suffices to choose the first five $g_i$ with sum $12-\delta_0$
and lower bounds $1+\max(0,\delta_{i+1}-\delta_i)$. Thus
\[
 A=2\sum_{r=1}^3\binom5{2r-1}\binom{11-r}4=4760.
\]
For reflection write $g=(a,b,c,d,e,f,e,d,c,b)$. The five-term
sums $U,V,W$ starting at $-2,-1,0$ belong to $\{11,12\}$ and
determine the others by reflection and complementation.
Then $d=c+V-U$, $e=b+W-V$, $a=U-2b-2c$, $f=23-U-2d-2e$.
By the upper bound on $b+c$ and the separate lower bounds on
$b,c$, the number of positive solutions is
\[
 \binom{\min(\floor{(U-1)/2},\floor{(22+U-2W)/2})
        -(V-W)_+-(U-V)_+}{2}.
\]
In lexicographic order these counts are $10,6,6,6,6,6,6,10$.
Thus $B=56$ and there are $252$ orbits.

\paragraph{Length seventeen.}
Set $z_i=g_{3i-1}+g_{3i}+g_{3i+1}-6$ with indices modulo ten.
The required inequalities say $z_i\ge0$, and
\[
 \sum_i z_i=9,\qquad g_{3i-2}=5-z_i-z_{i+1}-z_{i+2}.
\]
These identities are inverse by substitution. Thus we count
nonnegative ten-tuples of sum nine in which every consecutive triple
sums to at most four. Reflection still acts by negating indices.
Use the fifteen states $(i,j)$ with $i,j\ge0$ and $i+j\le4$.
Set $Z_{(i,j),(j,k)}=x^k$ when $i+j+k\le4$, with all other
entries zero. A labelled tuple gives a unique rooted closed walk
of length ten. Hence $A=[x^9]\operatorname{tr}(Z^{10})$.
For an initial state $u$, the entry $F_0(i,j,d)$ is one for
$(i,j)=u$ and $d=0$, and zero otherwise. The recurrence
\[
 F_{r+1}(j,k,d)=\sum_{i=0}^{4-j-k}F_r(i,j,d-k)
\]
counts walks by final state and total exponent, with negative
exponents interpreted as zero. For each $u=(i,j)$ the return
count $F_{10}(i,j,9)$ is given below, with rows and columns starting
at zero.
\[
\begin{array}{rrrrr}
1120&1300&890&390&75\\1300&1064&548&137\\890&548&156\\390&137\\75
\end{array}
\]
For $z=(a,b,c,d,e,f,e,d,c,b)$ take $f=9-a-2(b+c+d+e)\ge0$
and require
$\max(a+2b,a+b+c,b+c+d,c+d+e,d+e+f,2e+f)\le4$.
For $a=0,1,2,3,4$ the counts are $25,31,14,11,3$.
This gives $A=9020$, $B=84$ and $472$ orbits.

\par
\subsection{Gap certificates for the three individual bounds}\label{fivegap:certs}
Each entry gives $g_0\cdots g_9$ followed by eleven pairs $(j,a)$
for $t=1,\ldots,11$ in \eqref{fivegap:fail}. Read each row from left to right.
The letters \texttt{A} through \texttt{M} stand for ten through
twenty-two. For instance \texttt{2A} means $j=2$ and $a=10$.

\begingroup
\begin{longtable}{@{}l@{\enspace}l@{\qquad}l@{\enspace}l@{}}
\multicolumn{4}{@{}l}{\bfseries Length 10, required weight 4}\\[2pt]
\toprule
$g_0\cdots g_9$ & Pairs for $t=1,\ldots,11$ & $g_0\cdots g_9$ & Pairs for $t=1,\ldots,11$\\
\midrule
\endhead
\bottomrule
\endfoot
1212161216&303I204031603160312030&1212251216&30212H34214I3K4L282131\\
1212251225&30212H3A21303K2G302029&1212341216&3941204A213I2850302130\\
1212341225&3G412035213E3K2G2I212A&1212341234&3I3I2050213J502G302060\\
1212431216&3A3020243B512240482030&1212431225&3G302025303E30292I202B\\
1212431234&3I30207030243333512063&1212431243&3L30202E302J2B412I2063\\
\addlinespace[2pt]
1212521216&303020403850303G332030&1212521225&3027204A245I223333202C\\
1212521234&30302040254C3C22402030&1212521243&3030202E404F2430512030\\
1212521252&303020403C403030402030&1213151216&30422I2K37322E50212131\\
1213151225&304E342K414I2L2G302130&1213151315&304B3B2K40212L48282031\\
1213241216&37302I3G372L275030213B&1213241225&3G302J39242L272G202730\\
\addlinespace[2pt]
1213241234&4L302F2H412L272G2M212A&1213241315&3F302J252421314028213B\\
1213241324&3H302M3J40212E4530207E&1213331216&3A5020404020224040203C\\
1213331225&3G4E203D55202L292I2730&1213331234&5E4C202H4F202E3320272B\\
1213331243&6M3E202E40202741202060&1213331315&3F4320254L2020502A203C\\
1213331324&3H3A202A4G20204528204E&1213331333&6E50204040202040402050\\
\addlinespace[2pt]
1213421225&3B28202029512233582130&1213421234&5E3020202A502E453D212C\\
1213421243&7E3020204C522430222030&1213421315&3B302020312920502A2030\\
1213421324&3H3020203124205040202H&1214141216&30403647203K2927342730\\
1214141225&30403F30203I3F2E2I2130&1214141234&30402F3020302F2E302130\\
1214141315&30403B2420384F2G202150&1214141324&303D382420282F2G302130\\
\addlinespace[2pt]
1214141414&30403H3120313C2E342030&1214231225&3G30306H3C223F272I203K\\
1214231234&3J30284837222F2E342730&1214231315&3F3030243E383J602A2050\\
1214231324&3H3030244A242F46202950&1214321225&3B2A2048224J3F2E342030\\
1214321234&3J40205822302F223B2130&1214321315&3B40204141283J2H2A203H\\
1215131225&3040302637223I2F202730&1215131315&304030243E3A4070202A4E\\
\addlinespace[2pt]
1215221225&30253F3E2240232F2E2130&1221251225&3021313520384020522131\\
1221252125&3021393F20482127512029&1221341225&3I6D2M39292I502G252530\\
1221341234&3J452M502E3C3J2160217A&1221342125&3D3526212G2I5D2926212A\\
1221342134&3J5F2M212G3G3J303J207A&1221431225&3I7479262F384522602530\\
1221431234&3J5827802E37303025254E&1221432125&3D43265D203041275B202B\\
\addlinespace[2pt]
1221521225&30273264243840206B212H&1222151225&3021303D3E37552G252521\\
1222151315&3021303540217044252131&1222152125&3021343059576C20402124\\
1222241225&3J204920292I272G202721&1222241234&40204C202E2L273025253A\\
1222241315&3F203B2029213740252539&1222241324&40203B202E212E212A212A\\
1222242125&3D20332050205029262924&1222242134&4020372039202E213J212A\\
\addlinespace[2pt]
1222242215&3D203B2050205420282126&1222242224&4020412035202E202A2028\\
1222331225&3J20243D48372M29252720&1222331234&4120242H2E242E3020273C\\
1222331243&4120242F3925273320254K&1222331315&3F202526502F2044382539\\
1222331324&4120252A2E39204025252B&1222331333&4120252I352B2040382050\\
1222332125&3D20243D24407B223K2924&1222332134&4120242H39242E30262J2B\\
\addlinespace[2pt]
1222332143&4120242G3950402B5B204K&1222332215&3D202630242G3G22482026\\
1222332224&41205A2A40562E3J282028&1222332233&41202E2I402G2848502028\\
1222421225&3B20302029202730252720&1222421234&4J2028202A202E2225272H\\
1222421243&4I202B203920272J22272K&1222421252&3H2030202E202730252520\\
1222421315&3B20302050203240522130&1222421324&4J2030202E202E222B212C\\
\addlinespace[2pt]
1222421333&4H2028204020362J252038&1222421342&4J202E2037202C3H2D2038\\
1222422125&3B20352029204020492124&1222422134&4J204E2039202E207I212C\\
1222422143&4I207J2030204020262039&1222422152&3D203C202E202G20502039\\
1222422215&3B203A2030204420402026&1222422224&472040203I202E202B2028\\
1222422233&48202E2030203G20282028&1222422242&4J203B2030202G202D2028\\
\addlinespace[2pt]
1223141225&37603I37203C3E20252540&1223141234&4044713E203C2F20502521\\
1223141315&3F443B2420315020202538&1223141324&403D382420282F20252530\\
1223141414&3F45482520313B2G252137&1223142125&373832212H442720342140\\
1223142134&406032212H6K2720342124&1223142215&3D603B212M445220262128\\
1223142224&402841212M2831202A2126&1223142314&3H6D39212A29602E302026\\
\addlinespace[2pt]
1223231225&4120243E20373E22362540&1223231234&4120243E20242F59252720\\
1223231243&4120242F2025362E36253B&1223231315&3F2030262038573E25253C\\
1223231324&4120302A20282F3J20403C&1223231333&412028342028282J20252B\\
1223231414&3F20302A20362I3025253C&1223231423&41203068202B4B2E36204I\\
1223232125&3D20243E20402M22342040&1223232134&4120243E205E2G28342J24\\
\addlinespace[2pt]
1223232143&4120242G205F272834202B&1223232215&3D203A462046202A342028\\
1223232224&4120402A20522030262J26&1223232233&41202E5H2049202E342029\\
1223232314&3H20343F20432029342026&1223232323&41202E3F2050202934202B\\
1223321225&3B2A203E223740203B212J&1223321234&5042203E22242F20372720\\
1223321243&4J38202F223K392025272H&1223321252&3H2H2043224H2C20472520\\
\addlinespace[2pt]
1223321315&3B45203H2I22502H252138&1223321324&4839203H2E222F22253730\\
1223321333&4H5620562M224E2H22372C&1223321342&502I204E2I222C2J25253A\\
1223321414&3B43203926244720512137&1223321423&4G39203G2M2C402025202I\\
1223321432&504320502C4I5020772052&1223322125&3B2A20302050272040203F\\
1223322134&4760202A203L2G20342124&1223322224&4526202620242G222B2126\\
\addlinespace[2pt]
1223322233&45262030203K6E2E262029&1223322242&4526202820282G2J502029\\
1223322314&3H6H202A20336E20342026&1223322323&482920302033242034202C\\
1223322332&504C203020334220402054&1224131225&41605820303A3E2A20274E\\
1224131234&414528202E5E323J252540&1224131243&41386G203157272F2K2520\\
1224131315&3F423A20303A3E21202A38&1224131324&413936202E52385B252550\\
\addlinespace[2pt]
1224131333&41422820312B282J2E2530&1224131414&3F444B202443473I20254I\\
1224131423&41394120242B362F202537&1224131513&3F3J5J20252B3040202037\\
1224132125&3D45282025224A28352A4E&1224132134&41602820372231302E2040\\
1224132143&41566F204022272B612024&1224132224&4129542059284I31292029\\
1224132233&416H2E20594F292J2E2026&1224132314&3H6H332024445030262040\\
\addlinespace[2pt]
1224132323&41392E20245K442A352026&1224132413&413B40202A5J302K2E2026\\
1224221225&3B204220263A272F25272J&1224221234&60202920263D70212E212K\\
1224221243&60202B20302J2721252720&1224221252&3920332027662721542520\\
1224221315&3B203E2030223820252A38&1224221324&472060202E2238202B213L\\
1224221333&482029204E223620253C30&1224221414&3920462026334020252150\\
\addlinespace[2pt]
1224222224&452041203H2050202B2029&1224222233&45202E2056205020292026\\
1224222242&45203B203G2045202E202A&1224222314&3H2059202B204B202E2040\\
1224222323&46202E2029204020262026&1224222332&46202C202C20402050202C\\
1224222413&4820422030204F202E2026&1224222422&4H204C202G2046202E202C\\
1231241234&35542M42422020303J2140&1231241324&4L3D2M3M40202E21482130\\
\addlinespace[2pt]
1231242134&4L312M3160202E3M2M212A&1231242224&4C262M2640202E2148212A\\
1231243124&3F312M473120283040205C&1231331234&414M202248242030252540\\
1231331243&414M20223A252034472050&1231331324&413A2022402F2040282530\\
1231331333&41422022402B20452B204I&1231332134&4142204G3K242E37202A2B\\
1231332143&41422059302G2K37202040&1231332224&4128202A3L2G2040282H2B\\
\addlinespace[2pt]
1231332233&415K2030302E20442B204E&1231333124&3F5020403L2020406B204E\\
1231333133&4149202B302020402G204E&1231421234&354528502A2L2E224K212H\\
1231421243&35362B733A2E2430252050&1231421252&35362H452F57252C322052\\
1231421324&4K3736334024202240212I&1231421333&4J5C28404226203H28202K\\
1231421342&4K3D2E402K2G20302D2020&1231422224&4326412240242E2250212C\\
\addlinespace[2pt]
1231422233&43262E22402E393H282030&1231422242&43262J222K2630262D2030\\
1231423124&3F36373637202B41482030&1231423133&48372B274D20283G6E204B\\
1231423142&3F3H2J602K20302C322049&1232141234&35402L3020302F206A216E\\
1232141324&453D2L5020282F203F2521&1232141414&36402L3520303E2G302130\\
1232142134&36402L382H3F2028502126&1232142224&47282L262J2831303B5024\\
\addlinespace[2pt]
1232231234&412028472H242F40342540&1232231243&41202H602M252K3D34204K\\
1232231324&412033242I28203K252A20&1232231333&412028242M28203D2B253B\\
1232231414&3F2052252630203034253A&1232231423&41202I252M2B203D34202B\\
1232232134&41202840203J20285E2A26&1232232224&4120542A20792040202H24\\
1232232233&41202E40202E204420502B&1232232314&4120365C203F2029422H27\\
\addlinespace[2pt]
1232232323&41202E47202E2029402029&1232233124&3F20273620282038602A24\\
1232233133&4120282B202E20382G204E&1232233214&3F20274720292027522040\\
1232233223&41202I4G202E20273B202B&1232321234&5040204020362F2034213H\\
1232321243&4K38204H202E3D2034202H&1232321252&50402040204C4020322052\\
1232321324&4539204020242F22342A20&1232321333&4540204020263G2L25392I\\
\addlinespace[2pt]
1232321414&3B40203920303G20342130&1232322224&432420272028205B592H24\\
1232322233&43242036202E203H22502C&1232322242&432420282028202C602H4L\\
1232322314&4324202A203320294G2127&1232322323&4324204B202E202E442029\\
1232322332&4324204C202E2029482029&1232323124&3F34203620282B225C2124\\
1232323133&4534202C202E292M60203F&1232323142&3F34204320506C27422054\\
\addlinespace[2pt]
1232323214&3F4020402036402040203F&1232323223&4829204H202E242044202C\\
1232323232&50402040205F4020402054&1233131234&41402022303J223K6B2050\\
1233131243&41382022302E226C2E2040&1233131324&413920224C852240292540\\
1233131333&414020224F2B223D2B2520&1233131414&3F4020222639563I252539\\
1233131423&41392022292B473D2E2530&1233131513&3F402022402B33402E2038\\
\addlinespace[2pt]
1233132224&4129202462282236292H40&1233132233&414L20244C2E22362B5B24\\
1233132314&414E203029303640202H29&1233132323&41392030262E3D2A206427\\
1233132413&413620262A2J3340202027&1233133124&3F4020244B2820382G204E\\
1233133133&41402024422E20382E2024&1233133214&3F4020302B30203I602040\\
1233133223&41402030302E202A2G2040&1233133313&4140202B302J20492G204E\\
\addlinespace[2pt]
1233222224&43242024572236212E213K&1233222233&4324202442223D21294E24\\
1233222242&432420242K226C212E352C&1233222314&432420272B2I362B702129\\
1233222323&43242030292E242H225E27&1233222332&432420302C2E402A5A352A\\
1233222413&43242026352I3C392E2027&1233223124&3F3A203A37282B21402054\\
1233223133&456F2027642E24212E2024&1233223142&3F4F20282K30492140203C\\
\addlinespace[2pt]
1233223223&46272050242E222G602052&1233223313&484A202C352I243G572054\\
1241322233&43272E224G2F2G2L27202C&1241322242&3L273B224I262G262C2047\\
1241322323&43292E22272F242040202C&1241323133&446F2B2C222F293F222040\\
1241323142&3F3G3040226C2E306I2052&1241323223&4429303G222F2720422030\\
1242131243&45303H22382120442M254E&1242131333&44302722322B22442E2040\\
\addlinespace[2pt]
1242131423&44303E22292B2L44602520&1242131513&37303J2243252I406C2030\\
1242132233&45302E3D642029262E2027&1242132323&46302730262046265G2H24\\
1242133133&46302427402022602G2040&1242222233&43202E2040203K20292027\\
1242222242&43203B20402054202C202C&1242222323&43202E2029203K20272H24\\
1242222413&4320412038203C20402028&1242223133&44202B204C202721422054\\
\addlinespace[2pt]
1242223223&44203G202920242G222B24&1242223313&44202B203520273G4H203F\\
1242224213&4F209F2054202C2040203F&1313141315&40403G2020453920202440\\
1313141324&403F382020284020202430&1313141414&40404I202040402G20214G\\
1313142224&40284020302834202I2430&1313231315&404930264330503H202440\\
1313231324&403A302A2E28443E202840&1313231333&404D282F3128283M20242B\\
\addlinespace[2pt]
1313231414&404A302A24304041202440&1313231423&403E302E244J5730202040\\
1313232224&4026302A203B442E203030&1313232233&40262F2G204G242E20242B\\
1313232314&4034302E203B5E2E29243I&1313232323&4034302G2040602E30204E\\
1313241314&4030302025403M50252049&1313322224&402620263B25202A303030\\
1313322233&4026202G3050202E22302C&1313322314&404E202A2B35202E2B2130\\
\addlinespace[2pt]
1313331314&404020202B46207029203E&1314131414&4040552020434040202440\\
1314132224&40294C20202850392E2430&1314132314&404E33202030404020244E\\
1314222224&402440202I2240212E2130&1322231324&4020332230283G3A202824\\
1322231333&402028223828243D202440&1322231414&4020552226303G3429243C\\
1322232224&40204C2A383B202E202A20&1322232233&40202F2I2640204B20283I\\
\addlinespace[2pt]
1322232314&4020362E2439202E203H3C&1322232323&4020392J243E203020242B\\
1322233133&4020282B3040243B20242B&1322233223&40203D2E30302B272G2029\\
1322241323&40203820292M3430292045&1322242223&40203D20302034202B202B\\
1322322224&402249272028202A202A20&1322322233&40222F2I2046204I203H2I\\
1322322314&4022402A2035202B593130&1322322323&40223B2J20382042223H2C\\
\addlinespace[2pt]
1322323133&40222B2C2030204022302C&1322323223&40223D2E20302038652029\\
1322331323&4070262J3435203025202E&1323132314&4074302E29303636203H40\\
1323132323&4039303026304040205B30&1323133133&404524253G3G22492G2425\\
1323222224&40223H25202536262K282K&1323222233&40222F2520282B36223020\\
1323222323&40223B3E20382239204E30&1332222233&40222F223D212B21322B3I\\
\addlinespace[2pt]
2222232224&40204D20382A222A202820&2222232233&40204M20262G222E202620\\
2222232323&40204620242J245567242G&2222322224&40204A274K282028202820\\
2222322233&4020612I382G202E202820&2222322323&4020432J2438204920262E\\
2223222323&4020604029382036204020&2223223223&40204140224C2040204H2E\\
\end{longtable}
\endgroup

\begingroup
\begin{longtable}{@{}l@{\enspace}l@{\qquad}l@{\enspace}l@{}}
\multicolumn{4}{@{}l}{\bfseries Length 12, required weight 5}\\[2pt]
\toprule
$g_0\cdots g_9$ & Pairs for $t=1,\ldots,11$ & $g_0\cdots g_9$ & Pairs for $t=1,\ldots,11$\\
\midrule
\endhead
\bottomrule
\endfoot
1111711118&2020405140404E4C2J2020&1111711127&20204057304043482G2020\\
1111711217&202040304A4041412F2720&1112611127&2020464K3D3535402I2620\\
1112611136&20203E50503C42402H2I20&1112611217&20204230306546352F2020\\
1112611226&20204330304G4A402F2025&1112612117&202G30353D653540222520\\
1112612126&202F224B434G3340222E25&1112621117&2620306F33904041252120\\
\addlinespace[2pt]
1112621126&2D203K30404A403H272125&1113511136&2041704L32314240302H20\\
1113511145&203E44506C364B5E3E2H20&1113511226&20255L36323136402F2F20\\
1113511235&204I6I4B4A4041502J2F25&1113512126&203A225853314040222E20\\
1113512135&204E223040404C4B222E25&1113521126&2D25663040404040262720\\
1113521135&2D3L413046303I32392625&1114411145&20304058503042503C2H20\\
\addlinespace[2pt]
1114411235&203J4F504G3049673C2F20&1114411244&203B40233D404D23752F25\\
1114412135&203025223D304166302E20&1114412144&2030402262304022302E25\\
1114421135&2D3040213E324F6K4E2620&1121611217&205F413051343030402J20\\
1121611226&20254130373C5030402520&1121611316&20514330303C30304G3020\\
1121612117&2050213430603034252020&1121612126&203A213D30503D34402027\\
\addlinespace[2pt]
1121612216&20503K3C303G3036772E24&1121621126&2D253K343C503942212127\\
1121621216&2D41213C483G3242212824&1122511226&60204034363434342J2720\\
1122511235&60205B4J503623402H3H20&1122511316&2720403621313036422H20\\
1122511325&6D20405D234023412G2J26&1122512126&312F253E36584030392720\\
1122512135&312H25304258483I262E28&1122512216&31224E3C21314930502024\\
\addlinespace[2pt]
1122512225&31224030414F283E282026&1122521126&2D204E3242403434212420\\
1122521135&2D2040344M362140212428&1122521216&2D20243C41403035302124\\
1122521225&3B20404621302140282126&1123411235&7057705164343D4A2H3020\\
1123411244&707G45253D374E23403020&1123411325&702F505D223028412G4020\\
1123411334&70517030414030292K3D26&1123412135&504021253D41203B282E20\\
\addlinespace[2pt]
1123412144&503A21255C372222342E29&1123412225&4826412430302040262H24\\
1123412234&7D50423022302229262H26&1123421135&2D5641253E582050282420\\
1123421144&2D64422550412L27302429&1123421225&3B2621402A322040214I24\\
1123421234&704121512A412K29214I26&1124311244&6038412050422129403020\\
1124311253&605C41205738235E393020&1124311334&7031262330303020503820\\
\addlinespace[2pt]
1124311343&6F31432330302A23473D26&1124312144&7031212050402129402E20\\
1124312153&6I3121204L422I66262E2A&1124312234&7F6026222A403020502H24\\
1124312243&6B3A572241422F22262H26&1124321234&7041212H24303D273G3824\\
1124321243&6E39212F30542A5B21A026&1125211253&60204A304G392J34203020\\
1125211262&6020703040403G302H2520&1125211343&702040263I402260203C20\\
\addlinespace[2pt]
1125212153&313121394E302I34262E20&1125212162&312F213D4949304C26202B\\
1125212243&3122362B22512F60262H24&1125212252&3122403C2251225C262026\\
1125221243&6E20362F21502159204024&1131511316&2041403520203035502K20\\
1131511325&203E424K2023233C4B2G20&1131511415&204H436023202349402G20\\
1131512216&205E3K3E20203542412K20&1131512225&20263035202228406G2E24\\
\addlinespace[2pt]
1131512315&204E304A2F202840402E24&1131521216&2D51243D203D35306F3G20\\
1131521225&2J26303I2030283C402624&1131521315&2D4B59302D29283D402924\\
1132411325&7630484K2021283K4H2G20&1132411334&7D30603020236E306K3D20\\
1132411415&2830415E22202840472G20&1132411424&523043302F204030502K27\\
1132412225&4424452420302040222E20&1132412234&5224683520302233224E24\\
\addlinespace[2pt]
1132412315&2F3037402F2120403C2E24&1132412324&5130604B222922332I2K27\\
1132421225&3B2430412A2I2741212820&1132421234&6024265C2A215I30215024\\
1132421315&2D3030242F20273H572524&1132421324&593030302E2035302I2527\\
1133311334&6040223430304620503020&1133311343&6040222630303023503020\\
1133311424&80366330302250303D3020&1133312234&455E20382A2J3527293020\\
\addlinespace[2pt]
1133312243&6I3A20263D223927223024&1133312324&5438203D2A204036223024\\
1133312333&6C4920523C203D2A203027&1133321234&6040203D24214020293020\\
1133321243&6039202F3321352G213024&1133321324&543820385B204030213024\\
1134212243&6424302B30352M2A205020&1141411415&205F404020202840422L20\\
1141411424&203640362020354C462G20&1141412315&2040365020202747302L20\\
\addlinespace[2pt]
1141412324&203A4E6020203530302E24&1141412414&205040302029223I302E24\\
1141421315&2D584E242F20204E302520&1141421324&2K3636302E202K30302524\\
1142312324&4530243E24204030302E20&1212512126&3041205163333F22254F20\\
1212512135&3040203042364322254020&1212512216&304K205621334222332420\\
1212512225&3024203038504222332428&1212513125&304E2E3054404029373D26\\
\addlinespace[2pt]
1212521216&303020403850303F33202J&1212521225&3024204E215D2132332028\\
1212522125&30212D5121302129392126&1213412135&7H40202040412022284020\\
1213412144&543F202050372220404F20&1213412225&3E2620223050202G334I20\\
1213412234&5C4H2022245222223A4I29&1213413125&3D6D2E204C304H22354020\\
1213413134&42422E205F302A204D4J26&1213421225&3B26202K29502033582126\\
\addlinespace[2pt]
1213421234&5E30202H29502E293D2129&1213422125&3B262D2029404E264A4623\\
1213422134&70302D2060412E214F4D26&1214312234&5C4D202229512A204M4120\\
1214313134&42402620604021204F4120&1214321234&5E40202H21302E20442126\\
1221512216&306080402020333F333G20&1221512225&3026313320223340402620\\
1221512315&306D314E2E203040336020&1221513125&30506I3520223428402G28\\
\addlinespace[2pt]
1221521225&302632632035402140212G&1222412225&4121402135352033222820\\
1222412234&4121402124352235225H20&1222412315&3F21372LA8212040603G20\\
1222412324&41215A2G24372250295029&1222413125&3D2G4F2030303L263C2G20\\
1222413134&402I402030302922303D29&1222413215&3D2I37206521304A442I25\\
1222413224&402E40203H302922292K27&1222421225&3B20302K292I5I2G3C2620\\
\addlinespace[2pt]
1222421234&9020262G29212E2156262G&1222421315&3B203D215020364B4M212G\\
1222421324&4G20332140202E21292129&1222422125&3B203420292I4021452123\\
1222422134&41204D2033212E207D2129&1222422215&3B20392030204021402025\\
1222422224&412040203H202E20292027&1223312234&41582038293529202I3020\\
1223312243&416E20263D243922223020&1223312324&412G203F29242960225820\\
\addlinespace[2pt]
1223312333&4159205340223C2J203G2A&1223313134&404123212G512120303020\\
1223313143&4041232130332M2230302A&1223313224&402E22252G4G2160274825\\
1223313233&406E2230302A2L2A223D27&1223321234&5J41203D20242E20502620\\
1223321243&4K39202E2024392038262G&1223321324&512G203F2E212E20253627\\
1223321333&4H5520502M214D2G21362A&1223322134&4121232A203J2E20342123\\
\addlinespace[2pt]
1223322224&41212L252G232E20272125&1223322233&41212G2A2L2A272E252127\\
1224212243&6021302A4C2J3C2A205B20&1224212252&602130532633243F222620\\
1224212333&9021242I49223C21203G20&1224212342&6G21245030222B2M22592B\\
1224213143&4A306F2149224926393C20&1224213152&3D2G3C212B22692E3A332B\\
1224213233&4A30272I46204921273C25&1224213242&6C2E30305220332M276027\\
\addlinespace[2pt]
1224221243&60202B2E302I272E402620&1224221252&3B202B502665272154212G\\
1224221333&602027214D213620253C27&1224222233&41202G2048205020272125\\
1224222242&412039203F2040204D2027&1231412315&414036582120314B303J20\\
1231412324&413F6B5021202722303020&1231412414&414H3133242E2222336520\\
1231413215&3D4C36502120364E554020&1231413224&402E312321202922554025\\
\addlinespace[2pt]
1231413314&404292222G2E2922504025&1231421315&3B4C3D236B202033402120\\
1231421324&4336363240202E2140212G&1231421414&3B484033242D2021402A29\\
1231422224&4125402140202E21502125&1231422314&414F4121292D3B21502G25\\
1232312324&4138205A21202920273020&1232312333&4156204G21204B22223G20\\
1232312414&4133203029242920303020&1232312423&413320302G2240222A302A\\
\addlinespace[2pt]
1232313224&402E2225214A276F224120&1232313233&40342230212A4B30204025\\
1232313314&404722252E4021293K3025&1232313323&405022302E2A3428223D28\\
1232321324&4338204020242E20272920&1232321333&4340204020243F2J25392G\\
1232321414&3B40203820303G2033212G&1232322224&41212L25202A2E65252G23\\
1232322233&41212E2A202A2150215025&1232322314&41212L2A203020294C2125\\
\addlinespace[2pt]
1232322323&41212E4B202G202E252128&1233212333&5J40204021204220273020\\
1233212342&7440204H21203320273020&1233212423&5E2820392M224221203020\\
1233213233&4660203525203621204020&1233222233&41212E2340203D2M254D23\\
1233222242&41212G232J2040214M2125&1233222323&41212E30252E232E205B25\\
1233222332&41212B302B284028252128&1241312414&416049222930202H3H5820\\
\addlinespace[2pt]
1241312423&413537223D24202H303020&1241312513&416D72223F302E22304720\\
1241313314&404126202G3020205A4C20&1241313323&403F2520302A2022303725\\
1241313413&404240203D302E20304225&1241322314&4160342128402020402123\\
1241322323&41282E21232G202E402125&1241322413&4139402138332D204J2G25\\
1242222323&41202E202B203D2E252G23&1242222413&4120402038203C20402125\\
\addlinespace[2pt]
1313313134&40402120423B2020404620&1313313224&403821203C3C202A8F3020\\
1313313233&404021203745202A25302A&1313314133&40402F2090402B224G4527\\
1313322224&40252L203C232L2A303023&1313322233&40252F203050212E21302A\\
1322313224&403830205B462129252F20&1322313233&405C272025342E30223D20\\
1322313314&404726202E382029503720&1322322224&402140232J292029212920\\
\addlinespace[2pt]
1322322233&40212E2325402030203G23&1322322314&40213C2A21342029583023\\
1322322323&40212E2H21362037213G2A&1322323133&4021272A2040214021302A\\
1322323223&40213C2F203020372A2128&1323222233&40212E232J282334203020\\
1323222323&40212E3D21302137204D23&2222322224&4020492050272327202720\\
2222322233&40206020252F212D202720&2222322323&402043202336204220252D\\
\addlinespace[2pt]
2223222323&4020602023362034204020&2223223223&4020402F21502040204G28\\
\end{longtable}
\endgroup

\begingroup
\begin{longtable}{@{}l@{\enspace}l@{\qquad}l@{\enspace}l@{}}
\multicolumn{4}{@{}l}{\bfseries Length 17, required weight 7}\\[2pt]
\toprule
$g_0\cdots g_9$ & Pairs for $t=1,\ldots,11$ & $g_0\cdots g_9$ & Pairs for $t=1,\ldots,11$\\
\midrule
\endhead
\bottomrule
\endfoot
1141141145&205E407D20202E72404020&1141141235&2G504I4020202G4140A120\\
1141141244&2G3B40592F202050534G20&1141141325&2H6A405520202A50404I20\\
1141141334&2H604I582F202050546E20&1141141415&2050406220202B6F424020\\
1141141424&203B403720202B414B4020&1141141514&2050404120203A50404020\\
1141142135&2E5E4A3034202G50577025&1141142144&2E60403G2B202050402A25\\
\addlinespace[2pt]
1141142225&2H23403034202A4A584026&1141142234&2H3I403C2C202035404026\\
1141142315&2E3L30A034202B304C4I20&1141142324&50304A3F20202B33334920\\
1141143125&2H6D5B4234202820235650&1141143134&2H604022522B2020226050\\
1141143215&2G5648422L20289D47A02I&1141144115&207F40602L20288F602I2I\\
1141231235&805023402A203940366E20&1141231244&A0354049502030404I2229\\
\addlinespace[2pt]
1141231325&404D304D2A20205B367020&1141231334&50502235602020504C2229\\
1141231415&2A52605520202B4K424020&1141231424&503544502A202B4J402220\\
1141231514&2A503042212030404C7I20&1141232135&804G23472F20603D235824\\
1141232144&50405056202G2K353C2231&1141232225&4023507F2F2B2030234324\\
1141232234&5072584E203C20353C22A4&1141232315&414E306E20242BA04G5L20\\
\addlinespace[2pt]
1141232324&50355G45202C2B35402224&1141232414&5041594520242K44405C21\\
1141233125&3E4E23405020297120608B&1141233134&50402235632G2070222244\\
1141233215&3E4023402L202B2134602I&1141233224&50905A492J242B2140227C\\
1141233314&504121542E2030444I602A&1141234115&2A4D604D2L24228066442I\\
1141234124&51507D352J2C2069402232&1141234214&5G4130442E2420594C672A\\
\addlinespace[2pt]
1141241144&2A35523G29202I363F22A6&1141241234&50506043292B20303F225E\\
1141241324&5035303C29242E70542224&1141241414&2A50403020242E4E3G2521\\
1141242134&9035303I5D20207022225E&1141242224&512240225K203621502270\\
1141242314&5030303J2920394070A02A&1141243124&A035303951242080402233\\
1141321325&406040722B205040635020&1141321334&506022405F203H40702D29\\
\addlinespace[2pt]
1141321415&2B5345542020245040A620&1141321424&50354DA02B2024505F2F20\\
1141321514&2B6030502120344I476D20&1141322225&402370202F205C35304024\\
1141322234&407560222B2H9835212D6H&1141322315&2F6F30602B2524BD403720\\
1141322324&40354F50202C2450312E24&1141322414&2F6D402121253446304021\\
1141323125&406F30352G20392021765D&1141323134&406030222G2H303F202B52\\
\addlinespace[2pt]
1141323215&4148305020253A21406825&1141323224&40354060202C3A70402B68\\
1141323314&4160307021253470402B25&1141324115&2B7H406A2L2024675M2I2I\\
1141324124&503530352J25243G702E32&1141331234&506G22502B203H32212550\\
1141331324&406830222B252480502524&1141331414&2B4159212125367B335821\\
1141332134&506822603020394120264F&1141332224&406G4D2230253A70602665\\
\addlinespace[2pt]
1141333124&516022535F202480702I33&1141411415&205A404G20202540404020\\
1141411424&2035403220204043452F20&1141412315&2F45405J20202546305120\\
1141412324&50404D6F20264135302E20&1141412414&2F50403020262549304920\\
1141413215&2G45486F20209H70347420&1141413224&2K8A402220264024312E2G\\
1141414115&2045404F2020253G682H20&1141414124&2050403020265D3G432E2H\\
\addlinespace[2pt]
1141421324&503540302C204130702520&1141422224&402240202G20402460262D\\
1141423124&503548302H2043305A2H2D&1142132135&8060233031206130233231\\
1142132144&8E3F443B5C202K35602231&1142132225&402353303120292F503454\\
1142132234&503I8A30512E202F4F2290&1142132315&413L303030202B2G504L23\\
1142132324&5030303B25242B2G3FA020&1142133125&906F233B49202028233442\\
\addlinespace[2pt]
1142133134&91602222502E20285L2245&1142133215&3F68234040202B28206470\\
1142133224&513B44375H242128626045&1142134115&28745D3B42222120454566\\
1142134124&9I3B5L30782C2020402I2M&1142141234&50509930252B202F40226E\\
1142141324&503B303925243H2G402420&1142142134&913I70303129202840226E\\
1142142224&5122462255242128402470&1142222225&40204020712039204F2G6H\\
\addlinespace[2pt]
1142222234&40204D205020392F332D59&1142222315&402040203720402H5B4023\\
1142222324&40204A222B25573D334020&1142223125&40235430302031205E2F5D\\
1142223134&402I49206A2E302C212B52&1142223215&41205I6A30222429545070\\
1142223224&40204022302C212C202B5E&1142224115&2B20402M3G2024203F2I67\\
1142231234&503H4H404220392F302450&1142231324&402G302258255D3K337020\\
\addlinespace[2pt]
1142232134&503F5A2E3029312B212454&1142312315&413L307A3220713D3L6020\\
1142312324&50304F3D2C204035315420&1142313215&417130983220257037722G\\
1143123125&906G23723A204029203444&1143123134&906022223025332C202250\\
1143123215&90422354302262202I5670&1143213215&9E502340402053662H6D2F\\
1231231235&4I50205050204F40207020&1231231244&4K33226M50203D403A3624\\
\addlinespace[2pt]
1231231253&4I6020314020533B2D3420&1231231325&40722L9D312050502I6C24\\
1231231334&4050203130202043452060&1231231343&4I6B2022402020802H2243\\
1231231415&3E583F5F24203642606120&1231231424&4133404630202443482224\\
1231231433&4H60225E582030534L3020&1231231514&3E503K4J24205040586E21\\
1231231523&41682G5G50205F40336020&1231232135&4L7320584B204024204020\\
\addlinespace[2pt]
1231232144&4L40225F24204B3A204029&1231232153&4K76204031204020203020\\
1231232225&40212H3130205C35205B2H&1231232234&405B2240243C203D3A2240\\
1231232243&4J312F2B31205A302H2540&1231232315&405E205324207035294J20\\
1231232324&41332040202C24462B252I&1231232333&4J50204D6E203153293020\\
1231232414&4G444A4921206E35315821&1231232423&4G302G3634205031314020\\
\addlinespace[2pt]
1231233125&3E70204040205024205K26&1231233134&404420315720243F207029\\
1231233143&4C68206052204F20203544&1231233215&3E44204M47203724204020\\
1231233224&415D205270202B7J224E29&1231233233&4C6620475D203020224020\\
1231233314&4C44206E5H204840206021&1231233323&4C66207G40204021204020\\
1231234124&92502040302C2255302236&1231234133&4C5022526A2A5H532C332L\\
\addlinespace[2pt]
1231234214&5G4420403020243H2K7029&1231234223&4C3A2H9D402050502G6021\\
1231241234&5950224031202030552093&1231241243&95312C50312020738B204I\\
1231241324&4133314141202470482030&1231241333&4B66225F4B202273292230\\
1231241414&4B50403021203631602123&1231241423&4B3E3E3033207034503021\\
1231242134&903322315720246G502040&1231242143&90312D31402020AG2F2240\\
\addlinespace[2pt]
1231242224&412140225020306E48223F&1231242233&4B302D3040203085297H3I\\
1231242314&4B30303360203640636E23&1231242323&4B302D3EA02048382J5621\\
1231243124&923320433020225240207J&1231243133&4B652222402A205L402048\\
1231243214&594420433020244M552064&1231243223&4B3H2J50452A204K2J214I\\
1231251233&3M6H22404H20302022303I&1231251323&41642D3033204E21204121\\
\addlinespace[2pt]
1231252133&4C64225060282290272241&1231252223&41212J3A33285B35273040\\
1231321325&40702L90302080503A2D24&1231321334&40522040302020402I2260\\
1231321343&4I702022302020442G2050&1231321415&3847314924202H50487H20\\
1231321424&413331403B202040702F24&1231322225&40213E2039207J24308I2G\\
1231322234&40292F2250312035202540&1231322243&40292F203E2033302G2240\\
\addlinespace[2pt]
1231322315&4070305039252H8H2B3K20&1231322324&402931462460204021302G\\
1231322333&40702290B025224029254C&1231322414&4059422124292J69307G21\\
1231322423&4129302137206823306021&1231323125&40702M3030207322203A25\\
1231323134&40572222302L29A1207F29&1231323143&40702I22302H3023202652\\
1231323215&4047206H24253924214420&1231323224&4029315024602240203525\\
\addlinespace[2pt]
1231323233&40502246202C3940212I50&1231323314&40472032242L4824208B21\\
1231323323&41702030212548212C5J21&1231324124&41333042632H2041212E35\\
1231324133&40702E223G2522412C207D&1231324214&4E3030303B202A3G2K6629\\
1231324223&412930213420642336706E&1231331234&405020464220203050204F\\
1231331243&4I70202238202034402050&1231331324&404F202255292040292030\\
\addlinespace[2pt]
1231331333&404220224025204029205G&1231331414&4042802124292E70602923\\
1231331423&41712G213725206D68203C&1231332134&404H205030202B42202240\\
1231332143&4E402059302H20372F2040&1231332224&40292I223L2C2240212B25\\
1231332233&407022303I2C204029204A&1231332314&404E2032242L3924602B23\\
1231332323&41502032212E2L23502925&1231333124&415020404G20204068207K\\
\addlinespace[2pt]
1231333133&404220223G25204041204A&1231333214&4D4220493B202C5K52204D\\
1231333223&415F20873325204240206J&1231341233&4C42224462282249212650\\
1231341323&41652F21372845212B2966&1231342133&4C65222244252035292048\\
1231342223&41292J20362550233D2040&1231412315&384H315824203149305320\\
1231412324&414064502029255C303E20&1231412333&4H42225968204340233E20\\
\addlinespace[2pt]
1231412414&384E4532212925353B6720&1231412423&4G36303242204L4B3C7020\\
1231413215&386H3150242030706B4020&1231413224&40606B22242L2971534020\\
1231413233&406E295A20263940214120&1231413314&40428021242L29213B4020\\
1231413323&4160295021264021234020&1231414124&384J6079202L2573302E29\\
1231414133&40425E2220265743232E2L&1231414214&384D4532212L25603B5226\\
\addlinespace[2pt]
1231414223&416C452121266340368G2H&1231421324&413331414020259540202D\\
1231421333&4C6E22405020224A262030&1231421414&3847403221292568402923\\
1231421423&4C363G607026208060292F&1231422224&402140204I2036405F2H25\\
1231422233&40682G2240263740232G30&1231422314&40904H21242L3921505623\\
1231422323&41364350212E2L8E603825&1231423124&413331534G20254M412035\\
\addlinespace[2pt]
1231423133&406A29224B26224K70204A&1231423214&4D429150212L2540402026\\
1231423223&41364870212E204052206K&1231431233&4B70225061263D3D213FA0\\
1231431323&416029213628412123402E&1231432133&4B60227050263H3D232047\\
1231432223&41752J21502860333D292H&1231512323&41502A7C212052443A5020\\
1231513214&3846304024205M40452323&1231513223&406C306031205J32362D26\\
\addlinespace[2pt]
1231521323&41602A30362041212D4020&1231522223&402146213C205030306F2H\\
1232132225&40212H3030205324512440&1232132234&404B225H293C242F3F224B\\
1232132243&4J312E2564204H20904B2H&1232132315&407020442920402G20402I\\
1232132324&41332040202E2B2K226020&1232132333&4J7020604B204020224020\\
1232132414&4G49883321204035312421&1232132423&4G302G3033204030313L21\\
\addlinespace[2pt]
1232133125&4L4G205H70206A24203329&1232133134&40402025602L2028742490\\
1232133143&4K402025452G31202C4M26&1232133215&3F40204047206928204129\\
1232133224&414B208H552E2480205G20&1232133233&504B206440233020204020\\
1232133314&4F4720597020342C203521&1232134124&5B4A2098302E21204C242L\\
1232134214&5B47205H302E242C582136&1232141234&504022402037242F6A206E\\
\addlinespace[2pt]
1232141324&41406050202C3H2J3C2230&1232141414&3640503320304030352030\\
1232142134&5G4B2270312L202850204D&1232142224&41215025702C2430226E3I\\
1232222225&4020412035208022902440&1232222234&402050222B31294A312440\\
1232222243&40205E2045203323312240&1232222315&402033252B22573D21402G\\
1232222324&40206025297D213D204020&1232222333&402029254023403J21602E\\
\addlinespace[2pt]
1232222414&40205H212925703D303G21&1232222423&4120432137205223303L2A\\
1232223125&40212B3030253122593629&1232223134&402I2B223C48204A20505D\\
1232223143&40712B223C3130232C6A5D&1232223215&40202B4229252170204525\\
1232223224&40205H2529502048204020&1232223233&4020295I20602150205325\\
1232223314&40442B2529482J7B203521&1232223323&41212930212566232C6025\\
\addlinespace[2pt]
1232224124&412165253B50204921612L&1232224133&404E2B223G25215I2C7057\\
1232224214&4F20902536252A2460246F&1232224223&4120572133234E204A202B\\
1232231234&404C227D2B302B5950205G&1232231243&4I3129253025203640205F\\
1232231324&402G31252B30213K21293C&1232231333&40512225B025203625203C\\
1232231414&404852252030563K302031&1232231423&4134432521254836302031\\
\addlinespace[2pt]
1232232134&404822592G43205C5F2240&1232232224&402062252G4F2041202B25\\
1232232233&40202940204D2041215G25&1232232314&40489G58203C2E65402B25\\
1232232323&41212940203C2080402025&1232233124&417320403B4H204060204E\\
1232233133&404822253G4D2038702049&1232233214&4F44204021302C246F2050\\
1232233223&4121296021302023402040&1232241233&4F49294558252141206850\\
\addlinespace[2pt]
1232241323&4134432521255K232B3243&1232242133&4D3029254I23215K282040\\
1232242223&4120502130234820682040&1232312324&413320592026292K3E6020\\
1232312333&4H5120506G20483C217020&1232312414&4G5942302126292G3E3G20\\
1232312423&4G302I306820402G3E3I28&1232313224&402E31252C482573214020\\
1232313233&4090223020266854204020&1232313314&404420252C4D2529533120\\
\addlinespace[2pt]
1232313323&415I203021264M29233E25&1232314124&414831602048252040A020\\
1232314133&40482E2520264G20238G2E&1232314214&4H48323221512520402428\\
1232314223&4134422521264020603E28&1232321324&413320402026602J352920\\
1232321333&4K4G20406523603A23302D&1232321414&504060602030402G35202G\\
1232322224&402060252E4F2565257H20&1232322233&40202E40204A2150215I25\\
\addlinespace[2pt]
1232322314&404D425020302529482H25&1232322323&41212E4620302051253025\\
1232323124&41332040207D252059202L&1232323133&404D224H2048213A252038\\
1232323214&5040204020352520402037&1232323223&41212J502035202E612045\\
1232331233&4K4D204661234D3F20402D&1232331323&415H20302126602C233F29\\
1232332133&4D6120502K236C2023382H&1232332223&41212H322126402058202H\\
\addlinespace[2pt]
1232413223&41344425212I4026402026&1232421323&4A302A30362054292D4025\\
1232422223&412044213C204020905629&1233123314&464320496220413E203633\\
1233123323&4670204070204123203221&1233124124&38572040572E204A2A2457\\
1233124133&467022A0402521502A3335&1233124214&384820318A20236820245I\\
1233124223&46342G60402066232C3355&1233132224&402C2I22602C2331202B40\\
\addlinespace[2pt]
1233132233&405G225I582C2134257H23&1233132314&404B2031262L3640202B40\\
1233132323&41502031212F4140206023&1233133124&414H20504B2A20426F2049\\
1233133133&40402022402A20372C204E&1233133214&46402031302A23602J2040\\
1233133223&414M20313F2A206C2J204D&1233141323&41622C512125402320323H\\
1233142133&4661227M60252150282040&1233142223&414M2J2130255K23282040\\
\addlinespace[2pt]
1233213224&414E2052572062202C4D20&1233213233&466H207A40204020204020\\
1233213314&464320502F204E2A203628&1233214124&384020402J2E2320402450\\
1233222224&4020502255203620482H40&1233222233&40202C3040266147236020\\
1233222314&40482E502C2L362A702H3B&1233222323&41212C31212F6640205B23\\
1233223124&4191206D4C2A2320402050&1233223133&40702270622A2150532038\\
\addlinespace[2pt]
1233223223&41212C50212F202E2J2050&1233231323&416820302126402C20482F\\
1233232223&41212H70212A602C267B2H&1233313223&415F2052702A76372H7023\\
1233321323&466020704C204031204020&1233322223&41212F7D5520503H2H5D2H\\
1234132223&41592J2136263G22302040&1234213223&46342I603F248A2640205F\\
1234222223&41204620432059223B2540&1241241323&453G30323225202366263G\\
\addlinespace[2pt]
1241242133&9030263J4021209D212040&1241242223&45213G2136232023402040\\
1241322224&4021402050212820604425&1241322233&40772G224I26283F232G30\\
1241322314&406L3M21234F2820406A20&1241322323&41393E482140202D402G25\\
1241323133&406F26223G26283E23204G&1241323223&41393G802140202D40203H\\
1241331323&416826213626202C4F372D&1241332223&417E2J213126202C4J282H\\
\addlinespace[2pt]
1241413223&416K4821212I4A25462326&1241421323&4538363031232H25303720\\
1241422223&41214I203C2341255A3G2H&1242132224&41213G2240202AA4282040\\
1242132233&4530273C60212A362C204B&1242132314&4530303126206024205A24\\
1242132323&4530273126253D23672A21&1242133133&456F22224021206040204D\\
1242222224&4020402040204020402040&1242222233&40204E2040203D20402F40\\
\addlinespace[2pt]
1242222314&4020392070204020634824&1242222323&4120392177263D2D603920\\
1242223133&402J2C204521253G402050&1242223223&412048216E2D202D2J2A47\\
1242231323&412H30214026612C206520&1242232223&41205021312A202C202C2H\\
1242313223&412F3021502A4K3H2H5A20&1242322223&41203C2140285B30204120\\
1243132223&412D2J2036262070302540&1243222223&41203C2040242F253B2540\\
\addlinespace[2pt]
1251322223&402133215822532551402H&1252132223&41212J3530243722302040\\
1252222223&402040206C2283224A2340&1322222225&4020402070204G20602029\\
1322222234&40204D2050204G22502D44&1322222243&402038204420482040205G\\
1322222315&402033203020502K306268&1322222324&40207120292E293D352A44\\
1322222333&402029204420293C35224H&1322222414&4020402029204C2G352E6D\\
\addlinespace[2pt]
1322222423&402034204I205220352047&1322223134&402I3020506431225A4020\\
1322223224&40204720292E212C204020&1322223233&4020292E295A25A025502E\\
1322223314&40426220292E632C214321&1322223323&4021292F29236F2025542A\\
1322224133&40234I20442325204B952A&1322224223&4020382050204120502M28\\
1322231324&402G3020302C483620224E&1322231333&405026203023213B2G204E\\
\addlinespace[2pt]
1322231414&4050602021304836212050&1322232224&40206D20302C215020292L\\
1322232233&4020292C304D2044202940&1322232314&4070372C2130365020493B\\
1322232323&402129A0203C2550214940&1322233133&404226204356203B2J223C\\
1322233223&4021292D503G25442C202A&1322241323&4023342030233K3H212040\\
1322242223&4020372030203K202A2040&1322313224&402E3H205A482129645420\\
\addlinespace[2pt]
1322313233&406C262H525C2E70236220&1322313314&406C3H202G6020296K3420\\
1322322224&402040202G2A21293B2920&1322322233&40202G2A5048204B203A2D\\
1322322314&4068402A213020293B302H&1322322323&40213760205M2043213A2A\\
1322323133&4053262A2L4B20402J3026&1322323223&40213770205F2040602M26\\
1322331323&4070262B30302H4321A02H&1323132314&4068302621303640206140\\
\addlinespace[2pt]
1323132323&4032303020304040205323&1323133133&40422120437020442C2223\\
1323222224&402041202E2636263B2542&1323222233&40202E262E692340203G20\\
1323222323&40212E3720302340204823&1332222224&4020422067204020702144\\
1332222233&40202C2040212A4B3I2550&1422222224&402040208220402060202A\\
2222222225&4020402040205020422025&2222222234&4020402048205F20402D25\\
\addlinespace[2pt]
2222222324&402040204720562A4D2A25&2222222333&40204D2069204A20442G25\\
2222223224&40204020442A602890282K&2222223233&40204K20252C7920602840\\
2222232224&40204D20422836282J262I&2222232233&40205D20252C232A2J262I\\
2222232323&4020496A213C23933B2040&2222322224&40204420402636262J2620\\
2222322233&40206020252A234B20402D&2222322323&402042A321442042217K2A\\
\addlinespace[2pt]
2223222323&4020694D2142204020402F&2223223223&4020404021422040206028\\
\end{longtable}
\endgroup
\subsection{One violating window for each trail}\label{fivegap:trails}
For each nonzero count $c$ in Section~\ref{fivegap:joint} the next
two tables give exactly $c$ distinct local orderings. Rows with a
blank left column continue the previous $H$. Each six-character entry
has the form \texttt{xxxYta}. The first three characters encode an
integer in hexadecimal. Order the nonroot vertices of outdegree two
by increasing four-bit value. Bit $j$ of the integer, starting with
the least significant bit at $j=0$, prescribes the first exit at
the $j$th such vertex. Zero chooses the smaller edge, one the larger.
At the root use the prescribed least edge first.

The letter \texttt{Y} takes values \texttt{A}, \texttt{B}, \texttt{C},
\texttt{D} for lengths $8,10,12,17$ respectively. The last two
characters give the shift $t$ and start $a$ in the digit convention
of Section~\ref{fivegap:certs}. Follow the exits for $23$ steps and
check that the difference window has weight below $2,3,4,6$,
respectively. The determinant count proves that these witnesses
exhaust the trails, including those related by a symmetry of $H$.
\begingroup
\setlength{\tabcolsep}{3pt}
\begin{longtable}{@{}l*{8}{l}@{}}
\toprule
$H$ & \multicolumn{8}{l}{\makebox[0pt][l]{Local orderings and violating windows}}\\
\midrule
\endhead
\bottomrule
\endfoot
00160734&09ABB2&09BAB5&09EC85&09FA10&0BAC83&0BBB8L&0BEBB2&0BFA10\\*
&0D0A1I&0D1A1I&0D2A1I&0D3C1E&0D4C10&0D5A10&0D6B67&0D7A10\\*
&0DAA1I&0DBA7A&0DEB8C&0DFA10&0F0A1I&0F1A1I&0F2A1I&0F3C1E\\*
&0F4C10&0F5A10&0F6A73&0F7A10&0FAA1I&0FBB65&0FEAB4&0FFA10\\
\addlinespace[2pt]
01061259&054B2K&055A2E&056A7A&057B2I&05CB2K&05DA72&05EA23&05FB2I\\
\addlinespace[2pt]
010A1255&054B52&055A2E&056A10&057A10&05CA28&05DA7M&05EA10&05FA10\\*
&065B93&067A10&075AB4&077A10&07CAB2&07DB64&07EA10&07FA10\\
\addlinespace[2pt]
0121144B&0A2A31&0A3A98&0A6A31&0A7AA7&0AAB38&0ABBBM&0AEABH&0AFA77\\*
&0B2A73&0B3AA1&0B6BB6&0B7A91&0BAA81&0BBA3D&0BEA73&0BFA3D\\*
&0CBC52&0CFB4D&0EBA73&0EFA89&0FAB4L&0FBABD&0FEC57&0FFB35\\
\addlinespace[2pt]
01411827&0B2A2E&0B3A2E&0B6A9C&0B7A37&0BAA2B&0BBA2B&0BEABM&0BFA46\\*
&0DAA9L&0DBB8L&0DEAB3&0DFA23&0F3B8D&0F7AB6&0FAB4K&0FBB63\\*
&0FEA26&0FFA45&&&&&&\\
\addlinespace[2pt]
01621C24&052A83&053A37&056AA3&057A10&05AC3D&05BC39&05EA77&05FA10\\*
&06AB6K&06BAA4&06EB63&06FA10&073A9D&077A10&07AA77&07BB3F\\*
&07EA89&07FA10&&&&&&\\
\addlinespace[2pt]
020A1155&060A1I&062A10&064A1I&066A10&070A1I&072A10&074A1I&076A10\\
\addlinespace[2pt]
021C1660&064A1I&065C1E&066C10&067A10&074A1I&075C1E&076C10&077A10\\
\addlinespace[2pt]
022C1650&054B1A&055A8M&056A89&057A10&05CA82&05DA80&05EB17&05FA10\\*
&064A1I&065A1I&066A9L&067A10&074A1I&075A1I&076A8C&077A10\\*
&07CA1I&07DA9D&07EA8D&07FA10&&&&\\
\addlinespace[2pt]
02641C21&0B4B1A&0B5A91&0B6A91&0B7B38&0BCA89&0BDAB1&0BEAB1&0BFA10\\*
&0D0A1I&0D1A1I&0D2A1I&0D3A1I&0D4A1I&0D5B6J&0D6A1I&0D7AA3\\*
&0D8B66&0D9C1E&0DAAAA&0DBA10&0DCBA1&0DDB4C&0DEAAE&0DFA10\\*
&0F0A1I&0F1A1I&0F4A1I&0F5A76&0F6AB4&0F7B8B&0F8A7D&0F9AAE\\*
&0FCB32&0FDB5D&0FED58&0FFA10&&&&\\
\addlinespace[2pt]
04622914&038A1I&039C10&03AC1E&03BA10&&&&\\
\addlinespace[2pt]
04642A11&078A1I&079A42&07AC1E&07BB7E&07CB7J&07DC10&07EA4C&07FA10\\
\addlinespace[2pt]
08412117&0B1A27&0B3A2A&0B5A6A&0B7A71&0E0A77&0E1A29&0E4A6E&0E5A5F\\*
&0E8A2D&0E9A2D&0ECC27&0EDA97&0F0A7A&0F1C25&0F2A62&0F3A6L\\*
&0F4A26&0F5A23&0F6A29&0F7A74&0F8A5L&0F9A91&0FCA27&0FDA23\\
\addlinespace[2pt]
08522524&038A1I&039A7E&03AA7L&03BA10&&&&\\
\addlinespace[2pt]
08542621&078A1I&079B5J&07AB5G&07BA4D&07CA41&07DB5J&07EB5F&07FA10\\
\addlinespace[2pt]
08622514&029B7J&02BA10&038A1I&039A94&03AB7D&03BA10&03CA1I&03DA1I\\*
&03EA96&03FA10&&&&&&\\
\addlinespace[2pt]
08642611&048ABE&049A77&04CA59&04DA7A&058A55&059B5L&05AA72&05BA52\\*
&05CABH&05DA86&05EA75&05FA10&078A1I&079A1I&07AA85&07BAA3\\*
&07CA5C&07DAA6&07EB5E&07FA10&&&&\\
\addlinespace[2pt]
09423049&0A2A5L&0A3A98&0A6A2E&0A7A2E&0AAA26&0ABA23&0AEC94&0AFA92\\*
&0B2A2B&0B3C92&0B6A2E&0B7A2B&0BAAB6&0BBA23&0BEA74&0BFA5G\\*
&0D3A5K&0DBA5K&0F3A77&0F6A5H&0F7AB2&0FBA23&0FEA5H&0FFA26\\
\addlinespace[2pt]
11064298&034A20&035A2E&03CA20&03DA2I&&&&\\
\end{longtable}
\endgroup
\par
For example, at $H=\texttt{80210517}$ the first edge is $3$ and the
vertices with a choice are $3,6,7,9,11,12,13,14$ in that order.
The entry \texttt{032A5A} has set bits $1,4,5$. Starting at the
root $1$ gives the following edges in decimal notation,
\[
 3,6,13,26,20,9,18,5,11,23,14,28,25,19,7,15,30,29,27,22,12,24,17 .
\]
At $a=10$ and $t=5$ the two length-eight factors are
$\texttt{01110011}$ and $\texttt{01111011}$. Their distance is
one, so this trail violates $P(8)\le6$.
\begingroup
\setlength{\tabcolsep}{3pt}
\begin{longtable}{@{}l*{8}{l}@{}}
\toprule
$H$ & \multicolumn{8}{l}{\makebox[0pt][l]{Local orderings and violating windows}}\\
\midrule
\endhead
\bottomrule
\endfoot
110A4294&02FC65&034B2G&035A2E&036A2B&037A2E&03CA28&03DA2I&03FB65\\
\addlinespace[2pt]
11224489&05FA3E&062C32&063A37&06AB38&06BB7L&06EA32&06FC34&072B7C\\*
&073A39&07AC38&07BC39&07FB36&&&&\\
\addlinespace[2pt]
11824825&05EA8L&05FA10&072C35&073A10&076A2E&07AB59&07BA10&07EA2B\\*
&07FA10&&&&&&&\\
\addlinespace[2pt]
120A4194&02AA2A&02EC1F&03AC10&03EA28&&&&\\
\addlinespace[2pt]
120C4291&0ACA70&0ADA2A&0BCA23&0BDB9I&0BEA26&0BFA7D&0D8A9K&0D9D28\\*
&0DAA2E&0DBA2E&0DCAAG&0DDA2B&0DEA29&0DFA2E&0ECA7M&0EDB9D\\*
&0F8A23&0F9A28&0FAA9D&0FBAAG&0FCA23&0FDA27&0FED20&0FFA7C\\
\addlinespace[2pt]
1A486081&074A26&075A2B&076A23&077A28&07CA29&07DA2E&07EA26&07FA2B\\
\addlinespace[2pt]
1A886041&050AAB&051A10&054A5M&055A10&056AAH&057A10&070A28&071A10\\*
&074A5L&075A10&076AAH&077A10&07CA2E&07DA10&07EA2B&07FA10\\
\addlinespace[2pt]
28824115&064A1I&065A10&06CA6K&06DA10&070A1I&072A1I&074A1I&075A10\\*
&076A1I&077A10&07CA6F&07DA10&&&&\\
\addlinespace[2pt]
2A885041&074A1I&075A10&076A1I&077A10&07CA1I&07DA10&07EA1I&07FA10\\
\addlinespace[2pt]
80110527&032A5K&033A5A&036A5K&037A68&072A5G&073A35&076A5G&077A36\\*
&0A0A5B&0A1A3A&0A2A5L&0A3A54&0A4A9B&0A5A3B&0A6A5L&0A7AA2\\*
&0B2A39&0B3A3C&0B6A3A&0B7A3C&0E0AA6&0E1A34&0E2A32&0E3A9K\\*
&0E4A59&0E5A35&0E6A32&0E7A52&0F2A64&0F3A5F&0F6A53&0F7A5F\\
\addlinespace[2pt]
80210517&032A5A&033A72&036A82&037A68&03AA85&03BA5K&03EA61&03FA61\\*
&063A5J&067B6L&073A5J&077A74&07AA88&07BA5K&07EA53&07FA45\\*
&0A0AA7&0A1B96&0A2A4A&0A3A36&0A4A84&0A5A4C&0A6A66&0A7A37\\*
&0A8A3A&0A9A71&0AAA7M&0ABB36&0ACA3B&0ADABD&0AEB6C&0AFB37\\*
&0B2A49&0B3B9I&0B6A5G&0B7A8B&0BAA7M&0BBB6L&0BEA7C&0BFA7C\\*
&0E0A77&0E2A64&0E3A34&0E4A5H&0E6A79&0E7A35&0E8A38&0E9A42\\*
&0EAA8L&0EBABH&0ECA39&0EDB91&0EEB9B&0EFA7A&0F0B6C&0F2A6A\\*
&0F3A85&0F4A5H&0F6A5G&0F7AA1&0FAA6A&0FBA66&0FEA85&0FFA44\\
\addlinespace[2pt]
81221449&022A32&023A88&026A32&027B84&02AAA6&02BAA2&02EA64&02FA56\\*
&032A58&033B85&036AA7&037A82&03AA82&03BA3D&03EA78&03FA3D\\*
&04BAA4&04FA82&06BA74&06FA84&07AA89&07BA69&07EAA4&07FAA3\\
\addlinespace[2pt]
81421825&032A82&033A36&036A92&037A37&03AAA4&03BB59&03EA54&03FA46\\*
&05AA8L&05BA9L&05EA82&05FA86&073BBB&077AAF&07AABA&07BB5D\\*
&07EAA6&07FA45&&&&&&\\
\addlinespace[2pt]
820C1251&058B2K&059A5A&05AAB1&05BABG&05CA9F&05DB10&05EB2I&05FA71\\*
&078B2K&079BA3&07AA9I&07BA5A&07CAB1&07DA8I&07EB2I&07FB10\\*
&088A5B&089A81&08CB9B&08DB1K&098AB1&099B1J&09ABAH&09BA55\\*
&09CB73&09DAB1&09EAB1&09FBAK&0C8BAA&0C9AB1&0CCA59&0CDB1K\\*
&0D8B1G&0D9B1J&0DAA8G&0DBB9K&0DCA54&0DDA8A&0DEBA3&0DFA53\\*
&0F8A7B&0F9AB1&0FAB1G&0FBB77&0FCABF&0FDBAD&0FEA54&0FFAB1\\
\addlinespace[2pt]
88422115&031A6F&033A73&035A6A&037A8L&060A78&061B7L&064B6E&065B4B\\*
&068A75&069A72&06CAB9&06DA8K&070A8C&071ABM&072A63&073B6J\\*
&074A78&075A77&076A6L&077A73&078B42&079A8D&07CB7B&07DA7A\\
\addlinespace[2pt]
9101408B&05BA57&07BA3E&07EA55&07FA3E&0A2BBK&0A3A38&0A6A9J&0A7A36\\*
&0B2A4L&0B3A9H&0B6A4L&0B7A7M&0BAA31&0BBA4F&0BEA31&0BFA4F\\*
&0DBA58&0E2A7C&0E3A39&0E6A9F&0E7A37&0F2A4L&0F3A9D&0F6A4L\\*
&0F7BB8&0FBA4F&0FEA56&0FFA4F&&&&\\
\end{longtable}
\endgroup
\par

\section*{Declaration of AI-Assisted Research and Writing}

The author conceived the central ideas of this work, including the observation that the individual optima of the maximum partial Hamming correlation at different window lengths may be mutually incompatible for frequency-hopping sequence sets, and the proposal to establish joint lower bounds on the maximum partial Hamming correlation across multiple window lengths. AI tools were used to assist with the mathematical derivations and the preparation of the manuscript.

\phantomsection

\end{document}